%% file: main.tex
\pdfoutput=1
\documentclass[11pt]{article}

\usepackage[T1]{fontenc}
\usepackage[utf8]{inputenc}
\usepackage{lmodern}
\usepackage[margin=1in]{geometry}
\usepackage{amsmath,amssymb,amsthm}
\usepackage[authoryear]{natbib}
\bibpunct{(}{)}{;}{a}{,}{,}
\usepackage{graphicx}
\usepackage{booktabs}
\usepackage{array}
\usepackage{float}
\usepackage{url}
\usepackage{xcolor}
\usepackage{microtype}
\usepackage[colorlinks=true,linkcolor=blue!50!black,citecolor=blue!50!black,urlcolor=blue!50!black,bookmarksnumbered]{hyperref}

\allowdisplaybreaks
\AddToHook{env/table/begin}{\setlength{\belowcaptionskip}{6pt}}
\hypersetup{pdftitle={Learning Individualized Dose Rules from Delayed Outcomes with Auxiliary Guidance},pdfauthor={Kuancheng Ye, Hanwen Ye, Annie Qu}}

\newcounter{algorithm}
\renewcommand{\thealgorithm}{\arabic{algorithm}}
\NewDocumentEnvironment{algorithm}{O{}}{%
  \refstepcounter{algorithm}%
  \par\medskip\noindent
  \begin{minipage}{\linewidth}%
  \hrule height 0.8pt\relax
  \smallskip
  \begingroup
  \small
  \RenewDocumentCommand{\caption}{m}{%
    \par\noindent\textbf{Algorithm \thealgorithm} ##1\par
    \smallskip\hrule\smallskip
  }%
}{%
  \par\smallskip
  \hrule height 0.8pt\relax
  \endgroup
  \end{minipage}%
  \medskip
}%
\newcounter{algorithmicline}
\newcounter{algorithmicindentlevel}
\newlength{\algorithmicindent}
\newcommand{\algorithmicprintindent}{%
  \hspace*{\dimexpr\value{algorithmicindentlevel}\algorithmicindent\relax}%
}
\NewDocumentEnvironment{algorithmic}{O{}}{%
  \setcounter{algorithmicline}{0}%
  \setcounter{algorithmicindentlevel}{0}%
  \begin{list}{}{%
    \setlength{\labelwidth}{4.6em}%
    \setlength{\leftmargin}{5.2em}%
    \setlength{\labelsep}{0.6em}%
    \setlength{\itemsep}{0.15em}%
    \setlength{\topsep}{0.15em}%
    \setlength{\parsep}{0pt}%
    \setlength{\partopsep}{0pt}%
    \setlength{\listparindent}{0pt}%
  }%
}{%
  \end{list}%
}%
\providecommand{\Require}{\item[\textbf{Require:}] }
\providecommand{\State}{\stepcounter{algorithmicline}\item[\arabic{algorithmicline}:]\algorithmicprintindent}

\providecommand{\For}[1]{\stepcounter{algorithmicline}\item[\arabic{algorithmicline}:]\algorithmicprintindent\textbf{for} #1 \textbf{do}\addtocounter{algorithmicindentlevel}{1}}
\providecommand{\EndFor}{\addtocounter{algorithmicindentlevel}{-1}\stepcounter{algorithmicline}\item[\arabic{algorithmicline}:]\algorithmicprintindent\textbf{end for}}

\providecommand{\Return}{\textbf{return} }

\newtheorem{theorem}{Theorem}
\newtheorem{corollary}{Corollary}
\newtheorem{lemma}{Lemma}
\newtheorem{proposition}{Proposition}
\newtheorem{assumption}{Assumption}

\theoremstyle{remark}
\newtheorem{remark}{Remark}

\newcommand{\R}{\mathbb R}
\newcommand{\E}{\mathbb E}

\newcommand{\Fclass}{\mathcal F}
\newcommand{\Fint}{\mathcal F_{\phi}^{\mathrm{int}}}

\newcommand{\argmax}{\operatorname*{arg\,max}}
\newcommand{\one}{\mathbf 1}

\newenvironment{keywords}{\par\smallskip\noindent\textbf{Keywords:} }{\par\bigskip}

\makeatletter
\newcommand{\startsupplement}{%
  \setcounter{section}{0}\setcounter{subsection}{0}\setcounter{equation}{0}%
  \setcounter{table}{0}\setcounter{figure}{0}\setcounter{algorithm}{0}%
  \renewcommand{\thesection}{\Alph{section}}%
  \renewcommand{\figurename}{Web Figure}\renewcommand{\tablename}{Web Table}%
  \counterwithin{equation}{section}%
  \counterwithin{theorem}{section}\counterwithin{corollary}{section}\counterwithin{lemma}{section}%
  \counterwithin{proposition}{section}\counterwithin{assumption}{section}\counterwithin{remark}{section}%
  \setcounter{theorem}{0}\setcounter{corollary}{0}\setcounter{lemma}{0}%
  \setcounter{proposition}{0}\setcounter{assumption}{0}\setcounter{remark}{0}%
  \renewcommand{\theHsection}{web.\Alph{section}}%
  \renewcommand{\theHsubsection}{web.\Alph{section}.\arabic{subsection}}%
  \renewcommand{\theHequation}{web.\Alph{section}.\arabic{equation}}%
  \renewcommand{\theHtable}{web.\arabic{table}}\renewcommand{\theHfigure}{web.\arabic{figure}}%
  \renewcommand{\theHtheorem}{web.\Alph{section}.\arabic{theorem}}%
  \renewcommand{\theHcorollary}{web.\Alph{section}.\arabic{corollary}}%
  \renewcommand{\theHlemma}{web.\Alph{section}.\arabic{lemma}}%
  \renewcommand{\theHproposition}{web.\Alph{section}.\arabic{proposition}}%
  \renewcommand{\theHassumption}{web.\Alph{section}.\arabic{assumption}}%
  \renewcommand{\theHremark}{web.\Alph{section}.\arabic{remark}}%
  \renewcommand\@seccntformat[1]{\ifcsname format@##1\endcsname\csname format@##1\endcsname\else\csname the##1\endcsname\quad\fi}%
  \addtocontents{toc}{\protect\setcounter{tocdepth}{2}}%
  \begin{center}
  {\LARGE Supplementary Materials for ``Learning Individualized Dose Rules from Delayed Outcomes with Auxiliary Guidance''\par}
  \vspace{.8em}{\large Kuancheng Ye, Hanwen Ye, and Annie Qu\par}
  \end{center}\bigskip}
\newcommand\format@section{Web Appendix~\thesection.\quad}
\makeatother

\title{Learning Individualized Dose Rules from Delayed Outcomes\\ with Auxiliary Guidance}
\author{Kuancheng Ye\\
  \small Department of Statistics, University of California, Irvine
  \and Hanwen Ye\\
  \small Department of Statistics, University of California, Irvine
  \and Annie Qu\thanks{Corresponding author: \texttt{aqu2@ucsb.edu}.}\\
  \small Department of Statistics and Applied Probability,\\ \small University of California, Santa Barbara}
\date{}

\begin{document}
\maketitle
\addtocontents{toc}{\protect\setcounter{tocdepth}{-1}}

\input{sections/abstract}
\input{sections/introduction}
\input{sections/methods}
\input{sections/theory}
\input{sections/simulations}
\input{sections/realdata}
\input{sections/discussion}

\section*{Acknowledgments}

The authors used AI assistants (Claude, Anthropic; Codex, OpenAI) to help check the analysis code and to assist with writing and editing. The authors reviewed all such output and take full responsibility for the content of the paper.

\section*{Funding}

This research was supported by the National Science Foundation (DMS-2627378, CDS\&E-MSS-2401271) and the National Cancer Institute (R01CA297869).

\section*{Conflict of Interest}

None declared.

\section*{Ethics Statement}

This study is a secondary analysis of retrospective records from the University of California COVID Research Data Set (UC CORDS), a limited data set of electronic health records of patients tested for COVID-19 at University of California medical centers, accessed under a data use agreement. The institutional review boards of the University of California Health campuses determined that research use of UC CORDS is not human subjects research.

\section*{Data Availability}

The UC Health electronic health records used in Section~\ref{sec:realdata}, and the patient-level data derived from them, cannot be shared under institutional data governance. Code for the simulations and clinical analysis, and the aggregate results behind the tables and figures, are available at \mbox{\url{https://github.com/YYKKCC-kevin/DASH/tree/v1.1.0}} \citep[version 1.1.0;][]{ye2026dashidr}.

\section*{Supplementary Materials}

Web Appendices, Tables, and Figures referenced in Sections~\ref{sec:method}--\ref{sec:discussion} follow the references. The code for the simulations and clinical analysis and the aggregate results are available at \url{https://github.com/YYKKCC-kevin/DASH/tree/v1.1.0} (version 1.1.0).

\bibliographystyle{biom}
\bibliography{biblio}

\clearpage
\startsupplement

\noindent These Supplementary Materials accompany the main paper. Web Appendices~\ref{web-sec:setup}--\ref{web-sec:theory} give the complete development of the working target, the learners and the theory that the main paper summarizes in Sections~\ref{sec:method} and~\ref{sec:theory}; Web Appendix~\ref{web-app:target_distinctions} distinguishes the working, fixed-state and deployed values; Web Appendices~\ref{web-app:setup_proofs}--\ref{web-app:anchor_selection} contain the proofs; Web Appendices~\ref{web-xsec:simulation}--\ref{web-app:sim-critic} the extended simulation study; and Web Appendix~\ref{web-app:realdata} the tirzepatide application. Sections, tables, figures, equations and results cited without the prefix ``Web'' and without a letter in their number are those of the main paper.

{\setcounter{tocdepth}{2}\renewcommand{\contentsname}{Contents}\tableofcontents}
\clearpage

\input{supplement/sections_setup.tex}
\input{supplement/sections_methods.tex}
\input{supplement/sections_theory.tex}
\input{supplement/appendices_targets.tex}
\input{supplement/appendices_theory_proofs.tex}
\input{supplement/sections_simulations.tex}
\input{supplement/appendices_simulations.tex}
\input{supplement/appendices_realdata.tex}

\end{document}

%% file: sections/abstract.tex
\begin{abstract}
Learning individualized doses is difficult when the primary outcome appears after several decisions. Frequent auxiliary measurements add information but can favor doses that are suboptimal for that outcome. We study how auxiliary feedback of uncertain alignment affects continuous-dose learning from a delayed outcome, and what a critic fitted to the primary outcome adds. The learners share a localized loss with window-reward, auxiliary-reward, or critic-guided weights. The target is a primary working value over observed histories, not a deployed policy's return. With fixed weights, exact unpenalized hard-loss minimization over a fixed-dimensional interior continuous-dose rule class attains cube-root working-criterion regret up to logarithms. Under affine calibration, shaped regret bounds primary working-value regret, allowing for misalignment. In simulations, auxiliary weighting helped when the signal agreed with the primary outcome and often hurt when it was weak or biased. Among the variants tested in a constructed shared-bias setting, the primary-fitted critic improved the fixed-state score in larger samples. In 228 tirzepatide-treated patients, the combined learner and its matched primary-only version had mean primary fitted-Q scores, conditional on the recorded window structure, that both rounded to a 0.599 percentage-point hemoglobin A1c decrease per window. Across 30 patient-level partitions, adding body mass index and the critic changed the score by a median of 0.001 under the primary model and 0.003 under a linear one, with no consistent gain.
\end{abstract}
\begin{keywords}
Auxiliary outcome; Continuous treatment; Delayed outcome; Dynamic treatment regime; Outcome weighted learning; Precision medicine.
\end{keywords}

%% file: sections/introduction.tex
\section{Introduction}
\label{sec:introduction}

Frequent auxiliary measurements can improve dose learning when the primary outcome is delayed, but they can also favor doses that are suboptimal for that outcome. A clinician may adjust a dose several times before the next assessment of the primary outcome, while intermediate measurements give more frequent information about the patient's response. Our motivating tirzepatide cohort contains repeated dose records, a delayed hemoglobin A1c (HbA1c) outcome, and more frequent body-weight measurements from which we derive changes in body mass index. A dose rule trained only on the delayed outcome must attribute a window-level response to several decisions; a rule trained on the auxiliary measurements receives denser supervision but may optimize a different clinical objective.

Dynamic treatment regimes provide a framework for sequential treatment decisions \citep{murphy2003optimal,moodie2007demystifying,zhang2013robust,chakraborty2013statistical,chakraborty2014dynamic}, including estimation of the value of a specified regime from trials or observational records \citep{wahed2004optimal,young2011comparative,yang2018modeling}. Q-learning and A-learning model future outcomes or treatment contrasts \citep{moodie2012qlearning,schulte2014q,wallace2015doubly}, with extensions to censored outcomes and indefinite horizons \citep{goldberg2012q,ertefaie2018constructing}. Outcome weighted learning instead estimates decision rules through reward-weighted objectives \citep{zhao2012estimating,zhao2015new}, and related classification and tree-based methods also optimize the rule directly \citep{zhang2018c,tao2018tree}. Continuous-dose longitudinal rules have been studied through regret regression \citep{rosthoj2006regret,henderson2010regret,barrett2014doubly}, doubly robust estimation of dosing strategies \citep{schulz2021doubly}, simulation from pharmacokinetic models \citep{rich2014simulating,rich2016optimal}, and mechanistic models of HIV dynamics \citep{prague2012treatment}. Repeated-measures and joint-modeling methods address longitudinal endpoints and use a marker to predict a later outcome \citep{huang2015optimization,seewald2020sample,zhang2023trajectory,proustlima2009development,taylor2013real}.

Our learners build on two precedents. \citet{chen2016personalized} localize outcome weighted learning for a single continuous dose, giving weight to observed doses near the proposed one because exact agreement is too restrictive \citep[see also][]{fan2016comments,kallus2018policy}, and \citet{ye2024stage} relax agreement with a whole treatment sequence to stepwise matching. Neither uses an auxiliary outcome. \citet{fei2026learning} do use intermediate outcomes: they infer latent states from several domains and combine them with patient-specific weights into a composite reward consistent with the long-term final outcome, which is used to learn an individualized rule for an early treatment decision. We ask a different question: how does auxiliary feedback whose alignment with the primary outcome is uncertain affect the learning of several continuous doses from one delayed window-level outcome? The auxiliary outcome guides learning and does not replace the endpoint, which would require validating it as a surrogate \citep{buyse2000validation,alonso2015relationship,parast2016robust}.

To answer it, we propose DASH-IDR and compare it with two reference learners that share its localized continuous-dose loss and differ only in their step weights. DWL-IDR weights each decision by the delayed window reward alone, and AUX-IDR by the auxiliary reward alone. DASH-IDR combines the two: a working reward model fitted to the window rewards defines a critic, which adjusts the auxiliary rewards that fit the dose rule. The reference learners help assess when auxiliary information improves learning and when the primary-only learner is preferable.

The analytical target is a primary working value averaged over observed histories. It differs from the cumulative return obtained when a deployed policy changes later patient states, and neither the theory, the simulations nor the observational analysis identifies the clinical effect of deploying the full longitudinal rule.

The theory separates learning from alignment. For fixed step weights, a finite-sample bound separates sampling, localization, surrogate, penalty and optimization errors, and exact unpenalized hard-loss minimization over an interior continuous-dose class attains class-relative regret of order \((\log n/n)^{1/3}\), with arbitrary dependence among the decisions of a subject. A calibration condition then bounds the regret in the primary working value by the regret in the critic-shaped criterion plus an alignment error, and shows when stronger shaping lowers that error. In a discounted Markov decision process, shaping also preserves a policy that is greedy for both the optimal auxiliary action values and the critic.

The simulations show where auxiliary weights help and where a weak or biased signal makes the auxiliary learners worse than the primary-only learner: DASH-IDR matched or exceeded DWL-IDR when the auxiliary signal was informative, and DWL-IDR was preferable in most settings with a weak or biased signal. A second design, in which the auxiliary signal and the logged doses share a bias, separates the contributions of the critic and of the auxiliary stream; there the critic fitted to the primary outcome improved on a version without it when 500 or more subjects were available. In the tirzepatide application, a matched comparison adds the body-mass-index reward and the critic to the primary-window term. The two signals are weakly associated there, and the added components did not consistently improve the estimated HbA1c value.

%% file: sections/methods.tex
\section{Data, working target and learners}
\label{sec:method}

\subsection{Windowed observations and the primary working value}
\label{sec:setup}

Subject \(i\in\{1,\ldots,n\}\) contributes the trajectory \(O_i=[\{(H_{ijt},X_{ijt},A_{ijt},Z_{ijt})\}_{t=1}^{T_{ij}},R_{ij}]_{j=1}^{W_i}\), independently across subjects.
Here \(H_{ijt}\) is the history available before the dose \(A_{ijt}\in[0,u]\), \(X_{ijt}\) is the state vector used by the fitted rule, and \(Z_{ijt}\) provides an auxiliary reward \(r^{\mathrm{aux}}_{ijt}\). The primary reward \(R_{ij}\) is observed only at the end of window \(j\). A rule \(f=(f_1,\ldots,f_W)\) recommends the dose \(f_j(H_{ijt})\), and decisions and windows of a subject may be dependent. The learners accommodate unequal numbers and lengths of windows; for the population theory we use a fixed design with \(W\) windows of lengths \(T_j\le T\) and suppress the subject index. Let \(\pi_{jt}(a\mid H_{jt})\) be the behavior density of the dose, \(\Pi_j=\prod_{t}\pi_{jt}(A_{jt}\mid H_{jt})\), and \(\Pi_{j,-t}=\prod_{v\ne t}\pi_{jv}(A_{jv}\mid H_{jv})\).

With a finite dose set, a natural criterion would reward a window only when every logged dose matches the rule. Following stage-aware criteria \citep{ye2024stage}, we instead average stepwise matches within a window, which changes the criterion (Web Appendix~\ref{web-sec:setup}). For continuous doses, exact matching is replaced by the conditional means
\begin{equation}
 \mu_{jt}(a,h)=\E\bigl[R_j/\Pi_{j,-t}\mid A_{jt}=a,H_{jt}=h\bigr],
 \qquad
 V^{\mathrm{add}}(f)=\sum_{j=1}^W\frac1{T_j}\sum_{t=1}^{T_j}\E\bigl[\mu_{jt}\{f_j(H_{jt}),H_{jt}\}\bigr],
 \label{eq:target_add_cont}
\end{equation}
where the outer expectation is under the observed history distribution. We call \(V^{\mathrm{add}}\) the primary working value. Under the support conditions of Proposition~\ref{web-prop:uniform_char} in Web Appendix~\ref{web-sec:setup}, its window-\(j\) contribution equals \(u^{T_j-1}\) times the mean reward obtained by following \(f\) at one uniformly chosen step and randomizing the other doses uniformly. It is therefore not the value of deploying \(f\) at every decision.

Let \(K_\phi(v)=\phi^{-1}(1-|v|/\phi)_+\) and \(\ell_\phi(v)=\min(|v|/\phi,1)\), so that \(K_\phi=(1-\ell_\phi)/\phi\). The localized working value satisfies
\begin{equation}
 V_\phi(f)=\E\Bigl[\sum_{j=1}^W\frac{R_j}{T_j\Pi_j}\sum_{t=1}^{T_j}K_\phi\{A_{jt}-f_j(H_{jt})\}\Bigr]
 =C_\phi-\E\Bigl[\sum_{j=1}^W\frac{R_j}{T_j\Pi_j}\sum_{t=1}^{T_j}\frac{\ell_\phi\{A_{jt}-f_j(H_{jt})\}}{\phi}\Bigr],
 \label{eq:value_risk_identity}
\end{equation}
where \(C_\phi=\E\sum_jR_j/(\phi\Pi_j)\) does not depend on \(f\). Minimizing the localized risk on the right therefore maximizes \(V_\phi\), which approximates \(V^{\mathrm{add}}\) for interior rules (Section~\ref{sec:theory}).

\subsection{A common localized loss}
\label{sec:method_loss}

For window \(j\), let \(g_{\theta_j}(X)\in[0,u]\) be a neural dose rule with parameter \(\theta_j\in\R^P\), \(\theta=(\theta_1,\ldots,\theta_W)\), and \(\Delta_{ijt}(\theta)=|A_{ijt}-g_{\theta_j}(X_{ijt})|\). The hard loss \(\ell_\phi\) has no gradient outside the localization band, so the implementation uses the sigmoid-tail loss
\begin{equation}
 L^{\mathrm{tail}}(\Delta)=\frac1\phi\Bigl[(1-\rho_{\mathrm{tail}})\frac{\log(1+e^{\eta})-\log\{1+e^{\eta(1-\Delta/\phi)}\}}{\eta}+\rho_{\mathrm{tail}}\frac{\Delta}{\phi}\Bigr],
 \qquad \eta>0,\ 0\le\rho_{\mathrm{tail}}<1,
 \label{eq:sigmoid_tail_loss}
\end{equation}
whose discrepancy from \(\ell_\phi/\phi\) enters the theory explicitly. Every learner minimizes
\begin{equation}
 \widehat L(\theta)=\lambda_nJ(\theta)+\frac1n\sum_{i=1}^n\sum_{j}\sum_{t}w_{ijt}\,L^{\mathrm{tail}}\{\Delta_{ijt}(\theta)\},
 \label{eq:common_loss}
\end{equation}
with a parameter penalty \(J\) and step weights \(w_{ijt}\), which include the averaging convention; Table~\ref{tab:learner-weights} gives their definitions. DWL-IDR attaches the window reward to each of its decisions, \(w_{ijt}=R_{ij}/T_{ij}\). Multiplying by \(\Pi_{ij}^{-1}\) would give the propensity-weighted loss whose localized target is \(V_\phi\) in \eqref{eq:value_risk_identity}; our implementations omit this factor, which is constant when doses are uniformly randomized and windows have equal length. AUX-IDR uses the auxiliary step rewards and averages over each subject's \(T_i=\sum_jT_{ij}\) decisions, \(w_{ijt}=r^{\mathrm{aux}}_{ijt}/T_i\); its loss uses only the auxiliary rewards and need not optimize the primary reward.

\subsection{Critic-guided auxiliary weights}
\label{sec:method_shaping}

DASH-IDR keeps the form of the AUX-IDR weight but replaces \(r^{\mathrm{aux}}_{ijt}\) by a weight that also reflects the primary reward. It is fitted in three stages. First, a working reward network \(\widehat r\) is fitted so that its sum over a window approximates the window reward, by minimizing the Huber loss of \(\sum_t r_\vartheta(X_{ijt},A_{ijt})-R_{ij}\) over the observed windows. Window sums do not identify a unique step reward, so \(\widehat r\) is a working device. Second, a critic \(\widehat Q_w(x,a)\) is fitted to the reconstructed rewards by full-batch semi-gradient Q-learning, with targets
\begin{equation}
 y_{ijt}=\widehat r(X_{ijt},A_{ijt})+\gamma_{\mathrm{main}}(1-D_{ijt})\max_{a\in\mathcal G}Q(X_{ij,t+1},a),
 \label{eq:critic_target}
\end{equation}
where \(\mathcal G\) is an equally spaced dose grid, \(D_{ijt}=1\) at the last decision of a window, and each window is a separate episode. The critic is a working guidance model, and we do not claim that the procedure converges to a particular fixed point. Third, with \(\Psi(q)=\log(1+e^q)+10^{-6}\), \(\epsilon=10^{-6}\), \(q_{ijt}=\widehat Q_w(X_{ijt},A_{ijt})\) and \(q^+_{ijt}=\max_{a\in\mathcal G}\widehat Q_w(X_{ij,t+1},a)\), the shaped weight is
\begin{equation}
 \widetilde r^{\mathrm{aux}}_{ijt}=\max\bigl[r^{\mathrm{aux}}_{ijt}-\alpha_{\mathrm{sh}}\{\gamma_{\mathrm{main}}\Psi(q^+_{ijt})-\Psi(q_{ijt})\},\ \epsilon\bigr],
 \label{eq:shaped_aux_code}
\end{equation}
with the last observed state of a window used as its next state, and DASH-IDR uses \(w_{ijt}=\widetilde r^{\mathrm{aux}}_{ijt}/T_i\). The shaping strength \(\alpha_{\mathrm{sh}}\ge0\) sets the influence of the critic; with \(\alpha_{\mathrm{sh}}=0\), its loss is that of AUX-IDR up to the floor.

The clinical analysis of Section~\ref{sec:realdata} uses a standardized version of the same construction (Web Appendix~\ref{web-sec:method_shaping}). The auxiliary reward is first oriented by the primary outcome: on the training subjects, the window reward is regressed on the window mean of the auxiliary reward, and the auxiliary reward is reversed when the fitted slope is negative. The oriented auxiliary reward and the step reward implied by the critic are then standardized and combined, with relative weight \(\alpha_{\mathrm{sh}}\), into a nonnegative capped weight \(w^{\mathrm{std}}_{ijt}\), which is zero when the auxiliary reward is missing. A primary-window term is added, and both terms are multiplied by stabilized single-step inverse-propensity factors \(\widehat\omega_{ijt}\) estimated on the training subjects. The weight is \(\lambda_{\mathrm{win}}\widehat\omega_{ijt}R^{\mathrm{fit}}_{ij}/T_{ij}+\lambda_{\mathrm{aux}}\widehat\omega_{ijt}w^{\mathrm{std}}_{ijt}/T_i\), where \(R^{\mathrm{fit}}_{ij}=10(R_{ij}+c)\) is the window reward shifted by a training-sample constant \(c\ge0\) and rescaled for fitting, while evaluation uses \(R_{ij}\); setting \(\lambda_{\mathrm{aux}}=0\) leaves the window term alone, which is the matched primary-only learner of the clinical analysis.

\subsection{What each analysis evaluates}
\label{sec:method_scope}

Table~\ref{tab:target-map} connects the primary working value with the two quantities reported in Sections~\ref{sec:simulation} and~\ref{sec:realdata}. Full deployment instead induces its own history law, because earlier doses change later histories, and its value \(V^{\mathrm{seq}}(f)=\E_f(\sum_jR_j)\) can have a different maximizer even with randomized doses and full support (Web Appendix~\ref{web-app:target_distinctions}). Proposition~\ref{web-prop:fixed_state} in Web Appendix~\ref{web-sec:fixed_state} gives conditions, including uniformly randomized doses and no carryover of a dose into later step means, under which the three values order rules identically; the simulations do not satisfy them.

\begin{table}[tbp]
\centering
\caption{Step weights \(w_{ijt}\) in the common loss \eqref{eq:common_loss}, where they are used, and the results of Section~\ref{sec:theory} that apply. DASH-IDR is the proposed learner; DWL-IDR and AUX-IDR are its primary-only and auxiliary-only reference learners. Here \(T_{ij}\) is the length of window \(j\), \(T_i=\sum_jT_{ij}\), and \(R^{\mathrm{fit}}_{ij}=10(R_{ij}+c)\) is the shifted window reward used to fit the clinical learners. Theorem~\ref{thm:general} and Corollary~\ref{cor:rate} require fixed weights and the assumptions of Section~\ref{sec:theory}; they do not cover estimated or standardized weights or the six-level clinical dose grid.}
\label{tab:learner-weights}
\begin{tabular}{>{\raggedright\arraybackslash}p{.22\textwidth}>{\raggedright\arraybackslash}p{.27\textwidth}>{\raggedright\arraybackslash}p{.15\textwidth}>{\raggedright\arraybackslash}p{.26\textwidth}}
\toprule
Learner & Weight \(w_{ijt}\) & Used in & Theory\\
\midrule
DWL-IDR & \(R_{ij}/T_{ij}\) & Simulations & Fixed-design analogue, under Assumptions~\ref{ass:design}--\ref{ass:weights}\\[3pt]
AUX-IDR & \(r^{\mathrm{aux}}_{ijt}/T_i\) & Both studies & Fixed-design analogue, under Assumptions~\ref{ass:design}--\ref{ass:weights}\\[3pt]
DASH-IDR & \(\widetilde r^{\mathrm{aux}}_{ijt}/T_i\) & Simulations & Empirical-risk sensitivity to critic error\\[3pt]
DWL-IDR, window term & \(\lambda_{\mathrm{win}}\widehat\omega_{ijt}R^{\mathrm{fit}}_{ij}/T_{ij}\) & Clinical & Not covered\\[3pt]
DASH-IDR, standardized & \(\lambda_{\mathrm{win}}\widehat\omega_{ijt}R^{\mathrm{fit}}_{ij}/T_{ij}+\lambda_{\mathrm{aux}}\widehat\omega_{ijt}w^{\mathrm{std}}_{ijt}/T_i\) & Clinical & Not covered\\[3pt]
Propensity-weighted DWL & \(R_{j}/(T_{j}\Pi_{j})\), true densities & Theory only & Corollary~\ref{cor:rate}, target \(V^{\mathrm{add}}\)\\[3pt]
Oracle shaped & \(r^{\mathrm{sh}}_{jt}/(T_j\pi_{jt})\), true densities & Theory only & Theorem~\ref{thm:general}; primary transfer under calibration\\
\bottomrule
\end{tabular}
\end{table}

\begin{table}[tbp]
\centering
\caption{The primary working value and the two quantities reported in the empirical studies. Their agreement with full-trajectory value requires additional conditions.}
\label{tab:target-map}
\begin{tabular}{>{\raggedright\arraybackslash}p{.17\textwidth}>{\raggedright\arraybackslash}p{.27\textwidth}>{\raggedright\arraybackslash}p{.21\textwidth}>{\raggedright\arraybackslash}p{.24\textwidth}}
\toprule
Quantity & What is evaluated & Histories & Interpretation\\
\midrule
Primary working value \(V^{\mathrm{add}}\), \eqref{eq:target_add_cont} & Conditional mean of \(R_j/\Pi_{j,-t}\) at the recommended dose & Observed history law & Target of the theory; average of single-step substitutions\\[3pt]
Fixed-state simulation score (Section~\ref{sec:simulation}) & Known primary step rewards at the rule's doses, summed over each window & Behavior-generated test states, held fixed & Comparison of recommendations on common states; not a simulated deployment\\[3pt]
Clinical conditional fitted-Q score (Section~\ref{sec:realdata}) & Mean HbA1c decrease per window when a randomized version of the rule sets every dose of the window & Recorded first-decision states and recorded numbers of decisions, known in retrospect, with continuation estimated by FQE & Model-based score conditional on the recorded window structure, not a prospective value; conditioning on the recorded number of decisions can induce selection bias; a causal reading also requires no unmeasured confounding and an adequate Q-model\\
\bottomrule
\end{tabular}
\end{table}

%% file: sections/theory.tex
\section{Theory}
\label{sec:theory}

We first bound the regret of learning with fixed step weights, and then ask what regret in the critic-shaped criterion implies for the primary working value. All probability statements concern independent subjects; dependence among the decisions and windows of a subject is allowed. Web Appendix~\ref{web-sec:theory} gives the complete statements, further results and their scope, and Web Appendices~\ref{web-app:setup_proofs}--\ref{web-app:anchor_selection} the proofs.

\subsection{Learning with fixed step weights}
\label{sec:theory_general}

\begin{assumption}[Sampling and design]
\label{ass:design}
The subject records \(O_1,\ldots,O_n\) are independent and identically distributed. All subjects share a fixed number \(W\) of windows and fixed lengths \(1\le T_j\le T<\infty\); the records of a subject may be dependent. Within a window, \(H_{j,t+1}\) contains \((H_{jt},A_{jt})\), and given \(H_{jt}\) the dose \(A_{jt}\) has the conditional density \(\pi_{jt}(\cdot\mid H_{jt})\) on \([0,u]\); behavior densities appearing in a criterion are these true densities.
\end{assumption}

\begin{assumption}[Interior policy class]
\label{ass:interior}
The rules are \(f_\theta=(f_{\theta,1},\ldots,f_{\theta,W})\), \(\theta\in\Theta\subset\R^{PW}\), with \(\Theta\) compact, each \(f_{\theta,j}\) measurable, and \(\theta\mapsto f_{\theta,j}(h)\) Lipschitz uniformly in \(j\) and \(h\). For \(0<\phi\le u/2\), the class \(\Fint=\{f_\theta:\phi\le f_{\theta,j}(h)\le u-\phi\text{ for all }j\text{ and relevant }h\}\) is nonempty, and each estimator and its comparator use this class.
\end{assumption}

Let \(B_{jt}\ge0\) be the weight attached to decision \((j,t)\), so that the data-fit term of \eqref{eq:common_loss} is \(\widehat R^{\mathrm{tail}}_n(f)=n^{-1}\sum_i\sum_{j,t}B_{ijt}L^{\mathrm{tail}}\{|A_{ijt}-f_j(H_{ijt})|\}\). The working value that the localized loss targets is
\begin{equation}
 U(f)=\sum_{j=1}^W\sum_{t=1}^{T_j}\E\bigl[q_{jt}\{f_j(H_{jt}),H_{jt}\}\bigr],
 \qquad q_{jt}(a,h)=\pi_{jt}(a\mid h)\,\E\bigl[B_{jt}\mid A_{jt}=a,H_{jt}=h\bigr],
 \label{eq:general_target}
\end{equation}
and \(U_\phi(f)=\E\sum_{j,t}B_{jt}K_\phi\{A_{jt}-f_j(H_{jt})\}\) is its localized version. When the weights contain no inverse density, the behavior density enters the target through \(q_{jt}\).

\begin{assumption}[Fixed step weights]
\label{ass:weights}
Each \(B_{jt}\) is a fixed measurable function of the record \(O\) that does not depend on the learning sample, with \(0\le B_{jt}\le\beta_{jt}\) almost surely and \(M_B=\sum_{j,t}\beta_{jt}>0\). A fixed version of \(q_{jt}(\cdot,h)\) is defined and \(C_{jt}\)-Lipschitz on \([0,u]\), and for almost every \(h\) it is the Lebesgue density of \(D\mapsto\E[B_{jt}\one\{A_{jt}\in D\}\mid H_{jt}=h]\); write \(C_B=\sum_{j,t}C_{jt}\).
\end{assumption}

For a functional \(G\) and a rule \(f\in\Fint\), write \(\Delta_\phi(G,f)=\sup_{g\in\Fint}G(g)-G(f)\) for the regret within the class. Let \(\widehat{\mathfrak R}_n(\mathcal L_\phi)\) be the empirical Rademacher complexity, with one sign per subject, of the class of subject-level weighted hard losses \(\sum_{j,t}B_{jt}\ell_\phi\{A_{jt}-f_j(H_{jt})\}/\phi\), \(f\in\Fint\), and let \(D_\phi(u)=(1-\rho_{\mathrm{tail}})\log2/(\eta\phi)+\rho_{\mathrm{tail}}(u-\phi)_+/\phi^2\) bound the discrepancy between the sigmoid-tail and hard losses.

\begin{theorem}[Localized learning under fixed weights]
\label{thm:general}
Suppose Assumptions~\ref{ass:design}--\ref{ass:weights} hold. Then \(\sup_{f\in\Fint}|U_\phi(f)-U(f)|\le C_B\phi/3\). Let \(\widehat f=f_{\widehat\theta}\), where \(\widehat\theta\) minimizes \(\widehat R^{\mathrm{tail}}_n(f_\theta)+\lambda_nJ(\theta)\) over \(f_\theta\in\Fint\) to within \(\varepsilon_{\mathrm{opt}}\ge0\), with \(\lambda_n\ge0\) and a continuous penalty \(0\le J\le J_{\max}\). For every \(0<\delta<1\), with probability at least \(1-\delta\),
\begin{equation}
 \Delta_\phi(U,\widehat f)\le4\widehat{\mathfrak R}_n(\mathcal L_\phi)+\frac{6M_B}{\phi}\Bigl\{\frac{\log(3/\delta)}{2n}\Bigr\}^{1/2}+\frac{2C_B\phi}{3}+M_BD_\phi(u)+\lambda_nJ_{\max}+\varepsilon_{\mathrm{opt}}.
 \label{eq:general_excess}
\end{equation}
For the hard loss \(\ell_\phi/\phi\) in place of \(L^{\mathrm{tail}}\), the bound holds with \(D_\phi(u)=0\).
\end{theorem}

The bound, proved in Web Appendix~\ref{web-app:general}, separates sampling, localization, surrogate, penalty and optimization errors relative to the best rule in \(\Fint\); it is not a deployment guarantee.

\begin{corollary}[Class-relative rate]
\label{cor:rate}
Under Assumptions~\ref{ass:design}--\ref{ass:weights}, suppose \(C_B>0\) and, for \(n\ge3\), let \(\bar U=M_B/u+C_Bu/2\) and \(\phi_n=\{M_B\bar U\log n/(C_B^2n)\}^{1/3}\). Suppose \(\phi_n\le u/2\) and \(\mathcal F^{\mathrm{int}}_{\phi_n}\) is nonempty, and let \(\widehat f_n\) exactly minimize the unpenalized empirical hard-loss risk over this class. For fixed design, policy parameterization, \(u\), \(M_B\), \(C_B\) and \(0<\delta<1\), there is a constant \(C_\delta\) independent of \(n\) such that, for all sufficiently large \(n\), with probability at least \(1-\delta\),
\[
 \Delta_{\phi_n}(U,\widehat f_n)\le C_\delta(\log n/n)^{1/3}.
\]
\end{corollary}

The envelope argument behind \eqref{eq:general_excess} gives a fourth-root rate up to logarithmic factors. The sharper bound applies Bernstein's inequality across subjects to the whole record of a subject, so its decisions and windows may be dependent (Proposition~\ref{web-prop:rate} in Web Appendix~\ref{web-sec:theory}, proved in Web Appendix~\ref{web-app:variance_rate}). The comparator class changes with \(\phi_n\), so the rate is not unrestricted policy consistency, and a fixed positive tail coefficient leaves a nonvanishing surrogate term.

Two instances matter here. With the propensity-weighted DWL weights \(B_{jt}=R_j/(T_j\Pi_j)\), \(q_{jt}=\mu_{jt}/T_j\) and \(U=V^{\mathrm{add}}\). If \(0\le R_j\le R_{\max}\), \(\pi_{jt}\ge\pi_0\) with \(0<\pi_0\le1\), and \(\mu_{jt}(\cdot,h)\) is uniformly \(C_\mu\)-Lipschitz, Theorem~\ref{thm:general} applies with \(M_B=WR_{\max}\pi_0^{-T}\) and \(C_B=WC_\mu\), and Corollary~\ref{cor:rate} gives the rate under its bandwidth conditions. The second instance is the oracle shaped criterion below. The unweighted weights of Table~\ref{tab:learner-weights} target criteria that contain the behavior density. Under fixed design, equal window lengths and uniform conditional dosing, the unweighted data-fit terms are positive rescalings of their propensity-weighted counterparts, and the corresponding bounds carry over after rescaling the penalty and optimization tolerance, under their respective assumptions (Corollary~\ref{web-cor:uniform} in Web Appendix~\ref{web-sec:theory}).

\subsection{Critic shaping and calibration}
\label{sec:theory_shaping}

Fix a bounded reference critic \(Q_{\mathrm{ref}}(s,a)\), measurable and continuous in the dose and evaluated at a state \(S_{jt}=s_{jt}(H_{jt})\), and let \(\bar Q_{\mathrm{ref}}(s)=\max_{b\in[0,u]}Q_{\mathrm{ref}}(s,b)\). For \(\alpha_{\mathrm{sh}}>0\) and \(0\le\gamma<1\), the oracle shaped reward of a transition from \(s\) to \(s'\) is
\begin{equation}
 r^{\mathrm{sh}}(s,a,s')=r^{\mathrm{aux}}(s,a,s')-\alpha_{\mathrm{sh}}\bigl\{\gamma\bar Q_{\mathrm{ref}}(s')-Q_{\mathrm{ref}}(s,a)\bigr\},
 \label{eq:mdp_shaping}
\end{equation}
of which \eqref{eq:shaped_aux_code} is the fitted, transformed and floored version. For the stepwise rewards \(r^{\mathrm{sh}}_{jt}=r^{\mathrm{sh}}(S_{jt},A_{jt},S'_{jt})\), with \(S'_{jt}\) the next state under a stated window-end convention, let \(m^{\mathrm{sh}}_{jt}(a,h)=\E[r^{\mathrm{sh}}_{jt}\mid A_{jt}=a,H_{jt}=h]\) and
\[
 V^{\mathrm{sh}}(f)=\sum_{j=1}^W\frac1{T_j}\sum_{t=1}^{T_j}\E\bigl[m^{\mathrm{sh}}_{jt}\{f_j(H_{jt}),H_{jt}\}\bigr],
\]
with histories at their observed distribution. With a critic fixed independently of the sample, \(\pi_{jt}\ge\pi_0>0\), bounded nonnegative \(r^{\mathrm{sh}}_{jt}\), and uniformly dose-Lipschitz \(m^{\mathrm{sh}}_{jt}\), the weights \(r^{\mathrm{sh}}_{jt}/(T_j\pi_{jt})\) give \(U=V^{\mathrm{sh}}\) in Theorem~\ref{thm:general}. A small regret in \(V^{\mathrm{sh}}\) is useful for the primary outcome only if the two working values are aligned.

\begin{assumption}[Calibration]
\label{ass:primary_calibration}
For some \(c>0\), \(b\in\R\) and \(\varepsilon_{\mathrm{align}}\ge0\),
\(
 \sup_{f\in\Fint}|V^{\mathrm{sh}}(f)-cV^{\mathrm{add}}(f)-b|\le\varepsilon_{\mathrm{align}}.
\)
\end{assumption}

\begin{proposition}[Transfer to the primary working value]
\label{prop:primary_transfer}
Under Assumption~\ref{ass:primary_calibration}, every \(\widehat f\in\Fint\), including a data-dependent rule, satisfies
\(
 \Delta_\phi(V^{\mathrm{add}},\widehat f)\le\{\Delta_\phi(V^{\mathrm{sh}},\widehat f)+2\varepsilon_{\mathrm{align}}\}/c.
\)
\end{proposition}

The same assumption gives a threshold for comparisons: if \(V^{\mathrm{sh}}(f)-V^{\mathrm{sh}}(g)>2\varepsilon_{\mathrm{align}}\) for two rules in the class, then \(V^{\mathrm{add}}(f)>V^{\mathrm{add}}(g)\). It also shows how the auxiliary reward and the critic share the alignment error. Let \(m^{\mathrm{aux}}_{jt}\) and \(v^Q_{jt}\) be the conditional means, given \(A_{jt}=a\) and \(H_{jt}=h\), of \(r^{\mathrm{aux}}_{jt}\) and of the step reward \(Q_{\mathrm{ref}}(S_{jt},A_{jt})-\gamma\bar Q_{\mathrm{ref}}(S'_{jt})\) implied by the critic, so that \(m^{\mathrm{sh}}_{jt}=m^{\mathrm{aux}}_{jt}+\alpha_{\mathrm{sh}}v^Q_{jt}\). Suppose that, on the interior dose range, \(m^{\mathrm{aux}}_{jt}\) and \(v^Q_{jt}\) equal \(c_{\mathrm{aux}}\mu_{jt}\) and \(c_Q\mu_{jt}\), with constants \(c_{\mathrm{aux}},c_Q\ge0\), up to integrable dose-free offsets and residuals bounded by integrable functions of the history. If \(\bar e_{\mathrm{aux}}\) and \(\bar e_Q\) are the means of these two bounds over the observed histories, averaged within and summed over windows as in \(V^{\mathrm{sh}}\), Assumption~\ref{ass:primary_calibration} holds with \(c=c_{\mathrm{aux}}+\alpha_{\mathrm{sh}}c_Q\), when this is positive, and \(\varepsilon_{\mathrm{align}}=\bar e_{\mathrm{aux}}+\alpha_{\mathrm{sh}}\bar e_Q\), and the alignment term of Proposition~\ref{prop:primary_transfer} is
\begin{equation}
 \frac{2\varepsilon_{\mathrm{align}}}{c}=\frac{2(\bar e_{\mathrm{aux}}+\alpha_{\mathrm{sh}}\bar e_Q)}{c_{\mathrm{aux}}+\alpha_{\mathrm{sh}}c_Q}.
 \label{eq:alignment_term}
\end{equation}
For fixed decompositions with positive slopes, stronger shaping lowers this alignment bound exactly when \(\bar e_Q/c_Q<\bar e_{\mathrm{aux}}/c_{\mathrm{aux}}\), that is, when the critic's implied reward tracks the primary conditional mean more closely, relative to its slope, than the auxiliary reward does. A biased auxiliary reward thus leaves room for a primary-fitted critic, whereas an aligned one leaves little; under the state and transition conditions in Web Appendix~\ref{web-app:calibration_example}, an exact auxiliary-reward critic only rescales the oracle criterion, \(m^{\mathrm{sh}}_{jt}=(1+\alpha_{\mathrm{sh}})m^{\mathrm{aux}}_{jt}\), leaving the term unchanged when \(c_{\mathrm{aux}}>0\). Fitting window sums does not guarantee a small \(\bar e_Q\). Web Appendix~\ref{web-app:calibration_example} gives the derivation and a uniformly randomized example with \(\bar e_Q=0\) for windows of any common length, and Web Appendix~\ref{web-sec:theory} allows history-dependent slopes at the price of a class-approximation term.

With true single-step propensities and the fitted critic, the primary regret is, with probability at least \(1-\delta\), at most the sum of the fixed-oracle bound of Theorem~\ref{thm:general}, \(L^{\mathrm{tail}}(u)\bar\Delta_n\) and \(2\varepsilon_{\mathrm{align}}\), divided by \(c\) (Web Appendix~\ref{web-sec:theory}). Here \(\bar\Delta_n\) is the propensity-weighted mean absolute error of the shaped rewards at the logged transitions, including the next-state maximization. The critic may use the learning sample; its error has no established rate.

Shaping also has a property for cumulative returns. Consider a stationary Markov decision process with action set \([0,u]\), discount \(\gamma\) and bounded measurable rewards, and let \(Q^\star_{\mathrm{aux}}\) be the optimal action-value function of \(r^{\mathrm{aux}}\), a solution of its Bellman optimality equation.

\begin{theorem}[Optimality under shaping]
\label{thm:common_policy}
Suppose \(Q^\star_{\mathrm{aux}}\) and \(Q_{\mathrm{ref}}\) are bounded, measurable and continuous in the action, and a measurable deterministic policy \(\pi^\dagger\) satisfies \(\pi^\dagger(s)\in\argmax_aQ^\star_{\mathrm{aux}}(s,a)\cap\argmax_aQ_{\mathrm{ref}}(s,a)\) for every state \(s\). Then \(Q^\star_{\mathrm{aux}}+\alpha_{\mathrm{sh}}Q_{\mathrm{ref}}\) solves the Bellman optimality equation of \(r^{\mathrm{sh}}\) and is the action-value function of \(\pi^\dagger\) under \(r^{\mathrm{sh}}\), and \(\pi^\dagger\) is optimal for \(r^{\mathrm{sh}}\) among stationary Markov policies, randomized or not.
\end{theorem}

This statement, proved in Web Appendix~\ref{web-app:instances}, concerns discounted returns. The observed-history working values can have different maximizers, so it does not replace calibration.

These results cover the fitted procedures only in part. Corollary~\ref{cor:rate} assumes fixed weights and exact unpenalized hard-loss minimization over interior continuous-dose rules, whereas the fitted learner estimates its critic, and the clinical analysis also estimates the orientation, standardization, quantile caps and propensity factors and uses six coded doses; both are assessed empirically. In the simulations, doses are not uniformly randomized given the observed history and the number of windows varies, so the results serve there as a benchmark for the base learners.

%% file: sections/simulations.tex
\section{Simulation studies}
\label{sec:simulation}

The simulations ask when dense auxiliary rewards improve or harm a dose learner whose primary outcome is a window sum. They vary the response mechanism, the usefulness of the auxiliary signal, indexed by $\rho\in\{1,.8,.6,.4,.2\}$, and the sample size $N\in\{100,500,1000,5000\}$, with 50 replications of each configuration.

\subsection{Design and evaluation}
\label{sec:sim-design}

Each subject has eight state variables, a dose range of $[0,5]$, and one to five observed windows of five decisions; states evolve with the preceding state and dose. The primary dose center is $m_{\mathrm{lin}}(s)=s_1+s_2+s_4+2.5$ or $m_{\mathrm{nonlin}}(s)=s_1+3s_2^2+\sigma(s_4)+\sigma(s_5)+\sigma(s_6)$, with $\sigma$ the logistic function. The primary step reward is highest when the dose lies within $.3$ of $d^\star=\operatorname{clip}\{m(s)+\nu,0,5\}$, $\nu\sim\mathrm{Unif}(-.3,.3)$, and behavior doses are drawn from truncated uniform distributions centered at $d^\star$. Only the window sum of the primary step rewards is recorded. The auxiliary reward is recorded at every step and is highest within $.3$ of $\operatorname{clip}\{m(s)+\xi,0,5\}$. In the nonlinear mechanism $\xi\sim\mathrm{Unif}(-.3/\rho,.3/\rho)$, an unbiased offset that becomes noisier as $\rho$ decreases. In the linear mechanism $\xi$ is, with probability $\{(1-\rho)/.8\}^2$, a systematic offset that depends on state coordinates not entering $m$, and otherwise the same noise; at $\rho=.2$ every auxiliary step is biased. For uniformly distributed states, the primary and auxiliary optimal plateaus overlap with probability $1.00$, $.99$, $.93$, $.78$ and $.42$ at $\rho=1,.8,.6,.4,.2$ in both mechanisms. The auxiliary designs were chosen during development using these replications (Web Appendix~\ref{web-xsec:sim-design}). Both step rewards include a linear term in the state and can be negative, so the DWL-IDR and AUX-IDR weights of Table~\ref{tab:learner-weights} need not satisfy the nonnegativity required by Assumption~\ref{ass:weights}.

DWL-IDR, AUX-IDR and DASH-IDR share the localized policy class of Section~\ref{sec:method}. They never use the primary step rewards, the dose centers or the behavior density, and any tuning uses only the primary window sums of training subjects. Five comparators use no auxiliary reward: the O-learning estimators L-O and K-O of \citet{chen2016personalized}, the discretized-dose classifiers Grid-SOWL and Grid-SAL, and Broadcast-Q, a regression of the per-step window reward on state and dose (Web Appendix~\ref{web-app:simulation-baseline-details}). Each rule is evaluated on the held-out $20\%$ of subjects by substituting its doses, at their behavior-generated states, into the primary reward function with the noise-free center, and averaging the window sums. This is the fixed-state simulation score summarized in Table~\ref{tab:target-map}; these comparisons do not simulate the states a fitted policy would induce.

\begin{figure}[tbp]
\centering
\makebox[\textwidth][l]{\small (a)}\par\nointerlineskip
\includegraphics[width=.93\textwidth]{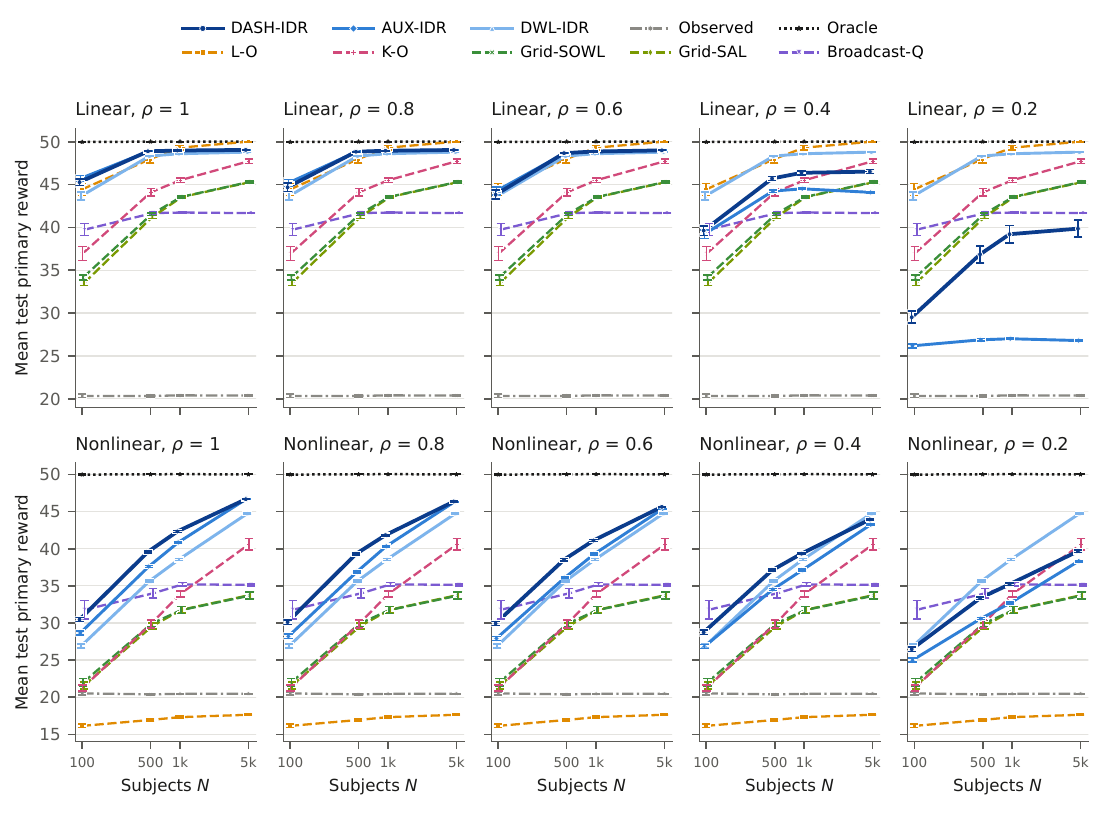}\par
\makebox[\textwidth][l]{\small (b)}\par\nointerlineskip
\includegraphics[width=.93\textwidth]{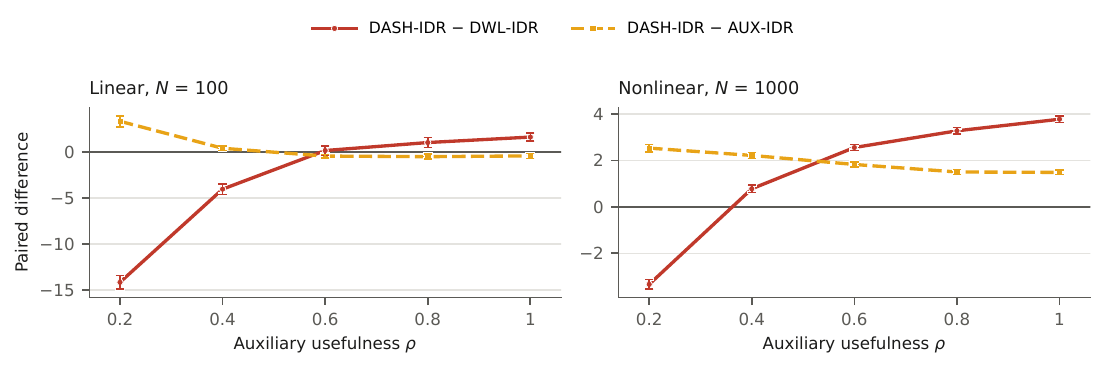}
\caption{(a) Mean fixed-state primary reward against the number of subjects $N$ (logarithmic axis) for every learner at every value of the auxiliary usefulness $\rho$, linear (top) and nonlinear (bottom) mechanisms. The three IDR learners (solid blue lines) share the localized loss and use different step weights; the comparators are dashed. Observed and Oracle are the rewards of the logged doses and of the noise-free dose center at the same test states; DWL-IDR, the comparators, Observed and Oracle use no auxiliary reward and repeat across columns. (b) Paired differences DASH-IDR $-$ DWL-IDR and DASH-IDR $-$ AUX-IDR against $\rho$, linear mechanism at $N=100$ and nonlinear mechanism at $N=1000$; above zero, DASH-IDR is better; Web Figure~\ref{web-fig:mixaux-gap-alln} gives every $N$. Means over 50 replications with one Monte Carlo standard error (paired, for the differences).}
\label{fig:sim-main}
\end{figure}
\begin{figure}[tbp]
\centering
\includegraphics[width=.62\textwidth]{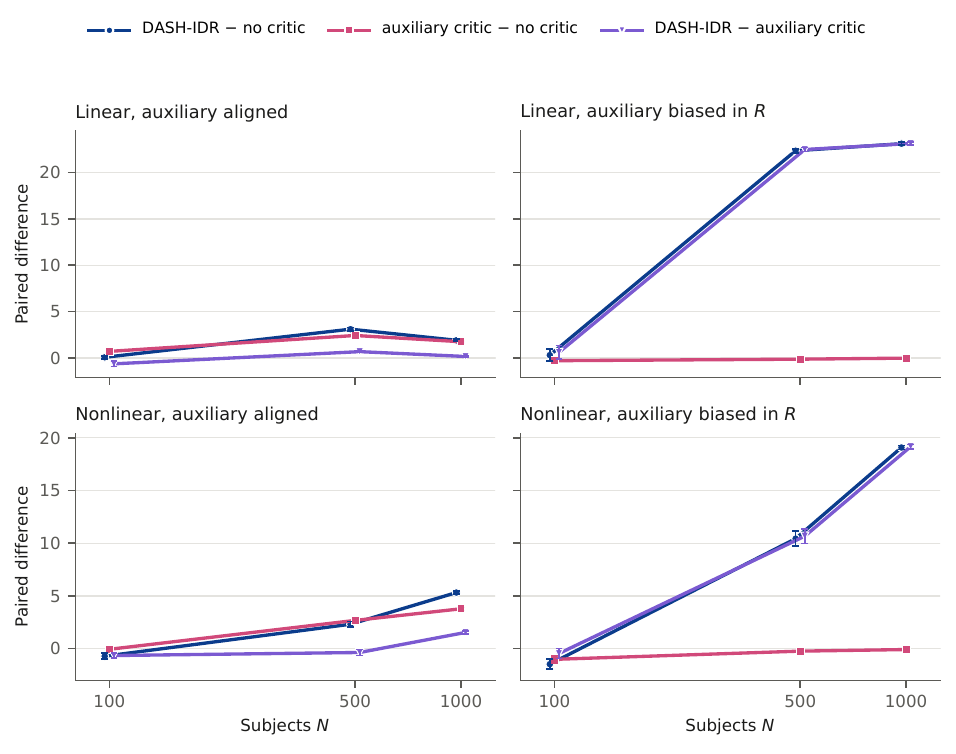}
\caption{Shared-bias design of Section~\ref{sec:sim-critic}: paired differences between three versions of DASH-IDR against $N$, linear (top) and nonlinear (bottom) mechanisms, with the auxiliary center aligned (left) or shifted in the region $R$ where the behavior doses are shifted (right). DASH-IDR fits its critic to the primary window sums, the auxiliary-critic version to the auxiliary window sums, and the no-critic version sets $\alpha_{\mathrm{sh}}=0$. Above zero, the first version is better. Means over 50 replications with one paired Monte Carlo standard error; Web Table~\ref{web-tab:sim-critic} gives the values.}
\label{fig:sim-critic-diff}
\end{figure}

\subsection{Results}
\label{sec:sim-results}

Figure~\ref{fig:sim-main} and Web Tables~\ref{web-tab:mixaux-n1000}--\ref{web-tab:mixaux-gaps} in Web Appendix~\ref{web-app:simulation-results} give the results. When the auxiliary signal was informative ($\rho\ge.6$), DASH-IDR matched or exceeded DWL-IDR in both mechanisms. In the linear mechanism the gain was $1.62$ (SE $.45$) and $1.03$ ($.53$) at $\rho=1$ and $.8$ with $N=100$, where DASH-IDR was $.42$ to $.51$ below AUX-IDR, and $.26$ to $.37$ ($.02$) at $N=1000$, where the two auxiliary learners were within $.01$ of each other. In the nonlinear mechanism at $N=1000$, DASH-IDR exceeded DWL-IDR by $2.55$ to $3.77$ (SE $\le.15$) and AUX-IDR by $1.48$ to $1.82$.

When the auxiliary signal was weak or biased ($\rho\le.4$), DASH-IDR fell below DWL-IDR, except in the nonlinear mechanism at $\rho=.4$ and $N\le1000$. In the linear mechanism at $\rho=.2$ and $N=100$, AUX-IDR dropped to $26.18$, against $43.66$ for DWL-IDR; DASH-IDR exceeded AUX-IDR by $3.34$ (SE $.59$) but trailed DWL-IDR by $14.15$ ($.74$). As the auxiliary signal becomes more useful, the difference from DWL-IDR rises at every $N$ and that from AUX-IDR generally falls (Web Figure~\ref{web-fig:mixaux-gap-alln}).

A component ablation at $N=1000$ (Web Appendix~\ref{web-app:sim-ablation}) locates these differences. In the linear mechanism the advantage of DASH-IDR over AUX-IDR at $\rho\le.4$ comes from the critic term: with $\alpha_{\mathrm{sh}}=0$, DASH-IDR is $1.85$ ($.21$) lower at $\rho=.4$ and $12.09$ ($1.00$) lower at $\rho=.2$. A critic fitted to auxiliary rather than primary rewards keeps nearly all of this advantage, so the gain here does not require primary-outcome information in the critic fit. In the nonlinear mechanism the critic term changes DASH-IDR by at most $.22$, and its advantage over AUX-IDR comes mainly from its smaller learning rate, which may also contribute to its differences from DWL-IDR. Among the comparators, L-O approaches the oracle in the linear mechanism, whose optimal rule lies in its class, but falls below the observed doses in the nonlinear one. K-O, Grid-SOWL and Grid-SAL are below DASH-IDR when $\rho\ge.6$, and so is Broadcast-Q except in the nonlinear mechanism at $N=100$; at $\rho=.2$ every comparator is above DASH-IDR in the linear one.

\subsection{Shared bias: the critic and the auxiliary stream}
\label{sec:sim-critic}

The second design asks what a primary-fitted critic adds when the auxiliary reward and the logged doses share an off-target bias, as when practice titrates to a fast marker that is biased for the delayed outcome. It sets $\rho=1$ and modifies the dose centers only in the region $R=\{s:s_5>0\}$, about $46\%$ of the decisions, where the behavior doses are centered at $d^\star+.7$ and the auxiliary center is aligned or shifted upward. DASH-IDR is compared with an auxiliary-critic version, whose reward model and critic use auxiliary window sums, and a no-critic version with $\alpha_{\mathrm{sh}}=0$. A first run uses an aligned center and a shift of $1.2$ selected on pilot replications; a second, with every setting fixed in advance, omits the auxiliary-critic version and uses shifts of $.7$ and $1.2$. Each has 50 new replications at each of $N=100$, $500$ and $1000$ (Web Appendix~\ref{web-app:sim-critic}).

In the first run (Figure~\ref{fig:sim-critic-diff}), with the auxiliary center shifted and $N\ge500$, DASH-IDR exceeded the no-critic version by $22.36$ to $23.12$ in the linear mechanism and by $10.43$ to $19.07$ in the nonlinear mechanism (SE at most $.70$). The auxiliary-critic version was within $.24$ of the no-critic version, and both were below DWL-IDR, which DASH-IDR exceeded by $4.11$ to $11.38$. With the center aligned, both critics improved on the no-critic version at $N\ge500$, by $1.91$ to $5.32$ and $1.75$ to $3.78$. At $N=100$ neither critic helped consistently, and the reward model explained little held-out variation in window sums (median $R^2$ $.11$ and $.06$, against $.67$ and $.57$ at $N=1000$). The second run reproduced the gain over the no-critic version at both shifts with $N\ge500$, smaller at shift $.7$, and again showed no consistent gain at $N=100$. Web Appendix~\ref{web-app:sim-critic} also compares DASH-IDR with a version that replaces the auxiliary reward by the step reward fitted to the primary window sums; DASH-IDR was higher with an aligned auxiliary signal at $N=100$ and lower or within $.01$ with a shifted one at $N\ge500$.

%% file: sections/realdata.tex
\section{Application to tirzepatide dosing}
\label{sec:realdata}

\subsection{Data, learners and evaluation}

We apply the learners to retrospective UC Health electronic health records of patients treated with tirzepatide, from the UC CORDS limited data set. Tirzepatide is prescribed at six strengths, from $2.5$ to $15$ mg, which we code as $A_{ijt}\in\{0,1,\dots,5\}$. A window runs from one HbA1c measurement to the next, with boundaries at least 28 days apart, and each tirzepatide exposure that starts within it is one decision. The primary window reward $R_{ij}$ is the decrease in HbA1c, in percentage points, between the opening and closing measurements. The auxiliary reward of a decision is the decrease in body mass index (BMI) over the decision's interval, computed from interpolated measurements. Of 745 patients exposed to tirzepatide, 228 contribute 312 windows and 935 decisions, 779 of which have a BMI reward; a decision without one keeps its place in the window and has zero auxiliary weight. The 22 state features, including the opening HbA1c, previous dose and latest BMI, use records dated on or before the decision day (Web Appendix~\ref{web-app:realdata-cohort}).

We draw 30 independent random partitions of the patients into training (137 patients), validation (46) and test (45) sets, keeping all windows of a patient in one set, and estimate the preprocessing parameters for each partition using only its training patients. DASH-IDR uses the standardized version of Section~\ref{sec:method_shaping}. Its matched primary-only learner, DWL-IDR, is the window term of the same loss alone, with the same network, warm start, propensity factors and preprocessing. The two are separately tuned variants under a common fitting protocol: each searches 224 candidates, DWL-IDR tuning the window coefficient $\lambda_{\mathrm{win}}$ and DASH-IDR the auxiliary coefficient $\lambda_{\mathrm{aux}}$. Two further variants, each fitted like DASH-IDR and tuned separately over the same 224 candidates, separate the added components: the window term plus the primary-oriented, standardized BMI term with $\alpha_{\mathrm{sh}}=0$, and a BMI-trained version. The BMI reward model of the latter was fitted to window sums of the oriented BMI reward on the training windows with complete BMI rewards (238 of 312 windows overall); its predicted step rewards were then used to train the critic on all fitting windows. Its contrast with DASH-IDR therefore compares two implementations. AUX-IDR and the comparators of Section~\ref{sec:simulation}, adapted to the six dose levels, are reported in Web Appendix~\ref{web-app:realdata-learners}, which also describes the tuning on the validation patients.

A fitted rule $f$ recommends a dose $f(x)\in[0,5]$, and we evaluate its randomized version $\pi_f(a\mid x)=\{1-|a-f(x)|\}_+$, $a=0,\dots,5$, which splits probability between the two nearest dose levels. Fitted-Q evaluation \citep[FQE;][]{levine2020offline} estimates on the training patients $Q_f(x,a,k)$, the expected window reward when dose $a$ is given at state $x$ with $k$ decisions after the current dose and $\pi_f$ chooses those doses. The estimated value $\widehat V(f)$ averages $\sum_a\pi_f(a\mid X_{ij1})\widehat Q_f(X_{ij1},a,T_{ij}-1)$ over the test windows. The primary Q-model, FQE-gbm, uses gradient-boosted regression trees, and the check, FQE-lin, uses ridge regression with dose-by-state interactions; neither enters a learner's loss, and test patients are used only for evaluation (Web Appendix~\ref{web-app:realdata-fqe}).

We call $\widehat V(f)$ the conditional fitted-Q score of $f$ (Table~\ref{tab:target-map}), a model-based score conditional on the recorded window structure: the estimated mean HbA1c decrease per window when $\pi_f$ sets every dose of a window with the recorded first-decision state and the recorded number of decisions. Earlier doses and monitoring may affect the recorded number of decisions, so conditioning on it can induce selection bias even under sequential exchangeability given the pre-dose history. The score is therefore not the value of following $f$ prospectively, which would need a specified decision and monitoring schedule. A causal reading also requires no unmeasured confounding, a Markov state and adequate extrapolation of the Q-model to rarely given doses. Because FQE extrapolates to such doses, we also evaluate each policy restricted to dose levels with estimated behavior probability at least $c=.10$, from a multinomial logistic model fitted on the training patients, renormalizing $\pi_f$ over them or moving it to the nearest one when it gives them no probability (Web Appendix~\ref{web-app:realdata-support}). We report paired differences within partitions; as the partitions reuse the same patients, their spread describes this cohort and gives no confidence statement about a new population.

\subsection{Results}

\begin{figure}[tbp]
\centering
\includegraphics[width=\textwidth]{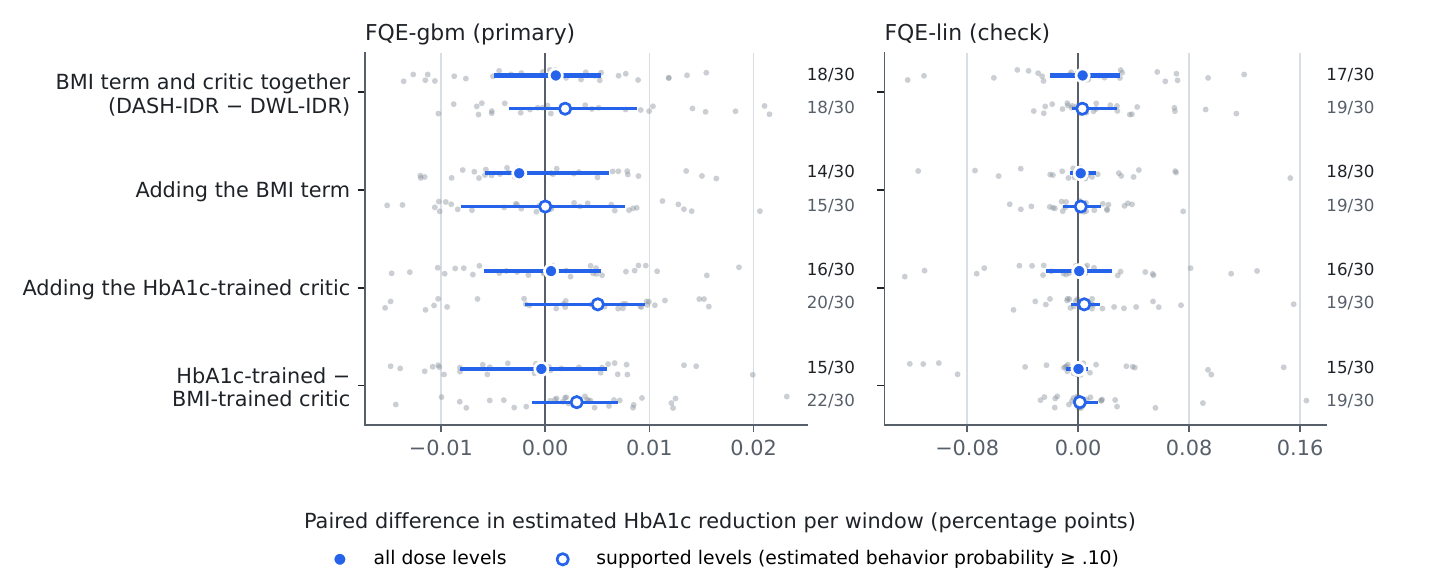}
\caption{Matched component contrasts on the tirzepatide cohort: paired differences in conditional fitted-Q score (estimated mean HbA1c decrease per window, in percentage points), the first variant minus the second, under FQE-gbm (left) and FQE-lin (right; the horizontal scales differ). Grey dots are the 30 patient-level partitions. The blue marker and bar are the median and interquartile range over partitions, filled for the fitted policies and hollow for the policies restricted to dose levels with estimated behavior probability at least $.10$, and the number at the right is the number of partitions, out of 30, in which the difference is positive. The partitions share patients, so the spread describes this cohort and not a new population. Table~\ref{tab:realdata-ablation} defines the variants.}
\label{fig:realdata-contrasts}
\end{figure}

Table~\ref{tab:realdata-ablation} and Figure~\ref{fig:realdata-contrasts} compare the matched variants. Under FQE-gbm, the mean conditional scores of DASH-IDR and DWL-IDR both rounded to $0.599$ ($0.5991$ and $0.5986$); their paired difference had median $0.001$ (interquartile range $-0.005$ to $0.005$), with DASH-IDR higher in 18 of 30 partitions. Under FQE-lin their means were $0.666$ and $0.660$, with a median difference of $0.003$ ($-0.020$ to $0.031$) and DASH-IDR higher in 17 partitions. By component, adding the BMI term changed the score by medians of $-0.002$ under FQE-gbm and $0.002$ under FQE-lin, and adding the HbA1c-trained critic by a median of $0.001$ under both, with the larger variant higher in 16 partitions each; the BMI-trained critic behaved similarly. Such small differences do not establish equivalence.

The support restriction moved $39\%$ to $42\%$ of the matched variants' dose probability and used the nearest-level fallback at $19\%$ to $22\%$ of their test decisions, so the restricted columns of Table~\ref{tab:realdata-ablation} describe materially modified policies, and estimated support does not establish overlap. For these policies DASH-IDR had mean scores $0.583$ and $0.648$, against $0.580$ and $0.633$ for DWL-IDR, and every contrast in Table~\ref{tab:realdata-ablation} had a median between $0.000$ and $0.005$ under both Q-models, with the first variant higher in 15 to 22 partitions. The threshold $c=.05$, which moved $23\%$ to $26\%$, gave a similar pattern (Web Table~\ref{web-tab:realdata-ablation-c05}).

The order of DASH-IDR and DWL-IDR under FQE-lin was sensitive to the handling of same-day records. It reversed when same-day decisions were collapsed (935 to 913), keeping the higher dose ($0.659$ against $0.676$), and when same-day covariates of unknown order were rebuilt from strictly earlier records and the 14 windows whose opening HbA1c was dated on the first dose day were excluded ($0.665$ against $0.672$); under FQE-gbm the two means stayed within $0.005$. These analyses and one that fills missing BMI rewards with the training median are reported in Web Appendix~\ref{web-app:realdata-sensitivity}.

DASH-IDR also outscored each of the six other learners on average and in most partitions, but these learners had smaller tuning grids and different fitting or tuning criteria, so the comparison does not isolate the auxiliary components (Web Table~\ref{web-tab:realdata-main}, Web Figures~\ref{web-fig:realdata-values} and~\ref{web-fig:realdata-paired}). The training-set Pearson correlation between the window-mean BMI reward and $R_{ij}$ ranged from $-0.08$ to $0.28$ across partitions. HbA1c monitoring times, which define the windows, depend on patient characteristics and are not modeled \citep{coulombe2021weighted,yang2022semiparametric}, the analysis was developed on this cohort, and the reward ignores tolerability. In this cohort, neither adding the BMI term to the matched primary-only learner nor subsequently adding the critic consistently increased the conditional score; their effects under deployment are unknown.

\begin{table}[tbp]
\centering
\caption{Matched component comparison on the tirzepatide cohort, 30 patient-level partitions. The four matched variants share the policy network, preprocessing, propensity factors and 224-candidate tuning budget of DASH-IDR and are tuned separately: the first is DWL-IDR, which tunes the window coefficient, and the other three tune the auxiliary coefficient. $\widehat V$ is the conditional fitted-Q score, the model-based mean HbA1c decrease per window, in percentage points, given the recorded first-decision state and number of decisions, with its standard deviation over partitions. The right-hand columns evaluate each policy after restriction to the dose levels with estimated behavior probability at least $c=.10$; probability moved is the average probability, over test decisions, that the fitted policy places on the excluded levels, so these columns describe modified policies. Contrasts are paired differences within partitions, the first variant minus the second: median, interquartile range, and the number of partitions, out of 30, in which the difference is positive. In the BMI-trained variant, the BMI reward model is fitted to window sums of the oriented BMI reward on training windows with complete BMI rewards (238 of all 312 windows have them), and its predicted step rewards are then used to train the critic on all fitting windows. The original DWL-IDR is an earlier, unweighted implementation of the primary-only learner.}
\label{tab:realdata-ablation}
{\setlength{\tabcolsep}{4pt}\makebox[\textwidth][c]{\resizebox{1.12\textwidth}{!}{\input{tables/realdata_ablation.tex}}}}
\end{table}

%% file: tables/realdata_ablation.tex
\begin{tabular}{lccccc}
\toprule
 & \multicolumn{2}{c}{All dose levels} & \multicolumn{3}{c}{Supported levels, $c=.10$}\\
\cmidrule(lr){2-3}\cmidrule(lr){4-6}
Variant & $\widehat V$ FQE-gbm (SD) & $\widehat V$ FQE-lin (SD) & Probability moved & $\widehat V$ FQE-gbm (SD) & $\widehat V$ FQE-lin (SD)\\
\midrule
Window term alone (DWL-IDR) & 0.599 (0.152) & 0.660 (0.159) & 39\% & 0.580 (0.149) & 0.633 (0.129)\\
Window term $+$ primary-oriented, standardized BMI, $\alpha_{\mathrm{sh}}=0$ & 0.598 (0.153) & 0.665 (0.169) & 39\% & 0.580 (0.148) & 0.636 (0.128)\\
Window term $+$ BMI $+$ HbA1c-trained critic (DASH-IDR) & 0.599 (0.150) & 0.666 (0.150) & 42\% & 0.583 (0.147) & 0.648 (0.122)\\
Window term $+$ BMI $+$ BMI-trained critic & 0.600 (0.151) & 0.667 (0.145) & 41\% & 0.580 (0.148) & 0.637 (0.123)\\
\emph{DWL-IDR, original implementation} & 0.556 (0.145) & 0.563 (0.119) & 17\% & 0.554 (0.143) & 0.560 (0.118)\\
\midrule
Contrast, all dose levels & \multicolumn{2}{c}{FQE-gbm: median [IQR], $n_+$} & \multicolumn{3}{c}{FQE-lin: median [IQR], $n_+$}\\
\midrule
BMI and critic together (DASH-IDR $-$ DWL-IDR) & \multicolumn{2}{c}{$+0.001$ [$-0.005$, $+0.005$], 18} & \multicolumn{3}{c}{$+0.003$ [$-0.020$, $+0.031$], 17}\\
Adding primary-oriented, standardized BMI & \multicolumn{2}{c}{$-0.002$ [$-0.006$, $+0.006$], 14} & \multicolumn{3}{c}{$+0.002$ [$-0.006$, $+0.013$], 18}\\
Adding the HbA1c-trained critic & \multicolumn{2}{c}{$+0.001$ [$-0.006$, $+0.005$], 16} & \multicolumn{3}{c}{$+0.001$ [$-0.023$, $+0.024$], 16}\\
HbA1c- versus BMI-trained critic implementation & \multicolumn{2}{c}{$0.000$ [$-0.008$, $+0.006$], 15} & \multicolumn{3}{c}{$0.000$ [$-0.009$, $+0.007$], 15}\\
\midrule
Contrast, supported levels ($c=.10$) & \multicolumn{2}{c}{FQE-gbm: median [IQR], $n_+$} & \multicolumn{3}{c}{FQE-lin: median [IQR], $n_+$}\\
\midrule
BMI and critic together (DASH-IDR $-$ DWL-IDR) & \multicolumn{2}{c}{$+0.002$ [$-0.003$, $+0.009$], 18} & \multicolumn{3}{c}{$+0.003$ [$-0.005$, $+0.028$], 19}\\
Adding primary-oriented, standardized BMI & \multicolumn{2}{c}{$0.000$ [$-0.008$, $+0.008$], 15} & \multicolumn{3}{c}{$+0.002$ [$-0.011$, $+0.016$], 19}\\
Adding the HbA1c-trained critic & \multicolumn{2}{c}{$+0.005$ [$-0.002$, $+0.010$], 20} & \multicolumn{3}{c}{$+0.004$ [$-0.005$, $+0.016$], 19}\\
HbA1c- versus BMI-trained critic implementation & \multicolumn{2}{c}{$+0.003$ [$-0.001$, $+0.007$], 22} & \multicolumn{3}{c}{$+0.001$ [$-0.003$, $+0.015$], 19}\\
\bottomrule
\end{tabular}

%% file: sections/discussion.tex
\section{Discussion}
\label{sec:discussion}

In the simulations, auxiliary weighting helped when the auxiliary signal agreed with the primary outcome and often hurt when it was weak or mostly biased. When the auxiliary signal shared the bias of the logged doses, the primary-fitted critic improved the fixed-state score in larger samples in both runs, whereas the auxiliary-fitted critic did not in the first run; in the main linear design, the auxiliary critic kept nearly all of the gain. In the tirzepatide cohort, the auxiliary components did not consistently improve the estimated HbA1c value.

When the auxiliary signal is biased, an auxiliary learner, DASH-IDR included, can do worse than ignoring it. Including DWL-IDR among the candidates for held-out selection (Web Appendix~\ref{web-sec:selection}) lets a comparison on primary outcomes fall back to the primary-only rule, but a noisy comparison can still pick the worse rule. We therefore recommend reporting the training-set association between window-averaged auxiliary rewards and primary window rewards alongside paired differences in estimated primary value, although an association does not imply a shared optimal dose. Controlling the probability or size of a loss relative to the primary-only learner remains an open problem.

Simulation scoring holds test histories fixed, and the clinical evaluation conditions on the recorded window structure, whereas full deployment can also change later histories; a working criterion can rank two rules in the opposite order to their deployed values. Further work should connect a prespecified intervention value to its learning and evaluation, with independent validation or inference that accounts for the fitted procedure. The evidence supports auxiliary guidance as a conditional source of information for delayed-outcome dose learning, judged against the primary reward and the available treatment support.

%% file: supplement/sections_setup.tex
\section{Data structure and working target}
\label{web-sec:setup}

Web Appendix~\ref{web-sub:setup-windows} defines the windowed observations and decision rules, Web Appendix~\ref{web-sub:setup-discrete} a discrete benchmark and its relaxation, Web Appendix~\ref{web-sub:setup-continuous} the continuous working value and its localization, and Web Appendix~\ref{web-sec:target_scope} the scope of the target.

\subsection{Windowed observations and decision rules}
\label{web-sub:setup-windows}

The observations are independent subject trajectories,
\[
 O_i=\left[\left\{(H_{ijt},X_{ijt},A_{ijt},Z_{ijt})\right\}_{t=1}^{T_{ij}},
 R_{ij}\right]_{j=1}^{W_i},\qquad i=1,\ldots,n .
\]
Here \(H_{ijt}\) is the history available before action \(A_{ijt}\in[0,u]\), \(X_{ijt}\) is the state vector used by the fitted rule, and \(Z_{ijt}\) provides an auxiliary reward \(r^{\mathrm{aux}}_{ijt}\). The primary reward \(R_{ij}\) is observed at the end of window \(j\). A rule \(f_j(H_{ijt})\) can use the decision index through its history; the numerical implementation uses window-specific neural heads applied to \(X_{ijt}\). Dependence within a subject is allowed.

The empirical learners accommodate unequal numbers and lengths of windows. For the population theory, we use a common fixed design with \(W\) windows and fixed \(T_j\leq T\), suppressing the subject index. Unobserved windows can be recorded as null contributions for computation. The fixed-design theory does not by itself address informative observation, censoring, or random window length.

Let \(\pi_{jt}(a\mid H_{jt})\) denote the behavior action density, and write
\[
 \Pi_j=\prod_{t=1}^{T_j}\pi_{jt}(A_{jt}\mid H_{jt}),\qquad
 \Pi_{j,-t}=\prod_{v\ne t}\pi_{jv}(A_{jv}\mid H_{jv}),\qquad
 R_\Sigma=\sum_{j=1}^W R_j .
\]
These continuous densities are distinct from the probability masses used in a finite clinical dose grid. Throughout, the dose unit, window weighting, and reference observation law are part of the criterion.

\subsection{A discrete benchmark and its relaxation}
\label{web-sub:setup-discrete}

For motivation only, suppose actions belong to a finite or countable set \(\mathcal A\), with behavior masses \(p_{jt}\). Define
\[
 I_j^{\mathrm{disc}}(f)=\prod_{t=1}^{T_j}\one\{A_{jt}=f_j(H_{jt})\},
 \qquad P_j=\prod_{t=1}^{T_j}p_{jt}(A_{jt}\mid H_{jt}).
\]
The full-trajectory discrete benchmark is
\begin{equation}
 V^{\mathrm{IPW,disc}}(f)=
 \E\left[R_\Sigma\prod_{j=1}^W\frac{I_j^{\mathrm{disc}}(f)}{P_j}\right].
 \label{web-eq:full_ipw}
\end{equation}
Its interpretation as a causal intervention value additionally requires consistency, sequential exchangeability given the legal history, and support for the intervention. Under reset conditions, in which window blocks are independent and actions do not affect other blocks, \eqref{web-eq:full_ipw} splits into window terms \(V_j^{\mathrm{IPW,disc}}(f)=\E\{R_jI_j^{\mathrm{disc}}(f)/P_j\}\) (Proposition~\ref{web-prop:decomp} in Web Appendix~\ref{web-app:setup_proofs}). We use this decomposition only as a benchmark.

Ordinary longitudinal records need not satisfy these reset conditions. Separately, a joint match within a window can be replaced by an average of matches, motivated by stage-aware criteria \citep{ye2024stage}:
\begin{equation}
 V_j^{\mathrm{add,disc}}(f)=
 \E\left[\frac{R_j}{P_j}\frac1{T_j}
 \sum_{t=1}^{T_j}\one\{A_{jt}=f_j(H_{jt})\}\right],
 \label{web-eq:window_add_disc}
\end{equation}
\begin{equation}
 V^{\mathrm{add,disc}}(f)=\sum_{j=1}^W V_j^{\mathrm{add,disc}}(f).
 \label{web-eq:full_add_disc}
\end{equation}
This is a change of criterion. The full within-window propensity product is retained, but the joint matching event is not. Neither the decomposition nor this relaxation establishes equality with the value of deploying \(f\) at all decisions.

\subsection{Continuous working value and localization}
\label{web-sub:setup-continuous}

Exact matching is degenerate under continuous actions. Define instead
\begin{equation}
 \mu_{jt}(a,h)=
 \E\left[\frac{R_j}{\Pi_{j,-t}}\;\middle|\; A_{jt}=a,H_{jt}=h\right],
 \label{web-eq:mujt}
\end{equation}
and the continuous delayed-window working value
\begin{equation}
 V^{\mathrm{add}}(f)=
 \sum_{j=1}^W\frac1{T_j}\sum_{t=1}^{T_j}
 \E\left[\mu_{jt}\{f_j(H_{jt}),H_{jt}\}\right].
 \label{web-eq:target_add_cont}
\end{equation}
The outer expectation is under the observed history distribution. The other-step propensity product remains in \(\mu_{jt}\); only the current action density cancels in the localization calculation.

The working value is an average of single-step interventions. For a rule \(f\), a window \(j\), and a step \(t\), let \(\E_{j,t,f}\) denote expectation under the law in which the window-start history \(H_{j1}\) has its observed distribution, the dose at step \(t\) is \(f_j(H_{jt})\), the dose at every other step of window \(j\) is drawn from the uniform distribution on \([0,u]\), and the variables recorded after each dose, including \(R_j\), follow their observed conditional laws given the past.

\begin{proposition}[Single-step interpretation of the working value]
\label{web-prop:uniform_char}
Suppose that, within each window, \(H_{j,t+1}\) consists of \((H_{jt},A_{jt})\) and newly recorded variables; that \(\pi_{jt}(\cdot\mid h)\) is the conditional density of \(A_{jt}\) given \(H_{jt}=h\), with \(\pi_{jt}(a\mid h)\ge\pi_0>0\) for all \(a\in[0,u]\) and all histories reached under the laws defining \(\E_{j,t,f}\); and that \(\mu_{jt}\) and \(\E_{j,t,f}\) are computed from the same specified versions of the conditional laws, defined for every dose, with the specified law of \(R_j\) supported on \([0,R_{\max}]\). Then
\begin{equation}
 V^{\mathrm{add}}(f)=\sum_{j=1}^W\frac{u^{T_j-1}}{T_j}\sum_{t=1}^{T_j}\E_{j,t,f}[R_j].
 \label{web-eq:uniform_char}
\end{equation}
\end{proposition}

The proof is in Web Appendix~\ref{web-app:setup_proofs}. Up to the factor \(u^{T_j-1}\), the window-\(j\) term is the expected primary reward when \(f\) is used at one step and the other doses of the window are uniformly randomized, averaged over that step. When \(T_j=1\), it is the expected reward of following \(f\) in the window, with the window-start history held at its observed law. The factor \(u^{T_j-1}\) depends on the dose unit and weights windows of different lengths differently. Each \(\E_{j,t,f}[R_j]\) is a g-formula functional evaluated with the specified conditional laws; at continuous doses these laws are not determined by the observed-data distribution without further regularity, and reading the functional as a mean potential outcome additionally requires consistency and sequential exchangeability. The representation also shows why \(V^{\mathrm{add}}\) is not a deployment value: \(f\) acts at one step at a time, and earlier windows keep their observed doses.

Let
\[
 K_\phi(v)=\frac1\phi\left(1-\frac{|v|}{\phi}\right)_+,\qquad
 \ell_\phi(v)=\min\left(\frac{|v|}{\phi},1\right).
\]
Then the localized value and its complementary risk are
\begin{align}
 V_\phi(f)&=\E\left[
 \sum_{j=1}^W\frac{R_j}{\Pi_j}\frac1{T_j}
 \sum_{t=1}^{T_j}K_\phi\{A_{jt}-f_j(H_{jt})\}\right],
 \label{web-eq:localized_value}\\
 R_\phi(f)&=\E\left[
 \sum_{j=1}^W\frac{R_j}{\Pi_j}\frac1{T_j}
 \sum_{t=1}^{T_j}\frac{\ell_\phi\{A_{jt}-f_j(H_{jt})\}}{\phi}\right].
 \label{web-eq:localized_risk}
\end{align}
They satisfy
\begin{equation}
 V_\phi(f)=C_\phi-R_\phi(f),\qquad
 C_\phi=\E\left[\sum_{j=1}^W\frac{R_j}{\phi\Pi_j}\right].
 \label{web-eq:value_risk_identity}
\end{equation}
Minimizing \(R_\phi\) therefore maximizes the localized working value. Web Appendix~\ref{web-sec:theory} controls its approximation to \(V^{\mathrm{add}}\) for interior policies. Boundary recommendations require separate correction or a restricted policy class.

\subsection{Scope of the target}
\label{web-sec:target_scope}

The deployed longitudinal value \(V^{\mathrm{seq}}(f)=\E_f[\sum_j R_j]\), the working value \(V^{\mathrm{add}}(f)\), and an auxiliary-shaped criterion are distinct objects. Under deployment, earlier actions can alter later histories. In contrast, \eqref{web-eq:target_add_cont} averages conditional quantities over the observed history law. A smooth two-decision counterexample in Web Appendix~\ref{web-app:target_distinctions} shows that their maximizers can differ even with randomized actions and full support. Proposition~\ref{web-prop:fixed_state} gives conditions under which the working value orders rules as a fixed-state value does, namely additive step means without carryover under uniformly randomized doses, and further conditions under which the fixed-state value equals the deployed value and the working value gives the same ranking.

This distinction defines the scope of the results below. The DWL bounds concern the observed-data working criterion. Transfer from an auxiliary criterion requires an explicit calibration condition. The simulation comparisons measure primary rewards on a specified test-state distribution, and the clinical comparison uses model-based estimates that rest on stated assumptions; none of them establishes the effect of a longitudinal dosing intervention. Pooling windows shares statistical information across repeated observations, without assuming independent windows in the actual cohort.

%% file: supplement/sections_methods.tex
\section{Localized learning and auxiliary guidance}
\label{web-sec:method}

We use a common localized loss to compare learners that weight each logged decision by the primary outcome, by the auxiliary outcome, or by both. The learners share this form of loss and use different step weights; the weights, including their normalization, determine the criterion being optimized. The critic-guided learner DASH-IDR is one way to form weights from both signals.

\begin{figure}[tbp]
\centering
\includegraphics[width=\textwidth]{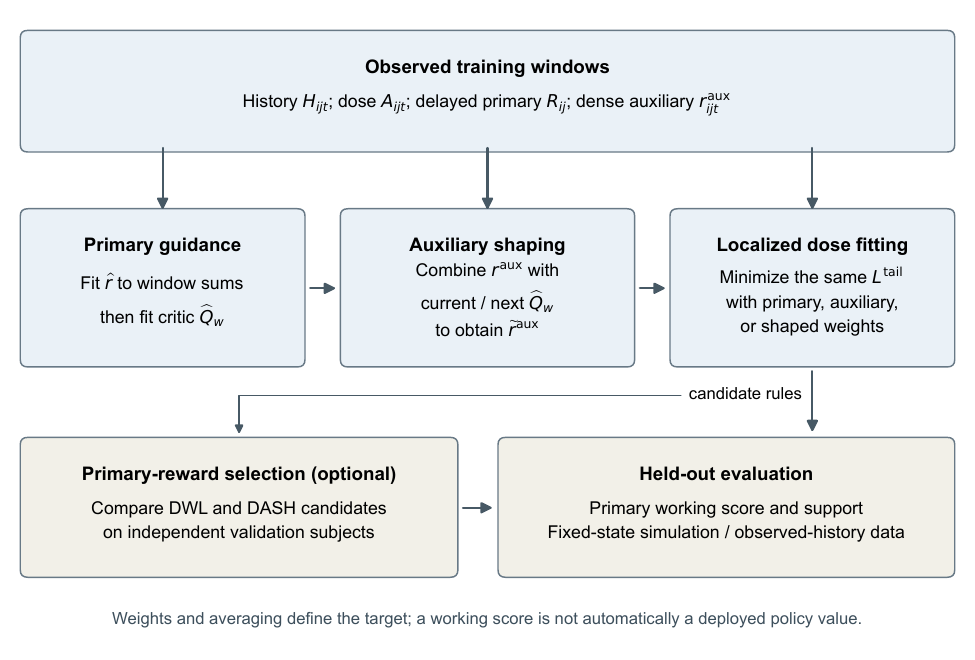}
\caption{Localized learning with delayed primary and dense auxiliary feedback. DWL, AUX, and DASH share a localized dose loss and differ in their step weights. In DASH, one way to combine the two signals, a working reward reconstruction and critic provide primary guidance for auxiliary weighting. Optional selection uses primary outcomes from separate validation subjects. The text specifies each weighting convention and the distinction between working-value analysis and longitudinal deployment.}
\label{web-fig:method-overview}
\end{figure}

Web Figure~\ref{web-fig:method-overview} summarizes the information available to each learner. The window reward supplies the primary supervision, while the auxiliary measurements supply a denser signal whose relevance must be assessed. In DASH-IDR a critic connects the two sources; it does not create new observed primary outcomes, and other ways of combining the two signals fit the same loss.

Web Appendix~\ref{web-sec:method_loss} gives the common loss and the learner weights; Web Appendices~\ref{web-sec:method_recon}, \ref{web-sec:method_critic} and~\ref{web-sec:method_shaping} the three stages of DASH-IDR, namely working reward reconstruction, the critic and the shaped auxiliary weights; Web Appendix~\ref{web-sec:selection} held-out selection using primary rewards; and Web Appendix~\ref{web-sec:method_scope} the targets and their interpretation.

\subsection{Common localized loss and learner weights}
\label{web-sec:method_loss}

For window \(j\), let \(g_{\theta_j}(X)\in[0,u]\) be a neural dose rule with parameter \(\theta_j\in\R^P\), and write
\(\theta=(\theta_1,\ldots,\theta_W)\) and
\(\Delta_{ijt}(\theta)=|A_{ijt}-g_{\theta_j}(X_{ijt})|\).
For \(s\geq0\) and \(\eta>0\), set
\begin{equation}
 c_\eta(s)=
 \frac{\log(1+\exp\eta)-\log\{1+\exp(\eta(1-s))\}}{\eta}.
 \label{web-eq:c_eta}
\end{equation}
With tail coefficient \(0\leq\rho_{\mathrm{tail}}<1\), the implementation loss is
\begin{equation}
 L_{\phi,\eta,\rho_{\mathrm{tail}}}^{\mathrm{tail}}(\Delta)=
 \frac1\phi\left\{(1-\rho_{\mathrm{tail}})c_\eta(\Delta/\phi)
              +\rho_{\mathrm{tail}}\Delta/\phi\right\}.
 \label{web-eq:sigmoid_tail_loss}
\end{equation}
Its derivative with respect to the nonnegative residual is
\begin{equation}
 \frac{dL^{\mathrm{tail}}}{d\Delta}=
 \phi^{-2}\left[(1-\rho_{\mathrm{tail}})
 \sigma\{\eta(1-\Delta/\phi)\}+\rho_{\mathrm{tail}}\right].
 \label{web-eq:sigmoid_tail_derivative}
\end{equation}
A positive tail preserves a gradient outside the localization band. The loss is smooth in \(\Delta\); its composition with \(|A-g_\theta(X)|\) uses a subgradient at zero. A fixed tail is an optimization choice, not a vanishing approximation error. The theoretical analysis makes its discrepancy explicit. The symbol \(\rho_{\mathrm{tail}}\) is unrelated to the auxiliary-alignment parameter used in the simulations.

All policy fits have the form
\begin{equation}
 \widehat L_m(\theta)=\lambda_nJ(\theta)+
 \frac1n\sum_i\sum_j\sum_t
 w^{(m)}_{ijt}
 L_{\phi,\eta,\rho_{\mathrm{tail}}}^{\mathrm{tail}}\{\Delta_{ijt}(\theta)\}.
 \label{web-eq:common_loss}
\end{equation}
Here \(J\) is a parameter penalty and the weights include the averaging convention but not the outer \(1/n\). Stochastic optimization and early stopping approximate this minimization; the exact empirical minimizers used in the oracle bounds are theoretical comparators. Web Table~\ref{web-tab:learner-weights} lists the weights \(w^{(m)}_{ijt}\) as implemented, together with the result of Web Appendix~\ref{web-sec:theory} that applies to each. A factor \(1/T_{ij}\) averages over the decisions of a window, and windows are then summed; a factor \(1/T_i\), with \(T_i=\sum_jT_{ij}\), averages over all observed decisions of a subject.

\begin{table}[tbp]
\centering\small
\caption{Weights \(w^{(m)}_{ijt}\) in the common loss \eqref{web-eq:common_loss}, the analyses that use them, and the results of Web Appendix~\ref{web-sec:theory} that apply. The shaped weights \(\widetilde r^{\mathrm{aux}}_{ijt}\) and \(w_{ijt}\) and the factors \(\widehat\omega_{ijt}\) are defined in Web Appendix~\ref{web-sec:method_shaping}. The results for continuous doses require the fixed-design, bounded nonnegative-weight, and smoothness assumptions of Web Appendix~\ref{web-sec:theory}; they do not directly cover the fits on the six-level clinical dose grid or the bootstrap augmentation used there.}
\label{web-tab:learner-weights}
\begin{tabular}{>{\raggedright\arraybackslash}p{.16\textwidth}>{\raggedright\arraybackslash}p{.30\textwidth}>{\raggedright\arraybackslash}p{.13\textwidth}>{\raggedright\arraybackslash}p{.29\textwidth}}
\toprule
Learner & Weight \(w^{(m)}_{ijt}\) & Used in & Theory\\
\midrule
DWL-IDR & \(R_{ij}/T_{ij}\) & Simulations; clinical reference & Fixed-weight criterion; comparison with \(U\) under the assumptions of Theorem~\ref{web-thm:general}; target \(V^{\mathrm{add}}\) up to a constant under the hypotheses of Corollary~\ref{web-cor:uniform}\\[3pt]
DWL-IDR, propensity-weighted & \(R_{ij}/(T_{ij}\Pi_{ij})\), true densities & Theory only & Targets \(V^{\mathrm{add}}\) (Corollary~\ref{web-cor:dwl})\\[3pt]
DWL-IDR, window term & \(\lambda_{\mathrm{win}}\widehat\omega_{ijt}R_{ij}/T_{ij}\) & Clinical & As for DWL-IDR with fixed factors; estimated factors not covered\\[3pt]
AUX-IDR & \(r^{\mathrm{aux}}_{ijt}/T_i\) & Simulations, clinical & Fixed-weight criterion, as for DWL-IDR\\[3pt]
DASH-IDR, base & \(\widetilde r^{\mathrm{aux}}_{ijt}/T_i\) & Simulations & Theorem~\ref{web-thm:perturbed_primary} under the hypotheses of Corollary~\ref{web-cor:uniform}; otherwise sensitivity of the empirical risk to critic error only (Proposition~\ref{web-prop:critic_perturbation})\\[3pt]
DASH-IDR, standardized & \(\lambda_{\mathrm{win}}\widehat\omega_{ijt}R_{ij}/T_{ij}+\lambda_{\mathrm{aux}}\widehat\omega_{ijt}w_{ijt}/T_i\) & Clinical & Anchor structure only (Proposition~\ref{web-prop:anchor}); estimated and standardized weights not covered\\[3pt]
Oracle shaped & \(r^{\mathrm{sh}}_{jt}/(T_j\pi_{jt})\), true densities & Theory only & Theorem~\ref{web-thm:general}; transfer to \(V^{\mathrm{add}}\) under calibration (Theorem~\ref{web-thm:perturbed_primary})\\
\bottomrule
\end{tabular}
\end{table}

\paragraph{Primary-only learner.}
DWL-IDR attaches the observed window reward to each localized decision in that window:
\begin{equation}
 \widehat L_n^{\mathrm{DWL}}(\theta)=\lambda_nJ(\theta)+
 \frac1n\sum_i\sum_j\frac{R_{ij}}{T_{ij}}
 \sum_t L^{\mathrm{tail}}\{\Delta_{ijt}(\theta)\}.
 \label{web-eq:code_window_loss}
\end{equation}
Multiplying each window term by \(\Pi_{ij}^{-1}\), with \(\Pi_{ij}=\prod_t\pi_{ijt}(A_{ijt}\mid H_{ijt})\), gives the propensity-weighted loss whose localized target approximates \(V^{\mathrm{add}}\) (Corollary~\ref{web-cor:dwl}). Our implementations omit this factor. Under the equal-window-length, uniform-dosing hypotheses of Corollary~\ref{web-cor:uniform}, \(\Pi_{ij}\) is a constant, so the data-fit terms of the two losses differ only by a constant factor, which can be absorbed into the penalty coefficient. More generally, with fixed rewards, \eqref{web-eq:code_window_loss} still defines a fixed-weight localized criterion of Web Appendix~\ref{web-sec:theory_general}. Its comparison with the working value \(U\) there, in which the behavior density enters through the weighted conditional mean, requires the regularity of that mean stated in Web Appendix~\ref{web-sec:theory_general}, and the tail loss adds an explicit surrogate discrepancy (Web Table~\ref{web-tab:general-instances}).

\paragraph{Auxiliary-only learner.}
\label{web-sec:method3_aux}
AUX-IDR replaces the window reward by the auxiliary step rewards and averages over each subject's observed decisions:
\begin{equation}
 \widehat L_n^{\mathrm{AUX}}(\theta)=\lambda_nJ(\theta)+
 \frac1n\sum_i\frac1{T_i}\sum_j\sum_t
 r^{\mathrm{aux}}_{ijt} L^{\mathrm{tail}}\{\Delta_{ijt}(\theta)\}.
 \label{web-eq:code_aux_loss}
\end{equation}
AUX-IDR is a comparison for the information carried by the auxiliary stream. It need not optimize the primary reward. The subject-level averaging in \eqref{web-eq:code_aux_loss} differs from the window sum in \eqref{web-eq:code_window_loss} when subjects contribute unequal numbers of windows. To make the difference explicit, let \(J_i\ge1\) be the number of windows of subject \(i\), all of the same length, with \(\E J_i<\infty\), and let \(U_i(f)\) be the average over these windows of a fixed window score of a rule \(f\), with \(\E|J_iU_i(f)|<\infty\). Pooling windows targets \(\E[J_iU_i(f)]/\E J_i\), the mean of the unnormalized window sum divided by \(\E J_i\); averaging subjects targets \(\E[U_i(f)]\); and
\begin{equation}
\frac{\E[J_iU_i(f)]}{\E J_i}-\E[U_i(f)]=\frac{\operatorname{Cov}\{J_i,U_i(f)\}}{\E J_i}.
\label{web-eq:window_subject_cov}
\end{equation}
The two targets assign the same difference to two rules \(f\) and \(g\) exactly when \(\operatorname{Cov}\{J_i,U_i(f)-U_i(g)\}=0\). The identity compares two ways of averaging one score; DWL-IDR and the auxiliary learners also attach different rewards to the decisions. With windows of unequal length, the subject average is \(T_i^{-1}\sum_jT_{ij}U_{ij}\), where \(U_{ij}\) is the average score of window \(j\), instead of the plain average of the window scores.

DASH-IDR keeps the auxiliary form of \eqref{web-eq:code_aux_loss} but replaces \(r^{\mathrm{aux}}_{ijt}\) by a weight that also reflects the primary reward. It is fitted in three stages: a working reconstruction of step rewards (Web Appendix~\ref{web-sec:method_recon}), a critic (Web Appendix~\ref{web-sec:method_critic}), and the shaped weights (Web Appendix~\ref{web-sec:method_shaping}).

\subsection{Working reward reconstruction}
\label{web-sec:method_recon}

The primary reward is observed once per window, so DASH-IDR first distributes it over the decisions of the window. A network \(r_\vartheta(X,A)\) is fitted so that its sum over a window approximates the window reward, by approximately minimizing, with gradient steps, weight decay, and early stopping,
\begin{equation}
 \widehat\vartheta\approx\arg\min_{\vartheta}\;
 \frac1{|\mathcal P_{\mathrm{fit}}|}\sum_{j\in\mathcal P_{\mathrm{fit}}}\frac1{n_j}\sum_{i:\,T_{ij}>0}
 H\Bigl\{\sum_{t=1}^{T_{ij}}r_{\vartheta,j}(X_{ijt},A_{ijt})-R_{ij}\Bigr\},
 \qquad
 H(e)=\begin{cases}e^2/2,&|e|\le1,\\|e|-1/2,&|e|>1,\end{cases}
 \label{web-eq:reward_recon}
\end{equation}
where \(n_j\) is the number of subjects with an observed window \(j\), \(\mathcal P_{\mathrm{fit}}=\{j:n_j>0\}\) is the set of window positions observed in the fitting data, and \(\widehat r_j=r_{\widehat\vartheta,j}\). In the main simulation design \(r_{\vartheta,j}\) has a separate output network for each window position \(j\), and \eqref{web-eq:reward_recon} gives each position equal weight. In the clinical analysis a single network is shared by all positions, \(r_{\vartheta,j}=r_\vartheta\) and hence \(\widehat r_j=\widehat r\), and the criterion is instead the average \((\sum_jn_j)^{-1}\sum_{i,j}H\{\sum_tr_\vartheta(X_{ijt},A_{ijt})-R_{ij}\}\) over all observed windows.

The reconstruction is a working device. Window sums do not identify a unique step reward: even if \(\widehat r_1+\widehat r_2=R\) exactly, then
\(\widehat r_1+\gamma\widehat r_2=\gamma R+(1-\gamma)\widehat r_1\).
With \(\gamma<1\), different reconstructions can therefore imply different discounted critics. We treat the resulting critic as a working guidance model. The transfer bounds of Web Appendix~\ref{web-sec:theory} require calibration to a chosen primary working target in addition to control of critic error.

\subsection{Critic}
\label{web-sec:method_critic}

A critic \(\widehat Q_w(x,a)\) is fitted to the reconstructed rewards. Its inputs are the state \(X\) and the dose. The state is a working summary of the history and is not assumed to be Markov. The critic does not receive the window or decision index, so a single function serves all windows and decisions. Each window is treated as a separate episode: \(D_{ijt}=1\) at the last decision of a window and \(D_{ijt}=0\) otherwise. Let \(\mathcal G\) be an equally spaced grid on \([0,u]\). At iteration \(k\), the targets
\begin{equation}
 y^{(k)}_{ijt}=\widehat r_j(X_{ijt},A_{ijt})+
 \gamma_{\mathrm{main}}(1-D_{ijt})
 \max_{a\in\mathcal G}Q^{(k)}(X_{ij,t+1},a)
 \label{web-eq:critic_target}
\end{equation}
are computed from the current critic \(Q^{(k)}\) and held fixed, and one full-batch optimizer step is taken on the average Huber loss \(N^{-1}\sum_{i,j,t}H\{Q(X_{ijt},A_{ijt})-y^{(k)}_{ijt}\}\), where \(N\) is the number of training decisions. The loss is recorded before each update. Whenever it improves on the best recorded value by more than a small threshold, the parameters obtained by that update are saved; the iterations stop after a fixed number of steps without such an improvement, and the last saved parameters give \(\widehat Q_w\). Because the targets change with the parameters, the monitored loss is not a fixed regression objective.

The procedure is thus a full-batch semi-gradient Q-learning update with maximization over \(\mathcal G\), rather than fitted Q iteration with a separate regression at each stage. We use it as a working approximation and do not claim that it converges to a particular fixed point. The theory of Web Appendix~\ref{web-sec:theory} enters through the discrepancy between \(\widehat Q_w\) and a fixed reference critic. The shared-bias design of Section~\ref{sec:sim-critic} uses the fitting procedure of Web Appendix~\ref{web-app:sim-critic}.

\subsection{Shaped auxiliary weights}
\label{web-sec:method_shaping}

The critic enters the policy loss only through a weight for each logged decision, which combines the auxiliary reward with a step reward implied by the critic. We use two versions.

\paragraph{Base version.}
The simulations apply
\(\Psi(q)=\log(1+\exp q)+10^{-6}\) and form
\begin{equation}
 \widetilde r^{\mathrm{aux}}_{ijt}=
 \max\left\{r^{\mathrm{aux}}_{ijt}
 -\alpha_{\mathrm{sh}}\left[
 \gamma_{\mathrm{main}}\Psi\left\{\max_{a\in\mathcal G}
              \widehat Q_w(X_{ij,t+1},a)\right\}
 -\Psi\{\widehat Q_w(X_{ijt},A_{ijt})\}\right],\epsilon\right\},
 \label{web-eq:shaped_aux_code}
\end{equation}
with \(\epsilon=10^{-6}\). At the last decision of a window, \(X_{ij,t+1}\) is set to the last observed state of that window, and unlike the critic target \eqref{web-eq:critic_target}, the shaping term has no terminal mask. These choices are part of the numerical procedure. The oracle shaping theorem analyzes the identity transform and the specified MDP reward, not an automatic policy-invariance claim for every transformation or terminal convention. The base DASH policy loss is
\begin{equation}
 \widehat L_n^{\mathrm{DASH}}(\theta)=\lambda_nJ(\theta)+
 \frac1n\sum_i\frac1{T_i}\sum_j\sum_t
 \widetilde r^{\mathrm{aux}}_{ijt}
 L^{\mathrm{tail}}\{\Delta_{ijt}(\theta)\}.
 \label{web-eq:code_shape_loss}
\end{equation}
As in \eqref{web-eq:code_aux_loss}, each subject receives equal averaging mass before reward weighting; after multiplication by the shaped rewards, the subjects' total weights generally differ. Multiplying by \(\Pi_i^{-1}\), where \(\Pi_i=\prod_j\Pi_{ij}\), or by \(\pi_{ijt}^{-1}\) would give losses with different population limits. The single-step inverse-density shaped criterion of Web Appendix~\ref{web-sec:theory} is an oracle analytical construction. Under uniformly randomized doses and the fixed design with windows of equal length, the single-step inverse-density empirical risk computed with the same fitted shaped rewards is \(uW\) times the data-fit term of base DASH (Corollary~\ref{web-cor:uniform}); replacing the fitted rewards by the reference rewards introduces the discrepancy bounded in Proposition~\ref{web-prop:critic_perturbation}. In general the two losses have different limits.

\paragraph{Standardized version.}
The application in Section~\ref{sec:realdata} uses a standardized form of the same construction, with two additional steps. First, the auxiliary reward is oriented by the primary outcome. On the training subjects, \(R_{ij}\) is regressed by ridge regression on the standardized window mean of \(r^{\mathrm{aux}}_{ijt}\); the fitted line is applied to each step reward, the predictions are standardized by their mean and standard deviation over the training steps, and the result is passed through the softplus to give \(\check r^{\mathrm{aux}}_{ijt}\). Because the regression has a single covariate, when its fitted slope is nonzero, \(r^{\mathrm{aux}}\) varies over the training steps, and the small constants that stabilize the divisions are negligible,
\[
 \check r^{\mathrm{aux}}_{ijt}\approx\log\left[1+\exp\left\{s\,\frac{r^{\mathrm{aux}}_{ijt}-m}{\mathrm{sd}}\right\}\right],
\]
where \(m\) and \(\mathrm{sd}\) are the mean and standard deviation of \(r^{\mathrm{aux}}\) over the training steps and \(s\in\{-1,1\}\) is the sign of the fitted slope. The auxiliary reward is therefore reversed when its window means are negatively associated with the primary reward on the training subjects. AUX-IDR uses the auxiliary reward without this step, so a comparison between DASH-IDR and AUX-IDR in the clinical analysis reflects this use of the primary outcome, the window term and the propensity factors as well as the critic; the matched ablation of Web Appendix~\ref{web-app:realdata-ablation} holds these fixed.

Second, both signals are standardized. Let
\(g_{ijt}=\widehat Q_w(X_{ijt},A_{ijt})-\gamma_{\mathrm{main}}\max_{a\in\mathcal G}\widehat Q_w(X_{ij,t+1},a)\)
be the step reward implied by the critic, with the same next-state convention and no terminal mask, and let \(z^{\mathrm{aux}}_{ijt}\) and \(z^{g}_{ijt}\) be \(\check r^{\mathrm{aux}}_{ijt}\) and \(g_{ijt}\) standardized by their means and standard deviations over the fitting steps, including bootstrap copies when they are used. Each step receives the weight
\begin{equation}
 w_{ijt}=\min\Bigl[\max\bigl\{\Psi_\tau\bigl(z^{\mathrm{aux}}_{ijt}+\alpha_{\mathrm{sh}}z^{g}_{ijt}\bigr),\epsilon\bigr\},\;q_{.99}\Bigr],
 \qquad \Psi_\tau(v)=\log\{1+\exp(v/\tau)\},
 \label{web-eq:std_shape_weight}
\end{equation}
where \(q_{.99}\) is the larger of \(\epsilon\) and the 99th percentile of \(\Psi_\tau(z^{\mathrm{aux}}+\alpha_{\mathrm{sh}}z^{g})\) over the fitting steps. The policy loss keeps a primary-window anchor,
\begin{equation}
 \begin{aligned}
 \widehat L_n^{\mathrm{DASH\text{-}std}}(\theta)={}&\lambda_nJ(\theta)
 +\frac{\lambda_{\mathrm{win}}}{n}\sum_{i,j}\frac{R^{\mathrm{fit}}_{ij}}{T_{ij}}\sum_{t}\widehat\omega_{ijt}\,L^{\mathrm{tail}}\{\Delta_{ijt}(\theta)\}\\
 &+\frac{\lambda_{\mathrm{aux}}}{n}\sum_{i}\frac1{T_i}\sum_{j,t}\widehat\omega_{ijt}\,w_{ijt}\,L^{\mathrm{tail}}\{\Delta_{ijt}(\theta)\},
 \end{aligned}
 \label{web-eq:std_shape_loss}
\end{equation}
with the stabilized single-step inverse-propensity factor
\begin{equation}
 \widehat\omega_{ijt}=\min\left[\frac{\widehat p_{\mathrm{marg}}(A_{ijt})}{\max\{\widehat p(A_{ijt}\mid X_{ijt}),10^{-3}\}},\;10\right].
 \label{web-eq:std_prop_weight}
\end{equation}
Here \(\widehat p(\cdot\mid X)\) is a multinomial logistic model for the six coded doses and \(\widehat p_{\mathrm{marg}}\) gives their marginal frequencies, both fitted on training subjects. These are probability masses on the dose grid, not the continuous densities of Web Appendix~\ref{web-sec:setup}. The window term multiplies the unweighted DWL contributions in \eqref{web-eq:code_window_loss} by the single-step factors \(\widehat\omega_{ijt}\); it uses no window-product inverse propensity, so it is a primary-window anchor and not the propensity-weighted DWL loss. The shaped term averages over each subject's steps, as in \eqref{web-eq:code_shape_loss}. Neither normalization is restored after the factors \(\widehat\omega_{ijt}\) are applied. The coefficient \(\lambda_{\mathrm{aux}}>0\) weights the shaped term. Setting \(\widehat\omega_{ijt}\equiv1\) gives the unweighted form, and \(\lambda_{\mathrm{win}}=0\) removes the window term. Setting \(\lambda_{\mathrm{aux}}=0\) leaves the window term alone; the clinical analysis uses this as its primary-only learner, which omits the auxiliary term and is tuned separately over \(\lambda_{\mathrm{win}}\) (Section~\ref{sec:realdata}). In \eqref{web-eq:std_shape_loss}, \(R^{\mathrm{fit}}_{ij}=10(R_{ij}+c)\) is the fitting reward of Web Appendix~\ref{web-app:realdata-learners}, the HbA1c reward shifted by a training-sample constant \(c\ge0\) and multiplied by 10; the reward reconstruction \eqref{web-eq:reward_recon} is also fitted to \(R^{\mathrm{fit}}_{ij}\) in the clinical analysis, whereas evaluation uses the raw reward \(R_{ij}\). The auxiliary and critic signals in \eqref{web-eq:std_shape_weight} are standardized and the window term is not, so this scaling changes the weight of the window term relative to the auxiliary term, as \(\lambda_{\mathrm{win}}\) and \(\lambda_{\mathrm{aux}}\) do.

The two versions share the reward reconstruction and the critic. With the fitted quantities held fixed, the weight of a logged dose in both is nondecreasing in its auxiliary signal, which is \(r^{\mathrm{aux}}_{ijt}\) in the base version and the oriented \(\check r^{\mathrm{aux}}_{ijt}\) in the standardized version, and in the respective critic contribution defined above, which is \(\Psi\{\widehat Q_w(X_{ijt},A_{ijt})\}-\gamma_{\mathrm{main}}\Psi\{\max_{a\in\mathcal G}\widehat Q_w(X_{ij,t+1},a)\}\) in the base version and \(g_{ijt}\) in the standardized version. In \eqref{web-eq:shaped_aux_code}, \(\alpha_{\mathrm{sh}}\) multiplies a critic term on the scale of \(\widehat Q_w\), which is added to \(r^{\mathrm{aux}}\) on its own scale, and the softplus is applied to each critic value. In \eqref{web-eq:std_shape_weight}, both signals are unit-free, so \(\alpha_{\mathrm{sh}}\) is their relative weight; the softplus, with temperature \(\tau\), is applied once to the combined signal, and the weights are capped. The standardized version also orients the auxiliary reward by the primary outcome, multiplies both loss terms by the propensity factors \eqref{web-eq:std_prop_weight}, and retains primary supervision through the window term, whereas \eqref{web-eq:code_shape_loss} relies on the shaped auxiliary weights alone. Web Appendix~\ref{web-sec:theory} does not cover the fitted orientation, the standardization, the quantile capping, or the estimated propensity factors (Remark~\ref{web-rem:scope}).

\begin{algorithm}[t]
\caption{Localized learning with optional held-out primary selection}
\label{web-alg:reward_shaping_additive}
\begin{algorithmic}[1]
\Require Independent fitting and validation subjects; the base or standardized version; candidate shaping coefficients.
\State Fit the working reward reconstruction \eqref{web-eq:reward_recon} on the fitting subjects.
\State Fit the critic \(\widehat Q_w\) by iterating \eqref{web-eq:critic_target}.
\State For the standardized version, fit the orientation of the auxiliary reward and the propensity model \eqref{web-eq:std_prop_weight} on the fitting subjects.
\State Fit AUX-IDR \eqref{web-eq:code_aux_loss} and DWL-IDR, by \eqref{web-eq:code_window_loss} for the base version or by \eqref{web-eq:std_shape_loss} with \(\lambda_{\mathrm{aux}}=0\) for the standardized version.
\For{each candidate \(\alpha_{\mathrm{sh}}\)}
 \State Form the shaped weights \eqref{web-eq:shaped_aux_code} or \eqref{web-eq:std_shape_weight} and fit a DASH-IDR rule by minimizing \eqref{web-eq:code_shape_loss} or \eqref{web-eq:std_shape_loss}.
\EndFor
\State If selection is used, choose among DWL-IDR and the DASH-IDR candidates by the validation score \eqref{web-eq:validation_score} (Proposition~\ref{web-prop:selection}).
\State \Return the fitted rules and, if selection is used, the selected rule.
\end{algorithmic}
\end{algorithm}

\subsection{Held-out selection using primary rewards}
\label{web-sec:selection}

Because a misleading auxiliary stream can make shaping harmful, the shaping strength can be chosen on held-out subjects using the primary outcome alone. For a validation sample \(\mathcal D_{\mathrm{val}}\) and a candidate rule \(f\), define the localized window weight and self-normalized score
\begin{align}
 \omega_{ij}^{f}
 &=\frac1{T_{ij}}
       \sum_t \frac{K_{\phi_{\mathrm{val}}}\{A_{ijt}-f_j(H_{ijt})\}}{\widehat p_{ijt}}, \nonumber\\
 \widehat V_{\mathrm{val}}(f)
 &=\frac{\sum_{i,j}\omega_{ij}^{f}R_{ij}}
         {\sum_{i,j}\omega_{ij}^{f}} ,
 \label{web-eq:validation_score}
\end{align}
where \(K_{\phi_{\mathrm{val}}}\) is a localizing kernel with bandwidth \(\phi_{\mathrm{val}}\) and \(\widehat p_{ijt}\) an optional estimate of the behavior density, set to one when no propensity model is used. Including DWL-IDR among the candidates lets the procedure fall back to the primary-only rule. A separate DWL candidate is needed because setting \(\alpha_{\mathrm{sh}}=0\) removes the critic contribution but does not in general recover DWL-IDR. For \(K\) candidates fitted on other subjects, and under the bounded-weight, denominator, and sample-size conditions of Proposition~\ref{web-prop:selection} in Web Appendix~\ref{web-app:anchor_selection}, the selected rule falls short of the best candidate by at most order \((R_{\max}B_v/d_0)\{\log(K/\delta)/n_{\mathrm{val}}\}^{1/2}\) in the population version of this ratio, with probability at least \(1-\delta\); here \(R_{\max}\) bounds the primary reward, \(B_v\) bounds the summed window weights of a subject, and \(d_0\) bounds the expected denominator from below. That population ratio averages single-decision weights within a window, so it need not equal \(V^{\mathrm{add}}\) or the value of deploying the sequential rule, and the result is not a guarantee on those targets. Proposition~\ref{web-prop:selection} concerns selection by \eqref{web-eq:validation_score} and does not cover selection by other criteria; the optional selection step of Algorithm~\ref{web-alg:reward_shaping_additive} is not asserted to be used in every analysis.

\subsection{Targets and interpretation}
\label{web-sec:method_scope}

In the simulations, behavior doses are drawn from a mixture of truncated uniform distributions around a dose center, so the behavior density is not constant; no learner uses it, and each learner is fitted under its own unweighted criterion (Web Table~\ref{web-tab:learner-weights}). Conditional on the dose center the density is piecewise constant, which does not make the doses uniformly randomized in the sense of Corollary~\ref{web-cor:uniform}. Web Table~\ref{web-tab:target-map} identifies the role of each criterion. This separation fixes the interpretation of the empirical conclusions: a comparison on the primary reward can assess the usefulness of auxiliary guidance under the stated evaluation, but does not by itself verify the calibration condition or a longitudinal intervention effect.

\begin{table}[tbp]
\centering\small
\caption{Targets, estimators, and the interpretation supported by each analysis.}
\label{web-tab:target-map}
\begin{tabular}{>{\raggedright\arraybackslash}p{.20\textwidth}>{\raggedright\arraybackslash}p{.35\textwidth}>{\raggedright\arraybackslash}p{.35\textwidth}}
\toprule
Object & Construction & Role in this paper\\
\midrule
Fixed-weight working value & $U$ in \eqref{web-eq:general_target}, observed-history expectation of the weighted conditional mean at the recommended dose & Approximated by the localized criterion of any fixed-weight loss with bounded nonnegative weights and a Lipschitz weighted conditional mean (Theorem~\ref{web-thm:general}), including base DWL and AUX with fixed nonnegative rewards.\\[3pt]
Primary working value & $V^{\mathrm{add}}$, the instance of $U$ with window-product inverse propensities; an average of single-step interventions (Proposition~\ref{web-prop:uniform_char}) & Target of DWL with true propensities (Corollary~\ref{web-cor:dwl}) and of the transfer results; also of unweighted DWL, up to a constant, under the hypotheses of Corollary~\ref{web-cor:uniform}.\\[3pt]
Oracle shaped value & $V^{\mathrm{sh}}$, the instance of $U$ with single-step inverse propensities and a fixed reference critic & Transfer to $V^{\mathrm{add}}$ requires calibration; the fitted critic enters through Theorem~\ref{web-thm:perturbed_primary}.\\[3pt]
Fixed-state test reward & Reward at fitted doses and common behavior-generated states, computed from the known generating model & Simulation comparisons (Section~\ref{sec:simulation}); related to the working value under the conditions of Proposition~\ref{web-prop:fixed_state}.\\[3pt]
Clinical conditional fitted-Q score & Fitted-Q evaluation of a randomized version of the rule over test windows, given the recorded first-decision states and numbers of decisions & Model-based score conditional on the recorded window structure, not a prospective value (Section~\ref{sec:realdata}); conditioning on the recorded number of decisions can induce selection bias; a causal reading also requires no unmeasured confounding and an adequate Q-model.\\[3pt]
Longitudinal return & $V^{\mathrm{seq}}=\E_f[\sum_jR_j]$ under policy-induced histories & Not estimated in this paper.\\
\bottomrule
\end{tabular}
\end{table}

%% file: supplement/sections_theory.tex
\section{Theory}
\label{web-sec:theory}

This section studies localized dose learning under fixed step weights, the working value \(V^{\mathrm{add}}\) in \eqref{web-eq:target_add_cont}, an oracle shaped criterion, and an anchored combination of the two. None of these is identified with the value of deploying a complete treatment trajectory. All probability statements concern independent subjects; dependence among decisions and windows within a subject is allowed. The sigmoid-tail loss \eqref{web-eq:sigmoid_tail_loss} enters with parameters \(\eta\) and \(\rho_{\mathrm{tail}}\), suppressed from the notation: \(L^{\mathrm{tail}}=L^{\mathrm{tail}}_{\phi,\eta,\rho_{\mathrm{tail}}}\). In each finite-sample statement these parameters are fixed; asymptotic sequences are specified separately. Proofs are in Web Appendices~\ref{web-app:general}--\ref{web-app:anchor_selection}.

Web Appendix~\ref{web-sub:theory-assumptions} states the assumptions and conventions, Web Appendix~\ref{web-sec:theory_general} gives a general localization guarantee, Web Appendix~\ref{web-sub:theory-shaping} the results on oracle shaping, critic perturbation and transfer, Web Appendix~\ref{web-sec:fixed_state} the relation among working, fixed-state and deployed values, and Web Appendix~\ref{web-sub:theory-anchored} anchored criteria.

\subsection{Assumptions and conventions}
\label{web-sub:theory-assumptions}

\begin{assumption}[Sampling and design]
\label{web-ass:design}
The subject records \(O_1,\ldots,O_n\) are independent and identically distributed. The theoretical design has a fixed number \(W\) of windows and fixed lengths \(1\le T_j\le T<\infty\), common to all subjects, and \(T_{\mathrm{tot}}=\sum_jT_j\). Within a subject, the records may be dependent. Within a window, histories are nested: \(H_{j,t+1}\) contains \((H_{jt},A_{jt})\). Given \(H_{jt}\), the dose \(A_{jt}\) has the conditional density \(\pi_{jt}(\cdot\mid H_{jt})\) on \([0,u]\) with respect to Lebesgue measure, and the behavior densities appearing in a criterion are these true densities.
\end{assumption}

\begin{assumption}[Bounded primary rewards and positivity]
\label{web-ass:bounded}
There exist \(R_{\max}>0\) and \(0<\pi_0\le1\) such that \(0\le R_j\le R_{\max}\) and \(\pi_{jt}(a\mid h)\ge\pi_0\) for all \(j,t\) and all relevant \((a,h)\). Consequently, \(0\le R_j/\Pi_j\le R_{\max}\pi_0^{-T}=:B_0\) almost surely.
\end{assumption}

\begin{assumption}[Policy class]
\label{web-ass:class}
The candidate class is a window-indexed family
\(
\Fclass=\{f_\theta=(f_{\theta,1},\dots,f_{\theta,W}):\theta\in\Theta\subset\R^{PW}\},
\)
where \(\theta=(\theta_1,\dots,\theta_W)\) collects a parameter vector \(\theta_j\in\R^P\) for each window, \(\Theta\) is compact, \(R_\Theta:=\sup_{\theta\in\Theta}\|\theta\|_2\) bounds the norm of the whole vector, each \(f_{\theta,j}\) is measurable, and there exists \(L_\Theta<\infty\) such that
\[
\max_{1\le j\le W}\sup_h |f_{\theta,j}(h)-f_{\theta',j}(h)|
\le L_\Theta\|\theta-\theta'\|_2,
\qquad \theta,\theta'\in\Theta.
\]
In the implementation of Web Appendix~\ref{web-sec:method}, \(f_{\theta,j}(H_{jt})=g_{\theta_j}(X_{jt})\).
\end{assumption}

\begin{assumption}[Interior localization]
\label{web-ass:interior}
Fix \(0<\phi\le u/2\). The candidate class is restricted to
\[
\Fint
=
\bigl\{
f\in\Fclass:
\phi\le f_j(h)\le u-\phi
\ \text{for all } j \text{ and all relevant } h
\bigr\},
\]
which is assumed nonempty, and \(\Theta_\phi=\{\theta\in\Theta:f_\theta\in\Fint\}\). The same restricted class is used for each estimator and its comparator.
\end{assumption}

The normalized kernel \(K_\phi(a-m)/\int_0^u K_\phi(s-m)\,ds\) would remove boundary truncation, but its denominator depends on \(m=f_j(h)\), so the empirical criterion and its constant-minus-risk identity would have to be redefined. We retain the uncorrected kernel and the interior class. Random or informative window lengths, estimated propensities, and unrestricted boundary recommendations require additional analysis; padding or bounding the lengths alone does not establish the claims below.

\paragraph{Optimizers and measurability.}
By Assumption~\ref{web-ass:class}, each map \(\theta\mapsto f_{\theta,j}(h)\) is continuous, so each constraint in Assumption~\ref{web-ass:interior} defines a closed set and \(\Theta_\phi\) is compact. For every sample, the empirical risks below, with the hard Bartlett loss, the sigmoid-tail loss, and a continuous penalty \(J(\theta)\), are continuous in \(\theta\), because both losses are continuous and \(f_\theta\) is uniformly Lipschitz in \(\theta\). The population values below are Lipschitz in \(\theta\) under their smoothness conditions. Hence the population maxima and the empirical minima used below are attained. All sample-dependent weights and fitted functions entering an empirical objective are measurable, so for each fixed parameter the objective is a measurable function of the sample; with continuity in the parameter, it is a Carath\'eodory function. Empirical minimizers can therefore be chosen measurably by the measurable maximum theorem \citep[Theorem~18.19]{aliprantis2006infinite}, and we always use such a selection. A supremum over \(\Fint\) of a process continuous in \(\theta\) equals the supremum over a countable dense subset of \(\Theta_\phi\) and is therefore measurable. Penalized criteria are minimized over \(\theta\in\Theta_\phi\), with \(0\le J\le J_{\max}\) on \(\Theta_\phi\), and the resulting rule is \(f_{\widehat\theta}\). Approximate minimization within \(\varepsilon_{\mathrm{opt}}\ge0\) enters once, at the empirical-optimality step.

\subsection{A general localization guarantee}
\label{web-sec:theory_general}

Every learner in Web Appendix~\ref{web-sec:method} minimizes a loss of the form \eqref{web-eq:common_loss}. Its population counterpart attaches a nonnegative weight \(B_{jt}\) to each decision. Define
\begin{equation}
 q_{jt}(a,h)=\pi_{jt}(a\mid h)\,\E\bigl[B_{jt}\mid A_{jt}=a,H_{jt}=h\bigr],
 \qquad
 U(f)=\sum_{j=1}^W\sum_{t=1}^{T_j}\E\bigl[q_{jt}\{f_j(H_{jt}),H_{jt}\}\bigr],
 \label{web-eq:general_target}
\end{equation}
together with the localized value, risk and empirical risk
\begin{align}
 U_\phi(f)&=\E\sum_{j,t}B_{jt}K_\phi\{A_{jt}-f_j(H_{jt})\},
 \qquad
 R^U_\phi(f)=\E\sum_{j,t}B_{jt}\frac{\ell_\phi\{A_{jt}-f_j(H_{jt})\}}{\phi},
 \label{web-eq:general_localized}\\
 \widehat R^U_{n}(f)&=\frac1n\sum_{i=1}^n\sum_{j,t}B_{ijt}\frac{\ell_\phi\{A_{ijt}-f_j(H_{ijt})\}}{\phi},
 \qquad
 \widehat R^{U,\mathrm{tail}}_{n}(f)=\frac1n\sum_{i=1}^n\sum_{j,t}B_{ijt}L^{\mathrm{tail}}\bigl(|A_{ijt}-f_j(H_{ijt})|\bigr).
 \nonumber
\end{align}
Since \(K_\phi=(1-\ell_\phi)/\phi\), \(U_\phi=C^U_\phi-R^U_\phi\) with the policy-independent constant \(C^U_\phi=\E\sum_{j,t}B_{jt}/\phi\). Thus \(U\) is the working value that the localized loss estimates. It integrates the weighted conditional mean against the behavior density at the recommended dose, so when the weights contain no inverse density, the behavior density itself enters the target.

\begin{assumption}[Fixed step weights]
\label{web-ass:weights}
Each \(B_{jt}\) is a fixed measurable function of the subject record \(O\) that does not depend on the learning sample, and \(0\le B_{jt}\le\beta_{jt}\) almost surely for constants \(\beta_{jt}\); write \(M_B=\sum_{j,t}\beta_{jt}\), assumed positive to exclude the trivial case. A specified version of \(q_{jt}\), defined for every \(a\in[0,u]\), satisfies \(|q_{jt}(a,h)-q_{jt}(a',h)|\le C_{jt}|a-a'|\); for almost every \(h\) under the law of \(H_{jt}\), \(q_{jt}(\cdot,h)\) is a density, with respect to Lebesgue measure, of the measure \(D\mapsto\E[B_{jt}\one\{A_{jt}\in D\}\mid H_{jt}=h]\). Write \(C_B=\sum_{j,t}C_{jt}\).
\end{assumption}

Let \(\mathcal L_\phi=\{g_f:f\in\Fint\}\) with \(g_f(O)=\sum_{j,t}B_{jt}\ell_\phi\{A_{jt}-f_j(H_{jt})\}/\phi\), and let
\[
\widehat{\mathfrak R}_n(\mathcal L_\phi)=\frac1n\E_\varepsilon\Bigl[\sup_{f\in\Fint}\sum_{i=1}^n\varepsilon_ig_f(O_i)\Bigm|O_1,\dots,O_n\Bigr]
\]
be its empirical Rademacher complexity, with independent signs across subjects. Let \(D_\phi(u)=(1-\rho_{\mathrm{tail}})\log2/(\eta\phi)+\rho_{\mathrm{tail}}(u-\phi)_+/\phi^2\) and \(f^\star_U\in\argmax_{f\in\Fint}U(f)\).

\begin{theorem}[Localized learning under fixed weights]
\label{web-thm:general}
Under Assumptions~\ref{web-ass:design}, \ref{web-ass:class}, \ref{web-ass:interior}, and \ref{web-ass:weights}:
\begin{enumerate}
\item[(a)] \(\sup_{f\in\Fint}|U_\phi(f)-U(f)|\le C_B\phi/3\).
\item[(b)] Let \(\widehat\theta\in\Theta_\phi\) minimize \(\widehat R^{U,\mathrm{tail}}_{n}(f_\theta)+\lambda_nJ(\theta)\) to within \(\varepsilon_{\mathrm{opt}}\), where \(\lambda_n\ge0\), and let \(\widehat f=f_{\widehat\theta}\). For every \(0<\delta<1\), with probability at least \(1-\delta\),
\begin{equation}
U(f^\star_U)-U(\widehat f)
\le
4\widehat{\mathfrak R}_n(\mathcal L_\phi)
+\frac{6M_B}{\phi}\sqrt{\frac{\log(3/\delta)}{2n}}
+\frac{2C_B}{3}\phi
+M_BD_\phi(u)+\lambda_nJ_{\max}+\varepsilon_{\mathrm{opt}}.
\label{web-eq:general_excess}
\end{equation}
If the hard loss \(\ell_\phi/\phi\) replaces \(L^{\mathrm{tail}}\), the bound holds with \(D_\phi(u)=0\).
\end{enumerate}
\end{theorem}

The bound separates three sources of error: estimation, measured by the complexity of the weighted loss class over independent subjects; localization bias, of order \(\phi\) under the Lipschitz condition; and the surrogate, penalty and optimization terms. The comparator \(f^\star_U\) maximizes \(U\) over the same restricted class, so the result is an oracle inequality within \(\Fint\), not a deployment guarantee. The concentration bound uses the number of independent subjects, \(n\). The proof is in Web Appendix~\ref{web-app:general}.

The complexity term of \eqref{web-eq:general_excess} can be bounded explicitly for the compact parametric class, and with the envelope-based deviation bound this gives a class-relative rate \(n^{-1/4}\) up to a logarithmic factor (Proposition~\ref{web-prop:rademacher_rate} in Web Appendix~\ref{web-app:complexity}). Uniformly over the policy class, the subject-level kernel summand defined next has a second moment of at most \(M_B\bar U/\phi\), whereas its squared envelope is \(M_B^2/\phi^2\); using the second moment gives a faster rate under the same assumptions. For \(f\in\Fint\) write
\[
k_f(O)=\sum_{j,t}B_{jt}K_\phi\{A_{jt}-f_j(H_{jt})\},\qquad
\widehat U_\phi(f)=\frac1n\sum_{i=1}^nk_f(O_i),
\]
so that \(\E k_f=U_\phi(f)\) and \(\widehat R^U_n(f)=n^{-1}\sum_i\sum_{j,t}B_{ijt}/\phi-\widehat U_\phi(f)\), and let
\begin{equation}
\bar U=\frac{M_B}{u}+\frac{C_Bu}{2},\qquad
L_{n,\phi}(\delta)=\log\frac2\delta+PW\log\Bigl(1+\frac{2R_\Theta L_\Theta n}{\phi}\Bigr).
\label{web-eq:ubar_L}
\end{equation}

\begin{proposition}[Variance-based deviation bound and rate]
\label{web-prop:rate}
Suppose Assumptions~\ref{web-ass:design}, \ref{web-ass:class}, \ref{web-ass:interior}, and \ref{web-ass:weights} hold, and let \(0<\delta<1\).
\begin{enumerate}
\item[(a)] With probability at least \(1-\delta\),
\begin{equation}
\sup_{f\in\Fint}|\widehat U_\phi(f)-U_\phi(f)|\le E_{n,\phi}(\delta):=
\sqrt{\frac{2M_B\bar U\,L_{n,\phi}(\delta)}{n\phi}}+\frac{2M_BL_{n,\phi}(\delta)}{3n\phi}+\frac{2M_B}{n\phi}.
\label{web-eq:bernstein_dev}
\end{equation}
\item[(b)] On the same event, the estimator \(\widehat f\) of Theorem~\ref{web-thm:general}(b) satisfies
\begin{equation}
U(f^\star_U)-U(\widehat f)\le2E_{n,\phi}(\delta)+\frac{2C_B}{3}\phi+M_BD_\phi(u)+\lambda_nJ_{\max}+\varepsilon_{\mathrm{opt}},
\label{web-eq:variance_excess}
\end{equation}
without the term \(M_BD_\phi(u)\) for the hard loss.
\item[(c)] Suppose \(C_B>0\), \(n\ge3\), \(\phi_n=\{M_B\bar U\log n/(C_B^2n)\}^{1/3}\le u/2\), and \(\mathcal F^{\mathrm{int}}_{\phi_n}\) is nonempty. With \(L_n=L_{n,\phi_n}(\delta)\), the hard-loss estimator with \(\lambda_n=\varepsilon_{\mathrm{opt}}=0\) satisfies, with probability at least \(1-\delta\),
\begin{equation}
U(f^\star_U)-U(\widehat f)\le(M_B\bar UC_B)^{1/3}\Bigl(\frac{\log n}{n}\Bigr)^{1/3}\Bigl\{2\sqrt{\frac{2L_n}{\log n}}+\frac23\Bigr\}+\Bigl(\frac{4L_n}{3}+4\Bigr)\frac{M_B}{n\phi_n}.
\label{web-eq:variance_rate}
\end{equation}
For a fixed design and fixed \(u\), \(M_B\), \(C_B\), \(R_\Theta\), \(L_\Theta\), \(PW\), and \(\delta\), \(L_n=O(\log n)\), the last term is \(O\{(\log n)^{2/3}n^{-2/3}\}\), and the right side is \(O\{(\log n/n)^{1/3}\}\).
\end{enumerate}
\end{proposition}

The proof, in Web Appendix~\ref{web-app:variance_rate}, applies Bernstein's inequality to the subject-level variables \(k_f(O_i)\) over a fixed net of the parameter set. It uses only the independence of the subjects. Because \(k_f^2\le(M_B/\phi)k_f\) holds for the whole record, no independence among the decisions or the windows of a subject is needed: windows with several decisions, dependent decisions, and transitions that depend on the dose are all allowed. The rate \((\log n/n)^{1/3}\) is that of a class-relative comparison for a fixed number \(PW\) of parameters and a bandwidth-dependent interior class, which expands as \(\phi_n\) decreases; it is not unrestricted policy consistency, and we do not claim that it is optimal. It concerns a fixed-weight criterion. With the sigmoid-tail loss the finite-sample bound \eqref{web-eq:variance_excess} holds, but the rate requires the surrogate, penalty, and optimization terms to be of the same order, which a fixed positive tail coefficient does not provide. If each \(q_{jt}(\cdot,h)\) is differentiable with a Lipschitz derivative, the localization bias is of order \(\phi^2\) and the rate of the exact hard-loss estimator improves to \((\log n/n)^{2/5}\) (Remark~\ref{web-rem:second_order}). The leading constant \((M_B\bar UC_B)^{1/3}\) records the size of the weights, the size of the target, and its smoothness. The explicit bounds primarily describe how the sources of error enter.

Web Table~\ref{web-tab:general-instances} lists the weights used below and in the base implementation. The first row gives \(U=V^{\mathrm{add}}\), because \(\pi_{jt}\E[R_j/(T_j\Pi_j)\mid A_{jt},H_{jt}]=\mu_{jt}/T_j\).

\begin{table}[tbp]
\centering\small
\caption{Instances of Theorem~\ref{web-thm:general}. Here \(T_{\mathrm{tot}}=\sum_jT_j\), \(0\le R_j\le R_{\max}\) and \(0\le r^{\mathrm{aux}}_{jt}\le R_{\mathrm{aux}}\). Corollary~\ref{web-cor:uniform} gives \(C_B\) for the last two rows under uniformly randomized doses.}
\label{web-tab:general-instances}
\begin{tabular}{>{\raggedright\arraybackslash}p{.21\textwidth}>{\raggedright\arraybackslash}p{.14\textwidth}>{\raggedright\arraybackslash}p{.27\textwidth}>{\raggedright\arraybackslash}p{.09\textwidth}>{\raggedright\arraybackslash}p{.12\textwidth}}
\toprule
Criterion & \(B_{jt}\) & \(q_{jt}(a,h)\) & \(M_B\) & \(C_B\)\\
\midrule
DWL, true propensities (\(U=V^{\mathrm{add}}\)) & \(R_j/(T_j\Pi_j)\) & \(\mu_{jt}(a,h)/T_j\) & \(WB_0\) & \(WC_\mu\)\\[2pt]
Oracle shaped (\(U=V^{\mathrm{sh}}\)) & \(r^{\mathrm{sh}}_{jt}/(T_j\pi_{jt})\) & \(m^{\mathrm{sh}}_{jt}(a,h)/T_j\) & \(WB_{\mathrm{sh},0}\) & \(WC_{\mathrm{sh}}\)\\[2pt]
Unweighted window loss (base DWL) & \(R_j/T_j\) & \(\pi_{jt}(a\mid h)\E[R_j\mid a,h]/T_j\) & \(WR_{\max}\) & if \(q_{jt}\) Lipschitz\\[2pt]
Unweighted subject-level loss (base AUX) & \(r^{\mathrm{aux}}_{jt}/T_{\mathrm{tot}}\) & \(\pi_{jt}(a\mid h)\E[r^{\mathrm{aux}}_{jt}\mid a,h]/T_{\mathrm{tot}}\) & \(R_{\mathrm{aux}}\) & if \(q_{jt}\) Lipschitz\\
\bottomrule
\end{tabular}
\end{table}

\begin{assumption}[Lipschitz weighted conditional window mean]
\label{web-ass:smooth}
For every \(j,t,h\) and \(a,b\in[0,u]\), a specified version of \eqref{web-eq:mujt}, defined for every dose, satisfies \(|\mu_{jt}(a,h)-\mu_{jt}(b,h)|\le C_\mu|a-b|\).
\end{assumption}

\begin{corollary}[DWL]
\label{web-cor:dwl}
Under Assumptions~\ref{web-ass:design}--\ref{web-ass:interior} and \ref{web-ass:smooth}, Theorem~\ref{web-thm:general} and Proposition~\ref{web-prop:rate} hold for the first row of Web Table~\ref{web-tab:general-instances}, with \(U=V^{\mathrm{add}}\), \(M_B=WB_0\), and \(C_B=WC_\mu\). In particular, \(\sup_{f\in\Fint}|V_\phi(f)-V^{\mathrm{add}}(f)|\le C_\mu W\phi/3\).
\end{corollary}

The constant \(B_0=R_{\max}\pi_0^{-T}\) carries the full within-window propensity product. For the unweighted rows, the behavior density enters \(q_{jt}\); under uniformly randomized doses it is a constant, and Corollary~\ref{web-cor:uniform} relates these rows to the propensity-weighted criteria. Lipschitz behavior densities and Lipschitz conditional reward means are sufficient for the Lipschitz condition; with density jumps, the regularity of the product \(q_{jt}\) must be checked directly. Conditional on the latent dose center, the simulation behavior density is piecewise constant. After integration over the latent perturbation, the density given the observed history need not retain those bands, so the regularity of \(q_{jt}\) cannot be inferred from conditional local uniformity alone. When \(q_{jt}\) is not Lipschitz, the deviation and optimization steps of Theorem~\ref{web-thm:general} still control the localized criterion \(U_\phi\), but the uniform \(O(\phi)\) comparison with \(U\) need not hold.

\subsection{Oracle shaping, critic perturbation, and transfer}
\label{web-sub:theory-shaping}

Fix a bounded reference critic \(Q_{\mathrm{ref}}(s,a)\), evaluated at a state \(S_{jt}=s_{jt}(H_{jt})\), that is measurable and continuous in the dose, and write \(\bar Q_{\mathrm{ref}}(s)=\max_{b\in[0,u]}Q_{\mathrm{ref}}(s,b)\); the maximum is attained and is measurable in \(s\). For a shaping strength \(\alpha_{\mathrm{sh}}>0\) and discount \(0\le\gamma<1\) (\(\gamma_{\mathrm{main}}\) in Web Appendix~\ref{web-sec:method}), the oracle shaped reward at a transition from \(s\) to the next state \(s'\) is
\begin{equation}
r^{\mathrm{sh}}(s,a,s')
=
r^{\mathrm{aux}}(s,a,s')
-\alpha_{\mathrm{sh}}\bigl\{\gamma\bar Q_{\mathrm{ref}}(s')-Q_{\mathrm{ref}}(s,a)\bigr\}.
\label{web-eq:mdp_shaping}
\end{equation}
In a discounted Markov decision process, a policy that is jointly greedy for the optimal auxiliary action-value function and for \(Q_{\mathrm{ref}}\) is optimal for \(r^{\mathrm{sh}}\) (Theorem~\ref{web-thm:common_policy} in Web Appendix~\ref{web-app:instances}). If \(Q_{\mathrm{ref}}\) is the optimal action-value function of a specified primary return, the Bellman equation gives \(\E[r^{\mathrm{sh}}\mid s,a]=\E[r^{\mathrm{aux}}+\alpha_{\mathrm{sh}}r^{\mathrm{primary}}\mid s,a]\). Both statements concern cumulative MDP returns. Shared optimal actions do not align the observed-history one-step value surfaces analyzed below, and maximizing a conditional immediate reward need not maximize a cumulative return.

For the stepwise shaped rewards \(r^{\mathrm{sh}}_{jt}=r^{\mathrm{sh}}(S_{jt},A_{jt},S'_{jt})\), where \(S'_{jt}\) is the next state under a stated window-end convention (Web Appendix~\ref{web-app:instances}), let \(m^{\mathrm{sh}}_{jt}(a,h)=\E[r^{\mathrm{sh}}_{jt}\mid A_{jt}=a,H_{jt}=h]\) and
\[
V^{\mathrm{sh}}(f)=\sum_{j=1}^W\frac1{T_j}\sum_{t=1}^{T_j}\E\bigl[m^{\mathrm{sh}}_{jt}\{f_j(H_{jt}),H_{jt}\}\bigr].
\]
The histories have their observed distribution, and the corresponding weights \(r^{\mathrm{sh}}_{jt}/(T_j\pi_{jt})\) contain only the current propensity.

\begin{assumption}[Bounded and Lipschitz oracle shaped rewards]
\label{web-ass:shape_smooth}
The reference critic is fixed independently of the learning sample. There are finite constants \(R_{\mathrm{sh}},C_{\mathrm{sh}}>0\) such that \(0\le r^{\mathrm{sh}}_{jt}\le R_{\mathrm{sh}}\) almost surely and a specified version of \(m^{\mathrm{sh}}_{jt}\), defined for every dose, satisfies \(|m^{\mathrm{sh}}_{jt}(a,h)-m^{\mathrm{sh}}_{jt}(b,h)|\le C_{\mathrm{sh}}|a-b|\). Write \(B_{\mathrm{sh},0}=R_{\mathrm{sh}}/\pi_0\).
\end{assumption}

Under Assumptions~\ref{web-ass:design}, \ref{web-ass:bounded}, and \ref{web-ass:shape_smooth}, the second row of Web Table~\ref{web-tab:general-instances} satisfies Assumption~\ref{web-ass:weights}, so Theorem~\ref{web-thm:general} applies to \(V^{\mathrm{sh}}\). Web Appendix~\ref{web-app:instances} gives primitive conditions on the auxiliary reward, the critic, and the transition kernel that imply Assumption~\ref{web-ass:shape_smooth}.

\paragraph{Reference and fitted critics.}
The fitted critic \(\widehat Q_w\) of Web Appendix~\ref{web-sec:method} is compared with \(Q_{\mathrm{ref}}\). Window-sum reconstruction does not identify a step reward, and a fitted Bellman procedure with function approximation need not converge to any particular fixed point. The discrepancy \(\varepsilon_Q\) below therefore aggregates reward-reconstruction ambiguity, model approximation, statistical error, optimization error, and any mismatch between the fitted procedure and the reference MDP. Finite-sample analyses of fitted value or Q-iteration \citep{munos2008finite,chen2019information,fan2020theoretical} bound such errors under concentrability, Bellman-completeness or inherent Bellman error, and function-class conditions that we do not verify here. Standard fitted-Q analyses control the regression error at each fitting stage; we do not establish such control for the single-update procedure of Web Appendix~\ref{web-sec:method_critic}, so the critic error is treated as given. Those bounds are stated in weighted \(L_p\) norms under the data distribution. The pointwise bound of Proposition~\ref{web-prop:critic_perturbation} uses a supremum over the evaluations entering the criteria, and Theorem~\ref{web-thm:perturbed_primary} an in-sample weighted absolute error that includes maxima over doses at the next states; neither is interchangeable with those norms without further conditions.

For a fitted critic \(\widehat Q_w\), a fixed \(1\)-Lipschitz map \(\Psi\), and a nonempty finite action grid \(\mathcal G\subset[0,u]\), put \(\widehat Q^{\Psi}=\Psi\circ\widehat Q_w\) and
\begin{equation}
\widehat r^{\mathrm{sh}}
=\max\Bigl[r^{\mathrm{aux}}-\alpha_{\mathrm{sh}}\Bigl\{\gamma\max_{b\in\mathcal G}\widehat Q^{\Psi}(s',b)-\widehat Q^{\Psi}(s,a)\Bigr\},\,\epsilon_{\mathrm{fl}}\Bigr],
\qquad \epsilon_{\mathrm{fl}}\ge0,
\label{web-eq:perturbed_shaped_reward}
\end{equation}
where \(\epsilon_{\mathrm{fl}}\) is the floor \(\epsilon\) of \eqref{web-eq:shaped_aux_code}. Both rewards use the same current and next states and the same terminal-state convention.

\begin{proposition}[Critic and grid perturbations]
\label{web-prop:critic_perturbation}
Suppose \(r^{\mathrm{sh}}\ge0\), \(\|\widehat Q_w-Q_{\mathrm{ref}}\|_\infty\le\varepsilon_Q\), and \(\|\Psi\circ Q_{\mathrm{ref}}-Q_{\mathrm{ref}}\|_\infty\le\tau_\Psi\), where these norms cover every current state--dose pair and every next-state grid evaluation entering the criteria. Suppose also that \(Q_{\mathrm{ref}}(s,\cdot)\) is \(L_Q\)-Lipschitz and \(\sup_{a\in[0,u]}\min_{b\in\mathcal G}|a-b|\le\delta_{\mathrm{grid}}\). Then
\begin{equation}
|\widehat r^{\mathrm{sh}}-r^{\mathrm{sh}}|\le
\Delta_{\mathrm{sh}}:=\alpha_{\mathrm{sh}}\{(1+\gamma)(\varepsilon_Q+\tau_\Psi)+\gamma L_Q\delta_{\mathrm{grid}}\}+\epsilon_{\mathrm{fl}}.
\label{web-eq:critic_reward_delta}
\end{equation}
Let \(\widehat V^{\mathrm{sh}}\) be \(V^{\mathrm{sh}}\) with the fitted reward function frozen, computed with the same specified conditional laws. If, for every relevant history and every dose in \([0,u]\), these laws are supported on configurations at which \(r^{\mathrm{sh}}\ge0\) and the critic bounds above hold, so that \eqref{web-eq:critic_reward_delta} holds there, then
\begin{equation}
\sup_{f\in\Fint}|\widehat V^{\mathrm{sh}}(f)-V^{\mathrm{sh}}(f)|\le W\Delta_{\mathrm{sh}}.
\label{web-eq:critic_population_mass}
\end{equation}
For a nonnegative loss \(L\) with \(L_{\max}=\sup_{0\le d\le u}L(d)<\infty\), let \(\widehat R^L_{n,Q_{\mathrm{ref}}}\) and \(\widehat R^L_{n,\widehat Q_w}\) be the empirical single-step-propensity risks with rewards \(r^{\mathrm{sh}}\) and \(\widehat r^{\mathrm{sh}}\), and let
\begin{equation}
\bar\Delta_n=\frac1n\sum_{i=1}^n\sum_{j=1}^W\frac1{T_j}\sum_{t=1}^{T_j}\frac{|\widehat r^{\mathrm{sh}}_{ijt}-r^{\mathrm{sh}}_{ijt}|}{\pi_{ijt}}
\label{web-eq:critic_mean_error}
\end{equation}
be the empirical weighted absolute error of the shaped rewards at the logged transitions. For every sample and every fitted critic, without the conditions above,
\begin{equation}
\sup_{f\in\Fint}|\widehat R^L_{n,\widehat Q_w}(f)-\widehat R^L_{n,Q_{\mathrm{ref}}}(f)|
\le L_{\max}\bar\Delta_n ,
\label{web-eq:critic_empirical_mass}
\end{equation}
and the discrepancy \(\widehat R^L_{n,\widehat Q_w}-\widehat R^L_{n,Q_{\mathrm{ref}}}\) changes by at most \(L_{\max}\bar\Delta_n\) between any two rules in \(\Fint\). If \eqref{web-eq:critic_reward_delta} holds at the logged transitions, then \(\bar\Delta_n\le\Delta_{\mathrm{sh}}M_n\), where
\[
M_n=\frac1n\sum_{i=1}^n\sum_{j=1}^W\frac1{T_j}\sum_{t=1}^{T_j}\frac1{\pi_{ijt}}\le\frac W{\pi_0}
\]
under Assumption~\ref{web-ass:bounded}. For the hard Bartlett loss \(L_{\max}=1/\phi\); for the sigmoid-tail loss \(L_{\max}=L^{\mathrm{tail}}(u)\). Exact continuous maximization removes the \(L_Q\delta_{\mathrm{grid}}\) term.
\end{proposition}

The factors \(W\) and \(M_n\) are the population and empirical weight masses; the risks are not self-normalized. The error \(\bar\Delta_n\) compares the fitted grid maxima with the reference continuous-action maxima at the logged next states, together with the current-state evaluations. It does not require every grid evaluation to have a small error, and a bound on the critic at the logged doses alone does not control it. Only the empirical comparison is relaxed in this way; the population bound \eqref{web-eq:critic_population_mass} keeps the pointwise conditions. The term \(\tau_\Psi\) keeps a critic transformation from being treated as estimation error.

\begin{assumption}[Affine calibration of the two working values]
\label{web-ass:primary_calibration}
For the same class \(\Fint\), there exist \(c>0\), \(b\in\R\), and \(\varepsilon_{\mathrm{align}}\ge0\) such that
\begin{equation}
\sup_{f\in\Fint}|V^{\mathrm{sh}}(f)-cV^{\mathrm{add}}(f)-b|\le\varepsilon_{\mathrm{align}}.
\label{web-eq:primary_calibration}
\end{equation}
\end{assumption}

Calibration concerns two value surfaces and is not implied by a shared MDP optimum or by primary-only validation. A sufficient condition is local: if, for integrable \(b_{jt}(h)\) and \(e_{jt}(h)\ge0\),
\begin{equation}
\sup_{\phi\le a\le u-\phi}\bigl|m^{\mathrm{sh}}_{jt}(a,h)-c\,\mu_{jt}(a,h)-b_{jt}(h)\bigr|\le e_{jt}(h)
\quad\text{for all }j,t,h,
\label{web-eq:calibration_sufficient}
\end{equation}
then \eqref{web-eq:primary_calibration} holds with \(b=\sum_jT_j^{-1}\sum_t\E\,b_{jt}(H_{jt})\) and \(\varepsilon_{\mathrm{align}}=\sum_jT_j^{-1}\sum_t\E\,e_{jt}(H_{jt})\) (Proposition~\ref{web-prop:calibration_sufficient}). The condition holds with \(e_{jt}=0\) when, on the interior dose range, the shaped conditional mean is the same positive multiple, across windows, decisions, and histories, of the primary conditional mean plus a term that does not depend on the dose. It asks for agreement of the whole dose--response surfaces up to such terms, which is stronger than agreement of their maximizers. Web Appendix~\ref{web-app:calibration_example} gives an example in which the misalignment of the auxiliary reward and that of the critic enter \(\varepsilon_{\mathrm{align}}/c\) with weights set by \(\alpha_{\mathrm{sh}}\), and shows that the critic's misalignment can vanish for windows of any common length when doses are uniformly randomized, the window reward has additive step means, and a dose does not carry over into later step means.

\begin{proposition}[Transfer to the primary working value]
\label{web-prop:primary_transfer}
Under Assumption~\ref{web-ass:primary_calibration}, every \(\widehat f\in\Fint\), including a data-dependent rule, satisfies
\begin{equation}
\sup_{f\in\Fint}V^{\mathrm{add}}(f)-V^{\mathrm{add}}(\widehat f)
\le\frac{\sup_{f\in\Fint}V^{\mathrm{sh}}(f)-V^{\mathrm{sh}}(\widehat f)+2\varepsilon_{\mathrm{align}}}{c}.
\label{web-eq:primary_transfer}
\end{equation}
Under the population-perturbation conditions of Proposition~\ref{web-prop:critic_perturbation}, the same holds with \(\widehat V^{\mathrm{sh}}\) in place of \(V^{\mathrm{sh}}\) and with \(2W\Delta_{\mathrm{sh}}\) added to the numerator.
\end{proposition}

A common slope is restrictive when dosing is not uniform. By the proof of Proposition~\ref{web-prop:uniform_char}, \(\mu_{jt}(a,h)=\{u^{T_j-t}/\Pi_{j,<t}(h)\}g_{jt}(a,h)\), where \(\Pi_{j,<t}(h)\) is the product of the behavior densities of the earlier doses of the window and \(g_{jt}(a,h)\) is the mean window reward when dose \(a\) is given at step \(t\) and the later doses are uniform. A shaped conditional mean that equals \(g_{jt}\) up to a term free of the dose therefore has the slope \(\Pi_{j,<t}(h)/u^{T_j-t}\) against \(\mu_{jt}\). This slope in general varies with the history, so matching the single-step response does not by itself give \eqref{web-eq:calibration_sufficient} with a common \(c\). The next result allows the slope to depend on the window, the decision, and the history, and compares with the best interior rule instead of the best rule in the class.

\begin{proposition}[Transfer with history-dependent slopes]
\label{web-prop:slope_transfer}
Suppose Assumptions~\ref{web-ass:design}, \ref{web-ass:bounded}, and \ref{web-ass:shape_smooth} hold, with jointly measurable and bounded specified versions of \(m^{\mathrm{sh}}_{jt}\) and \(\mu_{jt}\). Suppose that, for every \((j,t)\), almost every history \(h\) under the law of \(H_{jt}\), and every \(a\in[\phi,u-\phi]\),
\begin{equation}
m^{\mathrm{sh}}_{jt}(a,h)=c_{jt}(h)\mu_{jt}(a,h)+b_{jt}(h)+d_{jt}(a,h),
\qquad c_{jt}(h)\ge c_{\min}>0,\quad|d_{jt}(a,h)|\le e_{jt}(h),
\label{web-eq:slope_calibration}
\end{equation}
with \(c_{jt}\), \(b_{jt}\), \(d_{jt}\), and \(e_{jt}\) measurable functions of their arguments and \(\varepsilon_{\mathrm{sl}}=\sum_jT_j^{-1}\sum_t\E\,e_{jt}(H_{jt})<\infty\). Suppose also that there is a measurable rule \(f^\circ\) with values in \([\phi,u-\phi]\) such that \(f^\circ_j(h)\) maximizes \(\mu_{jt}(\cdot,h)\) over \([\phi,u-\phi]\) for every \((j,t)\) and almost every \(h\); it need not belong to \(\Fclass\). Extend \(V^{\mathrm{add}}\) and \(V^{\mathrm{sh}}\) by the same formulas to measurable rules with values in \([\phi,u-\phi]\). Then every \(\widehat f\in\Fint\), including a data-dependent rule, satisfies
\begin{equation}
V^{\mathrm{add}}(f^\circ)-V^{\mathrm{add}}(\widehat f)
\le\frac1{c_{\min}}\Bigl\{\bigl[V^{\mathrm{sh}}(f^\circ)-\sup_{f\in\Fint}V^{\mathrm{sh}}(f)\bigr]_+
+\sup_{f\in\Fint}V^{\mathrm{sh}}(f)-V^{\mathrm{sh}}(\widehat f)+2\varepsilon_{\mathrm{sl}}\Bigr\},
\label{web-eq:slope_transfer}
\end{equation}
and \(V^{\mathrm{add}}(f^\circ)\) is the supremum of \(V^{\mathrm{add}}\) over all measurable rules with values in \([\phi,u-\phi]\).
\end{proposition}

The left side of \eqref{web-eq:slope_transfer} is a regret against every measurable interior rule, not only against the class. The first term on the right is the error of approximating the shaped value of \(f^\circ\) within the class. It cannot be dropped: even with \(e_{jt}=0\), a restricted class must compromise across histories, and the reweighting of the histories by the slopes can change the ranking of its members. A measurable \(f^\circ\) exists, for instance, when the history space, with the decision index included in the history, is standard Borel and \(\mu_{jt}\) is measurable in the history and continuous in the dose. The proof is in Web Appendix~\ref{web-app:transfer}.

The main result combines the shaped learning bound, the empirical critic perturbation, and calibration. Let \(\widehat R^{\mathrm{tail}}_{n,\widehat Q_w}\) be the empirical sigmoid-tail risk with weights \(\widehat r^{\mathrm{sh}}_{ijt}/(T_j\pi_{ijt})\); only the shaped reward is estimated, and the true propensities and window normalizations are kept. Let \(\widehat{\mathfrak R}^{\mathrm{sh}}_n\) be the complexity of the oracle shaped loss class and
\[
\mathcal B^{\mathrm{sh}}_{n,\phi}(\delta)
=4\widehat{\mathfrak R}^{\mathrm{sh}}_n
+\frac{6WB_{\mathrm{sh},0}}{\phi}\sqrt{\frac{\log(3/\delta)}{2n}}
+\frac{2C_{\mathrm{sh}}W}{3}\phi.
\]

\begin{theorem}[Estimated critic: a conditional primary bound]
\label{web-thm:perturbed_primary}
Suppose Assumptions~\ref{web-ass:design}--\ref{web-ass:interior}, \ref{web-ass:shape_smooth}, and \ref{web-ass:primary_calibration} hold, and let \(\widehat\theta\in\Theta_\phi\) minimize \(\widehat R^{\mathrm{tail}}_{n,\widehat Q_w}(f_\theta)+\lambda_nJ(\theta)\) to within \(\varepsilon_{\mathrm{opt}}\), with \(\widehat f=f_{\widehat\theta}\). For every \(0<\delta<1\), with probability at least \(1-\delta\),
\begin{equation}
\begin{split}
\sup_{f\in\Fint}V^{\mathrm{add}}(f)-V^{\mathrm{add}}(\widehat f)
\le\frac1c\bigl\{&\mathcal B^{\mathrm{sh}}_{n,\phi}(\delta)+WB_{\mathrm{sh},0}D_\phi(u)\\
&+L^{\mathrm{tail}}(u)\bar\Delta_n+\lambda_nJ_{\max}+\varepsilon_{\mathrm{opt}}+2\varepsilon_{\mathrm{align}}\bigr\},
\end{split}
\label{web-eq:perturbed_primary_bound}
\end{equation}
where \(\bar\Delta_n\) is the empirical weighted absolute error \eqref{web-eq:critic_mean_error} of the fitted shaped rewards. If the pointwise bound \eqref{web-eq:critic_reward_delta} holds at the logged transitions, then \(\bar\Delta_n\le\Delta_{\mathrm{sh}}M_n\le W\Delta_{\mathrm{sh}}/\pi_0\); if it does so with probability at least \(1-\delta_Q\), the bound with \(\Delta_{\mathrm{sh}}M_n\) in place of \(\bar\Delta_n\) holds with probability at least \(1-\delta-\delta_Q\), and independence of the two events is not required. The same statements hold with \(\mathcal B^{\mathrm{sh}}_{n,\phi}(\delta)\) replaced by its variance form \(2E^{\mathrm{sh}}_{n,\phi}(\delta)+2C_{\mathrm{sh}}W\phi/3\), where \(E^{\mathrm{sh}}_{n,\phi}(\delta)\) is \eqref{web-eq:bernstein_dev} with \(M_B=WB_{\mathrm{sh},0}\) and \(C_B=WC_{\mathrm{sh}}\).
\end{theorem}

The concentration event concerns the fixed oracle class only, and the fitted critic enters through the deterministic comparison \eqref{web-eq:critic_empirical_mass}. The critic may therefore be fitted on the same sample as the policy, and the bound requires of it a small weighted absolute error of the shaped rewards at the logged transitions, not a uniform bound. The surrogate and critic terms enter once, not twice, because the empirical-optimality step uses only the difference between two rules. The critic term grows as \(\phi\) shrinks: since \(L^{\mathrm{tail}}(u)\le1/\phi+D_\phi(u)\) (Lemma~\ref{web-lem:tail_discrepancy}), it vanishes when \(\bar\Delta_n=o_p(\phi)\) and \(\phi D_\phi(u)\) stays bounded, as it does for \(\rho_{\mathrm{tail}}=0\) and a fixed \(\eta\). Corollary~\ref{web-cor:vanishing} in Web Appendix~\ref{web-app:transfer} gives conditions under which every term in the variance form of \eqref{web-eq:perturbed_primary_bound}, except the alignment term, vanishes. The theorem gives no rate for the critic error. A fixed transformation, floor, or grid can leave a persistent discrepancy in the shaped rewards, and a fixed tail coefficient a persistent surrogate term; a larger sample alone does not remove them.

\begin{corollary}[Estimated critic with history-dependent slopes]
\label{web-cor:slope_primary}
Suppose the assumptions of Theorem~\ref{web-thm:perturbed_primary} hold with Assumption~\ref{web-ass:primary_calibration} replaced by the conditions of Proposition~\ref{web-prop:slope_transfer}. For every \(0<\delta<1\), with probability at least \(1-\delta\),
\begin{equation}
\begin{split}
V^{\mathrm{add}}(f^\circ)-V^{\mathrm{add}}(\widehat f)
\le\frac1{c_{\min}}\Bigl\{&\bigl[V^{\mathrm{sh}}(f^\circ)-\sup_{f\in\Fint}V^{\mathrm{sh}}(f)\bigr]_++\mathcal B^{\mathrm{sh}}_{n,\phi}(\delta)+WB_{\mathrm{sh},0}D_\phi(u)\\
&+L^{\mathrm{tail}}(u)\bar\Delta_n+\lambda_nJ_{\max}+\varepsilon_{\mathrm{opt}}+2\varepsilon_{\mathrm{sl}}\Bigr\},
\end{split}
\label{web-eq:slope_primary_bound}
\end{equation}
and \(\mathcal B^{\mathrm{sh}}_{n,\phi}(\delta)\) may be replaced by its variance form.
\end{corollary}

Corollary~\ref{web-cor:slope_primary} keeps the learning, surrogate, critic, penalty, and optimization terms of Theorem~\ref{web-thm:perturbed_primary}, replaces the common slope by a common positive lower bound on the history-dependent slopes, and adds the class-approximation term. It bounds the regret against the best measurable interior rule.

\paragraph{Uniformly randomized doses.}
The unweighted base losses of Web Appendix~\ref{web-sec:method} carry no inverse densities. When doses are uniformly randomized and the windows have equal length, the inverse densities and their within-window products are constants, so the data-fit terms of the unweighted and propensity-weighted losses differ only by a constant factor; penalized minimization is then equivalent after the penalty coefficient is rescaled. Let \(m^R_{jt}(a,h)=\E[R_j\mid A_{jt}=a,H_{jt}=h]\) and \(V^{R}(f)=\sum_{j}T_j^{-1}\sum_{t}\E[m^R_{jt}\{f_j(H_{jt}),H_{jt}\}]\).

\begin{corollary}[Uniformly randomized doses]
\label{web-cor:uniform}
Suppose Assumptions~\ref{web-ass:design}, \ref{web-ass:class}, and \ref{web-ass:interior} hold, \(0\le R_j\le R_{\max}\), every window has the same number \(T_0\) of decisions, and \(\pi_{jt}(a\mid h)=1/u\) for all \(j\), \(t\), \(h\), and \(a\in[0,u]\). Throughout, conditional means evaluated at a prescribed dose are computed from the same specified conditional laws, defined for every dose. Then:
\begin{enumerate}
\item[(a)] \(\Pi_j=u^{-T_0}\), \(\mu_{jt}=u^{T_0-1}m^R_{jt}\), and \(V^{\mathrm{add}}=u^{T_0-1}V^R\). Under the support conditions of Proposition~\ref{web-prop:uniform_char}, the law defining \(\E_{j,t,f}\) replaces only the dose distribution at step \(t\) of the observed law of window \(j\), and \(\E[m^R_{jt}\{f_j(H_{jt}),H_{jt}\}]=\E_{j,t,f}[R_j]\); the histories after step \(t\) may change.
\item[(b)] The base DWL weights satisfy \(R_j/T_0=u^{-T_0}R_j/(T_0\Pi_j)\). If a specified version of \(m^R_{jt}\), defined for every dose, is \(C_R\)-Lipschitz in the dose, Theorem~\ref{web-thm:general} applies to the unweighted window loss \eqref{web-eq:code_window_loss} with \(U=u^{-T_0}V^{\mathrm{add}}\), \(M_B=WR_{\max}\), and \(C_B=WC_R/u\). Likewise, if \(0\le r^{\mathrm{aux}}_{jt}\le R_{\mathrm{aux}}\) and a specified version of \(m^{\mathrm{aux}}_{jt}(a,h)=\E[r^{\mathrm{aux}}_{jt}\mid A_{jt}=a,H_{jt}=h]\) is \(C_{\mathrm{aux}}\)-Lipschitz in the dose, it applies to the base AUX loss \eqref{web-eq:code_aux_loss} with \(U(f)=(uW)^{-1}\sum_jT_0^{-1}\sum_t\E[m^{\mathrm{aux}}_{jt}\{f_j(H_{jt}),H_{jt}\}]\), \(M_B=R_{\mathrm{aux}}\), and \(C_B=C_{\mathrm{aux}}/u\).
\item[(c)] Let the fitted shaped rewards \eqref{web-eq:perturbed_shaped_reward} use the transformation \(\Psi\) of the base weights, which is nondecreasing, and the state \(S_{jt}=X_{jt}\), action grid, floor \(\epsilon_{\mathrm{fl}}=\epsilon\), discount \(\gamma=\gamma_{\mathrm{main}}\), and window-end convention of the base weights \eqref{web-eq:shaped_aux_code}, which repeat the last observed state of a window and apply no terminal mask; the reference rewards use the same states and convention. Under the fixed design, \(T_i=WT_0\) for every subject, and the base DASH loss \eqref{web-eq:code_shape_loss} equals \((uW)^{-1}\{\widehat R^{\mathrm{tail}}_{n,\widehat Q_w}(f_\theta)+uW\lambda_nJ(\theta)\}\). If Assumptions~\ref{web-ass:shape_smooth} and \ref{web-ass:primary_calibration} also hold, Theorem~\ref{web-thm:perturbed_primary} applies to a rule that minimizes the base DASH loss over \(\Theta_\phi\) to within \(\varepsilon_{\mathrm{opt}}\), with \(\lambda_n\) and \(\varepsilon_{\mathrm{opt}}\) replaced by \(uW\lambda_n\) and \(uW\varepsilon_{\mathrm{opt}}\), with \(\pi_0=\min(1,1/u)\), and with \(\bar\Delta_n=uW\,n^{-1}\sum_iT_i^{-1}\sum_{j,t}|\widehat r^{\mathrm{sh}}_{ijt}-r^{\mathrm{sh}}_{ijt}|\).
\end{enumerate}
\end{corollary}

Under uniformly randomized doses, equal window lengths, and the fixed design, the base empirical objectives are thus rescalings of the corresponding analytical objectives, and the guarantees hold for them under the same conditions: the interior policy class, approximate minimization, and, for DASH-IDR, the oracle regularity and calibration assumptions. The proof is in Web Appendix~\ref{web-app:transfer}. Uniform dosing is a property of the design, not of the learners. In the simulations of Section~\ref{sec:simulation}, each dose is drawn from a mixture of two uniform distributions centered at a dose center that depends on the state and on a latent perturbation. Conditional on that center, the behavior density is piecewise constant: it takes one value within distance \(1\) of the center, where at least \(14/15\) of the doses fall, a smaller value between distances \(1\) and \(1.5\), and is zero beyond. This local constancy establishes neither uniform dosing given the observed history nor a quantitative approximation to Corollary~\ref{web-cor:uniform}. The number of windows also varies across simulated subjects, whereas the corollary uses the fixed design. The corollary does not concern the clinical analysis, whose doses are titrated on six levels.

\begin{remark}[Comparison of leading constants]
\label{web-rem:constants}
By Proposition~\ref{web-prop:rate}(c), the stochastic and localization terms combine into \((M_B\bar UC_B)^{1/3}(\log n/n)^{1/3}\) up to a bounded factor, with \(\bar U=M_B/u+C_Bu/2\). For DWL with true propensities, \(M_B=WB_0\) and \(C_B=WC_\mu\). For the shaped criterion in \eqref{web-eq:perturbed_primary_bound}, \(M_B=WB_{\mathrm{sh},0}\) and \(C_B=WC_{\mathrm{sh}}\), and the constant is divided by \(c\); the result is unchanged when the shaped rewards are multiplied by a common factor, since \(M_B\), \(\bar U\), \(C_B\), and \(c\) scale together. With non-uniform dosing, \(B_0\) carries the factor \(\pi_0^{-T}\) and \(B_{\mathrm{sh},0}\) only \(\pi_0^{-1}\). Under the uniform dosing of Corollary~\ref{web-cor:uniform}, with \(u\ge1\) and \(T=T_0\), these factors are constants of scale: \(B_0=R_{\max}u^{T_0}\), \(C_\mu=u^{T_0-1}C_R\), and \(B_{\mathrm{sh},0}=uR_{\mathrm{sh}}\). On the scale of \(V^R=u^{-(T_0-1)}V^{\mathrm{add}}\), and with \(\tilde c=cu^{T_0-1}\) the calibration slope of \(V^{\mathrm{sh}}\) against \(V^R\), the two leading constants are
\[
Wu^{1/3}\bigl\{R_{\max}C_R(R_{\max}+uC_R/2)\bigr\}^{1/3}
\qquad\text{and}\qquad
\frac{Wu^{1/3}}{\tilde c}\bigl\{R_{\mathrm{sh}}C_{\mathrm{sh}}(R_{\mathrm{sh}}+uC_{\mathrm{sh}}/2)\bigr\}^{1/3}.
\]
After this rescaling, no factor that grows exponentially in the window length through the inverse densities remains; \(R_{\max}\) bounds a window reward and \(R_{\mathrm{sh}}\) a shaped step reward. On the same scale the shaped bound also carries the alignment error \(2\varepsilon_{\mathrm{align}}/\tilde c\), and its critic, surrogate, penalty, and optimization terms are likewise divided by \(\tilde c\). The second moment used in Proposition~\ref{web-prop:rate} also admits an upper bound in terms of conditional second moments of the weights (Remark~\ref{web-rem:second_order}); under uniform dosing with windows of equal length these are, up to common factors, the conditional second moment of the window reward for DWL and of the shaped step reward for the shaped criterion. These quantities are upper bounds that do not use the covariances among the decisions of a subject, and on the primary scale the shaped second moment is further divided by the square of the calibration slope; they do not establish a smaller variance for either learner. \(R_{\mathrm{sh}}\), \(C_{\mathrm{sh}}\), and \(c\) may themselves depend on the window length, and the two bandwidths that balance the two bounds define different interior comparator classes. The bounds therefore do not rank the two learners.
\end{remark}

\subsection{Working, fixed-state, and deployed values}
\label{web-sec:fixed_state}

The simulations of Section~\ref{sec:simulation} score a rule by substituting its doses into the step rewards at the states generated under the behavior doses. This subsection relates such a fixed-state value to the working value, and to the value of deploying the rule, under the uniform dosing of Corollary~\ref{web-cor:uniform}. We use the specified conditional laws of Proposition~\ref{web-prop:uniform_char}, and write \(\kappa_{R,j}(\cdot\mid h,a)\) for the law of \(R_j\) given the complete history \(h\) and the last dose \(a\) of window \(j\).

\begin{assumption}[Additive conditional mean of the window reward]
\label{web-ass:additive}
Every window has \(T_0\) decisions, and there are bounded measurable functions \(\rho_{jt}\) such that, for every complete window history,
\[
\int r\,\kappa_{R,j}(dr\mid h_{T_0},a_{T_0})=\sum_{t=1}^{T_0}\rho_{jt}(h_t,a_t),
\]
where \((h_t,a_t)\) are the history and the dose at step \(t\) contained in \((h_{T_0},a_{T_0})\).
\end{assumption}

Under Assumption~\ref{web-ass:additive}, fix one such decomposition \((\rho_{jt})\); the quantities below depend on it. Let
\[
\mathcal C_{jt}(a,h)=\E\Bigl[\sum_{v>t}\rho_{jv}(H_{jv},A_{jv})\Bigm|H_{jt}=h,A_{jt}=a\Bigr]
\]
be the mean of the later step terms when dose \(a\) is given at step \(t\) and the later doses of the window are uniform on \([0,u]\), with \(\mathcal C_{jT_0}=0\). Assume that \(\omega_{jt}(h)=\sup_{a,a'\in[\phi,u-\phi]}|\mathcal C_{jt}(a,h)-\mathcal C_{jt}(a',h)|\) is measurable, and put
\begin{equation}
F(f)=\sum_{j=1}^W\sum_{t=1}^{T_0}\E\bigl[\rho_{jt}\{H_{jt},f_j(H_{jt})\}\bigr],\qquad
\Lambda=\sum_{j=1}^W\sum_{t=1}^{T_0}\E\,\omega_{jt}(H_{jt}).
\label{web-eq:fixed_state_value}
\end{equation}
The fixed-state value \(F\) substitutes the doses of \(f\) into the step terms at histories with their observed distribution, and \(\Lambda\) measures how much a dose carries over into the later step terms of its window.

\begin{proposition}[Working, fixed-state, and deployed values]
\label{web-prop:fixed_state}
Suppose the hypotheses of Corollary~\ref{web-cor:uniform} and Assumption~\ref{web-ass:additive} hold.
\begin{enumerate}
\item[(a)] For every \((j,t)\), every relevant history \(h\), and every \(a\in[0,u]\),
\(m^R_{jt}(a,h)=\sum_{v<t}\rho_{jv}(h_v,a_v)+\rho_{jt}(h,a)+\mathcal C_{jt}(a,h)\).
\item[(b)] For all \(f,f'\in\Fint\), \(|T_0\{V^R(f)-V^R(f')\}-\{F(f)-F(f')\}|\le\Lambda\). Consequently, every \(\widehat f\in\Fint\) satisfies
\begin{equation}
\sup_{f\in\Fint}F(f)-F(\widehat f)\le\frac{T_0}{u^{T_0-1}}\Bigl\{\sup_{f\in\Fint}V^{\mathrm{add}}(f)-V^{\mathrm{add}}(\widehat f)\Bigr\}+\Lambda .
\label{web-eq:fixed_state_regret}
\end{equation}
\item[(c)] If no \(\mathcal C_{jt}(a,h)\) depends on \(a\), then \(\Lambda=0\) and \(V^{\mathrm{add}}(f)=(u^{T_0-1}/T_0)\{F(f)+b_0\}\) for a constant \(b_0\) that does not depend on \(f\).
\item[(d)] Number the decisions of all windows consecutively by \(k=1,\dots,WT_0\). Use specified conditional laws for the whole record, under which the mean of \(R_j\), given the complete history of the record up to the last dose of window \(j\), is \(\sum_t\rho_{jt}(h_t,a_t)\) on every trajectory. Suppose that the rule and the step terms depend on the history only through covariates \(X^e_k\), that the law of \(X^e_1\) is the same under every dosing rule, and that for \(1\le k<WT_0\), including the transitions between windows, the specified conditional law of \(X^e_{k+1}\) given the complete history and the current dose is \(P_k(\cdot\mid X^e_k)\). Then the condition of part (c) holds, and \(F(f)\) is the expectation of \(\sum_jR_j\) under these laws when \(f\) is followed at every decision.
\end{enumerate}
\end{proposition}

Part (b) transfers a bound on the working value to the fixed-state value at the price of the carryover term. With Corollary~\ref{web-cor:uniform}, Theorem~\ref{web-thm:general}, and Theorem~\ref{web-thm:perturbed_primary}, it gives fixed-state bounds for base DWL-IDR and base DASH-IDR in a uniformly randomized design. Part (c) gives a sufficient condition for the working value and the fixed-state value to order all rules in the same way, and part (d) a case in which the fixed-state value is the deployed value, so that all three values order rules in the same way. The proof is in Web Appendix~\ref{web-app:fixed_state}. When dosing is not uniform, the inverse densities of the earlier doses contained in \(\mu_{jt}\) integrate out, and the single-step representation averages \(g_{jt}\) over histories generated by uniform earlier doses within the window, started from the observed law of the window-start history; these are not the observed histories. In the two-decision example of Web Appendix~\ref{web-app:target_distinctions} the first dose carries over into the second step term, and the fixed-state score selects the same rule as the working value, whose deployed reward is lower.

In the simulations of Section~\ref{sec:simulation}, the window reward is generated as a sum of step rewards and the test score has the fixed-state form. The transitions there depend on the dose, the doses are not uniformly randomized, the dose center has a latent component, and the number of windows varies, so Proposition~\ref{web-prop:fixed_state} describes when a fixed-state score and the working value agree and is not applied to that design.

\subsection{Anchored criteria}
\label{web-sub:theory-anchored}

The standardized variant \eqref{web-eq:std_shape_loss} adds a primary-window term to the shaped term. The following deterministic result describes what such an anchor provides.

\begin{proposition}[Regret transfer for anchored criteria]
\label{web-prop:anchor}
Let \(V_A\) (the anchor) and \(V_S\) (the shaped term) be bounded real functionals on a nonempty class \(\mathcal F_0\), let \(\lambda_{\mathrm{win}}>0\), \(\mathcal J=\lambda_{\mathrm{win}}V_A+V_S\), and \(\varepsilon_{\mathcal J}=\sup_{\mathcal F_0}\mathcal J-\mathcal J(\widehat f)\) for some \(\widehat f\in\mathcal F_0\).
\begin{enumerate}
\item[(a)] If \(\sup_{\mathcal F_0}|V_S-cV_A-b|\le\varepsilon\) for some \(c\ge0\) and \(b\in\R\), then \(\sup_{\mathcal F_0}V_A-V_A(\widehat f)\le(\varepsilon_{\mathcal J}+2\varepsilon)/(\lambda_{\mathrm{win}}+c)\).
\item[(b)] Without calibration, \(\sup_{\mathcal F_0}V_A-V_A(\widehat f)\le\{\varepsilon_{\mathcal J}+\operatorname{osc}_{\mathcal F_0}V_S\}/\lambda_{\mathrm{win}}\), where \(\operatorname{osc}_{\mathcal F_0}V_S=\sup_{\mathcal F_0}V_S-\inf_{\mathcal F_0}V_S\).
\end{enumerate}
\end{proposition}

When both terms are fixed-weight working values, \(\mathcal J\) is the working value with weights \(\lambda_{\mathrm{win}}B^A_{jt}+B^S_{jt}\), and Theorem~\ref{web-thm:general} controls \(\varepsilon_{\mathcal J}\) with \(M_B=\lambda_{\mathrm{win}}M_A+M_S\) and \(C_B=\lambda_{\mathrm{win}}C_A+C_S\). The anchor thus gives a regret bound for \(V_A\) that does not require calibration, but the oscillation of \(V_S\) can be large, so part (b) is not a noninferiority guarantee relative to a fitted DWL rule. Calibration improves the denominator from \(\lambda_{\mathrm{win}}\) to \(\lambda_{\mathrm{win}}+c\). The base DASH implementation \eqref{web-eq:code_shape_loss} has no anchor. In \eqref{web-eq:std_shape_loss} the shaped term carries the coefficient \(\lambda_{\mathrm{aux}}\), which belongs to \(V_S\). Writing \(V_S=\lambda_{\mathrm{aux}}V_{S,1}\), the oscillation term of part (b) is \((\lambda_{\mathrm{aux}}/\lambda_{\mathrm{win}})\operatorname{osc}_{\mathcal F_0}V_{S,1}\), which grows in proportion to \(\lambda_{\mathrm{aux}}\) for a fixed anchor coefficient. In the clinical analysis, \(V_A\) would be the localized score defined by the window term of \eqref{web-eq:std_shape_loss} with its propensity factors held fixed; it is not \(V^{\mathrm{add}}\). Those factors are estimated probability masses on six coded doses, so neither the fixed-weight condition nor the continuous approximation of Theorem~\ref{web-thm:general} holds exactly for it.

\begin{remark}[Scope of the results]
\label{web-rem:scope}
The results apply at three levels. (i) With fixed weights and continuous doses, Theorem~\ref{web-thm:general} gives both the approximation and the learning bound. This covers DWL with true propensities, the oracle shaped criterion, and, when the fixed reward is bounded and nonnegative and \(q_{jt}\) is Lipschitz, the unweighted base losses. Under uniformly randomized doses, equal window lengths, and the fixed design, the data-fit terms of the unweighted base losses are constant multiples of their propensity-weighted counterparts (Corollary~\ref{web-cor:uniform}). (ii) With fixed weights on a finite dose grid, the uniform deviation bound (Lemma~\ref{web-lem:dev}) still applies to the localized criterion, but the continuous \(O(\phi)\) approximation in part (a) does not. (iii) With weights estimated on the same sample, a pathwise comparison with fixed oracle weights is also required. Proposition~\ref{web-prop:critic_perturbation} gives one for the fitted critic. Its empirical bound holds for any fixed nonnegative multiplier of the shaped reward in place of \(1/(T_j\pi_{ijt})\), with the absolute error weighted by that multiplier; for the factor \(1/T_i\) of the base DASH loss \eqref{web-eq:code_shape_loss} this is the mean absolute error of the shaped weights over a subject's decisions, averaged over subjects. In general this gives the empirical-risk sensitivity of base DASH to critic error, not an excess-value or primary-transfer guarantee for it. Theorem~\ref{web-thm:perturbed_primary} states the single-step-propensity case, whose data-fit term is a constant multiple of that of base DASH under the hypotheses of Corollary~\ref{web-cor:uniform}. No result here covers the fitted, outcome-based orientation of the auxiliary reward, the standardization, quantile capping, or estimated propensity factors of \eqref{web-eq:std_shape_weight}--\eqref{web-eq:std_shape_loss}.
\end{remark}

%% file: supplement/appendices_targets.tex
\section{Distinguishing working scores from deployed policy values}
\label{web-app:target_distinctions}

A change in the matching rule can change the optimal policy even when the outcome and the behavior density are unchanged. Consider one two-decision window with independent randomized \(A_1,A_2\sim\mathrm{Unif}[0,1]\) and nonnegative smooth reward
\[
 R(a_1,a_2)=5-5a_1-a_2+7a_1a_2.
\]
The reward is bilinear and equals \(5,0,4,6\) at the four corners of \([0,1]^2\), so it is nonnegative on the whole square. The first decision has an uninformative history, and the second history contains \(A_1\). The policy class consists of rules that choose constants \((x,y)\) at the two decision indices; since such rules ignore the history, including \(A_1\) does not affect the calculation. For such a rule, the working criterion \eqref{web-eq:target_add_cont} is
\[
 V^{\mathrm{add}}(x,y)=\tfrac12\{(4.5-1.5x)+(2.5+2.5y)\}.
\]
It is maximized at \((0,1)\), whose deployed reward is \(4\). The joint intervention reward is maximized at \((1,1)\), with value \(6\). Restricting both actions to \([0.1,0.9]\) preserves the discrepancy: the respective maximizing rules give \(4.23\) and \(5.27\). Thus the distinction is not only a kernel-boundary issue. The fixed-state value of Web Appendix~\ref{web-sec:fixed_state} shares this limitation. Take \(S_2=A_1\), \(r_1(a)=1-a\), and \(r_2(s,a)=R(s,a)-(1-s)=4-4s-a+7sa\), both nonnegative on the unit square. The fixed-state score \(r_1(x)+\E[r_2(S_2,y)]=3-x+2.5y\) also selects \((0,1)\), whose deployed reward is \(4\). In the notation of Proposition~\ref{web-prop:fixed_state}, Assumption~\ref{web-ass:additive} holds with \(\rho_1=r_1\) and \(\rho_2=r_2\), but the first dose carries over into the second term, \(\mathcal C_1(a)=\E[r_2(a,A_2)]=3.5-0.5a\), and the reward-relevant second state equals the first dose, so parts (c) and (d) of that proposition do not apply.

The observational evaluation score has a related limitation. Let \(A_1,A_2\) be independent Bernoulli actions with mass \(1/2\), let \(R=\one\{A_1=0,A_2=0\}\), and consider the rule taking action zero twice. Its deployed value is \(1\). The step-averaged inverse-probability matching weight
\[
 w=\tfrac12\left\{\frac{\one(A_1=0)}{1/2}+
                       \frac{\one(A_2=0)}{1/2}\right\}
\]
instead gives \(\E[wR]/\E[w]=1/2\). Accurate propensities and randomization therefore do not turn average step matching into evaluation of an entire treatment sequence.

For a finite dose grid, an unnormalized dose-proximity kernel introduces a further distinction. A randomized local intervention would require a conditional normalization,
\[
 q_b(a\mid h)=
 \frac{\widetilde K_b\{a-f(h)\}}
      {\sum_{k\in\mathcal A_g}\widetilde K_b\{k-f(h)\}},
 \qquad a\in\mathcal A_g .
\]
This definition requires a positive denominator at the relevant history. An overall self-normalized ratio is not generally equivalent to this history-specific normalization, nor does it supply the sequential product required to evaluate a full policy path. The tirzepatide analysis therefore evaluates the normalized rule \eqref{web-eq:real-randomized-rule}, which is \(q_1\) with the triangular kernel on the six coded doses, and it does so by fitted-Q evaluation over the decisions of a window rather than by a self-normalized ratio.

%% file: supplement/appendices_theory_proofs.tex
\section{Proofs for Web Appendix~\ref{web-sec:setup}}
\label{web-app:setup_proofs}

Web Appendix~\ref{web-sub:proofs-reset} gives a discrete reset-episode decomposition, and Web Appendix~\ref{web-sub:proofs-uniform} proves Proposition~\ref{web-prop:uniform_char}.

\subsection{A discrete reset-episode decomposition}
\label{web-sub:proofs-reset}

Web Appendix~\ref{web-sec:setup} refers to the following benchmark calculation. It is not used elsewhere in the paper.

\begin{proposition}[Discrete reset-episode decomposition]
\label{web-prop:decomp}
In the discrete setting of Web Appendix~\ref{web-sec:setup}, suppose the within-subject blocks \(O_j=(H_{j,1:T_j},A_{j,1:T_j},R_j)\) are independent under the behavior policy, \(R_j\) is measurable with respect to \(O_j\), and the law of a block is unaffected by actions in other blocks. Suppose also that each rule \(f_j\) is measurable, that histories are nested within a window, so that \(H_{j,t+1}\) contains \((H_{jt},A_{jt})\), and that \(\E\{|R_j|I_j^{\mathrm{disc}}(f)/P_j\}<\infty\) for every \(j\). If \(p_{jt}(f_j(H_{jt})\mid H_{jt})>0\) almost surely, then
\begin{equation}
 V^{\mathrm{IPW,disc}}(f)=\sum_{j=1}^W V_j^{\mathrm{IPW,disc}}(f),
 \qquad
 V_j^{\mathrm{IPW,disc}}(f)=
 \E\left[R_j\frac{I_j^{\mathrm{disc}}(f)}{P_j}\right].
 \label{web-eq:decomp}
\end{equation}
\end{proposition}

\begin{proof}
Write \(L_j=I_j^{\mathrm{disc}}(f)/P_j\) and, for \(0\le t\le T_j\),
\[
L_{j,1:t}=\prod_{v=1}^{t}\frac{\one\{A_{jv}=f_j(H_{jv})\}}{p_{jv}(A_{jv}\mid H_{jv})},
\qquad L_{j,1:0}=1,
\]
so that \(L_j=L_{j,1:T_j}\). For each step, positivity gives
\[
\E\!\left[\frac{\one\{A_{jt}=f_j(H_{jt})\}}{p_{jt}(A_{jt}\mid H_{jt})}\,\middle|\,H_{jt}\right]
=\frac{p_{jt}(f_j(H_{jt})\mid H_{jt})}{p_{jt}(f_j(H_{jt})\mid H_{jt})}=1.
\]
Because the history is nested within the window, \(L_{j,1:t-1}\) is a measurable function of \(H_{jt}\). All factors are nonnegative, so
\[
\E\bigl[L_{j,1:t}\mid H_{jt}\bigr]=L_{j,1:t-1}\,
\E\!\left[\frac{\one\{A_{jt}=f_j(H_{jt})\}}{p_{jt}(A_{jt}\mid H_{jt})}\,\middle|\,H_{jt}\right]
=L_{j,1:t-1}.
\]
Taking expectations and iterating from \(t=T_j\) down to \(t=1\) gives \(\E L_j=\E L_{j,1:0}=1\). By the assumed independence of the blocks, \(R_jL_j\) is independent of \(\{L_k:k\ne j\}\). Since \(R_jL_j\) is integrable and each \(L_k\) is nonnegative with mean one,
\[
\E\!\left[R_j\prod_{k=1}^W L_k\right]
=\E[R_jL_j]\prod_{k\ne j}\E L_k
=\E[R_jL_j].
\]
Expand \(R_\Sigma=\sum_jR_j\) in \eqref{web-eq:full_ipw} and sum over \(j\); every summand is finite by the integrability condition.
\end{proof}

\subsection{Proof of Proposition~\ref{web-prop:uniform_char}}
\label{web-sub:proofs-uniform}

\begin{proof}
Fix a window \(j\) and suppress it from the notation. By nesting, \(H_{t+1}=(H_t,A_t,X^{\mathrm{new}}_{t+1})\), where \(X^{\mathrm{new}}_{t+1}\) collects the variables recorded after \(A_t\). Let \(P_1\) be the observed law of \(H_1\), let \(\kappa_t(\cdot\mid h,a)\) be the specified conditional law of \(X^{\mathrm{new}}_{t+1}\) given \((H_t,A_t)=(h,a)\), and let \(\kappa_R(\cdot\mid h,a)\) be the specified conditional law of \(R\) given \((H_T,A_T)=(h,a)\). The observed joint law of the window is
\[
P_1(dh_1)\Bigl\{\prod_{v=1}^{T-1}\pi_v(a_v\mid h_v)\,da_v\,\kappa_v(dx_{v+1}\mid h_v,a_v)\Bigr\}\pi_T(a_T\mid h_T)\,da_T\,\kappa_R(dr\mid h_T,a_T),
\]
and the law defining \(\E_{j,t,f}\) is obtained by replacing \(\pi_v(a_v\mid h_v)\,da_v\) with \(u^{-1}da_v\) for \(v\ne t\) and with the point mass at \(f(h_t)\) for \(v=t\).

Fix \(t\) and a history \(h_t\); the past doses \(a_1,\dots,a_{t-1}\) and histories \(h_1,\dots,h_{t-1}\) are coordinates of \(h_t\). Write \(\Pi_{<t}(h_t)=\prod_{v<t}\pi_v(a_v\mid h_v)\). This factor is determined by \(h_t\), so the specified version of \eqref{web-eq:mujt} is, for every \(a\in[0,u]\),
\[
\mu_t(a,h_t)=\frac{1}{\Pi_{<t}(h_t)}\int r\prod_{v>t}\frac{1}{\pi_v(a_v\mid h_v)}\;
\kappa_t(dx_{t+1}\mid h_t,a)\prod_{v>t}\Bigl\{\pi_v(a_v\mid h_v)\,da_v\,\kappa_v(dx_{v+1}\mid h_v,a_v)\Bigr\},
\]
where \(\kappa_T\) stands for \(\kappa_R\) and the last factor integrates \(r\). Positivity makes every ratio finite, and each future density cancels against its inverse. Hence
\[
\mu_t(a,h_t)=\frac{u^{T-t}}{\Pi_{<t}(h_t)}\,g_t(a,h_t),
\]
where \(g_t(a,h_t)\) is the expected reward when the dose \(a\) is given at step \(t\) after history \(h_t\) and the later doses are drawn independently from the uniform distribution on \([0,u]\). The observed law of \(H_t\) is
\(P_1(dh_1)\prod_{v<t}\pi_v(a_v\mid h_v)\,da_v\,\kappa_v(dx_{v+1}\mid h_v,a_v)\). Multiplying it by \(1/\Pi_{<t}(H_t)\) cancels the past densities, which leaves \(u^{t-1}\) times the law of \(H_t\) when the past doses are uniform. All integrands are nonnegative and \(0\le R\le R_{\max}\), so Tonelli's theorem justifies each step and
\[
\E\bigl[\mu_t\{f(H_t),H_t\}\bigr]
=u^{t-1}u^{T-t}\,\E_{j,t,f}\bigl[g_t\{f(H_t),H_t\}\bigr]
=u^{T-1}\E_{j,t,f}[R].
\]
Averaging over \(t\) and summing over \(j\) in \eqref{web-eq:target_add_cont} completes the proof.
\end{proof}

\section{Proof of Theorem~\ref{web-thm:general}}
\label{web-app:general}

Web Appendix~\ref{web-sub:general-kernel} gives a kernel representation and proves part (a), Web Appendix~\ref{web-sub:general-tail} treats the sigmoid-tail surrogate, Web Appendix~\ref{web-sub:general-sym} gives the symmetrization and uniform deviation bounds, and Web Appendix~\ref{web-sub:general-b} proves part (b).

Throughout this section, Assumptions~\ref{web-ass:design}, \ref{web-ass:class}, \ref{web-ass:interior}, and \ref{web-ass:weights} hold. Write
\[
g_f(O)=\sum_{j=1}^W\sum_{t=1}^{T_j}B_{jt}\,\frac{\ell_\phi\{A_{jt}-f_j(H_{jt})\}}{\phi},
\qquad M=\frac{M_B}{\phi},
\]
so that \(R^U_\phi(f)=\E g_f(O)\), \(\widehat R^U_n(f)=n^{-1}\sum_ig_f(O_i)\), and \(0\le g_f\le M\) because \(0\le\ell_\phi\le1\) and \(0\le B_{jt}\le\beta_{jt}\).

\subsection{Kernel representation and part (a)}
\label{web-sub:general-kernel}

\begin{lemma}[Kernel representation]
\label{web-lem:kernel_representation}
For every \(f\in\Fint\) and every \((j,t)\),
\begin{equation}
\E\bigl[B_{jt}K_\phi\{A_{jt}-f_j(H_{jt})\}\bigr]
=\E\left[\int_0^u q_{jt}(a,H_{jt})\,K_\phi\{a-f_j(H_{jt})\}\,da\right].
\label{web-eq:kernel_representation}
\end{equation}
\end{lemma}

\begin{proof}
Condition on \(H_{jt}\). Since \(f_j(H_{jt})\) is \(H_{jt}\)-measurable and \(A_{jt}\) has conditional density \(\pi_{jt}(\cdot\mid H_{jt})\),
\[
\E\bigl[B_{jt}K_\phi\{A_{jt}-f_j(H_{jt})\}\mid H_{jt}\bigr]
=\int_0^u\pi_{jt}(a\mid H_{jt})\,\E[B_{jt}\mid A_{jt}=a,H_{jt}]\,K_\phi\{a-f_j(H_{jt})\}\,da.
\]
The integrand is \(q_{jt}(a,H_{jt})K_\phi\{a-f_j(H_{jt})\}\). Two versions of the conditional mean agree for \(\pi_{jt}(\cdot\mid h)\)-almost every dose, so the corresponding versions of \(q_{jt}\) agree for Lebesgue-almost every dose, and the integral does not depend on the version. Take expectations.
\end{proof}

\begin{proof}[Proof of Theorem~\ref{web-thm:general}(a)]
Let \(m=f_j(h)\in[\phi,u-\phi]\). The support \([m-\phi,m+\phi]\) of \(K_\phi(\cdot-m)\) lies in \([0,u]\), and \(\int_0^uK_\phi(a-m)\,da=1\). Using the specified Lipschitz version of \(q_{jt}\),
\begin{align*}
\left|\int_0^u q_{jt}(a,h)K_\phi(a-m)\,da-q_{jt}(m,h)\right|
&\le\int_0^u|q_{jt}(a,h)-q_{jt}(m,h)|\,K_\phi(a-m)\,da\\
&\le C_{jt}\int_{-\phi}^{\phi}|z|\,\frac{1}{\phi}\Bigl(1-\frac{|z|}{\phi}\Bigr)dz
=\frac{2C_{jt}}{\phi}\Bigl(\frac{\phi^2}{2}-\frac{\phi^2}{3}\Bigr)
=\frac{C_{jt}\phi}{3}.
\end{align*}
In particular, \(0\le q_{jt}(m,h)\le\beta_{jt}/\phi+C_{jt}\phi/3\), because \(K_\phi\le1/\phi\) and \(\int_0^uq_{jt}(a,h)\,da=\E[B_{jt}\mid H_{jt}=h]\le\beta_{jt}\); hence every term of \(U(f)\) is finite. Put \(h=H_{jt}\), take expectations, apply Lemma~\ref{web-lem:kernel_representation}, and sum over \((j,t)\):
\[
|U_\phi(f)-U(f)|\le\sum_{j,t}\frac{C_{jt}\phi}{3}=\frac{C_B\phi}{3}.
\]
The bound does not depend on \(f\in\Fint\), and no independence within a subject is used. Finally, \(K_\phi(v)=\{1-\ell_\phi(v)\}/\phi\) for every \(v\), which gives \(U_\phi=C^U_\phi-R^U_\phi\).
\end{proof}

\subsection{The sigmoid-tail surrogate}
\label{web-sub:general-tail}

\begin{lemma}[Deterministic discrepancy of the sigmoid-tail loss]
\label{web-lem:tail_discrepancy}
Let \(\bar\ell_\phi(\Delta)=\ell_\phi(\Delta)/\phi=\min(\Delta,\phi)/\phi^2\) for \(\Delta\ge0\). Then
\[
\sup_{0\le\Delta\le u}\bigl|L^{\mathrm{tail}}(\Delta)-\bar\ell_\phi(\Delta)\bigr|\le D_\phi(u)
=\frac{(1-\rho_{\mathrm{tail}})\log2}{\eta\phi}+\frac{\rho_{\mathrm{tail}}(u-\phi)_+}{\phi^2}.
\]
The same bound holds for the oscillation: for all \(0\le\Delta,\Delta'\le u\),
\[
\bigl|\{L^{\mathrm{tail}}(\Delta)-\bar\ell_\phi(\Delta)\}-\{L^{\mathrm{tail}}(\Delta')-\bar\ell_\phi(\Delta')\}\bigr|\le D_\phi(u).
\]
Moreover, \(L^{\mathrm{tail}}\) is nondecreasing on \([0,\infty)\) and \(L^{\mathrm{tail}}(u)\le1/\phi+D_\phi(u)\).
\end{lemma}

\begin{proof}
Let \(s=\Delta/\phi\) and \(\chi_\eta(x)=\eta^{-1}\log(1+e^{\eta x})-x_+=\eta^{-1}\log(1+e^{-\eta|x|})\), so that \(0<\chi_\eta(x)\le\log2/\eta\). From \eqref{web-eq:c_eta}, \(c_\eta(s)=\{\chi_\eta(1)+1\}-\{\chi_\eta(1-s)+(1-s)_+\}\), and \(\min(s,1)=1-(1-s)_+\). Hence \(c_\eta(s)-\min(s,1)=\chi_\eta(1)-\chi_\eta(1-s)\), whose absolute value is at most \(\log2/\eta\). By \eqref{web-eq:sigmoid_tail_loss},
\[
L^{\mathrm{tail}}(\Delta)-\bar\ell_\phi(\Delta)
=\frac{1-\rho_{\mathrm{tail}}}{\phi}\{c_\eta(s)-\min(s,1)\}+\frac{\rho_{\mathrm{tail}}}{\phi}(s-1)_+ .
\]
For \(0\le\Delta\le u\), the second term is at most \(\rho_{\mathrm{tail}}(u-\phi)_+/\phi^2\). The triangle inequality gives the first claim. For the oscillation, \(\chi_\eta(1-s)\in(0,\log2/\eta]\), so the first term lies between \(\phi^{-1}(1-\rho_{\mathrm{tail}})\{\chi_\eta(1)-\log2/\eta\}\) and \(\phi^{-1}(1-\rho_{\mathrm{tail}})\chi_\eta(1)\), an interval of length \((1-\rho_{\mathrm{tail}})\log2/(\eta\phi)\), and the second term lies in \([0,\rho_{\mathrm{tail}}(u-\phi)_+/\phi^2]\). Two values of the sum therefore differ by at most \(D_\phi(u)\). The derivative \eqref{web-eq:sigmoid_tail_derivative} is nonnegative, so \(L^{\mathrm{tail}}\) is nondecreasing, and \(L^{\mathrm{tail}}(u)\le\bar\ell_\phi(u)+D_\phi(u)=1/\phi+D_\phi(u)\).
\end{proof}

\begin{corollary}[Empirical surrogate discrepancy]
\label{web-cor:tail_risk_discrepancy}
For every sample, \(\sup_{f\in\Fint}|\widehat R^{U,\mathrm{tail}}_n(f)-\widehat R^U_n(f)|\le M_BD_\phi(u)\), and for all \(f,g\in\Fint\),
\[
\bigl|\{\widehat R^{U,\mathrm{tail}}_n(f)-\widehat R^U_n(f)\}-\{\widehat R^{U,\mathrm{tail}}_n(g)-\widehat R^U_n(g)\}\bigr|\le M_BD_\phi(u).
\]
\end{corollary}

\begin{proof}
Apply Lemma~\ref{web-lem:tail_discrepancy} to each term, with \(\Delta=|A_{ijt}-f_j(H_{ijt})|\in[0,u]\), and use \(0\le B_{ijt}\le\beta_{jt}\):
\(|\widehat R^{U,\mathrm{tail}}_n(f)-\widehat R^U_n(f)|\le n^{-1}\sum_i\sum_{j,t}\beta_{jt}D_\phi(u)=M_BD_\phi(u)\). The second claim follows in the same way from the oscillation bound of the lemma, applied term by term with \(\Delta=|A_{ijt}-f_j(H_{ijt})|\) and \(\Delta'=|A_{ijt}-g_j(H_{ijt})|\).
\end{proof}

\subsection{Symmetrization and uniform deviation}
\label{web-sub:general-sym}

The suprema below are measurable: for each record, \(\theta\mapsto g_{f_\theta}(O)\) is continuous, because \(\ell_\phi\) is continuous and \(f_\theta\) is uniformly Lipschitz in \(\theta\), so each supremum over \(\Fint\) equals a supremum over a countable dense subset of \(\Theta_\phi\).

\begin{lemma}[Symmetrization]
\label{web-lem:symm}
With \(\widehat{\mathfrak R}_n=\widehat{\mathfrak R}_n(\mathcal L_\phi)\),
\[
\E\sup_{f\in\Fint}\bigl\{R^U_\phi(f)-\widehat R^U_n(f)\bigr\}\le2\E\widehat{\mathfrak R}_n,
\qquad
\E\sup_{f\in\Fint}\bigl\{\widehat R^U_n(f)-R^U_\phi(f)\bigr\}\le2\E\widehat{\mathfrak R}_n.
\]
\end{lemma}

\begin{proof}
Let \(O'_1,\dots,O'_n\) be an independent copy of the sample and \(\varepsilon_1,\dots,\varepsilon_n\) independent Rademacher signs, independent of both. Since \(R^U_\phi(f)=\E'\{n^{-1}\sum_ig_f(O'_i)\}\) and a supremum of expectations is at most the expectation of the supremum,
\[
\E\sup_f\{R^U_\phi(f)-\widehat R^U_n(f)\}
\le\E\sup_f\frac1n\sum_{i=1}^n\{g_f(O'_i)-g_f(O_i)\}.
\]
The pairs \((O_i,O'_i)\) are independent and each has an exchangeable joint law, so for every fixed sign vector, exchanging \(O_i\) and \(O'_i\) whenever \(\varepsilon_i=-1\) leaves the joint law of all pairs unchanged. Averaging over the signs,
\begin{align*}
\E\sup_f\frac1n\sum_i\{g_f(O'_i)-g_f(O_i)\}
&=\E\sup_f\frac1n\sum_i\varepsilon_i\{g_f(O'_i)-g_f(O_i)\}\\
&\le\E\sup_f\frac1n\sum_i\varepsilon_ig_f(O'_i)+\E\sup_f\frac1n\sum_i(-\varepsilon_i)g_f(O_i).
\end{align*}
Both terms equal \(\E\widehat{\mathfrak R}_n\), since \(-\varepsilon\) has the law of \(\varepsilon\) and \(O'\) has the law of \(O\). The second inequality follows by applying the same argument to \(-g_f\) and using the sign symmetry once more. Only independence across subjects is used; the coordinates of one record may be dependent.
\end{proof}

\begin{lemma}[Uniform deviation]
\label{web-lem:dev}
For every \(0<\delta<1\), with probability at least \(1-\delta\),
\[
\sup_{f\in\Fint}\bigl|R^U_\phi(f)-\widehat R^U_n(f)\bigr|
\le2\widehat{\mathfrak R}_n(\mathcal L_\phi)+\frac{3M_B}{\phi}\sqrt{\frac{\log(3/\delta)}{2n}}.
\]
\end{lemma}

\begin{proof}
Consider
\[
S_+=\sup_f\{R^U_\phi(f)-\widehat R^U_n(f)\},\qquad
S_-=\sup_f\{\widehat R^U_n(f)-R^U_\phi(f)\},\qquad
\widehat{\mathfrak R}_n=\widehat{\mathfrak R}_n(\mathcal L_\phi).
\]
Replace one record \(O_i\) by another value \(\tilde O_i\). Because \(0\le g_f\le M\), every \(\widehat R^U_n(f)\) changes by at most \(M/n\), and so do \(S_+\) and \(S_-\). For every sign vector and every \(f\), the sum \(\sum_k\varepsilon_kg_f(O_k)\) changes by \(\varepsilon_i\{g_f(\tilde O_i)-g_f(O_i)\}\), whose absolute value is at most \(M\); hence \(\widehat{\mathfrak R}_n\) also changes by at most \(M/n\). McDiarmid's inequality \citep{mcdiarmid1989bounded} with bounded differences \(M/n\) gives, for each of the three variables \(Y\) and each \(t>0\),
\(\Pr(Y-\E Y\ge t)\le\exp(-2nt^2/M^2)\) and \(\Pr(\E Y-Y\ge t)\le\exp(-2nt^2/M^2)\). Set
\[
t=M\sqrt{\frac{\log(3/\delta)}{2n}},
\]
so that each probability is \(\delta/3\). Use the upper tail for \(S_+\) and \(S_-\), and the lower tail for \(\widehat{\mathfrak R}_n\). On the intersection of the three events, which has probability at least \(1-\delta\), Lemma~\ref{web-lem:symm} gives
\[
S_\pm\le\E S_\pm+t\le2\E\widehat{\mathfrak R}_n+t\le2(\widehat{\mathfrak R}_n+t)+t=2\widehat{\mathfrak R}_n+3t.
\]
Since \(\sup_f|R^U_\phi(f)-\widehat R^U_n(f)|=\max(S_+,S_-)\) and \(M=M_B/\phi\), the lemma follows.
\end{proof}

\subsection{Proof of part (b)}
\label{web-sub:general-b}

\begin{proof}[Proof of Theorem~\ref{web-thm:general}(b)]
The map \(\theta\mapsto U(f_\theta)\) is continuous on the compact set \(\Theta_\phi\): by Assumption~\ref{web-ass:weights} and Assumption~\ref{web-ass:class}, \(|U(f_\theta)-U(f_{\theta'})|\le C_BL_\Theta\|\theta-\theta'\|_2\). Hence a maximizer \(f^\star_U=f_{\theta^\star}\) exists. Write \(\widehat f=f_{\widehat\theta}\).

\emph{Step 1: localization.} By part (a) at \(f^\star_U\) and \(\widehat f\), and the identity \(U_\phi=C^U_\phi-R^U_\phi\),
\[
U(f^\star_U)-U(\widehat f)
\le U_\phi(f^\star_U)-U_\phi(\widehat f)+\frac{2C_B\phi}{3}
=R^U_\phi(\widehat f)-R^U_\phi(f^\star_U)+\frac{2C_B\phi}{3}.
\]

\emph{Step 2: uniform deviation.} Adding and subtracting empirical risks,
\[
R^U_\phi(\widehat f)-R^U_\phi(f^\star_U)
\le2\sup_{f\in\Fint}|R^U_\phi(f)-\widehat R^U_n(f)|+\widehat R^U_n(\widehat f)-\widehat R^U_n(f^\star_U).
\]
The supremum is uniform over \(\Fint\), so the bound holds for the data-dependent \(\widehat f\).

\emph{Step 3: empirical optimality.} Only the difference between the two rules is needed, so by the second claim of Corollary~\ref{web-cor:tail_risk_discrepancy}, applied to the pair \((\widehat f,f^\star_U)\),
\[
\widehat R^U_n(\widehat f)-\widehat R^U_n(f^\star_U)
\le\widehat R^{U,\mathrm{tail}}_n(\widehat f)-\widehat R^{U,\mathrm{tail}}_n(f^\star_U)+M_BD_\phi(u).
\]
Since \(\theta^\star\in\Theta_\phi\), approximate penalized optimality gives
\(\widehat R^{U,\mathrm{tail}}_n(\widehat f)+\lambda_nJ(\widehat\theta)\le\widehat R^{U,\mathrm{tail}}_n(f^\star_U)+\lambda_nJ(\theta^\star)+\varepsilon_{\mathrm{opt}}\), so, with \(0\le J\le J_{\max}\),
\[
\widehat R^{U,\mathrm{tail}}_n(\widehat f)-\widehat R^{U,\mathrm{tail}}_n(f^\star_U)\le\lambda_nJ_{\max}+\varepsilon_{\mathrm{opt}}.
\]

\emph{Step 4: probability.} On the event of Lemma~\ref{web-lem:dev} with \(\delta\),
\[
2\sup_f|R^U_\phi(f)-\widehat R^U_n(f)|\le4\widehat{\mathfrak R}_n(\mathcal L_\phi)+\frac{6M_B}{\phi}\sqrt{\frac{\log(3/\delta)}{2n}}.
\]
Combining the four steps proves \eqref{web-eq:general_excess}. If the hard loss replaces \(L^{\mathrm{tail}}\), Step~3 holds without the term \(M_BD_\phi(u)\).
\end{proof}

\section{Compact-parameter complexity}
\label{web-app:complexity}

\begin{lemma}[Parameter-to-loss Lipschitz bound]
\label{web-lem:param_lipschitz}
Under Assumptions~\ref{web-ass:class}--\ref{web-ass:interior} and \ref{web-ass:weights}, for all \(\theta,\theta'\in\Theta_\phi\) and every record \(O\),
\[
|g_{f_\theta}(O)-g_{f_{\theta'}}(O)|\le\frac{M_BL_\Theta}{\phi^2}\|\theta-\theta'\|_2 .
\]
\end{lemma}

\begin{proof}
The map \(v\mapsto\ell_\phi(v)\) is \(1/\phi\)-Lipschitz, so
\[
|g_{f_\theta}(O)-g_{f_{\theta'}}(O)|
\le\sum_{j,t}\frac{B_{jt}}{\phi^2}|f_{\theta,j}(H_{jt})-f_{\theta',j}(H_{jt})|
\le\frac{1}{\phi^2}\Bigl(\sum_{j,t}\beta_{jt}\Bigr)L_\Theta\|\theta-\theta'\|_2 .
\]
\end{proof}

\begin{proposition}[Covering numbers]
\label{web-prop:cover_window_loss}
Under the conditions of Lemma~\ref{web-lem:param_lipschitz}, for every \(r>0\),
\[
\log N\bigl(r,\mathcal L_\phi,\|\cdot\|_{2,n}\bigr)
\le PW\log\Bigl(1+\frac{2R_\Theta M_BL_\Theta}{\phi^2r}\Bigr),
\]
where \(\|g\|_{2,n}^2=n^{-1}\sum_ig(O_i)^2\) and the covering centers lie in \(\mathcal L_\phi\).
\end{proposition}

\begin{proof}
If \(L_\Theta=0\), the class \(\mathcal L_\phi\) is a single function and the bound holds. Otherwise, put \(\varrho=r\phi^2/(M_BL_\Theta)\) and let \(\{\theta_1,\dots,\theta_N\}\subset\Theta_\phi\) be a maximal \(\varrho\)-separated subset of \(\Theta_\phi\); it is finite because \(\Theta_\phi\) is bounded. By maximality, every \(\theta\in\Theta_\phi\) lies within \(\varrho\) of some \(\theta_k\), and Lemma~\ref{web-lem:param_lipschitz} gives \(\|g_{f_\theta}-g_{f_{\theta_k}}\|_{2,n}\le r\). Thus \(\{g_{f_{\theta_k}}\}_{k\le N}\) is an \(r\)-cover with centers in \(\mathcal L_\phi\). The Euclidean balls of radius \(\varrho/2\) about the \(\theta_k\) are disjoint and lie in the ball of radius \(R_\Theta+\varrho/2\) about the origin. Comparing volumes in the ambient parameter space \(\R^{PW}\),
\[
N\le\Bigl(\frac{R_\Theta+\varrho/2}{\varrho/2}\Bigr)^{PW}=\Bigl(1+\frac{2R_\Theta}{\varrho}\Bigr)^{PW},
\]
which is the claim after substituting \(\varrho\).
\end{proof}

\begin{proposition}[Compact-parameter complexity and an envelope-based rate]
\label{web-prop:rademacher_rate}
Under Assumptions~\ref{web-ass:class}, \ref{web-ass:interior}, and \ref{web-ass:weights},
\[
\widehat{\mathfrak R}_n(\mathcal L_\phi)
\le
\frac{M_B}{\phi\sqrt n}\Bigl\{2+\sqrt{2PW\log\Bigl(1+\frac{L_\Theta R_\Theta\sqrt n}{\phi}\Bigr)}\Bigr\}.
\]
Consequently, if Assumption~\ref{web-ass:design} also holds, \(C_B>0\), \(\phi_n=\{M_B/(C_B\sqrt n)\}^{1/2}\le u/2\), and \(\mathcal F_{\phi_n}^{\mathrm{int}}\) is nonempty, the hard-loss estimator with \(\lambda_n=\varepsilon_{\mathrm{opt}}=0\) satisfies, with probability at least \(1-\delta\),
\[
U(f^\star_U)-U(\widehat f)
\le
\sqrt{M_BC_B}\,n^{-1/4}
\Bigl\{\tfrac{26}{3}
+4\sqrt{2PW\log\bigl(1+L_\Theta R_\Theta n^{3/4}\sqrt{C_B/M_B}\bigr)}
+6\sqrt{\log(3/\delta)/2}\Bigr\}.
\]
\end{proposition}

This bound makes the data-dependent complexity term of Theorem~\ref{web-thm:general} explicit. Its rate \(n^{-1/4}\) comes from the envelope \(M_B/\phi\) of the loss. Proposition~\ref{web-prop:rate} uses a second moment in the square-root term of Bernstein's inequality; its linear remainder still uses the envelope.

\begin{proof}
Fix \(r>0\) and an \(r\)-cover \(\{g_1,\dots,g_N\}\subset\mathcal L_\phi\) as in Proposition~\ref{web-prop:cover_window_loss}. For each \(g\in\mathcal L_\phi\), choose \(k(g)\) with \(\|g-g_{k(g)}\|_{2,n}\le r\). By the Cauchy--Schwarz inequality, for every sign vector,
\[
\frac1n\sum_i\varepsilon_i\{g(O_i)-g_{k(g)}(O_i)\}\le\Bigl(\frac1n\sum_i\{g(O_i)-g_{k(g)}(O_i)\}^2\Bigr)^{1/2}\le r,
\]
so \(\widehat{\mathfrak R}_n(\mathcal L_\phi)\le r+n^{-1}\E_\varepsilon\max_{k\le N}\sum_i\varepsilon_ig_k(O_i)\). For the finite maximum, let \(a_{ki}=g_k(O_i)\), so that \(\sum_ia_{ki}^2\le nM^2\) with \(M=M_B/\phi\). For \(\lambda>0\), Jensen's inequality, a union bound, and Hoeffding's lemma \(\E e^{\lambda\varepsilon_ia}\le e^{\lambda^2a^2/2}\) give
\[
\exp\Bigl(\lambda\E_\varepsilon\max_k\sum_i\varepsilon_ia_{ki}\Bigr)
\le\sum_{k=1}^N\prod_i\E e^{\lambda\varepsilon_ia_{ki}}
\le N\exp(\lambda^2nM^2/2).
\]
Taking logarithms and choosing \(\lambda=(2\log N)^{1/2}/(M\sqrt n)\) when \(N>1\) gives \(\E_\varepsilon\max_k\sum_i\varepsilon_ia_{ki}\le M\sqrt{2n\log N}\); when \(N=1\) the left side is zero. This is Massart's finite-class bound. Hence
\[
\widehat{\mathfrak R}_n(\mathcal L_\phi)\le r+M\sqrt{\frac{2\log N}{n}}.
\]
Choose \(r=2M/\sqrt n=2M_B/(\phi\sqrt n)\). By Proposition~\ref{web-prop:cover_window_loss}, \(\log N\le PW\log(1+2R_\Theta M_BL_\Theta/(\phi^2r))=PW\log(1+L_\Theta R_\Theta\sqrt n/\phi)\), which proves the complexity bound.

For the rate, apply Theorem~\ref{web-thm:general}(b) with the hard loss, \(\lambda_n=\varepsilon_{\mathrm{opt}}=0\), and \(\phi=\phi_n\), and insert the complexity bound:
\[
U(f^\star_U)-U(\widehat f)\le\frac{M_B}{\phi_n\sqrt n}\Bigl\{8+4\sqrt{2PW\log\Bigl(1+\frac{L_\Theta R_\Theta\sqrt n}{\phi_n}\Bigr)}+6\sqrt{\frac{\log(3/\delta)}{2}}\Bigr\}+\frac{2C_B\phi_n}{3}.
\]
With \(\phi_n=\{M_B/(C_B\sqrt n)\}^{1/2}\), we have \(M_B/(\phi_n\sqrt n)=C_B\phi_n=\sqrt{M_BC_B}\,n^{-1/4}\) and \(\sqrt n/\phi_n=n^{3/4}(C_B/M_B)^{1/2}\). Since \(8+2/3=26/3\), the stated bound follows. The comparator maximizes \(U\) over \(\mathcal F_{\phi_n}^{\mathrm{int}}\), which changes with \(n\).
\end{proof}

For sharper entropy bounds, a raw-output metric is convenient. Define the sample-dependent metric
\[
\|f-\tilde f\|_{\beta,n}^2=\frac1n\sum_{i=1}^n\sum_{j,t}\frac{\beta_{jt}}{M_B}\{f_j(H_{ijt})-\tilde f_j(H_{ijt})\}^2.
\]

\begin{lemma}[Raw-output metric and the loss class]
\label{web-lem:loss_metric_add}
Under Assumption~\ref{web-ass:weights}, for all \(f,\tilde f\in\Fint\),
\(\|g_f-g_{\tilde f}\|_{2,n}\le(M_B/\phi^2)\|f-\tilde f\|_{\beta,n}\). Consequently, \(N(r,\mathcal L_\phi,\|\cdot\|_{2,n})\le N(r\phi^2/M_B,\Fint,\|\cdot\|_{\beta,n})\) for covers with centers in the respective classes.
\end{lemma}

\begin{proof}
Write \(\xi_{ijt}=f_j(H_{ijt})-\tilde f_j(H_{ijt})\). As in Lemma~\ref{web-lem:param_lipschitz}, \(|g_f(O_i)-g_{\tilde f}(O_i)|\le\phi^{-2}\sum_{j,t}\beta_{jt}|\xi_{ijt}|\). By the Cauchy--Schwarz inequality, \(\bigl(\sum_{j,t}\beta_{jt}|\xi_{ijt}|\bigr)^2\le M_B\sum_{j,t}\beta_{jt}\xi_{ijt}^2\). Average over \(i\).
\end{proof}

For the DWL weights, \(\beta_{jt}/M_B=1/(WT_j)\), and the lemma reads
\[
\|g_f-g_{\tilde f}\|_{2,n}\le\frac{B_0\sqrt W}{\phi^2}\Bigl\{\frac1n\sum_i\sum_j\frac1{T_j}\sum_t\xi_{ijt}^2\Bigr\}^{1/2}.
\]

\begin{remark}[Other entropy bounds]
\label{web-rem:neural_specialization}
The compact-parameter bound is conservative. Under a spectrally normalized network structure for each head \(f_j\), Lemma~\ref{web-lem:loss_metric_add} transfers a cover of the raw network outputs to the loss class. Weighted empirical covering results, such as Theorem~3.3 of \citet{bartlett2017spectrally}, combined with a chaining bound such as Dudley's entropy integral \citep[Theorem~6.25]{zhang2023lt}, may then give a sharper bound under the corresponding network and input conditions.
\end{remark}

\subsection{Proof of Proposition~\ref{web-prop:rate}}
\label{web-app:variance_rate}

\begin{proof}
Write \(b=M_B/\phi\) and \(L=L_{n,\phi}(\delta)\).

\emph{Step 1: envelope and mean.} Since \(0\le K_\phi\le1/\phi\) and \(0\le B_{jt}\le\beta_{jt}\), \(0\le k_f\le b\) for the whole record. By Lemma~\ref{web-lem:kernel_representation}, \(\E k_f=U_\phi(f)=\E\sum_{j,t}\int_0^uq_{jt}(a,H_{jt})K_\phi\{a-f_j(H_{jt})\}\,da\).

\emph{Step 2: a bound on \(q_{jt}\).} For almost every \(h\) under the law of \(H_{jt}\), \(\nu_h(D)=\E[B_{jt}\one\{A_{jt}\in D\}\mid H_{jt}=h]\) is a nonnegative measure on \([0,u]\) of mass at most \(\beta_{jt}\), and the specified version \(q_{jt}(\cdot,h)\) is its Lipschitz density with respect to Lebesgue measure. It is therefore nonnegative almost everywhere and, by continuity, everywhere on \([0,u]\), and \(\int_0^uq_{jt}(s,h)\,ds\le\beta_{jt}\). For every \(a\in[0,u]\),
\[
q_{jt}(a,h)=\frac1u\int_0^uq_{jt}(s,h)\,ds+\frac1u\int_0^u\{q_{jt}(a,h)-q_{jt}(s,h)\}\,ds
\le\frac{\beta_{jt}}u+\frac{C_{jt}}u\int_0^u|a-s|\,ds\le\frac{\beta_{jt}}u+\frac{C_{jt}u}2 ,
\]
because \(\int_0^u|a-s|\,ds=\{a^2+(u-a)^2\}/2\le u^2/2\). For an interior rule \(\int_0^uK_\phi\{a-f_j(h)\}\,da=1\), so \(U_\phi(f)\le\sum_{j,t}(\beta_{jt}/u+C_{jt}u/2)=\bar U\).

\emph{Step 3: second moment.} Because \(0\le k_f\le b\), \(k_f^2\le b\,k_f\), and therefore \(\operatorname{Var}\{k_f(O)\}\le\E k_f^2\le b\,U_\phi(f)\le v:=M_B\bar U/\phi\). This step treats the record as a whole: no covariance among its decisions is expanded or discarded, and no independence within a subject is used.

\emph{Step 4: one rule.} The variables \(k_f(O_1),\dots,k_f(O_n)\) are independent and identically distributed with values in \([0,b]\), so \(|k_f(O_i)-U_\phi(f)|\le b\), and Bernstein's inequality \citep{boucheron2013concentration} gives, for every \(t>0\),
\[
\Pr\bigl\{|\widehat U_\phi(f)-U_\phi(f)|\ge t\bigr\}\le2\exp\Bigl\{-\frac{nt^2}{2v+2bt/3}\Bigr\}.
\]
For \(\ell>0\) put \(\alpha=\sqrt{2v\ell/n}\), \(\beta=2b\ell/(3n)\), and \(t_0=\alpha+\beta\). Then \(nt_0^2-\ell(2v+2bt_0/3)=n\alpha\beta\ge0\), so the probability at \(t=t_0\) is at most \(2e^{-\ell}\).

\emph{Step 5: a net.} If \(L_\Theta=0\), the class \(\{k_{f_\theta}:\theta\in\Theta_\phi\}\) is a single function; take \(N=1\). Otherwise put \(\varrho=\phi/(L_\Theta n)\) and let \(\{\theta_1,\dots,\theta_N\}\subset\Theta_\phi\) be a maximal \(\varrho\)-separated subset of \(\Theta_\phi\), fixed before the sample is seen. By the volume comparison in the proof of Proposition~\ref{web-prop:cover_window_loss}, \(N\le(1+2R_\Theta/\varrho)^{PW}=(1+2R_\Theta L_\Theta n/\phi)^{PW}\). The kernel \(K_\phi\) is \(\phi^{-2}\)-Lipschitz, so for \(\|\theta-\theta_k\|_2\le\varrho\) and every record,
\[
|k_{f_\theta}(O)-k_{f_{\theta_k}}(O)|\le\sum_{j,t}\frac{B_{jt}}{\phi^2}|f_{\theta,j}(H_{jt})-f_{\theta_k,j}(H_{jt})|\le\frac{M_BL_\Theta\varrho}{\phi^2}=\frac{M_B}{n\phi}.
\]
The empirical averages and the expectations of the two functions therefore each differ by at most \(M_B/(n\phi)\).

\emph{Step 6: union.} Apply Step 4 to the \(N\) centers with \(\ell=\log(2N/\delta)\le L\). With probability at least \(1-\delta\), every center satisfies \(|\widehat U_\phi(f_{\theta_k})-U_\phi(f_{\theta_k})|\le\sqrt{2vL/n}+2bL/(3n)\). On this event, Step 5 gives
\[
\sup_{\theta\in\Theta_\phi}|\widehat U_\phi(f_\theta)-U_\phi(f_\theta)|\le\sqrt{\frac{2vL}{n}}+\frac{2bL}{3n}+\frac{2M_B}{n\phi}=E_{n,\phi}(\delta),
\]
which is part (a).

\emph{Part (b).} By Theorem~\ref{web-thm:general}(a) at \(f^\star_U\) and \(\widehat f\), \(U(f^\star_U)-U(\widehat f)\le U_\phi(f^\star_U)-U_\phi(\widehat f)+2C_B\phi/3\). Because \(\ell_\phi/\phi=1/\phi-K_\phi\), \(\widehat R^U_n(f)=\widehat C-\widehat U_\phi(f)\) with \(\widehat C=n^{-1}\sum_i\sum_{j,t}B_{ijt}/\phi\) free of \(f\), so
\begin{align*}
U_\phi(f^\star_U)-U_\phi(\widehat f)
&=\{U_\phi-\widehat U_\phi\}(f^\star_U)+\{\widehat U_\phi-U_\phi\}(\widehat f)+\widehat R^U_n(\widehat f)-\widehat R^U_n(f^\star_U)\\
&\le2\sup_{f\in\Fint}|\widehat U_\phi(f)-U_\phi(f)|+\widehat R^U_n(\widehat f)-\widehat R^U_n(f^\star_U).
\end{align*}
The random constant \(\widehat C\) cancels exactly, so its deviation does not enter. Step~3 of the proof of Theorem~\ref{web-thm:general}(b) bounds the last difference by \(M_BD_\phi(u)+\lambda_nJ_{\max}+\varepsilon_{\mathrm{opt}}\), and by \(\lambda_nJ_{\max}+\varepsilon_{\mathrm{opt}}\) for the hard loss. On the event of part (a) this is \eqref{web-eq:variance_excess}.

\emph{Part (c).} With \(\phi_n^3=M_B\bar U\log n/(C_B^2n)\),
\[
\frac{M_B\bar U}{n\phi_n}=\frac{(M_B\bar UC_B)^{2/3}}{n^{2/3}(\log n)^{1/3}},
\qquad
2\sqrt{\frac{2M_B\bar UL_n}{n\phi_n}}=2\sqrt{\frac{2L_n}{\log n}}\,(M_B\bar UC_B)^{1/3}\Bigl(\frac{\log n}{n}\Bigr)^{1/3},
\]
and \(2C_B\phi_n/3=(2/3)(M_B\bar UC_B)^{1/3}(\log n/n)^{1/3}\). The two remaining terms of \(2E_{n,\phi_n}(\delta)\) are \((4L_n/3+4)M_B/(n\phi_n)\). For fixed constants \(\phi_n\) is of order \((\log n/n)^{1/3}\), so \(\log(1+2R_\Theta L_\Theta n/\phi_n)=O(\log n)\), \(L_n=O(\log n)\), and \(M_BL_n/(n\phi_n)=O\{(\log n)^{2/3}n^{-2/3}\}\). The comparator maximizes \(U\) over \(\mathcal F_{\phi_n}^{\mathrm{int}}\), which changes with \(n\).
\end{proof}

\begin{remark}[Second-order smoothness and second moments]
\label{web-rem:second_order}
Suppose that, for every \(h\), \(q_{jt}(\cdot,h)\) is differentiable on \([0,u]\) with a \(C^{(2)}_{jt}\)-Lipschitz derivative \(q'_{jt}(\cdot,h)\), and write \(C^{(2)}_B=\sum_{j,t}C^{(2)}_{jt}\). For an interior point \(m\in[\phi,u-\phi]\), the symmetry of \(K_\phi\) gives \(\int zK_\phi(z)\,dz=0\), so
\begin{align*}
\Bigl|\int_0^uq_{jt}(a,h)K_\phi(a-m)\,da-q_{jt}(m,h)\Bigr|
&=\Bigl|\int_{-\phi}^{\phi}\{q_{jt}(m+z,h)-q_{jt}(m,h)-q'_{jt}(m,h)z\}K_\phi(z)\,dz\Bigr|\\
&\le\frac{C^{(2)}_{jt}}2\int_{-\phi}^{\phi}z^2K_\phi(z)\,dz=\frac{C^{(2)}_{jt}\phi^2}{12}.
\end{align*}
Hence \(\sup_{f\in\Fint}|U_\phi(f)-U(f)|\le C^{(2)}_B\phi^2/12\), the term \(2C_B\phi/3\) of \eqref{web-eq:variance_excess} can be replaced by \(C^{(2)}_B\phi^2/6\), and for the exact, unpenalized hard-loss estimator, with fixed constants and a nonempty interior class, \(\phi_n\asymp(\log n/n)^{1/5}\) gives a class-relative regret of order \((\log n/n)^{2/5}\) in probability; the sigmoid-tail version requires separate control of its remaining terms. The simulation rewards of Section~\ref{sec:simulation} have a jump, so this refinement is not claimed for that design.

The second moment bounded in Step 3 admits an alternative upper bound. Since \((\sum_{j,t}x_{jt})^2\le T_{\mathrm{tot}}\sum_{j,t}x_{jt}^2\) and \(\int K_\phi(z)^2\,dz=2/(3\phi)\),
\[
\E k_f^2\le\frac{2T_{\mathrm{tot}}}{3\phi}\sum_{j,t}\operatorname*{ess\,sup}_{(a,h)}\bigl\{\pi_{jt}(a\mid h)\,\E[B_{jt}^2\mid A_{jt}=a,H_{jt}=h]\bigr\},
\]
with the essential supremum taken with respect to the product of Lebesgue measure and the law of \(H_{jt}\), and the smaller of this bound and \(v\) may be used in the proof. It involves the conditional second moments of the weights; the cross-products among the decisions of a subject are bounded without estimating any within-subject covariance.
\end{remark}

\section{Instances, shaping regularity, and common-policy optimality}
\label{web-app:instances}

Web Appendix~\ref{web-sub:inst-rows} derives the instances in Web Table~\ref{web-tab:general-instances} and proves Corollary~\ref{web-cor:dwl}, Web Appendix~\ref{web-sub:inst-smooth} gives primitive conditions for Assumption~\ref{web-ass:shape_smooth}, and Web Appendix~\ref{web-sub:inst-mdp} states and proves Theorem~\ref{web-thm:common_policy} on shaping in a discounted Markov decision process.

\subsection{The rows of Web Table~\ref{web-tab:general-instances} and Corollary~\ref{web-cor:dwl}}
\label{web-sub:inst-rows}

\begin{proof}[Proof of Corollary~\ref{web-cor:dwl}]
Take \(B_{jt}=R_j/(T_j\Pi_j)\). Under Assumption~\ref{web-ass:bounded}, \(0\le B_{jt}\le R_{\max}\pi_0^{-T_j}/T_j\le B_0/T_j=:\beta_{jt}\), because \(T_j\le T\) and \(\pi_0\le1\); hence \(M_B=\sum_j\sum_tB_0/T_j=WB_0\). The weights are fixed functions of the record. Since \(\pi_{jt}(A_{jt}\mid H_{jt})\) is a function of \((A_{jt},H_{jt})\),
\[
q_{jt}(a,h)=\pi_{jt}(a\mid h)\,\E\Bigl[\frac{R_j}{T_j\pi_{jt}(A_{jt}\mid H_{jt})\Pi_{j,-t}}\Bigm|A_{jt}=a,H_{jt}=h\Bigr]=\frac{\mu_{jt}(a,h)}{T_j},
\]
and we take the specified version of \(\mu_{jt}\) in Assumption~\ref{web-ass:smooth}. Then \(C_{jt}=C_\mu/T_j\), \(C_B=WC_\mu\), and \(U=V^{\mathrm{add}}\) by \eqref{web-eq:target_add_cont}. With these weights, \(U_\phi\), \(R^U_\phi\), and \(C^U_\phi\) are \eqref{web-eq:localized_value}, \eqref{web-eq:localized_risk}, and the constant in \eqref{web-eq:value_risk_identity}. Theorem~\ref{web-thm:general} and Proposition~\ref{web-prop:rate} apply.
\end{proof}

For the oracle shaped row, \(B_{jt}=r^{\mathrm{sh}}_{jt}/(T_j\pi_{jt})\le B_{\mathrm{sh},0}/T_j\) under Assumptions~\ref{web-ass:bounded} and \ref{web-ass:shape_smooth}, \(q_{jt}=m^{\mathrm{sh}}_{jt}/T_j\) by the same cancellation, \(M_B=WB_{\mathrm{sh},0}\), \(C_B=WC_{\mathrm{sh}}\), and \(U=V^{\mathrm{sh}}\).

For the unweighted window loss, \(B_{jt}=R_j/T_j\le R_{\max}/T_j\), so \(M_B=WR_{\max}\), and \(q_{jt}(a,h)=\pi_{jt}(a\mid h)\E[R_j\mid A_{jt}=a,H_{jt}=h]/T_j\). If \(\pi_{jt}(\cdot\mid h)\) is \(L_\pi\)-Lipschitz and bounded by \(\bar\pi\), and the specified conditional mean of \(R_j\) is \(C_R\)-Lipschitz in the dose, then \(q_{jt}\) is \((R_{\max}L_\pi+\bar\pi C_R)/T_j\)-Lipschitz. For the subject-level auxiliary loss, \(B_{jt}=r^{\mathrm{aux}}_{jt}/T_{\mathrm{tot}}\), \(M_B=\sum_{j,t}R_{\mathrm{aux}}/T_{\mathrm{tot}}=R_{\mathrm{aux}}\), and the same product rule applies. These are sufficient conditions. With density jumps, \(q_{jt}\) can jump as well; the kernel representation of Lemma~\ref{web-lem:kernel_representation} still identifies \(U_\phi\), but the uniform \(O(\phi)\) bound of part (a) need not hold.

\subsection{Primitive conditions for Assumption~\ref{web-ass:shape_smooth}}
\label{web-sub:inst-smooth}

Let \(S'_{jt}\) denote the next state used in the shaped reward: \(S'_{jt}=S_{j,t+1}\) for \(t<T_j\), and at a window end it follows the terminal convention of the criterion. Write \(r^{\mathrm{sh}}_{jt}=r^{\mathrm{aux}}_{jt}-\alpha_{\mathrm{sh}}\{\gamma\bar Q_{\mathrm{ref}}(S'_{jt})-Q_{\mathrm{ref}}(S_{jt},A_{jt})\}\).

\begin{assumption}[Auxiliary reward and reference-critic regularity]
\label{web-ass:aux_critic_reg}
There are positive constants \(R_{\mathrm{aux}}\), \(C_{\mathrm{aux}}\), \(Q_{\max}\), \(C_Q\), \(L_Q^{(s)}\), and \(L_\kappa\) such that:
\begin{enumerate}
\item[(i)] \(0\le r^{\mathrm{aux}}_{jt}\le R_{\mathrm{aux}}\) almost surely, and a specified version of \(m^{\mathrm{aux}}_{jt}(a,h)=\E[r^{\mathrm{aux}}_{jt}\mid A_{jt}=a,H_{jt}=h]\), defined for every dose, is \(C_{\mathrm{aux}}\)-Lipschitz in \(a\);
\item[(ii)] the state \(S_{jt}=s_{jt}(H_{jt})\) takes values in a separable metric space \((\mathcal S,d_{\mathcal S})\); \(\sup_{s,a}|Q_{\mathrm{ref}}(s,a)|\le Q_{\max}\); \(Q_{\mathrm{ref}}(s,\cdot)\) is \(C_Q\)-Lipschitz; and \(Q_{\mathrm{ref}}(\cdot,a)\) is \(L_Q^{(s)}\)-Lipschitz for each \(a\);
\item[(iii)] a specified version \(\kappa_{jt}(\cdot\mid h,a)\) of the conditional law of \(S'_{jt}\) given \((H_{jt},A_{jt})=(h,a)\), defined for every \(a\in[0,u]\) and with finite first moment, satisfies \(\mathcal W_1\{\kappa_{jt}(\cdot\mid h,a_1),\kappa_{jt}(\cdot\mid h,a_2)\}\le L_\kappa|a_1-a_2|\), where \(\mathcal W_1\) is the Wasserstein-\(1\) distance on \((\mathcal S,d_{\mathcal S})\);
\item[(iv)] the chosen \(\alpha_{\mathrm{sh}}>0\) gives \(r^{\mathrm{sh}}_{jt}\ge0\) almost surely.
\end{enumerate}
\end{assumption}

Condition (iv) does not follow from (i)--(iii).

\begin{lemma}[Bounded shaped reward]
\label{web-lem:shape_bound_aux}
Under Assumptions~\ref{web-ass:bounded} and \ref{web-ass:aux_critic_reg}, \(0\le r^{\mathrm{sh}}_{jt}\le R_{\mathrm{aux}}+\alpha_{\mathrm{sh}}(1+\gamma)Q_{\max}=:R_{\mathrm{sh}}\), and \(0\le r^{\mathrm{sh}}_{jt}/\pi_{jt}(A_{jt}\mid H_{jt})\le R_{\mathrm{sh}}/\pi_0=B_{\mathrm{sh},0}\) almost surely.
\end{lemma}

\begin{proof}
The lower bound is condition (iv). Since \(|\bar Q_{\mathrm{ref}}|\le Q_{\max}\) and \(|Q_{\mathrm{ref}}|\le Q_{\max}\), \(r^{\mathrm{sh}}_{jt}\le R_{\mathrm{aux}}+\alpha_{\mathrm{sh}}\gamma Q_{\max}+\alpha_{\mathrm{sh}}Q_{\max}\). Positivity gives the second claim.
\end{proof}

\begin{lemma}[Lipschitz next-state envelope]
\label{web-lem:next_value_lipschitz_add}
Under Assumption~\ref{web-ass:aux_critic_reg}, the map \(a\mapsto g_{jt}(a,h)=\int\bar Q_{\mathrm{ref}}(s')\,\kappa_{jt}(ds'\mid h,a)\) is \(L_Q^{(s)}L_\kappa\)-Lipschitz for every \(h\).
\end{lemma}

\begin{proof}
For each \(b\), \(s\mapsto Q_{\mathrm{ref}}(s,b)\) is \(L_Q^{(s)}\)-Lipschitz, so the pointwise maximum \(\bar Q_{\mathrm{ref}}\) is \(L_Q^{(s)}\)-Lipschitz. By the Kantorovich--Rubinstein duality,
\(|g_{jt}(a_1,h)-g_{jt}(a_2,h)|\le L_Q^{(s)}\mathcal W_1\{\kappa_{jt}(\cdot\mid h,a_1),\kappa_{jt}(\cdot\mid h,a_2)\}\le L_Q^{(s)}L_\kappa|a_1-a_2|\); see \citet{asadi2018lipschitz} for this type of argument.
\end{proof}

\begin{proposition}[Primitive conditions for oracle shaping]
\label{web-prop:shape_smooth_from_aux}
Under Assumptions~\ref{web-ass:bounded} and \ref{web-ass:aux_critic_reg}, Assumption~\ref{web-ass:shape_smooth} holds with \(R_{\mathrm{sh}}\) as in Lemma~\ref{web-lem:shape_bound_aux} and
\[
C_{\mathrm{sh}}=C_{\mathrm{aux}}+\alpha_{\mathrm{sh}}\bigl(\gamma L_Q^{(s)}L_\kappa+C_Q\bigr).
\]
\end{proposition}

\begin{proof}
Using the specified laws, \(m^{\mathrm{sh}}_{jt}(a,h)=m^{\mathrm{aux}}_{jt}(a,h)-\alpha_{\mathrm{sh}}\{\gamma g_{jt}(a,h)-Q_{\mathrm{ref}}(s_{jt}(h),a)\}\). Subtract this identity at \(a\) and \(b\), and apply the triangle inequality with Assumption~\ref{web-ass:aux_critic_reg}(i)--(ii) and Lemma~\ref{web-lem:next_value_lipschitz_add}. Boundedness is Lemma~\ref{web-lem:shape_bound_aux}.
\end{proof}

\subsection{Shaping in a discounted Markov decision process}
\label{web-sub:inst-mdp}

Consider a stationary MDP with state space \((\mathcal S,d_{\mathcal S})\), action set \([0,u]\), transition kernel \(\kappa(ds'\mid s,a)\), discount \(0\le\gamma<1\), and bounded measurable rewards \(r(s,a,s')\). For bounded measurable \(Q\) that are continuous in the action, so that the maxima below are attained and measurable, and for a stationary Markov policy \(\pi\), possibly randomized, define
\begin{align*}
(\mathcal T_rQ)(s,a)&=\E\Bigl[r(s,a,S')+\gamma\max_{b\in[0,u]}Q(S',b)\Bigm|s,a\Bigr],\\
(\mathcal T^\pi_rQ)(s,a)&=\E\Bigl[r(s,a,S')+\gamma\!\int Q(S',b)\,\pi(db\mid S')\Bigm|s,a\Bigr],
\end{align*}
The policy operator \(\mathcal T^\pi_r\) maps bounded measurable functions to bounded measurable functions, is monotone, and is a \(\gamma\)-contraction in the supremum norm. The action-value function \(Q^\pi_r\) is its unique bounded fixed point and depends on the reward only through \(\E[r(s,a,S')\mid s,a]\). We use \(\mathcal T_r\) only to state Bellman optimality equations for specified functions.

\begin{lemma}[Shaping with a primary critic]
\label{web-lem:bellman_shaping}
Suppose \(Q_{\mathrm{ref}}\) is bounded, continuous in the action, and satisfies \(Q_{\mathrm{ref}}=\mathcal T_{r^{\mathrm{prim}}}Q_{\mathrm{ref}}\) for a primary reward \(r^{\mathrm{prim}}\). Then, for every \((s,a)\),
\(\E[r^{\mathrm{sh}}(s,a,S')\mid s,a]=\E[r^{\mathrm{aux}}(s,a,S')+\alpha_{\mathrm{sh}}r^{\mathrm{prim}}(s,a,S')\mid s,a]\). Consequently, every stationary policy has the same action-value function under \(r^{\mathrm{sh}}\) and under \(r^{\mathrm{aux}}+\alpha_{\mathrm{sh}}r^{\mathrm{prim}}\), and the two rewards have the same optimal policies.
\end{lemma}

\begin{proof}
By the fixed-point equation, \(\E[\gamma\bar Q_{\mathrm{ref}}(S')\mid s,a]=Q_{\mathrm{ref}}(s,a)-\E[r^{\mathrm{prim}}(s,a,S')\mid s,a]\). Substituting this into the conditional mean of \eqref{web-eq:mdp_shaping} gives the first claim. The second follows because \(Q^\pi_r\) depends on \(r\) only through its conditional mean.
\end{proof}

\begin{assumption}[Common-policy alignment]
\label{web-ass:common}
The auxiliary reward has an optimal action-value function \(Q^\star_{\mathrm{aux}}=\mathcal T_{r^{\mathrm{aux}}}Q^\star_{\mathrm{aux}}\). The functions \(Q^\star_{\mathrm{aux}}\) and \(Q_{\mathrm{ref}}\) are bounded, measurable, and continuous in the action. There is a measurable deterministic policy \(\pi^\dagger\) such that, for every state \(s\),
\[
\pi^\dagger(s)\in\argmax_{a\in[0,u]}Q^\star_{\mathrm{aux}}(s,a)\cap\argmax_{a\in[0,u]}Q_{\mathrm{ref}}(s,a).
\]
\end{assumption}

\begin{theorem}[Common-policy alignment under shaping]
\label{web-thm:common_policy}
Suppose Assumption~\ref{web-ass:common} holds and the rewards are bounded. Then \(\widetilde Q=Q^\star_{\mathrm{aux}}+\alpha_{\mathrm{sh}}Q_{\mathrm{ref}}\) satisfies the Bellman optimality equation \(\widetilde Q=\mathcal T_{r^{\mathrm{sh}}}\widetilde Q\) for \(r^{\mathrm{sh}}\) in \eqref{web-eq:mdp_shaping}, \(\widetilde Q=Q^{\pi^\dagger}_{r^{\mathrm{sh}}}\), and \(Q^\pi_{r^{\mathrm{sh}}}\le\widetilde Q\) for every stationary Markov policy \(\pi\). Hence \(\pi^\dagger\) is optimal for \(r^{\mathrm{sh}}\) among stationary Markov policies.
\end{theorem}

\begin{proof}
\emph{Step 1: fixed point.} For every next state \(s'\), \(\pi^\dagger(s')\) maximizes both \(Q^\star_{\mathrm{aux}}(s',\cdot)\) and \(Q_{\mathrm{ref}}(s',\cdot)\), hence also their positive combination, and
\[
\max_b\widetilde Q(s',b)=\max_bQ^\star_{\mathrm{aux}}(s',b)+\alpha_{\mathrm{sh}}\bar Q_{\mathrm{ref}}(s')=\widetilde Q\{s',\pi^\dagger(s')\}.
\]
Therefore
\begin{align*}
(\mathcal T_{r^{\mathrm{sh}}}\widetilde Q)(s,a)
&=\E\Bigl[r^{\mathrm{aux}}-\alpha_{\mathrm{sh}}\gamma\bar Q_{\mathrm{ref}}(S')+\alpha_{\mathrm{sh}}Q_{\mathrm{ref}}(s,a)+\gamma\max_bQ^\star_{\mathrm{aux}}(S',b)+\alpha_{\mathrm{sh}}\gamma\bar Q_{\mathrm{ref}}(S')\Bigm|s,a\Bigr]\\
&=(\mathcal T_{r^{\mathrm{aux}}}Q^\star_{\mathrm{aux}})(s,a)+\alpha_{\mathrm{sh}}Q_{\mathrm{ref}}(s,a)=\widetilde Q(s,a).
\end{align*}
Here \(\widetilde Q\) is bounded, measurable, and continuous in the action, so the maximum is attained and measurable.

\emph{Step 2: value of \(\pi^\dagger\).} By Step 1, \((\mathcal T^{\pi^\dagger}_{r^{\mathrm{sh}}}\widetilde Q)(s,a)=\E[r^{\mathrm{sh}}+\gamma\widetilde Q\{S',\pi^\dagger(S')\}\mid s,a]=(\mathcal T_{r^{\mathrm{sh}}}\widetilde Q)(s,a)=\widetilde Q(s,a)\). Uniqueness of the fixed point of \(\mathcal T^{\pi^\dagger}_{r^{\mathrm{sh}}}\) gives \(Q^{\pi^\dagger}_{r^{\mathrm{sh}}}=\widetilde Q\).

\emph{Step 3: comparison.} For any stationary Markov \(\pi\), \(\int\widetilde Q(s',b)\,\pi(db\mid s')\le\max_b\widetilde Q(s',b)\), so \(\mathcal T^\pi_{r^{\mathrm{sh}}}\widetilde Q\le\mathcal T_{r^{\mathrm{sh}}}\widetilde Q=\widetilde Q\). By monotonicity and induction, \((\mathcal T^\pi_{r^{\mathrm{sh}}})^k\widetilde Q\le\widetilde Q\) for all \(k\). The left side converges uniformly to \(Q^\pi_{r^{\mathrm{sh}}}\), so \(Q^\pi_{r^{\mathrm{sh}}}\le\widetilde Q=Q^{\pi^\dagger}_{r^{\mathrm{sh}}}\). The state values satisfy \(\int Q^\pi_{r^{\mathrm{sh}}}(s,b)\pi(db\mid s)\le\max_b\widetilde Q(s,b)=\widetilde Q\{s,\pi^\dagger(s)\}\) for every initial state.
\end{proof}

The theorem concerns cumulative discounted returns in the MDP. It does not imply that the one-step value surfaces \(V^{\mathrm{sh}}\) and \(V^{\mathrm{add}}\) of Web Appendix~\ref{web-sec:theory} share maximizers.

\section{Critic perturbation, calibration, and transfer}
\label{web-app:transfer}

Web Appendix~\ref{web-app:critic_perturbation} proves Proposition~\ref{web-prop:critic_perturbation}. Web Appendix~\ref{web-sub:tr-sufficient} gives a sufficient condition for calibration and Web Appendix~\ref{web-app:calibration_example} an example. Web Appendices~\ref{web-app:primary_transfer}, \ref{web-sub:tr-slope}, \ref{web-sub:tr-perturbed}, \ref{web-sub:tr-slope-primary}, \ref{web-sub:tr-uniform} and~\ref{web-app:fixed_state} prove, in this order, Propositions~\ref{web-prop:primary_transfer} and~\ref{web-prop:slope_transfer}, Theorem~\ref{web-thm:perturbed_primary}, Corollaries~\ref{web-cor:slope_primary} and~\ref{web-cor:uniform}, and Proposition~\ref{web-prop:fixed_state}. Web Appendix~\ref{web-sub:tr-vanish} gives sufficient conditions under which every term of the variance form of the bound in Theorem~\ref{web-thm:perturbed_primary}, except the alignment term, vanishes.

\subsection{Proof of Proposition~\ref{web-prop:critic_perturbation}}
\label{web-app:critic_perturbation}

\begin{proof}
Write \(Q=Q_{\mathrm{ref}}\), \(\widehat Q^\Psi=\Psi\circ\widehat Q_w\), and \(e=\varepsilon_Q+\tau_\Psi\).

\emph{Step 1: transformed critic.} At every evaluated pair, since \(\Psi\) is \(1\)-Lipschitz,
\[
|\widehat Q^\Psi(s,a)-Q(s,a)|\le|\Psi\{\widehat Q_w(s,a)\}-\Psi\{Q(s,a)\}|+|\Psi\{Q(s,a)\}-Q(s,a)|\le e .
\]

\emph{Step 2: grid maximum.} The maximum over \(\mathcal G\) is \(1\)-Lipschitz in the supremum norm over \(\mathcal G\), so \(|\max_{b\in\mathcal G}\widehat Q^\Psi(s',b)-\max_{b\in\mathcal G}Q(s',b)|\le e\). The function \(Q(s',\cdot)\) is continuous on \([0,u]\); let \(a^\ast\) attain \(\bar Q_{\mathrm{ref}}(s')\) and pick \(b\in\mathcal G\) with \(|a^\ast-b|\le\delta_{\mathrm{grid}}\). Then \(0\le\bar Q_{\mathrm{ref}}(s')-\max_{b\in\mathcal G}Q(s',b)\le L_Q\delta_{\mathrm{grid}}\), and
\(|\max_{b\in\mathcal G}\widehat Q^\Psi(s',b)-\bar Q_{\mathrm{ref}}(s')|\le e+L_Q\delta_{\mathrm{grid}}\).

\emph{Step 3: reward before the floor.} Let \(\widehat x=r^{\mathrm{aux}}-\alpha_{\mathrm{sh}}\{\gamma\max_{b\in\mathcal G}\widehat Q^\Psi(s',b)-\widehat Q^\Psi(s,a)\}\) and \(x=r^{\mathrm{sh}}\). By Steps 1 and 2, \(|\widehat x-x|\le\alpha_{\mathrm{sh}}\{\gamma(e+L_Q\delta_{\mathrm{grid}})+e\}\).

\emph{Step 4: floor.} The map \(y\mapsto\max(y,\epsilon_{\mathrm{fl}})\) is \(1\)-Lipschitz, and for \(x\ge0\), \(0\le\max(x,\epsilon_{\mathrm{fl}})-x\le\epsilon_{\mathrm{fl}}\). Hence \(|\widehat r^{\mathrm{sh}}-r^{\mathrm{sh}}|\le|\widehat x-x|+\epsilon_{\mathrm{fl}}\le\Delta_{\mathrm{sh}}\), which is \eqref{web-eq:critic_reward_delta}.

\emph{Step 5: population mass.} Freeze \(\widehat Q_w\) as a fixed function, and let \(\widehat m^{\mathrm{sh}}_{jt}(a,h)\) be the conditional mean of the frozen fitted reward under the specified laws. Under the support condition, \(|\widehat m^{\mathrm{sh}}_{jt}(a,h)-m^{\mathrm{sh}}_{jt}(a,h)|\le\Delta_{\mathrm{sh}}\) for every relevant \((a,h)\). Evaluating at \(a=f_j(h)\), taking expectations, averaging over \(t\), and summing over \(j\) gives \(|\widehat V^{\mathrm{sh}}(f)-V^{\mathrm{sh}}(f)|\le\sum_jT_j^{-1}\sum_t\Delta_{\mathrm{sh}}=W\Delta_{\mathrm{sh}}\), which is \eqref{web-eq:critic_population_mass}. This step treats the fitted function as an argument of a population functional; it does not condition the observation law on the training data.

\emph{Step 6: empirical comparison.} For every sample and every \(f\), subtract the two empirical risks term by term:
\[
|\widehat R^L_{n,\widehat Q_w}(f)-\widehat R^L_{n,Q_{\mathrm{ref}}}(f)|
\le\frac1n\sum_{i,j}\frac1{T_j}\sum_t\frac{|\widehat r^{\mathrm{sh}}_{ijt}-r^{\mathrm{sh}}_{ijt}|}{\pi_{ijt}}L(|A_{ijt}-f_j(H_{ijt})|)
\le L_{\max}\bar\Delta_n .
\]
This uses only \(0\le L\le L_{\max}\) and holds for every realized sample and critic, so neither a bound on the critic nor independence between the critic and the sample is used. For two rules \(f\) and \(g\), the discrepancies differ by \(n^{-1}\sum_{i,j}T_j^{-1}\sum_t\pi_{ijt}^{-1}(\widehat r^{\mathrm{sh}}_{ijt}-r^{\mathrm{sh}}_{ijt})\{L(|A_{ijt}-f_j(H_{ijt})|)-L(|A_{ijt}-g_j(H_{ijt})|)\}\), and the two loss values lie in \([0,L_{\max}]\), so this difference is also at most \(L_{\max}\bar\Delta_n\) in absolute value. If \eqref{web-eq:critic_reward_delta} holds at the logged transitions, each summand of \(\bar\Delta_n\) is at most \(\Delta_{\mathrm{sh}}/(T_j\pi_{ijt})\), so \(\bar\Delta_n\le\Delta_{\mathrm{sh}}M_n\), and positivity gives \(M_n\le W/\pi_0\). The hard-loss envelope is \(1/\phi\), and by Lemma~\ref{web-lem:tail_discrepancy} the tail-loss envelope on \([0,u]\) is \(L^{\mathrm{tail}}(u)\).
\end{proof}

The argument of Step 6 applies to any fixed nonnegative factor \(\nu_{ijt}\) in place of \(1/(T_j\pi_{ijt})\), with \(\bar\Delta_n\) replaced by \(n^{-1}\sum_{i,j,t}\nu_{ijt}|\widehat r^{\mathrm{sh}}_{ijt}-r^{\mathrm{sh}}_{ijt}|\). For the factor \(\nu_{ijt}=1/T_i\) of the base DASH loss \eqref{web-eq:code_shape_loss}, with \(T_i\) the number of observed steps of subject \(i\), this is the mean absolute error of the shaped weights over a subject's decisions, averaged over subjects, also for records of unequal length; under \eqref{web-eq:critic_reward_delta} it is at most \(\Delta_{\mathrm{sh}}\), because \(n^{-1}\sum_iT_i^{-1}\sum_{j,t}1=1\). This bounds the sensitivity of the base DASH empirical risk to critic error. An excess-value statement additionally requires a fixed reference criterion with a known target, as under the hypotheses of Corollary~\ref{web-cor:uniform}, together with this control of the empirical error.

\subsection{A sufficient condition for calibration}
\label{web-sub:tr-sufficient}

\begin{proposition}[Local calibration implies Assumption~\ref{web-ass:primary_calibration}]
\label{web-prop:calibration_sufficient}
Suppose \eqref{web-eq:calibration_sufficient} holds for some \(c>0\) and integrable \(b_{jt}(H_{jt})\) and \(e_{jt}(H_{jt})\ge0\). Then \eqref{web-eq:primary_calibration} holds with \(b=\sum_jT_j^{-1}\sum_t\E\,b_{jt}(H_{jt})\) and \(\varepsilon_{\mathrm{align}}=\sum_jT_j^{-1}\sum_t\E\,e_{jt}(H_{jt})\).
\end{proposition}

\begin{proof}
For \(f\in\Fint\), \(f_j(h)\in[\phi,u-\phi]\), so \eqref{web-eq:calibration_sufficient} applies at \(a=f_j(h)\). By the definitions of \(V^{\mathrm{sh}}\) and \(V^{\mathrm{add}}\),
\[
V^{\mathrm{sh}}(f)-cV^{\mathrm{add}}(f)-b=\sum_j\frac1{T_j}\sum_t\E\bigl[m^{\mathrm{sh}}_{jt}\{f_j(H_{jt}),H_{jt}\}-c\mu_{jt}\{f_j(H_{jt}),H_{jt}\}-b_{jt}(H_{jt})\bigr].
\]
Each expectation is bounded in absolute value by \(\E\,e_{jt}(H_{jt})\), uniformly in \(f\).
\end{proof}

\subsection{An example of calibration}
\label{web-app:calibration_example}

The example concerns the oracle shaped reward \eqref{web-eq:mdp_shaping}. The transform \(\Psi\), the grid, and the floor of the implementation enter through \(\Delta_{\mathrm{sh}}\) in Proposition~\ref{web-prop:critic_perturbation}, not through calibration. Take specified versions, defined for every dose, of \(m^{\mathrm{aux}}_{jt}\) and of the conditional law \(\kappa_{jt}(\cdot\mid h,a)\) of \(S'_{jt}\), compute \(m^{\mathrm{sh}}_{jt}\) from them, and let
\[
v^Q_{jt}(a,h)=Q_{\mathrm{ref}}\{s_{jt}(h),a\}-\gamma\int\bar Q_{\mathrm{ref}}(s')\,\kappa_{jt}(ds'\mid h,a)
\]
be the conditional mean of the step reward implied by the reference critic. By \eqref{web-eq:mdp_shaping}, \(m^{\mathrm{sh}}_{jt}=m^{\mathrm{aux}}_{jt}+\alpha_{\mathrm{sh}}v^Q_{jt}\).

Suppose there are constants \(c_{\mathrm{aux}},c_Q\ge0\) with \(c=c_{\mathrm{aux}}+\alpha_{\mathrm{sh}}c_Q>0\) such that, for all \(j,t,h\) and \(\phi\le a\le u-\phi\),
\[
m^{\mathrm{aux}}_{jt}(a,h)=c_{\mathrm{aux}}\mu_{jt}(a,h)+b^{\mathrm{aux}}_{jt}(h)+d^{\mathrm{aux}}_{jt}(a,h),
\qquad
v^Q_{jt}(a,h)=c_Q\mu_{jt}(a,h)+b^Q_{jt}(h)+d^Q_{jt}(a,h),
\]
with \(|d^{\mathrm{aux}}_{jt}(a,h)|\le e^{\mathrm{aux}}_{jt}(h)\), \(|d^Q_{jt}(a,h)|\le e^Q_{jt}(h)\), and integrable \(b^{\mathrm{aux}}_{jt},b^Q_{jt},e^{\mathrm{aux}}_{jt},e^Q_{jt}\). Then \(m^{\mathrm{sh}}_{jt}-c\mu_{jt}-(b^{\mathrm{aux}}_{jt}+\alpha_{\mathrm{sh}}b^Q_{jt})=d^{\mathrm{aux}}_{jt}+\alpha_{\mathrm{sh}}d^Q_{jt}\), so \eqref{web-eq:calibration_sufficient} holds with \(b_{jt}=b^{\mathrm{aux}}_{jt}+\alpha_{\mathrm{sh}}b^Q_{jt}\) and \(e_{jt}=e^{\mathrm{aux}}_{jt}+\alpha_{\mathrm{sh}}e^Q_{jt}\). With \(\bar e_{\mathrm{aux}}=\sum_jT_j^{-1}\sum_t\E\,e^{\mathrm{aux}}_{jt}(H_{jt})\) and \(\bar e_Q=\sum_jT_j^{-1}\sum_t\E\,e^Q_{jt}(H_{jt})\), Proposition~\ref{web-prop:calibration_sufficient} gives Assumption~\ref{web-ass:primary_calibration} with \(\varepsilon_{\mathrm{align}}=\bar e_{\mathrm{aux}}+\alpha_{\mathrm{sh}}\bar e_Q\), and the calibration term of \eqref{web-eq:primary_transfer} becomes
\[
\frac{2\varepsilon_{\mathrm{align}}}{c}=\frac{2(\bar e_{\mathrm{aux}}+\alpha_{\mathrm{sh}}\bar e_Q)}{c_{\mathrm{aux}}+\alpha_{\mathrm{sh}}c_Q}.
\]
This is an upper bound built from the chosen decompositions, not the smallest calibration error.

If both dose responses are exactly affine in \(\mu_{jt}\) up to dose-free terms, \(\bar e_{\mathrm{aux}}=\bar e_Q=0\) and calibration is exact for every \(\alpha_{\mathrm{sh}}\). Otherwise the derivative of the bound in \(\alpha_{\mathrm{sh}}\) is \(2(\bar e_Qc_{\mathrm{aux}}-\bar e_{\mathrm{aux}}c_Q)/(c_{\mathrm{aux}}+\alpha_{\mathrm{sh}}c_Q)^2\), and when \(c_Q>0\) the bound tends to \(2\bar e_Q/c_Q\) as \(\alpha_{\mathrm{sh}}\) grows. When both slopes are positive, stronger shaping therefore lowers the bound exactly when \(\bar e_Q/c_Q<\bar e_{\mathrm{aux}}/c_{\mathrm{aux}}\), that is, when the critic's implied reward is better aligned with \(\mu_{jt}\), relative to its slope, than the auxiliary reward. For single-decision windows (\(T_j=1\)), suppose the window-end convention sets the next-state term of \eqref{web-eq:mdp_shaping} to zero and \(Q_{\mathrm{ref}}\) is the primary regression function, with versions chosen so that \(\mu_{j1}(a,h)=Q_{\mathrm{ref}}\{s_{j1}(h),a\}\) for every \(j\), every \(h\), and every \(a\in[\phi,u-\phi]\); this requires \(\E[R_j\mid A_{j1}=a,H_{j1}=h]\) to depend on \(h\) only through \(s_{j1}(h)\). Then \(v^Q_{j1}=\mu_{j1}\), so \(c_Q=1\), \(\bar e_Q=0\), and the bound is \(2\bar e_{\mathrm{aux}}/(c_{\mathrm{aux}}+\alpha_{\mathrm{sh}})\). For \(T_j>1\), \(\mu_{jt}\) contains the window reward and the inverse propensities of the other steps. \(\bar e_Q\) then measures the alignment of the chosen reference critic, which may depend on the step-reward decomposition used to define it; the error of the fitted critic enters separately through \(\varepsilon_Q\). The other terms of Theorem~\ref{web-thm:perturbed_primary} also depend on \(\alpha_{\mathrm{sh}}\), through \(B_{\mathrm{sh},0}\), \(C_{\mathrm{sh}}\), \(\Delta_{\mathrm{sh}}\), and the requirement \(r^{\mathrm{sh}}_{jt}\ge0\) of Assumption~\ref{web-ass:shape_smooth}, so the example does not by itself favor a large \(\alpha_{\mathrm{sh}}\).

\paragraph{A critic fitted to the auxiliary reward.}
Suppose that \(m^{\mathrm{aux}}_{jt}(a,h)\) and \(\kappa_{jt}(\cdot\mid h,a)\) depend on \(h\) only through \(s=s_{jt}(h)\) and are the same functions \(\bar m^{\mathrm{aux}}(s,a)\) and \(\bar\kappa(\cdot\mid s,a)\) for every decision, the last decision of a window with its window-end convention included; the index \((j,t)\) may be part of the state. Let the reference critic solve the Bellman optimality equation of the auxiliary reward, \(Q_{\mathrm{ref}}(s,a)=\bar m^{\mathrm{aux}}(s,a)+\gamma\int\bar Q_{\mathrm{ref}}(s')\,\bar\kappa(ds'\mid s,a)\). Then \(v^Q_{jt}=m^{\mathrm{aux}}_{jt}\) and \(m^{\mathrm{sh}}_{jt}=(1+\alpha_{\mathrm{sh}})m^{\mathrm{aux}}_{jt}\), so \(V^{\mathrm{sh}}\) is a multiple of the working value of the auxiliary reward. The decomposition above holds with \(c_Q=c_{\mathrm{aux}}\) and \(\bar e_Q=\bar e_{\mathrm{aux}}\), and when \(c_{\mathrm{aux}}>0\) the calibration term equals \(2\bar e_{\mathrm{aux}}/c_{\mathrm{aux}}\) for every \(\alpha_{\mathrm{sh}}\ge0\). The statement concerns the reference critic and the untransformed reward \eqref{web-eq:mdp_shaping}; it does not cover the transformed and floored weights \eqref{web-eq:shaped_aux_code} or a fitted critic.

\paragraph{Windows with several decisions.}
The single-decision case extends to windows of any common length. Suppose the hypotheses of Corollary~\ref{web-cor:uniform} and Assumption~\ref{web-ass:additive} hold. By Corollary~\ref{web-cor:uniform}(a) and Proposition~\ref{web-prop:fixed_state}(a),
\[
u^{1-T_0}\mu_{jt}(a,h)=\sum_{v<t}\rho_{jv}(h_v,a_v)+\rho_{jt}(h,a)+\mathcal C_{jt}(a,h).
\]
Let \(G_{jt}(a,h)=v^Q_{jt}(a,h)-\rho_{jt}(h,a)-\mathcal C_{jt}(a,h)\), so that \(v^Q_{jt}-u^{1-T_0}\mu_{jt}\) equals \(G_{jt}\) minus a term that does not depend on the dose. Assume that the supremum and the infimum of \(G_{jt}(\cdot,h)\) over \([\phi,u-\phi]\) are measurable in \(h\) and integrable. Taking \(b^Q_{jt}(h)\) as their midpoint minus \(\sum_{v<t}\rho_{jv}(h_v,a_v)\) gives the decomposition of \(v^Q_{jt}\) used above with
\[
c_Q=u^{1-T_0},\qquad
e^Q_{jt}(h)=\frac12\operatorname*{osc}_{a\in[\phi,u-\phi]}G_{jt}(a,h),\qquad
\bar e_Q=\frac12\sum_{j}\frac1{T_0}\sum_t\E\Bigl[\operatorname*{osc}_{a\in[\phi,u-\phi]}G_{jt}(a,H_{jt})\Bigr],
\]
where \(\operatorname{osc}\) denotes the supremum minus the infimum; this is the smallest \(\bar e_Q\) in a decomposition of this form, with a uniform error at each history, for the fixed slope \(c_Q\). It is not a minimum of the calibration error over the policy class. In particular \(\bar e_Q=0\) whenever no \(G_{jt}\) depends on the dose, and the calibration term is then \(2\bar e_{\mathrm{aux}}/(c_{\mathrm{aux}}+\alpha_{\mathrm{sh}}u^{1-T_0})\) for every common window length \(T_0\ge1\). For unequal window lengths the natural critic slope is \(u^{1-T_j}\), which can vary across windows. If the resulting shaped means satisfy the slope, approximation-error, and maximizer conditions of Proposition~\ref{web-prop:slope_transfer}, that proposition gives the corresponding transfer bound.

The following construction gives \(\bar e_Q=0\). Let the critic state \(S_{jt}=s_{jt}(H_{jt})\) evolve within a window by a Markov kernel \(P(ds'\mid s)\) that does not depend on the dose: given the complete history and the current dose, the next state has law \(P(\cdot\mid S_{jt})\). Let \(\rho_{jt}(h,a)=\rho\{s_{jt}(h),a\}\) with \(\rho\) bounded, measurable, and continuous in the dose, and put \(\rho^\star(s)=\max_a\rho(s,a)\). The map \(w\mapsto\rho^\star+\gamma Pw\) is a \(\gamma\)-contraction on bounded measurable functions; let \(w\) be its fixed point and \(Q_{\mathrm{ref}}(s,a)=\rho(s,a)+\gamma(Pw)(s)\), so that \(\bar Q_{\mathrm{ref}}=w\) and \(Q_{\mathrm{ref}}\) satisfies the Bellman optimality equation for the step reward \(\rho\). Because the later states do not depend on the dose and the later doses are uniform, \(\mathcal C_{jt}\) does not depend on the dose. Before the window end, \(v^Q_{jt}(a,h)=Q_{\mathrm{ref}}(s,a)-\gamma(Pw)(s)=\rho(s,a)\). At the window end, under the convention that repeats the last state and applies no terminal mask, \(v^Q_{jT_0}(a,h)=Q_{\mathrm{ref}}(s,a)-\gamma w(s)=\rho(s,a)+\gamma\{(Pw)(s)-w(s)\}\). In both cases \(G_{jt}\) is free of the dose, so \(\bar e_Q=0\). The step means and the kernel may also depend on \((j,t)\) when this index is part of the reference state; the implemented critic has no such index, so the construction shows that an aligned reference critic exists, not that the fitted critic has this form. With a dose-dependent transition kernel \(P_a\) that matches the reference Bellman equation, \(Q_{\mathrm{ref}}(s,a)=\rho(s,a)+\gamma(P_aw)(s)\), one has \(G_{jt}=-\mathcal C_{jt}\) at the steps before the window end, and under the repeated-state convention the residual at the window end is \(\gamma\{(P_aw)(s)-w(s)\}\). The oscillations of both residuals enter \(\bar e_Q\), which may be positive or zero. As in the single-decision case, the misalignment \(\bar e_{\mathrm{aux}}\) of the auxiliary reward remains, and the error of the fitted critic enters separately through \(\bar\Delta_n\).

\subsection{Proof of Proposition~\ref{web-prop:primary_transfer}}
\label{web-app:primary_transfer}

\begin{proof}
Fix any \(f\in\Fint\). Applying \eqref{web-eq:primary_calibration} at \(f\) and at \(\widehat f\),
\[
c\{V^{\mathrm{add}}(f)-V^{\mathrm{add}}(\widehat f)\}
\le V^{\mathrm{sh}}(f)-V^{\mathrm{sh}}(\widehat f)+2\varepsilon_{\mathrm{align}}
\le\sup_{\Fint}V^{\mathrm{sh}}-V^{\mathrm{sh}}(\widehat f)+2\varepsilon_{\mathrm{align}}.
\]
Take the supremum over \(f\) and divide by \(c>0\); no maximizer is needed. Calibration is uniform over \(\Fint\), so the argument holds pathwise for a data-dependent \(\widehat f\). Under the conditions for \eqref{web-eq:critic_population_mass}, \(\sup_{f\in\Fint}|\widehat V^{\mathrm{sh}}(f)-cV^{\mathrm{add}}(f)-b|\le\varepsilon_{\mathrm{align}}+W\Delta_{\mathrm{sh}}\), and the same argument adds \(2W\Delta_{\mathrm{sh}}\).
\end{proof}

\subsection{Proof of Proposition~\ref{web-prop:slope_transfer}}
\label{web-sub:tr-slope}

\begin{proof}
Fix \((j,t)\) and a history \(h\) at which \eqref{web-eq:slope_calibration} and the maximizing property of \(f^\circ\) hold, and write \(a^\circ=f^\circ_j(h)\), \(\widehat a=\widehat f_j(h)\in[\phi,u-\phi]\), and \(\Delta\mu=\mu_{jt}(a^\circ,h)-\mu_{jt}(\widehat a,h)\ge0\). By \eqref{web-eq:slope_calibration},
\[
c_{jt}(h)\Delta\mu=m^{\mathrm{sh}}_{jt}(a^\circ,h)-m^{\mathrm{sh}}_{jt}(\widehat a,h)-d_{jt}(a^\circ,h)+d_{jt}(\widehat a,h)
\le m^{\mathrm{sh}}_{jt}(a^\circ,h)-m^{\mathrm{sh}}_{jt}(\widehat a,h)+2e_{jt}(h).
\]
Because \(\Delta\mu\ge0\) and \(c_{jt}(h)\ge c_{\min}\), the left side is at least \(c_{\min}\Delta\mu\). The sign of \(\Delta\mu\) is used here; the shaped difference on the right, which may be negative, is never divided by a slope. Put \(h=H_{jt}\). Both sides of \(c_{\min}\Delta\mu\le m^{\mathrm{sh}}_{jt}(a^\circ,h)-m^{\mathrm{sh}}_{jt}(\widehat a,h)+2e_{jt}(h)\) are integrable at \(h=H_{jt}\), since the specified versions are bounded and \(e_{jt}(H_{jt})\) is integrable; no integrability of the intercepts is needed. For a data-dependent \(\widehat f\) the argument applies to each realization of the rule. Taking expectations, averaging over \(t\), and summing over \(j\),
\[
c_{\min}\{V^{\mathrm{add}}(f^\circ)-V^{\mathrm{add}}(\widehat f)\}\le V^{\mathrm{sh}}(f^\circ)-V^{\mathrm{sh}}(\widehat f)+2\varepsilon_{\mathrm{sl}} .
\]
Write \(V^{\mathrm{sh}}(f^\circ)-V^{\mathrm{sh}}(\widehat f)=\{V^{\mathrm{sh}}(f^\circ)-\sup_{\Fint}V^{\mathrm{sh}}\}+\{\sup_{\Fint}V^{\mathrm{sh}}-V^{\mathrm{sh}}(\widehat f)\}\) and bound the first bracket by its positive part to obtain \eqref{web-eq:slope_transfer}. Finally, for any measurable rule \(f\) with values in \([\phi,u-\phi]\), \(\mu_{jt}\{f_j(h),h\}\le\mu_{jt}\{f^\circ_j(h),h\}\) for almost every \(h\), so \(V^{\mathrm{add}}(f)\le V^{\mathrm{add}}(f^\circ)\).
\end{proof}

\subsection{Proof of Theorem~\ref{web-thm:perturbed_primary}}
\label{web-sub:tr-perturbed}

\begin{proof}
Use the oracle shaped weights \(B_{jt}=r^{\mathrm{sh}}_{jt}/(T_j\pi_{jt})\), for which Assumption~\ref{web-ass:weights} holds with \(M_B=WB_{\mathrm{sh},0}\) and \(C_B=WC_{\mathrm{sh}}\) (Web Appendix~\ref{web-app:instances}). Let \(\widehat R\) and \(\widehat S\) be the oracle empirical hard and tail risks, and \(f^\star_{\mathrm{sh}}=f_{\theta^\star}\).

\emph{Surrogate.} By the second claim of Corollary~\ref{web-cor:tail_risk_discrepancy}, the difference \(\widehat R-\widehat S\) changes by at most \(d_{\mathrm{tail}}:=WB_{\mathrm{sh},0}D_\phi(u)\) between any two rules.

\emph{Critic.} By Proposition~\ref{web-prop:critic_perturbation} with \(L=L^{\mathrm{tail}}\), for every sample the difference \(\widehat R^{\mathrm{tail}}_{n,\widehat Q_w}-\widehat S\) changes by at most \(d_Q:=L^{\mathrm{tail}}(u)\bar\Delta_n\) between any two rules.

\emph{Empirical optimality.} Approximate penalized optimality and \(0\le J\le J_{\max}\) give
\(\widehat R^{\mathrm{tail}}_{n,\widehat Q_w}(\widehat f)\le\widehat R^{\mathrm{tail}}_{n,\widehat Q_w}(f^\star_{\mathrm{sh}})+\lambda_nJ_{\max}+\varepsilon_{\mathrm{opt}}\). Moving from the fitted tail risk to \(\widehat S\) and then to \(\widehat R\), and using the two bounds above for the pair \((\widehat f,f^\star_{\mathrm{sh}})\),
\[
\widehat R(\widehat f)-\widehat R(f^\star_{\mathrm{sh}})\le d_{\mathrm{tail}}+d_Q+\lambda_nJ_{\max}+\varepsilon_{\mathrm{opt}}.
\]

\emph{Shaped excess value.} Steps 1, 2, and 4 of the proof of Theorem~\ref{web-thm:general}(b), applied to the oracle weights on the event of Lemma~\ref{web-lem:dev}, give
\[
V^{\mathrm{sh}}(f^\star_{\mathrm{sh}})-V^{\mathrm{sh}}(\widehat f)\le\mathcal B^{\mathrm{sh}}_{n,\phi}(\delta)+d_{\mathrm{tail}}+d_Q+\lambda_nJ_{\max}+\varepsilon_{\mathrm{opt}}.
\]
This event concerns the fixed oracle loss class only; the fitted critic enters through the deterministic comparison above, so it may depend on the same sample. Alternatively, on the event of Proposition~\ref{web-prop:rate}(a) for the oracle weights, the argument of Proposition~\ref{web-prop:rate}(b) with the empirical-optimality bound above gives the same inequality with \(\mathcal B^{\mathrm{sh}}_{n,\phi}(\delta)\) replaced by \(2E^{\mathrm{sh}}_{n,\phi}(\delta)+2C_{\mathrm{sh}}W\phi/3\).

\emph{Transfer.} The maximizer \(f^\star_{\mathrm{sh}}\) exists because \(\theta\mapsto V^{\mathrm{sh}}(f_\theta)\) is continuous on the compact set \(\Theta_\phi\) (proof of Theorem~\ref{web-thm:general}(b)), so the left side above is \(\sup_{\Fint}V^{\mathrm{sh}}-V^{\mathrm{sh}}(\widehat f)\). Proposition~\ref{web-prop:primary_transfer} converts it into \eqref{web-eq:perturbed_primary_bound}, which therefore holds on the event of Lemma~\ref{web-lem:dev} for every fitted critic. If \eqref{web-eq:critic_reward_delta} holds at the logged transitions, \(\bar\Delta_n\le\Delta_{\mathrm{sh}}M_n\) by Proposition~\ref{web-prop:critic_perturbation}; if it fails with probability at most \(\delta_Q\), the union bound gives probability at least \(1-\delta-\delta_Q\) for the bound with \(\Delta_{\mathrm{sh}}M_n\).
\end{proof}

\subsection{Proof of Corollary~\ref{web-cor:slope_primary}}
\label{web-sub:tr-slope-primary}

\begin{proof}
The steps of the proof of Theorem~\ref{web-thm:perturbed_primary} that precede the transfer step do not use calibration. On the event of Lemma~\ref{web-lem:dev} they give
\[
\sup_{\Fint}V^{\mathrm{sh}}-V^{\mathrm{sh}}(\widehat f)\le\mathcal B^{\mathrm{sh}}_{n,\phi}(\delta)+WB_{\mathrm{sh},0}D_\phi(u)+L^{\mathrm{tail}}(u)\bar\Delta_n+\lambda_nJ_{\max}+\varepsilon_{\mathrm{opt}},
\]
and on the event of Proposition~\ref{web-prop:rate}(a) the same bound with the variance form of \(\mathcal B^{\mathrm{sh}}_{n,\phi}(\delta)\). Insert this into \eqref{web-eq:slope_transfer}.
\end{proof}

\subsection{Proof of Corollary~\ref{web-cor:uniform}}
\label{web-sub:tr-uniform}

\begin{proof}
(a) Each \(\pi_{jv}\equiv1/u\), so \(\Pi_j=u^{-T_0}\) and \(\Pi_{j,-t}=u^{-(T_0-1)}\) are constants, and \eqref{web-eq:mujt} gives \(\mu_{jt}=u^{T_0-1}m^R_{jt}\) for versions computed from the same conditional laws. Substituting into \eqref{web-eq:target_add_cont} with \(T_j=T_0\) gives \(V^{\mathrm{add}}=u^{T_0-1}V^R\). The positivity condition of Proposition~\ref{web-prop:uniform_char} holds with \(\pi_0=\min(1,1/u)\); impose its specified-version and support conditions. Under the observed law every dose of the window is uniform on \([0,u]\) given the past, so the law defining \(\E_{j,t,f}\) replaces only the dose distribution at step \(t\). Under that law \(H_{jt}\) has its observed distribution, and given \((H_{jt},A_{jt})\) the later doses and recorded variables follow the observed conditional laws; hence \(\E_{j,t,f}[R_j]=\E[m^R_{jt}\{f_j(H_{jt}),H_{jt}\}]\).

(b) The identity for the weights follows from \(\Pi_j=u^{-T_0}\). For \(B_{jt}=R_j/T_0\), \(0\le B_{jt}\le R_{\max}/T_0\), so \(M_B=WR_{\max}\); \(q_{jt}(a,h)=u^{-1}m^R_{jt}(a,h)/T_0\) is \(C_R/(uT_0)\)-Lipschitz, so \(C_B=WC_R/u\); and \(U=u^{-1}V^R=u^{-T_0}V^{\mathrm{add}}\). The loss \eqref{web-eq:code_window_loss} is \(\widehat R^{U,\mathrm{tail}}_n(f_\theta)+\lambda_nJ(\theta)\) for these weights. In terms of the propensity-weighted empirical risk \(\widehat R^{\mathrm{tail}}_{n,\Pi}\), with weights \(R_j/(T_0\Pi_j)\), the same loss is \(u^{-T_0}\{\widehat R^{\mathrm{tail}}_{n,\Pi}(f_\theta)+u^{T_0}\lambda_nJ(\theta)\}\), so the two penalized problems coincide after the penalty coefficient is multiplied by \(u^{T_0}\). For \(B_{jt}=r^{\mathrm{aux}}_{jt}/(WT_0)\), the bounds \(0\le B_{jt}\le R_{\mathrm{aux}}/(WT_0)\) over the \(WT_0\) decisions give \(M_B=R_{\mathrm{aux}}\); \(q_{jt}=m^{\mathrm{aux}}_{jt}/(uWT_0)\), so \(C_B=C_{\mathrm{aux}}/u\) and \(U\) is as stated.

(c) For a nondecreasing \(\Psi\) and a finite grid, \(\Psi\{\max_{a\in\mathcal G}\widehat Q_w(s',a)\}=\max_{a\in\mathcal G}\widehat Q^\Psi(s',a)\). With the stated common inputs and conventions, the weights \eqref{web-eq:shaped_aux_code} are therefore the fitted shaped rewards \eqref{web-eq:perturbed_shaped_reward}. With \(T_i=WT_0\) and \(\pi_{ijt}=1/u\),
\[
\frac{\widehat r^{\mathrm{sh}}_{ijt}}{T_i}=\frac1{uW}\,\frac{\widehat r^{\mathrm{sh}}_{ijt}}{T_0\pi_{ijt}},
\]
so \eqref{web-eq:code_shape_loss} equals \(\lambda_nJ(\theta)+(uW)^{-1}\widehat R^{\mathrm{tail}}_{n,\widehat Q_w}(f_\theta)\). A parameter in \(\Theta_\phi\) that minimizes it to within \(\varepsilon_{\mathrm{opt}}\) minimizes \(\widehat R^{\mathrm{tail}}_{n,\widehat Q_w}(f_\theta)+uW\lambda_nJ(\theta)\) to within \(uW\varepsilon_{\mathrm{opt}}\). Assumption~\ref{web-ass:bounded} holds with \(\pi_0=\min(1,1/u)\), and \eqref{web-eq:critic_mean_error} becomes
\[
\bar\Delta_n=\frac1n\sum_i\sum_j\frac1{T_0}\sum_tu\,|\widehat r^{\mathrm{sh}}_{ijt}-r^{\mathrm{sh}}_{ijt}|
=uW\,\frac1n\sum_i\frac1{T_i}\sum_{j,t}|\widehat r^{\mathrm{sh}}_{ijt}-r^{\mathrm{sh}}_{ijt}| .
\]
Theorem~\ref{web-thm:perturbed_primary} then applies with these replacements.
\end{proof}

\subsection{Proof of Proposition~\ref{web-prop:fixed_state}}
\label{web-app:fixed_state}

\begin{proof}
(a) Under the hypotheses of Corollary~\ref{web-cor:uniform}, every dose of the observed law is uniform on \([0,u]\) given the past, so \(m^R_{jt}(a,h)\) is the function \(g_t(a,h)\) in the proof of Proposition~\ref{web-prop:uniform_char}: the mean of \(R_j\) when \((H_{jt},A_{jt})=(h,a)\) and the later doses of the window are uniform. By the tower property and Assumption~\ref{web-ass:additive}, this mean equals \(\E[\sum_{v=1}^{T_0}\rho_{jv}(H_{jv},A_{jv})\mid H_{jt}=h,A_{jt}=a]\) under that law. For \(v<t\) the pair \((H_{jv},A_{jv})\) is contained in \(h\) by the nesting of the histories, the term \(v=t\) is \(\rho_{jt}(h,a)\), and the terms \(v>t\) sum to \(\mathcal C_{jt}(a,h)\). The step terms are bounded, so all expectations are finite.

(b) By definition, \(V^R(f)=T_0^{-1}\sum_{j,t}\E[m^R_{jt}\{f_j(H_{jt}),H_{jt}\}]\). Insert (a). The terms with \(v<t\) do not depend on the rule, so
\[
T_0\{V^R(f)-V^R(f')\}=F(f)-F(f')+\sum_{j,t}\E\bigl[\mathcal C_{jt}\{f_j(H_{jt}),H_{jt}\}-\mathcal C_{jt}\{f'_j(H_{jt}),H_{jt}\}\bigr].
\]
Interior rules take values in \([\phi,u-\phi]\), so each expectation in the last sum is at most \(\E\,\omega_{jt}(H_{jt})\) in absolute value, which gives the first claim. For any \(f\in\Fint\), \(F(f)-F(\widehat f)\le T_0\{V^R(f)-V^R(\widehat f)\}+\Lambda\le T_0\{\sup_{\Fint}V^R-V^R(\widehat f)\}+\Lambda\). Take the supremum over \(f\) and use \(V^{\mathrm{add}}=u^{T_0-1}V^R\) from Corollary~\ref{web-cor:uniform}(a).

(c) If \(\mathcal C_{jt}(a,h)=\mathcal C_{jt}(h)\), then \(\omega_{jt}=0\), and by (a), \(T_0V^R(f)=F(f)+b_0\) with
\[
b_0=\sum_{j,t}\E\Bigl[\sum_{v<t}\rho_{jv}(H_{jv},A_{jv})+\mathcal C_{jt}(H_{jt})\Bigr].
\]
Multiply by \(u^{T_0-1}/T_0\).

(d) Write \(f_j(H_{jt})=\tilde f_k(X^e_k)\) and \(\rho_{jt}(H_{jt},a)=\tilde\rho_k(X^e_k,a)\) for the decision \(k\) that corresponds to \((j,t)\). Under any dosing rule, including the uniform doses of the observed law, \(X^e_1\) has the common initial law and \(X^e_{k+1}\) has the conditional law \(P_k(\cdot\mid X^e_k)\) given the past; by induction on \(k\), the joint law of \((X^e_k)_k\) is the same under every rule. Given \((H_{jt},A_{jt})=(h,a)\) and uniform later doses, the later covariates of the window follow the kernels \(P_k\) started from the value of \(X^e_k\) contained in \(h\), and the later doses are independent uniform variables, so \(\mathcal C_{jt}(a,h)\) does not depend on \(a\). When \(f\) is followed at every decision, the full-record form of the additive mean stated in part (d) and the tower property give \(\E_f[R_j]=\sum_t\E_f[\tilde\rho_k\{X^e_k,\tilde f_k(X^e_k)\}]\). For each fixed rule \(f\), the integrand \(x\mapsto\tilde\rho_k\{x,\tilde f_k(x)\}\) is the same under the deployed and the observed laws, and so is the marginal law of \(X^e_k\); the two expectations therefore agree, and the second is the corresponding term of \(F(f)\).
\end{proof}

\subsection{When the terms vanish}
\label{web-sub:tr-vanish}

The following conditions make every term of \eqref{web-eq:perturbed_primary_bound}, taken in its variance form, except \(2\varepsilon_{\mathrm{align}}/c\) vanish. They are sufficient conditions, not properties of the implementation.

\begin{corollary}[Vanishing terms]
\label{web-cor:vanishing}
Suppose the conditions of Theorem~\ref{web-thm:perturbed_primary} hold along a sequence \(\phi=\phi_n\), with the design \((W,T_j)\), the reference critic, \(\alpha_{\mathrm{sh}}\), \(\gamma\), \(\pi_0\), \(L_Q\), \(c\), \(\varepsilon_{\mathrm{align}}\), \(B_{\mathrm{sh},0}\), \(C_{\mathrm{sh}}\), \(L_\Theta\), \(R_\Theta\), and the dimension \(PW\) fixed. Suppose also that (i) \(\phi_n\to0\) and \(n\phi_n/\log n\to\infty\); (ii) \(\rho_{\mathrm{tail}}=0\) and \(\eta_n\phi_n\to\infty\), or more generally \(D_{\phi_n}(u)\to0\); (iii) \(\lambda_nJ_{\max,n}\to0\) and \(\varepsilon_{\mathrm{opt},n}\to0\); and (iv) \(\bar\Delta_n/\phi_n\to0\) in probability. Then
\[
\sup_{f\in\mathcal F^{\mathrm{int}}_{\phi_n}}V^{\mathrm{add}}(f)-V^{\mathrm{add}}(\widehat f_n)\le\frac{2\varepsilon_{\mathrm{align}}}{c}+o_p(1).
\]
Condition (iv) holds, in particular, when \(Q_{\mathrm{ref}}(s,\cdot)\) is \(L_Q\)-Lipschitz as in Proposition~\ref{web-prop:critic_perturbation}, \(\Psi\) is the identity, \(\delta_{\mathrm{grid},n}=o(\phi_n)\), \(\epsilon_{\mathrm{fl},n}=o(\phi_n)\), and there are constants \(\varepsilon_{Q,n}=o(\phi_n)\) such that \(\|\widehat Q_{w}-Q_{\mathrm{ref}}\|_\infty\le\varepsilon_{Q,n}\), over the evaluations entering the criteria, with probability \(1-\delta_{Q,n}\to1\).
\end{corollary}

\begin{proof}
Use the variance form of Theorem~\ref{web-thm:perturbed_primary} with \(\delta_n=n^{-2}\). By (i), \(\phi_n\ge1/n\) for all large \(n\), so \(L_{n,\phi_n}(\delta_n)\le\log(2n^2)+PW\log(1+2R_\Theta L_\Theta n^2)=O(\log n)\). With \(M_B=WB_{\mathrm{sh},0}\) and \(\bar U=WB_{\mathrm{sh},0}/u+WC_{\mathrm{sh}}u/2\) fixed, \(E^{\mathrm{sh}}_{n,\phi_n}(\delta_n)=O[\{\log n/(n\phi_n)\}^{1/2}+\log n/(n\phi_n)]\), which tends to zero by (i). The localization term \(2C_{\mathrm{sh}}W\phi_n/3\) vanishes because \(\phi_n\to0\). Condition (ii) removes the surrogate term. By Lemma~\ref{web-lem:tail_discrepancy},
\[
L^{\mathrm{tail}}(u)\bar\Delta_n\le\Bigl\{\frac1{\phi_n}+D_{\phi_n}(u)\Bigr\}\bar\Delta_n
=\{1+\phi_nD_{\phi_n}(u)\}\frac{\bar\Delta_n}{\phi_n},
\]
which tends to zero in probability by (ii) and (iv). Condition (iii) removes the remaining terms. The bound of Theorem~\ref{web-thm:perturbed_primary} holds on events of probability at least \(1-\delta_n\to1\), and its right side is \(2\varepsilon_{\mathrm{align}}/c\) plus terms that tend to zero in probability.

For the sufficient condition, on the critic-bound events, which have probability at least \(1-\delta_{Q,n}\), Proposition~\ref{web-prop:critic_perturbation} with \(\tau_\Psi=0\) gives \(\bar\Delta_n\le W\Delta_{\mathrm{sh}}/\pi_0\) with \(\Delta_{\mathrm{sh}}=\alpha_{\mathrm{sh}}\{(1+\gamma)\varepsilon_{Q,n}+\gamma L_Q\delta_{\mathrm{grid},n}\}+\epsilon_{\mathrm{fl},n}=o(\phi_n)\). Hence, for every \(\varsigma>0\), \(\Pr(\bar\Delta_n/\phi_n>\varsigma)\le\delta_{Q,n}\) for all large \(n\), which is (iv).
\end{proof}

The comparator changes with \(n\), so the conclusion is class-relative. A fixed transformation, floor, or grid spacing can leave a persistent discrepancy in the shaped rewards, and a fixed positive tail coefficient a nonvanishing surrogate term; a larger sample alone does not remove them, and the corollary gives no rate for the critic error.

\section{Anchored criteria and held-out selection}
\label{web-app:anchor_selection}

Web Appendix~\ref{web-sub:anchor-proof} proves Proposition~\ref{web-prop:anchor}, and Web Appendix~\ref{web-sub:anchor-heldout} treats held-out selection.

\subsection{Proof of Proposition~\ref{web-prop:anchor}}
\label{web-sub:anchor-proof}

\begin{proof}
(a) Write \(V_S=cV_A+b+e\) with \(\sup_{\mathcal F_0}|e|\le\varepsilon\). Then \(\mathcal J=(\lambda_{\mathrm{win}}+c)V_A+b+e\), and for every \(f\in\mathcal F_0\),
\[
(\lambda_{\mathrm{win}}+c)\{V_A(f)-V_A(\widehat f)\}=\mathcal J(f)-\mathcal J(\widehat f)-e(f)+e(\widehat f)\le\varepsilon_{\mathcal J}+2\varepsilon .
\]
Take the supremum over \(f\) and divide by \(\lambda_{\mathrm{win}}+c>0\).

(b) For every \(f\), \(\lambda_{\mathrm{win}}\{V_A(f)-V_A(\widehat f)\}=\mathcal J(f)-\mathcal J(\widehat f)-V_S(f)+V_S(\widehat f)\le\varepsilon_{\mathcal J}+\operatorname{osc}_{\mathcal F_0}V_S\). Equivalently, (b) is (a) with \(c=0\), \(b=(\sup V_S+\inf V_S)/2\), and \(\varepsilon=\operatorname{osc}V_S/2\).
\end{proof}

If \(V_A\) and \(V_S\) are fixed-weight working values with weights \(B^A_{jt}\) and \(B^S_{jt}\) satisfying Assumption~\ref{web-ass:weights}, then \(\mathcal J\) is the fixed-weight value with weights \(\lambda_{\mathrm{win}}B^A_{jt}+B^S_{jt}\), envelope \(\lambda_{\mathrm{win}}M_A+M_S\), and Lipschitz constant \(\lambda_{\mathrm{win}}C_A+C_S\), because \(q_{jt}\) is linear in the weights. Theorem~\ref{web-thm:general}(b) then bounds \(\varepsilon_{\mathcal J}\) for the minimizer of the combined localized loss.

\subsection{Held-out selection}
\label{web-sub:anchor-heldout}

Consider \(K\) candidate rules \(f_1,\dots,f_K\), together with the density estimate \(\widehat p\) in \eqref{web-eq:validation_score}. All of them are fitted on subjects independent of the validation sample, and we condition on them. For a validation subject \(i\), put
\[
\Omega_i(f)=\sum_j\omega^f_{ij},\qquad\Omega^R_i(f)=\sum_j\omega^f_{ij}R_{ij},
\qquad
V_{\mathrm{val}}(f)=\frac{\E\,\Omega^R(f)}{\E\,\Omega(f)},
\]
so that \(\widehat V_{\mathrm{val}}(f)=\sum_i\Omega^R_i(f)/\sum_i\Omega_i(f)\), set to zero when the denominator is zero; this convention only makes the selector defined everywhere and does not matter on the event used below. The population value \(V_{\mathrm{val}}\) is a self-normalized localized working value with the validation kernel and \(\widehat p\); it need not equal \(V^{\mathrm{add}}\) or a deployment value. Window lengths may vary across validation subjects.

\begin{proposition}[Oracle inequality for held-out selection]
\label{web-prop:selection}
Suppose the \(n_{\mathrm{val}}\) validation subjects are independent and identically distributed and independent of the fitting data, \(0\le R_{ij}\le R_{\max}\), the window weights \(\omega^{f_k}_{ij}\) are well defined and nonnegative, and there are constants \(B_v\) and \(d_0>0\) with \(\Omega_i(f_k)\le B_v\) almost surely and \(\E\,\Omega(f_k)\ge d_0\) for every \(k\). Let \(\widehat k\in\argmax_k\widehat V_{\mathrm{val}}(f_k)\) and \(\epsilon_n=\{\log(4K/\delta)/(2n_{\mathrm{val}})\}^{1/2}\). If \(B_v\epsilon_n\le d_0/2\), then with probability at least \(1-\delta\),
\[
V_{\mathrm{val}}(f_{\widehat k})\ge\max_{1\le k\le K}V_{\mathrm{val}}(f_k)-\frac{8R_{\max}B_v}{d_0}\epsilon_n .
\]
\end{proposition}

\begin{proof}
For each \(k\), \(\Omega^R_i(f_k)\in[0,R_{\max}B_v]\) and \(\Omega_i(f_k)\in[0,B_v]\). Hoeffding's inequality and a union bound over these \(2K\) averages, each with two-sided failure probability \(\delta/(2K)\), show that with probability at least \(1-\delta\), simultaneously for all \(k\),
\[
\Bigl|\frac1{n_{\mathrm{val}}}\sum_i\Omega^R_i(f_k)-\E\,\Omega^R(f_k)\Bigr|\le R_{\max}B_v\epsilon_n,\qquad
\Bigl|\frac1{n_{\mathrm{val}}}\sum_i\Omega_i(f_k)-\E\,\Omega(f_k)\Bigr|\le B_v\epsilon_n .
\]
On this event, write \(\bar\Omega^R_k\) and \(\bar\Omega_k\) for the two averages and \(V_k=V_{\mathrm{val}}(f_k)\in[0,R_{\max}]\). Since \(\E\,\Omega^R(f_k)=V_k\E\,\Omega(f_k)\),
\[
\widehat V_{\mathrm{val}}(f_k)-V_k=\frac{\{\bar\Omega^R_k-\E\,\Omega^R(f_k)\}-V_k\{\bar\Omega_k-\E\,\Omega(f_k)\}}{\bar\Omega_k},
\]
whose numerator is at most \(2R_{\max}B_v\epsilon_n\) in absolute value, and \(\bar\Omega_k\ge d_0-B_v\epsilon_n\ge d_0/2\). Hence \(\max_k|\widehat V_{\mathrm{val}}(f_k)-V_k|\le e_n:=4R_{\max}B_v\epsilon_n/d_0\). For every \(k\), \(V_{\widehat k}\ge\widehat V_{\mathrm{val}}(f_{\widehat k})-e_n\ge\widehat V_{\mathrm{val}}(f_k)-e_n\ge V_k-2e_n\).
\end{proof}

With nonnegative kernels bounded by \(1/\phi_{\mathrm{val}}\), \(\widehat p\ge p_{\min}>0\), and at most \(W_{\max}\) windows, one may take \(B_v=W_{\max}/(\phi_{\mathrm{val}}p_{\min})\). The proposition bounds the shortfall of the selected rule simultaneously against every candidate, \(V_{\mathrm{val}}(f_{\widehat k})\ge V_{\mathrm{val}}(f_k)-8R_{\max}B_v\epsilon_n/d_0\) for all \(k\), at a cost logarithmic in the number of candidates. This is a statement about the validation working target; it is not a guarantee on \(V^{\mathrm{add}}\), on the simulation test reward, or under deployment.

%% file: supplement/sections_simulations.tex
\section{Extended description of the simulation study}
\label{web-xsec:simulation}

The simulations ask when dense auxiliary rewards improve a dose learner whose primary outcome is observed only as a window sum, and when they harm it. Three factors are varied: the response mechanism (a linear or nonlinear dose center, each with its own form of auxiliary error), the usefulness of the auxiliary signal, indexed by $\rho\in\{1,.8,.6,.4,.2\}$, and the number of subjects $N\in\{100,500,1000,5000\}$. Each of the 40 configurations is replicated 50 times.

Web Appendix~\ref{web-xsec:sim-design} describes the design, Web Appendix~\ref{web-xsec:sim-methods} the learners, tuning and evaluation, Web Appendix~\ref{web-xsec:sim-results} the results, and Web Appendix~\ref{web-xsec:sim-critic} a shared-bias illustration of the critic.

\subsection{Design}
\label{web-xsec:sim-design}

Each subject has eight state variables, a dose range of $[0,5]$, and $J_i\in\{1,\ldots,5\}$ observed windows with probabilities $(.30,.25,.20,.15,.10)$; each window contains five decisions. Initial states are uniform on $[-1,1]^8$, and later states depend on the preceding state and dose. The primary dose center is
\[
m_{\mathrm{lin}}(s)=s_1+s_2+s_4+2.5,
\qquad
m_{\mathrm{nonlin}}(s)=s_1+3s_2^2+\sigma(s_4)+\sigma(s_5)+\sigma(s_6),
\]
with $\sigma(z)=(1+e^{-z})^{-1}$. The primary step reward is highest when the dose lies within $.3$ of $d^\star=\operatorname{clip}\{m(s)+\nu,0,5\}$, $\nu\sim\mathrm{Unif}(-.3,.3)$. Both step rewards include a linear term in the state and can be negative, so the DWL-IDR and AUX-IDR weights need not satisfy the nonnegativity required by Assumption~\ref{web-ass:weights}. Behavior doses are drawn from a mixture of uniform distributions centered at $d^\star$ (weights $.8$ and $.2$, half-widths $1$ and $1.5$, truncated to $[0,5]$). Only the window sum of the five primary step rewards is recorded; the auxiliary reward is recorded at every step. Web Appendix~\ref{web-app:simulation-protocol} gives the reward and transition functions.

The auxiliary step reward is highest when the dose lies within $.3$ of $d^\star_{\mathrm{aux}}=\operatorname{clip}\{m(s)+\xi,0,5\}$. The two mechanisms differ in the offset $\xi$. In the nonlinear mechanism $\xi\sim\mathrm{Unif}(-.3/\rho,.3/\rho)$, an offset centered at zero that becomes noisier as $\rho$ decreases. In the linear mechanism the offset also carries a bias. With probability $w(\rho)=\{(1-\rho)/.8\}^2$ it equals
\[
\zeta(s)=\frac{.3}{\rho}\bigl\{2F(s_3+s_7+s_8)-1\bigr\},
\]
where $F$ is the distribution function of a sum of three independent $\mathrm{Unif}(-1,1)$ variables; otherwise $\xi\sim\mathrm{Unif}(-.3/\rho,.3/\rho)$. The coordinates $s_3,s_7,s_8$ do not enter $m$, so $\zeta$ is a bias that a learner cannot remove by averaging. Smaller $\rho$ therefore makes the linear-mechanism offset both wider and more often systematic: $E(\xi\mid s)=w(\rho)\zeta(s)$, and at $\rho=.2$ every auxiliary step is biased. At $\rho=1$ the offset is pure noise of the same width as $\nu$ in both mechanisms. As a descriptive summary, the probability that the primary and auxiliary optimal plateaus overlap, $P(|d^\star-d^\star_{\mathrm{aux}}|\le .6)$, is $1.00$, $.99$, $.93$, $.78$ and $.42$ at $\rho=1,.8,.6,.4,.2$ for uniformly distributed states, in both mechanisms up to rounding. States, behavior doses, primary rewards and data splits do not depend on $\rho$ or on the form of the offset within a replication.

The auxiliary designs were chosen during development, using these same 50 replications. An earlier version biased the auxiliary steps in both mechanisms, first with the linear share $(1-\rho)/.8$, under which DASH-IDR did not improve on DWL-IDR at $\rho=.6$, and then with the squared share. With an unbiased offset in both mechanisms, DASH-IDR and AUX-IDR nearly coincided in the linear mechanism. The final design keeps the unbiased offset in the nonlinear mechanism and the squared-share bias in the linear one. The results below should be read with this history in mind.

\subsection{Learners, tuning and evaluation}
\label{web-xsec:sim-methods}

DWL-IDR, AUX-IDR and DASH-IDR use the localized policy class of Web Appendix~\ref{web-sec:method} with different step weights. The learners see states, doses, primary window sums and auxiliary step rewards. They never use the primary step rewards, the dose centers or the behavior density, in fitting or in tuning.

In the linear mechanism, DWL-IDR and AUX-IDR choose their network and the bandwidth of the localized loss by cross-validation over the training subjects with the window score \eqref{web-eq:validation_score}, which uses only the primary window sums. DASH-IDR uses the network and bandwidth chosen for AUX-IDR and chooses its shaping strength $\alpha_{\mathrm{sh}}\ge0$ by the same cross-validation, with $\alpha_{\mathrm{sh}}=0$ among the candidates. The chosen configurations are refit on all training subjects. In the nonlinear mechanism the three IDR learners use a fixed network with two hidden layers and fixed optimization settings and shaping strength, without tuning (Web Appendix~\ref{web-app:simulation-protocol}).

The comparators use no auxiliary reward, so their results do not depend on $\rho$. L-O and K-O are the linear and kernel O-learning estimators of \citet{chen2016personalized}, applied to the step rows with the window reward divided by the number of steps, without a density factor. Grid-SOWL and Grid-SAL classify discretized doses with reward weights; Grid-SAL also weights the decisions within a window by stage weights that can emphasize early or late decisions. Broadcast-Q regresses the window reward per step on state and dose. Grid-SOWL, Grid-SAL and Broadcast-Q choose their tuning parameters by the same cross-validation with the window score (Web Appendix~\ref{web-app:simulation-baseline-details}).

Each fitted rule is evaluated on the held-out $20\%$ of subjects. At their behavior-generated states, the recommended doses are substituted into the primary reward function with the noise-free center $\bar m(s)=\operatorname{clip}\{m(s),0,5\}$. The resulting window sums are averaged over windows and then over subjects. These fixed-state comparisons do not simulate the states a fitted policy would induce. The oracle reference applies $\bar m(s)$ at the same states, and the observed reference keeps the logged behavior doses. We report means over the 50 replications with Monte Carlo standard errors (SD$/\sqrt{50}$). In every figure each point carries a bar of one standard error above and below the mean, not a confidence interval; differences between methods are paired within replication and their bars show one paired standard error. Where a standard error is smaller than the width of a line, only the two caps of its bar are visible.

\subsection{Results}
\label{web-xsec:sim-results}

Figure~\ref{fig:sim-main} of the main paper gives the values of all learners against $N$ at every $\rho$ (panel a) and the paired differences for the linear mechanism at $N=100$ and the nonlinear mechanism at $N=1000$ (panel b). Web Tables~\ref{web-tab:mixaux-n1000}--\ref{web-tab:mixaux-gaps} report every configuration.

When the auxiliary signal is informative ($\rho\ge.6$), DASH-IDR matched or exceeded DWL-IDR in both mechanisms and, for $N\le1000$, exceeded AUX-IDR in the nonlinear mechanism, where the two are within $.27$ of each other at $N=5000$; in the linear mechanism it was level with AUX-IDR for $N\ge500$ and slightly below it at $N=100$. In the linear mechanism at $N=100$, DASH-IDR exceeds DWL-IDR by $1.62$ (SE $.45$) and $1.03$ ($.53$) at $\rho=1$ and $.8$, in 41 and 36 of the 50 replications; at $\rho=.6$ the difference is $.16$ ($.52$). It is below AUX-IDR by $.42$ to $.51$ (paired SE $.19$ to $.28$). With more subjects the three linear learners approach the oracle and the differences shrink: at $N=1000$, DASH-IDR exceeds DWL-IDR by $.37$ ($.02$), $.35$ ($.02$) and $.26$ ($.02$) at $\rho=1$, $.8$ and $.6$, in at least 49 replications, and is within $.01$ of AUX-IDR. In the nonlinear mechanism at $N=1000$, DASH-IDR exceeds DWL-IDR by $3.77$ ($.15$), $3.27$ ($.14$) and $2.55$ ($.12$) at $\rho=1$, $.8$ and $.6$, and AUX-IDR by $1.48$ ($.09$), $1.50$ ($.11$) and $1.82$ ($.11$), in at least 49 of the 50 replications.

When the auxiliary signal is weak or biased ($\rho\le.4$), DASH-IDR falls below DWL-IDR, except in the nonlinear mechanism at $\rho=.4$ and $N\le1000$ ($.78$ higher, SE $.16$, at $N=1000$). In the linear mechanism, where most auxiliary steps are then biased, AUX-IDR drops to $26.18$ at $\rho=.2$ and $N=100$, against $43.66$ for DWL-IDR and $20.33$ for the observed doses. DASH-IDR recovers part of this loss. It exceeds AUX-IDR by $3.34$ ($.59$) at $\rho=.2$, in 41 replications, and by $9.98$ to $13.07$ at $N\ge500$, but remains $14.15$ ($.74$) below DWL-IDR at $N=100$. In the nonlinear mechanism at $N=1000$ and $\rho=.2$, DASH-IDR is $3.34$ ($.21$) below DWL-IDR and $2.53$ ($.16$) above AUX-IDR. A component ablation at $N=1000$ (Web Appendix~\ref{web-app:sim-ablation}) locates the differences between the auxiliary learners. In the linear mechanism the advantage of DASH-IDR over AUX-IDR at $\rho\le.4$ comes from the critic term: with $\alpha_{\mathrm{sh}}=0$ and otherwise the same settings, DASH-IDR is $1.85$ ($.21$) lower at $\rho=.4$ and $12.09$ ($1.00$) lower at $\rho=.2$. A critic fitted to auxiliary rather than primary rewards keeps nearly all of this advantage, so in this design the advantage does not depend on primary-outcome information in the critic; Section~\ref{sec:sim-critic} examines that information in a design built for the purpose. In the nonlinear mechanism, setting $\alpha_{\mathrm{sh}}=0$ changes the value of DASH-IDR by at most $.22$, and its advantage over AUX-IDR comes mainly from its smaller learning rate. DWL-IDR also uses the larger learning rate, so the nonlinear differences from DWL-IDR may partly reflect the learning rate as well; their decline as $\rho$ decreases is due to the auxiliary signal, because DWL-IDR and the settings of DASH-IDR do not change with $\rho$. As the auxiliary signal becomes more useful, the difference from DWL-IDR rises and the difference from AUX-IDR generally falls in both mechanisms (Figure~\ref{fig:sim-main}). Web Figure~\ref{web-fig:mixaux-gap-alln} shows the same pattern at every $N$, except that at $N=100$ the nonlinear difference from AUX-IDR stays between $1.48$ and $2.02$ at every $\rho$; in the linear mechanism the difference from AUX-IDR levels off for $\rho\ge.6$.

Among the comparators, L-O approaches the oracle in the linear mechanism as $N$ grows ($49.31$ at $N=1000$ and $50.02$ at $N=5000$), because the optimal rule lies in its linear class. It is then above the IDR learners, by $.97$ ($.01$) over DASH-IDR at $N=5000$ and $\rho=1$; at $N=100$ it is level with DASH-IDR for $\rho\ge.6$ ($44.43$, against $43.82$ to $45.28$). In the nonlinear mechanism L-O falls below the observed doses ($17.32$ against $20.45$ at $N=1000$). K-O, Grid-SOWL and Grid-SAL are below DASH-IDR whenever $\rho\ge.6$, in both mechanisms and at every $N$. So is Broadcast-Q, except in the nonlinear mechanism at $N=100$, where it is above DASH-IDR at every $\rho$ ($31.77$, against $30.46$ at $\rho=1$); Broadcast-Q penalizes departures from the fitted mean of the logged doses, which in this design are centered at the optimal dose. At $\rho=.2$ every comparator is above DASH-IDR in the linear mechanism at every $N$. In the nonlinear mechanism at $N=500$ and $1000$, DASH-IDR is above every comparator for $\rho\ge.4$, and at $\rho=.2$ it is level with Broadcast-Q at $N=1000$ ($35.21$ against $35.19$) and below it at $N=500$ ($33.33$ against $33.99$).

\subsection{A shared-bias illustration of the critic}
\label{web-xsec:sim-critic}

In the design above, a critic fitted to the auxiliary rewards did as well as one fitted to the primary window sums (Web Appendix~\ref{web-app:sim-ablation}). The outcome used to fit the critic can matter when the auxiliary reward and the logged doses both favor doses away from the primary optimum, so that both the auxiliary weights and the behavior-dose centers favor off-target doses; clinically, practice may titrate to a fast marker that is biased for the delayed outcome in some patients. We therefore ran a second design built for this purpose. It keeps the two response mechanisms, the primary reward, the transitions and the evaluation of Section~\ref{sec:sim-design} and Web Appendix~\ref{web-xsec:sim-methods}, with the unbiased auxiliary offset of $\rho=1$, and modifies the dose centers only in the region $R=\{s:s_5>0\}$, which contains about $46\%$ of the decisions. In $R$ the behavior mixture is centered at $d^\star+.7$ instead of $d^\star$, and the auxiliary center is shifted by $\Delta_{\mathrm{aux}}$, with $\Delta_{\mathrm{aux}}=0$ (auxiliary aligned) or $\Delta_{\mathrm{aux}}=1.2$ (auxiliary biased in $R$). Three versions of DASH-IDR are compared at $N=100$, $500$ and $1000$, with 50 new replications: DASH-IDR itself, whose critic is fitted to the primary window sums; an auxiliary-critic version, whose working reward model and critic are fitted to the window sums of the auxiliary rewards; and a no-critic version with $\alpha_{\mathrm{sh}}=0$. The first two choose $\alpha_{\mathrm{sh}}$ by the cross-validation of Web Appendix~\ref{web-xsec:sim-methods}, which scores held-out primary window sums. The behavior-dose shift is present in both arms, so the arms differ only in the auxiliary center, and the design shows the effect of the auxiliary shift given shifted behavior doses. It is constructed to illustrate when the outcome used to fit the critic matters. Web Appendix~\ref{web-app:sim-critic} gives the details and the complete results (Web Table~\ref{web-tab:sim-critic}), and Figure~\ref{fig:sim-critic-diff} of the main paper the paired differences.

When the auxiliary signal was biased in $R$ and $N\ge500$, DASH-IDR substantially recovered the lost fixed-state score, unlike the auxiliary-critic and no-critic versions. It exceeded the no-critic version by $22.36$ (SE $.21$) and $23.12$ ($.16$) in the linear mechanism at $N=500$ and $1000$, and by $10.43$ ($.70$) and $19.07$ ($.20$) in the nonlinear mechanism, in at least 47 of the 50 replications; it reached $47.17$ and $48.98$ in the linear and $33.82$ and $43.15$ in the nonlinear mechanism, against an oracle value of $50.07$ and $50.04$. The auxiliary-critic version was within $.24$ of the no-critic version in these four cells, and both were below DWL-IDR, which DASH-IDR exceeded by $4.11$ to $11.38$. The difference arises mainly in $R$. There the auxiliary-critic and no-critic rules recommended doses $.80$ to $.86$ above the noise-free primary center on average, following the shifted auxiliary center, and their mean primary step reward in $R$ was $1.64$ to $2.39$; the doses of DASH-IDR were within $.06$ of the center on average, and its mean step reward in $R$ was $6.48$ to $9.75$, against $10.01$ for the oracle.

When the auxiliary signal was aligned, both critics improved on the no-critic version at $N\ge500$, DASH-IDR by $1.91$ to $5.32$ and the auxiliary-critic version by $1.75$ to $3.78$. DASH-IDR was ahead of the auxiliary-critic version by $.16$ to $1.54$, except in the nonlinear mechanism at $N=500$, where it was $.36$ (SE $.28$) behind. At $N=100$ neither critic improved the score consistently. The working reward model then explained little of the held-out variation in the window sums (median $R^2$ of $.11$ and $.06$ in the two mechanisms, against $.67$ and $.57$ at $N=1000$), and the three versions differed by at most $1.47$; with the biased auxiliary signal all three were below DWL-IDR. In this design, then, a critic fitted to the primary outcome corrected an auxiliary signal that was biased in the same direction as the logged doses, once there were enough subjects to fit it, whereas a critic fitted to the auxiliary signal inherited its bias. Web Appendix~\ref{web-app:sim-critic} also compares DASH-IDR with a version that replaces the auxiliary reward by the reconstructed primary step reward (Web Table~\ref{web-tab:sim-recon}).

%% file: supplement/appendices_simulations.tex
\section{Supplementary material for the simulation study}
\label{web-app:simulation-results}

Web Appendix~\ref{web-app:simulation-protocol} gives the simulation protocol and Web Appendix~\ref{web-app:mixaux-results} the complete results of the main design.

\subsection{Simulation protocol}
\label{web-app:simulation-protocol}

The simulation mechanisms in Section~\ref{sec:sim-design} use the primary reward
\[
r_j^{\mathrm{main}}(s,a;d)=\beta_j^\top s+h(|a-d|),
\qquad
h(x)=\begin{cases}10,&0\leq x<.3,\\x^{-1},&x\geq .3,\end{cases}
\]
and auxiliary reward
\[
r_j^{\mathrm{aux}}(s,a;d^\star_{\mathrm{aux}})
=\beta_{2j}^\top s+20\{1-\Phi(\widetilde x)\},
\qquad
\widetilde x=\begin{cases}0,&|a-d^\star_{\mathrm{aux}}|<.3,\\|a-d^\star_{\mathrm{aux}}|,&\text{otherwise},\end{cases}
\]
where $\Phi$ is the standard normal distribution function. The first five components of each $\beta_j$ and $\beta_{2j}$ are drawn independently from $\mathrm{Unif}(-1,1)$ for each simulation seed; the remaining components are zero. The primary reward has a plateau and a discontinuity at distance $.3$. It is an empirical stress-test reward, not an example satisfying all the differentiability conditions of the approximation theory. The local behavior mixture also generally assigns zero density to part of $[0,5]$, so the formal global positivity condition is not automatically satisfied by this mechanism. Varying $\rho$ does not change this support restriction. The latent perturbation $\nu$ affects both the behavior doses and the primary reward.

For the state transition, let $x=(s+1)/2$ and $a^\circ=\operatorname{round}(a)+1$. A proposal $z$ is drawn uniformly on $[0,1]^8$ and accepted with probability
\[
\min\left\{1,
\frac{\sum_{k=1}^{8}e^{-z_k}\{x_k(a^\circ+1)+a^\circ/8\}}
{(a^\circ+1)\sum_{k=1}^{8}z_k+a^\circ}\right\}.
\]
The next state is $2z-1$. The implementation samples proposals in batches of 256, using the first accepted proposal; after 50 unsuccessful batches it uses the first proposal of the final batch. States continue across observed windows. This transition is used to generate the behavior data; the evaluation score in Section~\ref{sec:sim-design} holds those states fixed.

In the linear mechanism, $d^\star_{\mathrm{aux}}$ is the mixed center of Section~\ref{sec:sim-design}. Both the choice between the systematic offset $\zeta(s)$ and the uniform offset and the uniform draw itself are computed from the single uniform draw of the unbiased design used in the nonlinear mechanism, so the random-number stream, and hence every state, behavior dose and primary reward, is the same at every $\rho$ and for either form of the offset in a given replication.

Within a replication, all learners share the generated data, the subject split and the initialization seed. The simulation shaping implementation uses $\Psi(q)=\operatorname{softplus}(q)+10^{-6}$, $\gamma_{\mathrm{main}}=.9$, and a shaped-reward floor of $10^{-6}$. Upper clipping is disabled and shaped rewards are not standardized. These conventions differ from the standardized, primary-anchored real-data implementation. The working reward model has a separate output network for each of the five window positions, the critic is shared by all windows and decisions, and the critic grid \(\mathcal G\) has 41 equally spaced doses on \([0,5]\). In the nonlinear mechanism the IDR policy networks have two hidden layers of 16 units and are trained for 500 epochs, with learning rate \(5\times10^{-3}\) for DWL-IDR and AUX-IDR and \(10^{-3}\) for DASH-IDR, whose shaping strength is \(\alpha_{\mathrm{sh}}=5\).

\subsection{Complete results}
\label{web-app:mixaux-results}

\begin{figure}[H]
\centering
\includegraphics[width=\textwidth]{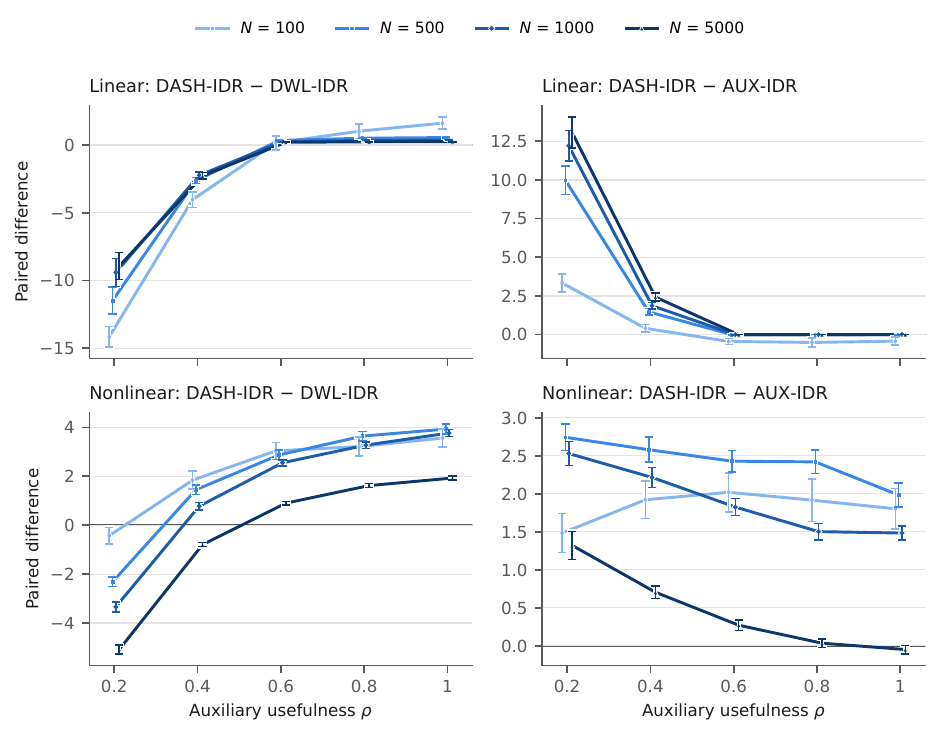}
\caption{Paired differences DASH-IDR $-$ DWL-IDR (left) and DASH-IDR $-$ AUX-IDR (right) against $\rho$, one line per sample size, for the linear (top) and nonlinear (bottom) mechanisms. Means over 50 replications; bars show one paired Monte Carlo standard error. Above zero, DASH-IDR is better.}
\label{web-fig:mixaux-gap-alln}
\end{figure}

Web Table~\ref{web-tab:mixaux-n1000} gives every learner at $N=1000$. Web Tables~\ref{web-tab:mixaux-full-linear} and~\ref{web-tab:mixaux-full-nonlinear} give the auxiliary-dependent learners at every $N$ and $\rho$, and Web Table~\ref{web-tab:mixaux-gaps} gives the paired differences with the number of replications in which DASH-IDR is better. Figure~\ref{fig:sim-main}(a) of the main paper plots every learner at every $N$ and $\rho$, and Web Figure~\ref{web-fig:mixaux-gap-alln} repeats the paired differences of its panel (b) at every $N$. Learners that use no auxiliary reward appear once per mechanism.

\begin{table}[H]
\centering\small
\caption{Mean fixed-state primary reward at $N=1000$, with Monte Carlo standard errors over 50 replications in parentheses.}
\label{web-tab:mixaux-n1000}
\resizebox{\textwidth}{!}{\input{tables/sim51_n1000.tex}}
\end{table}
\begin{table}[H]
\centering\small
\caption{Linear mechanism: mean fixed-state primary reward (Monte Carlo standard error) over 50 replications.}
\label{web-tab:mixaux-full-linear}
\input{tables/sim51_full_linear.tex}
\end{table}
\begin{table}[H]
\centering\small
\caption{Nonlinear mechanism: mean fixed-state primary reward (Monte Carlo standard error) over 50 replications.}
\label{web-tab:mixaux-full-nonlinear}
\input{tables/sim51_full_nonlinear.tex}
\end{table}
\begin{table}[H]
\centering\small
\caption{Paired differences: mean (paired Monte Carlo standard error) [number of the 50 replications in which DASH-IDR is better].}
\label{web-tab:mixaux-gaps}
\resizebox{\textwidth}{!}{\input{tables/sim51_gaps.tex}}
\end{table}

\section{Additional simulation baseline details}
\label{web-app:simulation-baseline-details}

Web Appendix~\ref{web-sub:baseline-comparators} describes the statistical and discretized comparators.

\subsection{Statistical and discretized comparators}
\label{web-sub:baseline-comparators}

The grid classifiers discretize the dose to $\{0,.5,1,\ldots,5\}$. The implemented Grid-SOWL criterion is a reward-weighted sum of action-classification log losses, obtained from the negative log of a product of action probabilities. Its row weight is $w_{ij}/T_{ij}$, where $w_{ij}$ is a softplus transform of the standardized window reward with temperature $\tau_R$. Grid-SAL uses $w_{ij}\lambda_t$ with stage weights $\lambda_t=\exp(\kappa t/T_{ij})/\sum_{s=0}^{T_{ij}-1}\exp(\kappa s/T_{ij})$, $t=0,\ldots,T_{ij}-1$, so that $\kappa>0$ emphasizes later and $\kappa<0$ earlier decisions in the window; at $\kappa=0$, $\lambda_t=1/T_{ij}$ and the two objectives coincide term by term. Grid-SOWL chooses $\tau_R$, and Grid-SAL chooses $\tau_R$ and $\kappa$, by cross-validation with the window score \eqref{web-eq:validation_score}. These are implemented adaptations, not the original SOWL and SAL procedures in their full generality.

Broadcast Q-regression assigns the surrogate step reward $R_{ij}/T_{ij}$, fits a dose-response score $\widehat Q(H,a)$, and recommends
\[
\arg\max_{a\in\mathcal A_q}
\left[\widehat Q(H,a)-\lambda_{\mathrm{sup}}\{a-\widehat m_{\mathrm{beh}}(H)\}^2\right].
\]
The quadratic penalty stabilizes recommendations near a fitted behavior-action mean; $\lambda_{\mathrm{sup}}$ is chosen by cross-validation with the window score, and a large value keeps the recommendation close to $\widehat m_{\mathrm{beh}}(H)$. This is a model-based delayed-window comparator, rather than an exact reconstruction of unobserved primary step rewards.

L-O and K-O follow \citet{chen2016personalized}. Each decision is a row with state, dose and outcome equal to the window reward divided by the number of decisions in the window. L-O fits a linear dose rule and K-O a Gaussian-kernel rule by the difference-of-convex O-learning algorithm, with doses rescaled to $[0,1]$ and localization width $.1$. Both start from the least-squares fit of the dose on the state among rows whose outcome is at least the median. The penalty, and for K-O the kernel scale, are tuned. The behavior density is set to a constant in both the weights and the criterion, the variant examined in Section~6.2 of \citet{chen2016personalized}, so no learner in Section~\ref{sec:simulation} uses a density.

\section{Component ablation}
\label{web-app:sim-ablation}

This exploratory ablation changes one component of DASH-IDR at a time under the main design at $N=1000$, for all five values of $\rho$, both mechanisms and the same 50 replications. Each variant keeps the network, learning rate, bandwidth, critic and shaping strength $\alpha_{\mathrm{sh}}$ of the DASH-IDR fit in the same replication, except for the component it changes, and is not tuned separately. Refitting DASH-IDR with these settings reproduced its Section~\ref{sec:sim-results} value in every replication. The four variants are:
\begin{itemize}
\item \emph{Critic only.} The auxiliary reward is removed from \eqref{web-eq:shaped_aux_code}, so the weight is the floored critic term $\max\{-\alpha_{\mathrm{sh}}[\cdot],\epsilon\}$, rescaled to the mean of the DASH-IDR weights in that replication. Where $\alpha_{\mathrm{sh}}=0$ these weights are constant and the variant fits the logged doses without reward information.
\item \emph{Auxiliary critic.} The working reward model is fitted so that its window sums approximate the window sums of the auxiliary step rewards instead of $R_{ij}$; the critic \eqref{web-eq:critic_target} and the weights \eqref{web-eq:shaped_aux_code} are then formed as before, so the critic is fitted without primary rewards.
\item \emph{Discretized dose.} The DASH-IDR weights are kept, and the localized dose rule is replaced by a network classifier over $\{0,.5,\ldots,5\}$ trained by weighted cross-entropy, as for Grid-SOWL. This changes the action space, the loss and the form of the rule together.
\item \emph{No critic.} The shaping strength is set to $\alpha_{\mathrm{sh}}=0$, leaving the floored auxiliary reward as the weight; the variant uses the network, learning rate and bandwidth of DASH-IDR. In the linear mechanism these are the settings chosen for AUX-IDR, so the variant differs from AUX-IDR only in the reward floor and in numerical details of the fitting code. In the nonlinear mechanism it uses the learning rate $10^{-3}$ of DASH-IDR, whereas AUX-IDR and DWL-IDR use $5\times10^{-3}$ (Web Appendix~\ref{web-app:simulation-protocol}).
\end{itemize}
Where $\alpha_{\mathrm{sh}}=0$, the auxiliary-critic variant coincides with DASH-IDR; the last row of each block of Web Table~\ref{web-tab:sim-ablation} counts these replications, which occur only in the linear mechanism. Because the primary reward is constant within $.3$ of the optimal dose, different rules can also have identical values, so exact ties are common.

\begin{figure}[H]
\centering
\includegraphics[width=\textwidth]{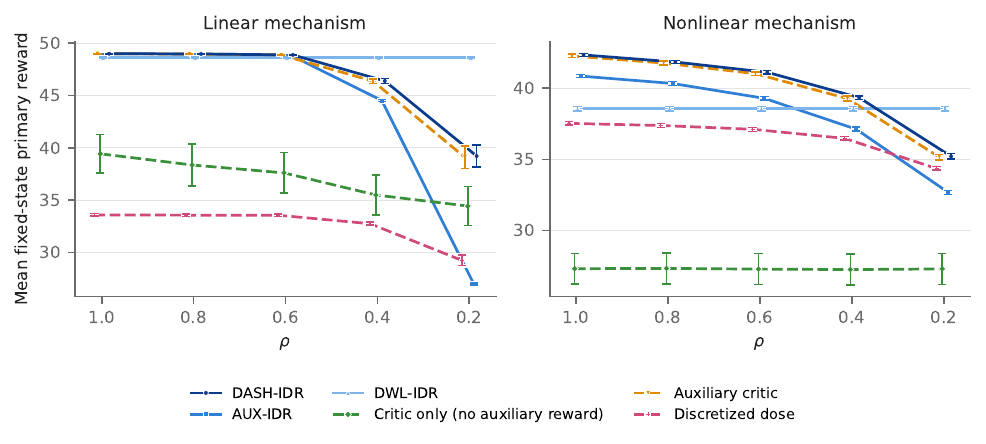}
\caption{Component ablation at $N=1000$: mean fixed-state primary reward against $\rho$ for the linear (left) and nonlinear (right) mechanisms. DASH-IDR, AUX-IDR and DWL-IDR are those of Section~\ref{sec:sim-results}; the dashed variants each change one component of DASH-IDR. The auxiliary-critic variant nearly coincides with DASH-IDR. Means over 50 replications with one Monte Carlo standard error.}
\label{web-fig:sim-ablation}
\end{figure}

Web Figure~\ref{web-fig:sim-ablation} and Web Table~\ref{web-tab:sim-ablation} give the results. Removing the auxiliary reward from the weights lowers the value at every $\rho$, by $4.78$ to $11.27$ in the linear mechanism and $7.90$ to $14.99$ in the nonlinear one, and leaves the critic-only rule below DWL-IDR. Fitting the critic to auxiliary rather than primary rewards changes little: the auxiliary-critic rule is within $.14$ of DASH-IDR in every cell, in either direction, and this remains so when the replications with $\alpha_{\mathrm{sh}}=0$ are set aside. The recommended doses are also close, not only their values: in those replications the mean absolute distance from the noise-free dose center differs between the two rules by less than $.005$ on average. The auxiliary-critic rule therefore keeps nearly all of the advantage of DASH-IDR over AUX-IDR, which in the linear mechanism arises only at $\rho\le.4$, and this experiment does not isolate a benefit from primary-outcome information in critic training; Section~\ref{sec:sim-critic} and Web Appendix~\ref{web-app:sim-critic} examine it in a design built for that purpose. The discretized-dose variant is below DASH-IDR by $9.97$ to $15.40$ in the linear mechanism, in all 50 replications at every $\rho$, and by $2.85$ to $4.80$ in the nonlinear mechanism at $\rho\ge.4$, in all 50. At $\rho=.2$ the nonlinear difference is $.85$ (paired SE $.16$), in 38 of the 50 replications. Because the variant changes several things at once, these differences are not attributable to localization alone.

Web Table~\ref{web-tab:sim-alpha0} gives the no-critic variant. In the linear mechanism it is within $.12$ of AUX-IDR at every $\rho$. At $\rho\ge.6$ DASH-IDR, the no-critic variant and AUX-IDR have the same value up to $.01$, close to the oracle. At $\rho=.4$ and $.2$ DASH-IDR exceeds the no-critic variant by $1.85$ (paired SE $.21$) and $12.09$ ($1.00$), in 44 and 47 of the 50 replications. In the linear mechanism, therefore, the advantage of DASH-IDR over AUX-IDR comes from the critic term and arises only when the auxiliary signal is biased; the auxiliary-critic result above shows that the term does not need primary rewards to have this effect. In the nonlinear mechanism the no-critic variant is within $.22$ of DASH-IDR at every $\rho$, and slightly above it on average, while it exceeds AUX-IDR by $1.50$ to $2.62$, in at least 49 of the 50 replications. There the advantage of DASH-IDR over AUX-IDR in Section~\ref{sec:sim-results} comes mainly from its smaller learning rate, not from the critic term. DWL-IDR also uses the larger learning rate, so the nonlinear differences between DASH-IDR and DWL-IDR may partly reflect the learning rate as well. Their decline as $\rho$ decreases does not depend on it, because DWL-IDR and the settings of DASH-IDR are the same at every $\rho$.

These comparisons hold the DASH-IDR settings fixed, which may not suit the variants, and they cover one design and one sample size.

\begin{table}[H]
\centering\small
\caption{Component ablation at $N=1000$: mean fixed-state primary reward (Monte Carlo standard error) [DASH-IDR minus the learner; number of the 50 replications in which DASH-IDR is better]. The last row of each block counts the replications in which the DASH-IDR fit has $\alpha_{\mathrm{sh}}=0$.}
\label{web-tab:sim-ablation}
\input{tables/ablation_52.tex}
\end{table}

\begin{table}[H]
\centering\small
\caption{No-critic variant at $N=1000$: mean fixed-state primary reward (Monte Carlo standard error). The bracket under the no-critic row is [DASH-IDR minus the variant; number of the 50 replications in which DASH-IDR is better], and the bracket under AUX-IDR is [the variant minus AUX-IDR; number in which the variant is better]. The last row of each block counts the replications in which the DASH-IDR fit has $\alpha_{\mathrm{sh}}=0$; there the variant coincides with DASH-IDR.}
\label{web-tab:sim-alpha0}
\input{tables/alpha0_53.tex}
\end{table}

\section{Shared-bias design for the critic}
\label{web-app:sim-critic}

This section gives the details of the design of Section~\ref{sec:sim-critic}. Everything not stated here is as in Section~\ref{sec:sim-design} and Web Appendix~\ref{web-app:simulation-protocol}, at $\rho=1$.

\paragraph{Data.} Let $R=\{s:s_5>0\}$. In $R$ the behavior mixture of Section~\ref{sec:sim-design} is centered at $d^\star(s)+\Delta_{\mathrm{beh}}$ with $\Delta_{\mathrm{beh}}=.7$, the largest shift that keeps the primary plateau $[d^\star-.3,d^\star+.3]$ inside the high-density band of the mixture. The auxiliary center is $d^\star_{\mathrm{aux}}(s)=\operatorname{clip}\{m(s)+\xi+\Delta_{\mathrm{aux}}1(s\in R),0,5\}$ with $\xi\sim\mathrm{Unif}(-.3,.3)$, so outside $R$ the auxiliary signal is the unbiased signal of $\rho=1$. Outside $R$ nothing changes. Across the training data, $46.5\%$ of the decisions fall in $R$, and the logged doses there lie on average $.62$ above the noise-free center $\bar m(s)$ (less than $.7$ because of truncation at 5); outside $R$ the average offset is below $.005$. The bias $\Delta_{\mathrm{aux}}=1.2$ was chosen between $.7$ and $1.2$ on five pilot replications that are not used elsewhere, as the value with the larger advantage of DASH-IDR in $R$ over the better of the other two versions. The second run below reports both values.

\paragraph{Learners.} In the linear mechanism DWL-IDR and AUX-IDR are tuned as in Web Appendix~\ref{web-xsec:sim-methods}, and the three versions of DASH-IDR use the network and bandwidth chosen for AUX-IDR. In the nonlinear mechanism all IDR learners use the fixed network of Web Appendix~\ref{web-app:simulation-protocol} with the same learning rate, $10^{-3}$. DASH-IDR and the auxiliary-critic version choose $\alpha_{\mathrm{sh}}$ and the learning rate of the critic by the cross-validation of Web Appendix~\ref{web-xsec:sim-methods}, with $\alpha_{\mathrm{sh}}=0$ among the candidates; the folds are scored on the primary window sums in both versions. The no-critic version is the $\alpha_{\mathrm{sh}}=0$ candidate. In this design the working reward model is one network shared by the window positions, with the position as an input, fitted by least squares to the standardized window sums with early stopping on $20\%$ of the training subjects and the best of five initializations; the critic is fitted by ten rounds of fitted Q iteration. The auxiliary-critic version applies the same procedure to the window sums of the auxiliary rewards. These settings were fixed on separate development replications of this design before the reported replications were generated. No learner uses $R$, $d^\star$, the behavior or auxiliary centers, or the primary step rewards.

\begin{figure}[H]
\centering
\includegraphics[width=.85\textwidth]{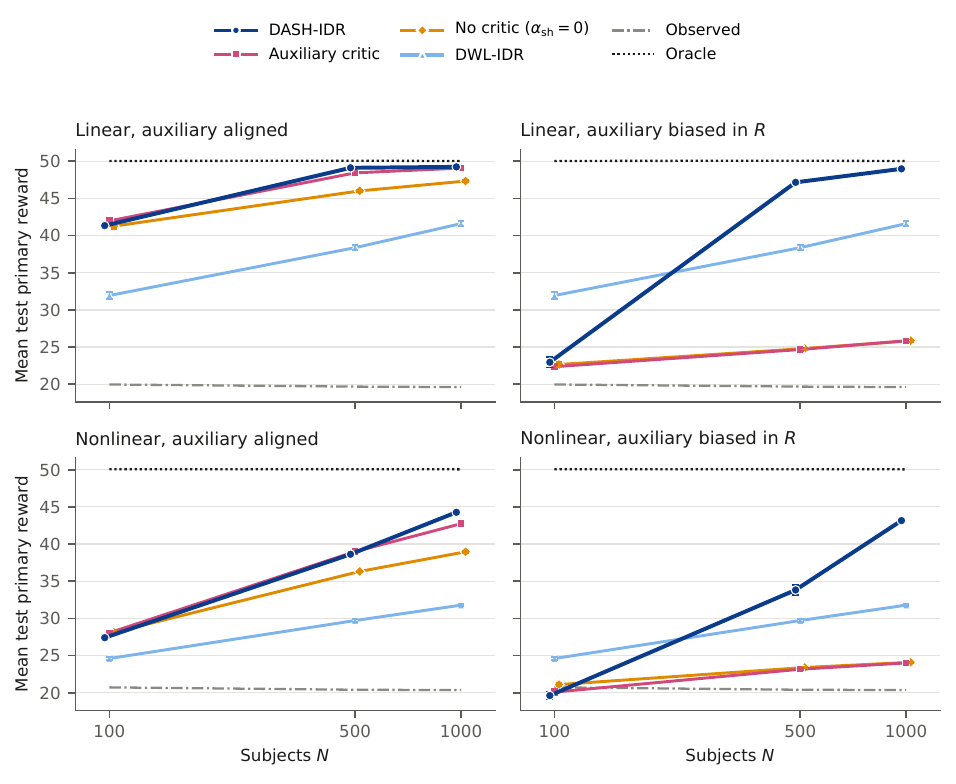}
\caption{Shared-bias design: mean fixed-state primary reward against $N$ for the linear (top) and nonlinear (bottom) mechanisms, with the auxiliary signal aligned (left) or biased in $R$ (right). DASH-IDR fits its critic to the primary window sums, the auxiliary-critic version to the auxiliary window sums, and the no-critic version sets $\alpha_{\mathrm{sh}}=0$. Means over 50 replications with one Monte Carlo standard error; the sample-size axis is logarithmic.}
\label{web-fig:sim-critic-values}
\end{figure}

\paragraph{Results.} Web Table~\ref{web-tab:sim-critic} gives the values and paired differences, Web Figure~\ref{web-fig:sim-critic-values} the values and Figure~\ref{fig:sim-critic-diff} of the main paper the paired differences between the three versions. AUX-IDR is within $.10$ of the no-critic version in every cell. The differences in Section~\ref{sec:sim-critic} come mainly from the decisions in $R$, but not only: with the auxiliary signal biased in $R$ and $N\ge500$, DASH-IDR also has a higher mean step reward outside $R$ than the no-critic version in the linear mechanism ($9.37$ and $9.75$ against $7.59$ and $8.14$) and at $N=1000$ in the nonlinear mechanism ($8.53$ against $6.97$), because one rule is fitted to all decisions. With the auxiliary signal biased in $R$ and $N=100$, DASH-IDR was below DWL-IDR, by $8.98$ in the linear mechanism and $4.98$ in the nonlinear one.

\begin{table}[H]
\centering\small
\caption{Shared-bias design: mean fixed-state primary reward (Monte Carlo standard error), 50 replications per cell. The bracket under a learner is [DASH-IDR minus the learner; number of the 50 replications in which DASH-IDR is better]. DWL-IDR, Observed and Oracle do not depend on the auxiliary signal and are the same in both conditions.}
\label{web-tab:sim-critic}
\resizebox{\textwidth}{!}{\input{tables/critic_54.tex}}
\end{table}

\paragraph{Primary-reconstruction version.} This version compares auxiliary with reconstructed primary step rewards under the DASH-IDR fitting protocol. The step reward $\widehat r_j(X_{ijt},A_{ijt})$ of the working reward model, in the units of the primary reward, replaces $r^{\mathrm{aux}}_{ijt}$ in \eqref{web-eq:shaped_aux_code}; the critic term and the floor are kept. The reward model, the critic and the policy are fitted by the same procedures, with the same network, bandwidth and candidate values, and $\alpha_{\mathrm{sh}}$ and the learning rate of the critic are selected for this version by the same cross-validation. In the linear mechanism the network and bandwidth are those chosen for AUX-IDR, as for DASH-IDR. The version was added after the results of the other versions were available and runs on the same 50 replications. Web Table~\ref{web-tab:sim-recon} compares it with DASH-IDR.

With the auxiliary center aligned, DASH-IDR had the higher mean primary reward at $N=100$ in both mechanisms, by $9.70$ (SE $.68$) and $5.59$ ($.42$), and at $N=500$ in the nonlinear one, by $1.69$ ($.46$), was within $.02$ in the linear mechanism at $N\ge500$, and was $.63$ ($.10$) lower in the nonlinear one at $N=1000$. The gain was largest at $N=100$, where the working reward model explains little of the window sums; there AUX-IDR also exceeded the reconstruction version in both mechanisms, and DASH-IDR was within $.72$ of AUX-IDR (Web Table~\ref{web-tab:sim-critic}). With the auxiliary center biased in $R$, DASH-IDR had the lower mean in all six cells, by $.05$ to $4.18$, with the smallest difference in the linear mechanism at $N=1000$.

\begin{table}[H]
\centering\small
\caption{Shared-bias design: DASH-IDR and the primary-reconstruction version, mean fixed-state primary reward (Monte Carlo standard error) over 50 replications. Difference is DASH-IDR minus the reconstruction version (paired standard error), and Wins the number of the 50 replications in which DASH-IDR is higher.}
\label{web-tab:sim-recon}
\input{tables/sim_recon.tex}
\end{table}

\paragraph{Second run with fixed settings.} A second run repeats the design with every setting of the first run fixed in advance (code, candidate values and selection rules), at both auxiliary shifts considered in the pilot, $\Delta_{\mathrm{aux}}=.7$ and $1.2$, with 50 fresh replications at each of $N=100$, $500$ and $1000$. It fits DASH-IDR, DWL-IDR, the no-critic version and the reconstruction version; the auxiliary-critic version is not refitted. Before the new results were inspected, the code exactly reproduced the first-run values of these versions and of AUX-IDR on two first-run replications at each of $N=100$ and $500$, in both mechanisms. Web Table~\ref{web-tab:sim-shift61} gives every cell, and Web Table~\ref{web-tab:sim-shift61-more} the other quantities fixed in advance: AUX-IDR, the logged and oracle doses, the reconstruction version against the no-critic version and DWL-IDR, and the change of the DASH-IDR contrasts between the two shifts. With $N\ge500$, DASH-IDR exceeded the no-critic version at both shifts in every cell, by $19.57$ to $23.02$ in the linear mechanism and $8.27$ to $19.06$ in the nonlinear one, and was higher in at least 47 of the 50 replications; it exceeded DWL-IDR by $4.75$ to $11.86$. The gain over the no-critic version was smaller at $.7$ than at $1.2$, by $2.80$ to $3.72$ in paired comparisons (SE at most $.36$). Against the reconstruction version, DASH-IDR was within $.31$ in the linear mechanism, never higher by more than $.01$, and $1.48$ to $2.45$ lower in the nonlinear one. At $N=100$ the critic gave no consistent gain over the no-critic version, and DASH-IDR was below DWL-IDR in all four cells, by $1.56$ to $9.74$; it was below the reconstruction version by $3.26$ and $4.64$ in the linear mechanism and by $2.23$ in the nonlinear one at shift $1.2$, and above it by $1.22$ (SE $.36$) at shift $.7$. At shift $1.2$ the three DASH-IDR contrasts kept their first-run signs in every cell (Web Tables~\ref{web-tab:sim-critic} and~\ref{web-tab:sim-recon}); in the nonlinear mechanism at $N=100$ the difference from the no-critic version was $-1.47$ in the first run and $-1.37$ in the second, with DASH-IDR higher in 15 and 17 of the 50 replications. The working reward model again explained little of the held-out window sums at $N=100$ (median $R^2$ $.13$ and $.06$ in the linear and nonlinear mechanisms) and more at $N=1000$ ($.65$ and $.57$).

\begin{table}[H]
\centering\small
\caption{Shared-bias design, second run with settings fixed in advance: mean fixed-state primary reward (Monte Carlo standard error) over 50 fresh replications per cell, with the auxiliary center shifted by $.7$ or $1.2$ in $R$. The last three columns give DASH-IDR minus the version: mean (paired standard error) and the number of the 50 replications in which DASH-IDR is higher. DWL-IDR does not depend on the shift; nor does the reconstruction version in the nonlinear mechanism, while in the linear one it uses the network and bandwidth chosen for AUX-IDR, which depend on the shift.}
\label{web-tab:sim-shift61}
\resizebox{\textwidth}{!}{\input{tables/sim_shift61.tex}}
\end{table}

\begin{table}[H]
\centering\small
\caption{Shared-bias design, second run: the other quantities fixed in advance. Top: mean fixed-state primary reward (Monte Carlo standard error) of AUX-IDR, of the logged doses (Observed) and of the noise-free dose center (Oracle), and the reconstruction version minus the no-critic version and minus DWL-IDR: mean (paired standard error) and the number of the 50 replications in which the reconstruction version is higher. Bottom: a DASH-IDR contrast at shift $1.2$ minus the same contrast at shift $.7$, paired by replication: mean (paired standard error) and the number of the 50 replications in which it is positive.}
\label{web-tab:sim-shift61-more}
\resizebox{\textwidth}{!}{\begin{minipage}{1.2\textwidth}\centering\input{tables/sim_shift61_more.tex}\end{minipage}}
\end{table}

%% file: tables/sim51_n1000.tex
\begin{tabular}{lccccc}
\toprule
Method & $\rho=1$ & $\rho=0.8$ & $\rho=0.6$ & $\rho=0.4$ & $\rho=0.2$\\
\midrule
\multicolumn{6}{l}{\textit{Linear mechanism}}\\
DASH-IDR & 48.98 (0.04) & 48.95 (0.04) & 48.86 (0.04) & 46.38 (0.22) & 39.21 (1.03)\\
AUX-IDR & 48.98 (0.04) & 48.95 (0.04) & 48.87 (0.04) & 44.51 (0.10) & 27.00 (0.10)\\
DWL-IDR & \multicolumn{5}{c}{48.61 (0.04)}\\
L-O & \multicolumn{5}{c}{49.31 (0.27)}\\
K-O & \multicolumn{5}{c}{45.52 (0.28)}\\
Grid-SOWL & \multicolumn{5}{c}{43.56 (0.11)}\\
Grid-SAL & \multicolumn{5}{c}{43.56 (0.11)}\\
Broadcast-Q & \multicolumn{5}{c}{41.74 (0.07)}\\
Observed doses & \multicolumn{5}{c}{20.39 (0.06)}\\
Oracle & \multicolumn{5}{c}{50.03 (0.03)}\\
\midrule
\multicolumn{6}{l}{\textit{Nonlinear mechanism}}\\
DASH-IDR & 42.32 (0.11) & 41.82 (0.11) & 41.10 (0.12) & 39.33 (0.13) & 35.21 (0.18)\\
AUX-IDR & 40.84 (0.10) & 40.32 (0.13) & 39.28 (0.13) & 37.11 (0.14) & 32.68 (0.14)\\
DWL-IDR & \multicolumn{5}{c}{38.55 (0.16)}\\
L-O & \multicolumn{5}{c}{17.32 (0.14)}\\
K-O & \multicolumn{5}{c}{33.91 (0.42)}\\
Grid-SOWL & \multicolumn{5}{c}{31.72 (0.47)}\\
Grid-SAL & \multicolumn{5}{c}{31.78 (0.44)}\\
Broadcast-Q & \multicolumn{5}{c}{35.19 (0.25)}\\
Observed doses & \multicolumn{5}{c}{20.45 (0.07)}\\
Oracle & \multicolumn{5}{c}{50.03 (0.03)}\\
\bottomrule
\end{tabular}

%% file: tables/sim51_full_linear.tex
\begin{tabular}{llcccc}
\toprule
$\rho$ & Method & $N=100$ & $N=500$ & $N=1000$ & $N=5000$\\
\midrule
1 & DASH-IDR & 45.28 (0.40) & 48.89 (0.05) & 48.98 (0.04) & 49.05 (0.03)\\
 & AUX-IDR & 45.71 (0.36) & 48.89 (0.05) & 48.98 (0.04) & 49.05 (0.03)\\
\addlinespace[2pt]
0.8 & DASH-IDR & 44.69 (0.47) & 48.84 (0.05) & 48.95 (0.04) & 49.05 (0.03)\\
 & AUX-IDR & 45.20 (0.42) & 48.85 (0.05) & 48.95 (0.04) & 49.04 (0.03)\\
\addlinespace[2pt]
0.6 & DASH-IDR & 43.82 (0.52) & 48.68 (0.06) & 48.86 (0.04) & 49.00 (0.03)\\
 & AUX-IDR & 44.27 (0.46) & 48.68 (0.06) & 48.87 (0.04) & 49.01 (0.03)\\
\addlinespace[2pt]
0.4 & DASH-IDR & 39.63 (0.55) & 45.71 (0.22) & 46.38 (0.22) & 46.52 (0.24)\\
 & AUX-IDR & 39.22 (0.51) & 44.24 (0.16) & 44.51 (0.10) & 44.10 (0.07)\\
\addlinespace[2pt]
0.2 & DASH-IDR & 29.51 (0.70) & 36.86 (0.98) & 39.21 (1.03) & 39.86 (0.99)\\
 & AUX-IDR & 26.18 (0.24) & 26.88 (0.15) & 27.00 (0.10) & 26.79 (0.05)\\
\addlinespace[2pt]
\midrule
all & DWL-IDR & 43.66 (0.45) & 48.33 (0.06) & 48.61 (0.04) & 48.80 (0.03)\\
all & L-O & 44.43 (0.72) & 47.99 (0.46) & 49.31 (0.27) & 50.02 (0.03)\\
all & K-O & 36.95 (0.81) & 44.11 (0.44) & 45.52 (0.28) & 47.73 (0.27)\\
all & Grid-SOWL & 34.17 (0.29) & 41.55 (0.15) & 43.56 (0.11) & 45.32 (0.10)\\
all & Grid-SAL & 33.51 (0.30) & 41.22 (0.17) & 43.56 (0.11) & 45.29 (0.11)\\
all & Broadcast-Q & 39.74 (0.69) & 41.68 (0.12) & 41.74 (0.07) & 41.67 (0.05)\\
all & Observed doses & 20.33 (0.20) & 20.32 (0.10) & 20.39 (0.06) & 20.37 (0.04)\\
all & Oracle & 49.98 (0.05) & 50.02 (0.03) & 50.03 (0.03) & 50.02 (0.03)\\
\bottomrule
\end{tabular}

%% file: tables/sim51_full_nonlinear.tex
\begin{tabular}{llcccc}
\toprule
$\rho$ & Method & $N=100$ & $N=500$ & $N=1000$ & $N=5000$\\
\midrule
1 & DASH-IDR & 30.46 (0.29) & 39.58 (0.15) & 42.32 (0.11) & 46.66 (0.05)\\
 & AUX-IDR & 28.66 (0.26) & 37.59 (0.13) & 40.84 (0.10) & 46.71 (0.05)\\
\addlinespace[2pt]
0.8 & DASH-IDR & 30.11 (0.30) & 39.29 (0.14) & 41.82 (0.11) & 46.35 (0.06)\\
 & AUX-IDR & 28.19 (0.29) & 36.87 (0.13) & 40.32 (0.13) & 46.32 (0.05)\\
\addlinespace[2pt]
0.6 & DASH-IDR & 29.94 (0.27) & 38.52 (0.14) & 41.10 (0.12) & 45.64 (0.06)\\
 & AUX-IDR & 27.92 (0.26) & 36.09 (0.11) & 39.28 (0.13) & 45.36 (0.06)\\
\addlinespace[2pt]
0.4 & DASH-IDR & 28.74 (0.30) & 37.10 (0.13) & 39.33 (0.13) & 43.94 (0.09)\\
 & AUX-IDR & 26.82 (0.28) & 34.52 (0.13) & 37.11 (0.14) & 43.23 (0.08)\\
\addlinespace[2pt]
0.2 & DASH-IDR & 26.47 (0.32) & 33.33 (0.15) & 35.21 (0.18) & 39.65 (0.19)\\
 & AUX-IDR & 24.98 (0.27) & 30.59 (0.12) & 32.68 (0.14) & 38.33 (0.09)\\
\addlinespace[2pt]
\midrule
all & DWL-IDR & 26.89 (0.29) & 35.65 (0.16) & 38.55 (0.16) & 44.73 (0.08)\\
all & L-O & 16.13 (0.22) & 16.93 (0.14) & 17.32 (0.14) & 17.64 (0.08)\\
all & K-O & 21.25 (0.38) & 29.85 (0.51) & 33.91 (0.42) & 40.57 (0.78)\\
all & Grid-SOWL & 22.00 (0.49) & 29.92 (0.41) & 31.72 (0.47) & 33.67 (0.47)\\
all & Grid-SAL & 21.58 (0.46) & 29.59 (0.41) & 31.78 (0.44) & 33.77 (0.46)\\
all & Broadcast-Q & 31.77 (1.25) & 33.99 (0.64) & 35.19 (0.25) & 35.13 (0.12)\\
all & Observed doses & 20.51 (0.18) & 20.39 (0.10) & 20.45 (0.07) & 20.48 (0.04)\\
all & Oracle & 49.98 (0.05) & 50.02 (0.03) & 50.03 (0.03) & 50.02 (0.03)\\
\bottomrule
\end{tabular}

%% file: tables/sim51_gaps.tex
\begin{tabular}{lllcccc}
\toprule
Mechanism & Comparison & $\rho$ & $N=100$ & $N=500$ & $N=1000$ & $N=5000$\\
\midrule
Linear & DASH $-$ DWL & 1 & $+1.62$ (0.45) [41] & $+0.56$ (0.03) [50] & $+0.37$ (0.02) [50] & $+0.26$ (0.01) [50]\\
 &  & 0.8 & $+1.03$ (0.53) [36] & $+0.51$ (0.03) [50] & $+0.35$ (0.02) [50] & $+0.25$ (0.01) [50]\\
 &  & 0.6 & $+0.16$ (0.52) [32] & $+0.34$ (0.03) [47] & $+0.26$ (0.02) [49] & $+0.20$ (0.01) [50]\\
 &  & 0.4 & $-4.03$ (0.56) [4] & $-2.62$ (0.22) [1] & $-2.23$ (0.22) [0] & $-2.28$ (0.24) [2]\\
 &  & 0.2 & $-14.15$ (0.74) [1] & $-11.48$ (0.99) [0] & $-9.40$ (1.03) [0] & $-8.94$ (0.99) [0]\\
\addlinespace[2pt]
 & DASH $-$ AUX & 1 & $-0.42$ (0.26) [18] & $-0.00$ (0.01) [23] & $+0.00$ (0.00) [25] & $+0.00$ (0.00) [24]\\
 &  & 0.8 & $-0.51$ (0.28) [20] & $-0.00$ (0.00) [23] & $+0.00$ (0.00) [24] & $+0.00$ (0.00) [27]\\
 &  & 0.6 & $-0.44$ (0.19) [24] & $-0.00$ (0.01) [21] & $-0.01$ (0.01) [16] & $-0.00$ (0.00) [23]\\
 &  & 0.4 & $+0.41$ (0.25) [30] & $+1.47$ (0.21) [43] & $+1.87$ (0.21) [45] & $+2.42$ (0.26) [47]\\
 &  & 0.2 & $+3.34$ (0.59) [41] & $+9.98$ (0.93) [49] & $+12.21$ (1.00) [49] & $+13.07$ (0.99) [50]\\
\midrule
Nonlinear & DASH $-$ DWL & 1 & $+3.56$ (0.37) [46] & $+3.93$ (0.21) [50] & $+3.77$ (0.15) [50] & $+1.93$ (0.08) [50]\\
 &  & 0.8 & $+3.22$ (0.40) [42] & $+3.64$ (0.19) [50] & $+3.27$ (0.14) [50] & $+1.62$ (0.08) [50]\\
 &  & 0.6 & $+3.04$ (0.35) [45] & $+2.87$ (0.19) [50] & $+2.55$ (0.12) [50] & $+0.90$ (0.07) [49]\\
 &  & 0.4 & $+1.84$ (0.37) [36] & $+1.45$ (0.19) [44] & $+0.78$ (0.16) [35] & $-0.80$ (0.08) [4]\\
 &  & 0.2 & $-0.43$ (0.34) [22] & $-2.31$ (0.19) [3] & $-3.34$ (0.21) [0] & $-5.08$ (0.18) [0]\\
\addlinespace[2pt]
 & DASH $-$ AUX & 1 & $+1.80$ (0.27) [40] & $+1.98$ (0.16) [49] & $+1.48$ (0.09) [50] & $-0.05$ (0.06) [23]\\
 &  & 0.8 & $+1.92$ (0.28) [41] & $+2.42$ (0.15) [49] & $+1.50$ (0.11) [49] & $+0.03$ (0.06) [28]\\
 &  & 0.6 & $+2.02$ (0.26) [44] & $+2.43$ (0.14) [49] & $+1.82$ (0.11) [50] & $+0.27$ (0.07) [37]\\
 &  & 0.4 & $+1.92$ (0.25) [42] & $+2.58$ (0.16) [48] & $+2.21$ (0.13) [49] & $+0.70$ (0.08) [46]\\
 &  & 0.2 & $+1.48$ (0.26) [41] & $+2.74$ (0.17) [50] & $+2.53$ (0.16) [49] & $+1.32$ (0.18) [44]\\
\bottomrule
\end{tabular}

%% file: tables/ablation_52.tex
\begin{tabular}{lccccc}
\toprule
Learner & $\rho=1$ & $\rho=0.8$ & $\rho=0.6$ & $\rho=0.4$ & $\rho=0.2$\\
\midrule
\multicolumn{6}{l}{\textit{Linear mechanism}}\\
DASH-IDR & 48.98 (0.04) & 48.95 (0.04) & 48.86 (0.04) & 46.38 (0.22) & 39.21 (1.03)\\
Critic only & 39.42 (1.84) & 38.35 (2.00) & 37.60 (1.94) & 35.49 (1.91) & 34.43 (1.85)\\
 & {\footnotesize [+9.56; 50]} & {\footnotesize [+10.60; 50]} & {\footnotesize [+11.27; 50]} & {\footnotesize [+10.89; 46]} & {\footnotesize [+4.78; 33]}\\[1pt]
Auxiliary critic & 48.98 (0.04) & 48.95 (0.04) & 48.87 (0.04) & 46.36 (0.23) & 39.08 (1.06)\\
 & {\footnotesize [+0.00; 13]} & {\footnotesize [+0.00; 15]} & {\footnotesize [$-$0.00; 22]} & {\footnotesize [+0.02; 25]} & {\footnotesize [+0.13; 32]}\\[1pt]
Discretized dose & 33.58 (0.12) & 33.56 (0.12) & 33.56 (0.12) & 32.74 (0.15) & 29.24 (0.50)\\
 & {\footnotesize [+15.40; 50]} & {\footnotesize [+15.39; 50]} & {\footnotesize [+15.31; 50]} & {\footnotesize [+13.64; 50]} & {\footnotesize [+9.97; 50]}\\[1pt]
AUX-IDR & 48.98 (0.04) & 48.95 (0.04) & 48.87 (0.04) & 44.51 (0.10) & 27.00 (0.10)\\
 & {\footnotesize [+0.00; 25]} & {\footnotesize [+0.00; 24]} & {\footnotesize [$-$0.01; 16]} & {\footnotesize [+1.87; 45]} & {\footnotesize [+12.21; 49]}\\[1pt]
DWL-IDR & 48.61 (0.04) & 48.61 (0.04) & 48.61 (0.04) & 48.61 (0.04) & 48.61 (0.04)\\
 & {\footnotesize [+0.37; 50]} & {\footnotesize [+0.35; 50]} & {\footnotesize [+0.26; 49]} & {\footnotesize [$-$2.23; 0]} & {\footnotesize [$-$9.40; 0]}\\[1pt]
\addlinespace[2pt]
\multicolumn{1}{l}{\footnotesize Seeds with $\alpha_{\mathrm{sh}}=0$} & 23 & 20 & 13 & 4 & 2\\
\midrule
\multicolumn{6}{l}{\textit{Nonlinear mechanism}}\\
DASH-IDR & 42.32 (0.11) & 41.82 (0.11) & 41.10 (0.12) & 39.33 (0.13) & 35.21 (0.18)\\
Critic only & 27.33 (1.08) & 27.35 (1.08) & 27.30 (1.08) & 27.27 (1.07) & 27.31 (1.08)\\
 & {\footnotesize [+14.99; 50]} & {\footnotesize [+14.47; 50]} & {\footnotesize [+13.80; 50]} & {\footnotesize [+12.06; 50]} & {\footnotesize [+7.90; 48]}\\[1pt]
Auxiliary critic & 42.26 (0.12) & 41.75 (0.13) & 41.01 (0.13) & 39.26 (0.16) & 35.15 (0.20)\\
 & {\footnotesize [+0.07; 23]} & {\footnotesize [+0.07; 23]} & {\footnotesize [+0.10; 26]} & {\footnotesize [+0.06; 26]} & {\footnotesize [+0.06; 26]}\\[1pt]
Discretized dose & 37.52 (0.13) & 37.38 (0.13) & 37.11 (0.14) & 36.47 (0.12) & 34.36 (0.12)\\
 & {\footnotesize [+4.80; 50]} & {\footnotesize [+4.45; 50]} & {\footnotesize [+4.00; 50]} & {\footnotesize [+2.85; 50]} & {\footnotesize [+0.85; 38]}\\[1pt]
AUX-IDR & 40.84 (0.10) & 40.32 (0.13) & 39.28 (0.13) & 37.11 (0.14) & 32.68 (0.14)\\
 & {\footnotesize [+1.48; 50]} & {\footnotesize [+1.50; 49]} & {\footnotesize [+1.82; 50]} & {\footnotesize [+2.21; 49]} & {\footnotesize [+2.53; 49]}\\[1pt]
DWL-IDR & 38.55 (0.16) & 38.55 (0.16) & 38.55 (0.16) & 38.55 (0.16) & 38.55 (0.16)\\
 & {\footnotesize [+3.77; 50]} & {\footnotesize [+3.27; 50]} & {\footnotesize [+2.55; 50]} & {\footnotesize [+0.78; 35]} & {\footnotesize [$-$3.34; 0]}\\[1pt]
\addlinespace[2pt]
\multicolumn{1}{l}{\footnotesize Seeds with $\alpha_{\mathrm{sh}}=0$} & 0 & 0 & 0 & 0 & 0\\
\bottomrule
\end{tabular}

%% file: tables/alpha0_53.tex
\begin{tabular}{lccccc}
\toprule
Learner & $\rho=1$ & $\rho=0.8$ & $\rho=0.6$ & $\rho=0.4$ & $\rho=0.2$\\
\midrule
\multicolumn{6}{l}{\textit{Linear mechanism}}\\
DASH-IDR & 48.98 (0.04) & 48.95 (0.04) & 48.86 (0.04) & 46.38 (0.22) & 39.21 (1.03)\\
No critic, $\alpha_{\mathrm{sh}}=0$ & 48.98 (0.04) & 48.95 (0.04) & 48.87 (0.04) & 44.53 (0.10) & 27.12 (0.10)\\
 & {\footnotesize [+0.00; 14]} & {\footnotesize [+0.00; 13]} & {\footnotesize [$-$0.01; 13]} & {\footnotesize [+1.85; 44]} & {\footnotesize [+12.09; 47]}\\[1pt]
AUX-IDR & 48.98 (0.04) & 48.95 (0.04) & 48.87 (0.04) & 44.51 (0.10) & 27.00 (0.10)\\
 & {\footnotesize [$-$0.00; 22]} & {\footnotesize [+0.00; 22]} & {\footnotesize [+0.00; 21]} & {\footnotesize [+0.01; 31]} & {\footnotesize [+0.11; 47]}\\[1pt]
$\alpha_{\mathrm{sh}}=0$ chosen & 23 & 20 & 13 & 4 & 2\\
\midrule
\multicolumn{6}{l}{\textit{Nonlinear mechanism}}\\
DASH-IDR & 42.32 (0.11) & 41.82 (0.11) & 41.10 (0.12) & 39.33 (0.13) & 35.21 (0.18)\\
No critic, $\alpha_{\mathrm{sh}}=0$ & 42.34 (0.13) & 41.88 (0.12) & 41.18 (0.12) & 39.55 (0.12) & 35.30 (0.14)\\
 & {\footnotesize [$-$0.02; 21]} & {\footnotesize [$-$0.06; 27]} & {\footnotesize [$-$0.08; 22]} & {\footnotesize [$-$0.22; 17]} & {\footnotesize [$-$0.09; 25]}\\[1pt]
AUX-IDR & 40.84 (0.10) & 40.32 (0.13) & 39.28 (0.13) & 37.11 (0.14) & 32.68 (0.14)\\
 & {\footnotesize [+1.50; 49]} & {\footnotesize [+1.56; 49]} & {\footnotesize [+1.90; 50]} & {\footnotesize [+2.43; 50]} & {\footnotesize [+2.62; 50]}\\[1pt]
$\alpha_{\mathrm{sh}}=0$ chosen & 0 & 0 & 0 & 0 & 0\\
\bottomrule
\end{tabular}

%% file: tables/critic_54.tex
\begin{tabular}{lcccccc}
\toprule
 & \multicolumn{3}{c}{Auxiliary aligned} & \multicolumn{3}{c}{Auxiliary biased in $R$}\\
\cmidrule(lr){2-4}\cmidrule(lr){5-7}
Learner & $N=100$ & $N=500$ & $N=1000$ & $N=100$ & $N=500$ & $N=1000$\\
\midrule
\multicolumn{7}{l}{\textit{Linear mechanism}}\\
DASH-IDR & 41.35 (0.40) & 49.12 (0.06) & 49.25 (0.04) & 22.97 (0.70) & 47.17 (0.21) & 48.98 (0.05)\\
Auxiliary critic & 41.98 (0.35) & 48.44 (0.12) & 49.09 (0.05) & 22.37 (0.37) & 24.68 (0.18) & 25.85 (0.15)\\
 & {\footnotesize [$-$0.64; 14]} & {\footnotesize [+0.68; 43]} & {\footnotesize [+0.16; 39]} & {\footnotesize [+0.60; 20]} & {\footnotesize [+22.49; 50]} & {\footnotesize [+23.14; 50]}\\[1pt]
No critic, $\alpha_{\mathrm{sh}}=0$ & 41.28 (0.36) & 46.02 (0.17) & 47.34 (0.10) & 22.66 (0.30) & 24.81 (0.15) & 25.87 (0.14)\\
 & {\footnotesize [+0.07; 24]} & {\footnotesize [+3.10; 50]} & {\footnotesize [+1.91; 50]} & {\footnotesize [+0.31; 19]} & {\footnotesize [+22.36; 50]} & {\footnotesize [+23.12; 50]}\\[1pt]
AUX-IDR & 41.26 (0.35) & 46.02 (0.18) & 47.35 (0.10) & 22.64 (0.29) & 24.76 (0.16) & 25.88 (0.14)\\
DWL-IDR & 31.95 (0.49) & 38.38 (0.32) & 41.61 (0.36) & 31.95 (0.49) & 38.38 (0.32) & 41.61 (0.36)\\
 & {\footnotesize [+9.40; 50]} & {\footnotesize [+10.74; 50]} & {\footnotesize [+7.63; 50]} & {\footnotesize [$-$8.98; 2]} & {\footnotesize [+8.79; 50]} & {\footnotesize [+7.37; 50]}\\[1pt]
Observed & 19.97 (0.23) & 19.69 (0.09) & 19.62 (0.07) & 19.97 (0.23) & 19.69 (0.09) & 19.62 (0.07)\\
Oracle & 50.05 (0.06) & 50.07 (0.04) & 50.04 (0.03) & 50.05 (0.06) & 50.07 (0.04) & 50.04 (0.03)\\
\midrule
\multicolumn{7}{l}{\textit{Nonlinear mechanism}}\\
DASH-IDR & 27.40 (0.33) & 38.62 (0.25) & 44.27 (0.14) & 19.62 (0.44) & 33.82 (0.70) & 43.15 (0.18)\\
Auxiliary critic & 28.05 (0.25) & 38.99 (0.19) & 42.73 (0.13) & 20.07 (0.38) & 23.15 (0.12) & 24.00 (0.12)\\
 & {\footnotesize [$-$0.65; 16]} & {\footnotesize [$-$0.36; 23]} & {\footnotesize [+1.54; 44]} & {\footnotesize [$-$0.46; 24]} & {\footnotesize [+10.66; 48]} & {\footnotesize [+19.15; 50]}\\[1pt]
No critic, $\alpha_{\mathrm{sh}}=0$ & 28.11 (0.27) & 36.31 (0.15) & 38.95 (0.13) & 21.09 (0.22) & 23.39 (0.14) & 24.09 (0.12)\\
 & {\footnotesize [$-$0.71; 15]} & {\footnotesize [+2.32; 46]} & {\footnotesize [+5.32; 50]} & {\footnotesize [$-$1.47; 15]} & {\footnotesize [+10.43; 47]} & {\footnotesize [+19.07; 50]}\\[1pt]
AUX-IDR & 28.11 (0.27) & 36.28 (0.15) & 38.95 (0.13) & 21.01 (0.25) & 23.39 (0.15) & 24.14 (0.12)\\
DWL-IDR & 24.59 (0.24) & 29.71 (0.18) & 31.78 (0.13) & 24.59 (0.24) & 29.71 (0.18) & 31.78 (0.13)\\
 & {\footnotesize [+2.80; 41]} & {\footnotesize [+8.92; 50]} & {\footnotesize [+12.49; 50]} & {\footnotesize [$-$4.98; 0]} & {\footnotesize [+4.11; 39]} & {\footnotesize [+11.38; 50]}\\[1pt]
Observed & 20.71 (0.23) & 20.39 (0.10) & 20.35 (0.07) & 20.71 (0.23) & 20.39 (0.10) & 20.35 (0.07)\\
Oracle & 50.05 (0.06) & 50.07 (0.04) & 50.04 (0.03) & 50.05 (0.06) & 50.07 (0.04) & 50.04 (0.03)\\
\bottomrule
\end{tabular}

%% file: tables/sim_recon.tex
\begin{tabular}{llcccc}
\toprule
Auxiliary & $N$ & DASH-IDR & Reconstruction & Difference & Wins\\
\midrule
\multicolumn{6}{l}{\textit{Linear mechanism}}\\
Aligned & 100 & 41.35 (0.40) & 31.65 (0.75) & +9.70 (0.68) & 50\\
 & 500 & 49.12 (0.06) & 49.14 (0.06) & $-$0.02 (0.01) & 20\\
 & 1000 & 49.25 (0.04) & 49.24 (0.04) & 0.00 (0.00) & 28\\
Biased in $R$ & 100 & 22.97 (0.70) & 27.15 (0.74) & $-$4.18 (0.60) & 5\\
 & 500 & 47.17 (0.21) & 47.64 (0.17) & $-$0.47 (0.09) & 7\\
 & 1000 & 48.98 (0.05) & 49.04 (0.06) & $-$0.05 (0.02) & 21\\
\midrule
\multicolumn{6}{l}{\textit{Nonlinear mechanism}}\\
Aligned & 100 & 27.40 (0.33) & 21.81 (0.32) & +5.59 (0.42) & 48\\
 & 500 & 38.62 (0.25) & 36.93 (0.57) & +1.69 (0.46) & 37\\
 & 1000 & 44.27 (0.14) & 44.90 (0.13) & $-$0.63 (0.10) & 8\\
Biased in $R$ & 100 & 19.62 (0.44) & 21.81 (0.32) & $-$2.20 (0.47) & 10\\
 & 500 & 33.82 (0.70) & 36.93 (0.57) & $-$3.11 (0.42) & 4\\
 & 1000 & 43.15 (0.18) & 44.90 (0.13) & $-$1.74 (0.17) & 2\\
\bottomrule
\end{tabular}

%% file: tables/sim_shift61.tex
\begin{tabular}{llccccccc}
\toprule
 & & \multicolumn{4}{c}{Mean (SE)} & \multicolumn{3}{c}{DASH-IDR minus the version: mean (SE), wins}\\
\cmidrule(lr){3-6}\cmidrule(lr){7-9}
Shift & $N$ & DASH-IDR & DWL-IDR & No critic & Reconstruction & DWL-IDR & No critic & Reconstruction\\
\midrule
\multicolumn{9}{l}{\textit{Linear mechanism}}\\
$.7$ & 100 & 26.85 (0.56) & 32.42 (0.48) & 27.13 (0.41) & 30.11 (0.88) & $-$5.57 (0.70), 5 & $-$0.28 (0.45), 13 & $-$3.26 (0.68), 11\\
 & 500 & 48.70 (0.14) & 37.75 (0.41) & 29.13 (0.15) & 48.78 (0.13) & +10.96 (0.44), 50 & +19.57 (0.16), 50 & $-$0.07 (0.03), 17\\
 & 1000 & 49.24 (0.04) & 40.56 (0.35) & 29.50 (0.09) & 49.24 (0.04) & +8.68 (0.36), 50 & +19.74 (0.09), 50 & 0.00 (0.01), 23\\
$1.2$ & 100 & 22.68 (0.82) & 32.42 (0.48) & 22.05 (0.31) & 27.32 (0.90) & $-$9.74 (0.82), 1 & +0.63 (0.70), 25 & $-$4.64 (0.66), 7\\
 & 500 & 47.29 (0.21) & 37.75 (0.41) & 24.62 (0.16) & 47.60 (0.17) & +9.55 (0.48), 50 & +22.68 (0.27), 50 & $-$0.31 (0.09), 13\\
 & 1000 & 48.94 (0.06) & 40.56 (0.35) & 25.92 (0.13) & 48.98 (0.06) & +8.38 (0.36), 50 & +23.02 (0.15), 50 & $-$0.04 (0.02), 20\\
\midrule
\multicolumn{9}{l}{\textit{Nonlinear mechanism}}\\
$.7$ & 100 & 22.83 (0.31) & 24.40 (0.27) & 23.49 (0.25) & 21.61 (0.31) & $-$1.56 (0.38), 14 & $-$0.66 (0.28), 10 & +1.22 (0.36), 38\\
 & 500 & 35.40 (0.53) & 29.68 (0.16) & 27.13 (0.14) & 36.88 (0.63) & +5.73 (0.60), 44 & +8.27 (0.56), 49 & $-$1.48 (0.30), 6\\
 & 1000 & 43.30 (0.18) & 31.44 (0.15) & 27.96 (0.12) & 44.91 (0.15) & +11.86 (0.23), 50 & +15.34 (0.22), 50 & $-$1.61 (0.15), 3\\
$1.2$ & 100 & 19.38 (0.39) & 24.40 (0.27) & 20.75 (0.22) & 21.61 (0.31) & $-$5.02 (0.47), 2 & $-$1.37 (0.40), 17 & $-$2.23 (0.47), 13\\
 & 500 & 34.43 (0.76) & 29.68 (0.16) & 23.36 (0.13) & 36.88 (0.63) & +4.75 (0.82), 41 & +11.07 (0.77), 47 & $-$2.45 (0.31), 2\\
 & 1000 & 43.27 (0.17) & 31.44 (0.15) & 24.21 (0.15) & 44.91 (0.15) & +11.83 (0.23), 50 & +19.06 (0.22), 50 & $-$1.64 (0.14), 1\\
\bottomrule
\end{tabular}

%% file: tables/sim_shift61_more.tex
\begin{tabular}{llccccc}
\toprule
 & & \multicolumn{3}{c}{Mean (SE)} & \multicolumn{2}{c}{Reconstruction minus: mean (SE), wins}\\
\cmidrule(lr){3-5}\cmidrule(lr){6-7}
Shift & $N$ & AUX-IDR & Observed & Oracle & No critic & DWL-IDR\\
\midrule
\multicolumn{7}{l}{\textit{Linear mechanism}}\\
$.7$ & 100 & 27.08 (0.42) & 19.31 (0.20) & 50.03 (0.04) & +2.98 (0.73), 37 & $-$2.31 (0.85), 19\\
 & 500 & 29.20 (0.14) & 19.69 (0.08) & 50.02 (0.03) & +19.64 (0.16), 50 & +11.03 (0.44), 50\\
 & 1000 & 29.50 (0.09) & 19.52 (0.08) & 49.98 (0.03) & +19.74 (0.09), 50 & +8.68 (0.36), 50\\
$1.2$ & 100 & 22.32 (0.31) & 19.31 (0.20) & 50.03 (0.04) & +5.27 (0.77), 45 & $-$5.10 (0.85), 9\\
 & 500 & 24.58 (0.16) & 19.69 (0.08) & 50.02 (0.03) & +22.99 (0.24), 50 & +9.86 (0.45), 50\\
 & 1000 & 25.94 (0.13) & 19.52 (0.08) & 49.98 (0.03) & +23.06 (0.15), 50 & +8.42 (0.36), 50\\
\midrule
\multicolumn{7}{l}{\textit{Nonlinear mechanism}}\\
$.7$ & 100 & 23.48 (0.24) & 19.95 (0.22) & 50.03 (0.04) & $-$1.88 (0.38), 13 & $-$2.79 (0.33), 5\\
 & 500 & 27.12 (0.14) & 20.39 (0.08) & 50.02 (0.03) & +9.75 (0.65), 48 & +7.20 (0.68), 43\\
 & 1000 & 27.96 (0.13) & 20.21 (0.08) & 49.98 (0.03) & +16.95 (0.19), 50 & +13.46 (0.21), 50\\
$1.2$ & 100 & 20.74 (0.22) & 19.95 (0.22) & 50.03 (0.04) & +0.86 (0.35), 32 & $-$2.79 (0.33), 5\\
 & 500 & 23.33 (0.14) & 20.39 (0.08) & 50.02 (0.03) & +13.52 (0.65), 49 & +7.20 (0.68), 43\\
 & 1000 & 24.24 (0.14) & 20.21 (0.08) & 49.98 (0.03) & +20.70 (0.19), 50 & +13.46 (0.21), 50\\
\bottomrule
\end{tabular}

\medskip

\begin{tabular}{llcc}
\toprule
 & & \multicolumn{2}{c}{Shift $1.2$ minus shift $.7$: mean (SE), positive}\\
\cmidrule(lr){3-4}
Mechanism & $N$ & DASH-IDR minus no critic & DASH-IDR minus reconstruction\\
\midrule
Linear & 100 & +0.91 (0.66), 28 & $-$1.39 (0.72), 18\\
 & 500 & +3.11 (0.26), 49 & $-$0.24 (0.09), 21\\
 & 1000 & +3.27 (0.12), 50 & $-$0.05 (0.02), 21\\
Nonlinear & 100 & $-$0.71 (0.37), 22 & $-$3.46 (0.41), 3\\
 & 500 & +2.80 (0.36), 44 & $-$0.97 (0.33), 16\\
 & 1000 & +3.72 (0.15), 50 & $-$0.03 (0.06), 22\\
\bottomrule
\end{tabular}

%% file: supplement/appendices_realdata.tex
\section{Tirzepatide application}
\label{web-app:realdata}

This appendix describes the data (Web Appendix~\ref{web-app:realdata-cohort}), the learners (Web Appendix~\ref{web-app:realdata-learners}) and the evaluation (Web Appendix~\ref{web-app:realdata-fqe}) behind Section~\ref{sec:realdata}, and gives the complete matched contrasts (Web Appendix~\ref{web-app:realdata-ablation}), the comparison with all learners (Web Appendix~\ref{web-app:realdata-all}), the dose-support restriction (Web Appendix~\ref{web-app:realdata-support}), the sensitivity analyses (Web Appendix~\ref{web-app:realdata-sensitivity}), and the scope of the analysis and data access (Web Appendix~\ref{web-sub:realdata-scope}).

\subsection{Data and analysis cohort}
\label{web-app:realdata-cohort}

The records come from the University of California COVID Research Data Set (UC CORDS), a limited data set of electronic health records of patients tested for COVID-19 at University of California medical centers, stored in the OMOP common data model. The primary outcome, hemoglobin A1c (HbA1c), is measured every few months, while tirzepatide exposures and body weight are recorded more often, so several dose decisions precede each primary measurement.

\paragraph{Exposures.} Tirzepatide exposures are drug-exposure records of the six standard tirzepatide drug concepts, whose strengths are $2.5$, $5$, $7.5$, $10$, $12.5$ and $15$ mg (codes $0$ to $5$). No other tirzepatide concept occurs in the exposure table. The start of an exposure is its start date-time, or its start date when the time is missing. Records with the same patient, start date and strength are collapsed into one. This leaves 3,523 exposure records for 745 patients.

\paragraph{Measurements.} A measurement is dated by its measurement date and must have a numeric value. Same-day measurements of the same concept are averaged. HbA1c uses the three measurement concepts whose names contain ``A1c'' and whose values are reported as a percentage of total hemoglobin, restricted to values in $[3,20]$. Weight is converted to kilograms and height to meters from the recorded unit. In the state, BMI is a weight divided by the square of the latest height recorded on or before the decision day, retained in $[15,80]$ kg/m$^2$.

\paragraph{Windows and decisions.} For each patient, the first HbA1c date is retained, then the next date at least 28 days after the last retained one, and so on. Consecutive retained dates $(t_0,t_1)$ define a window, and an exposure belongs to the window with $t_0\le\text{start}<t_1$. A window is kept if it contains at least one exposure. Its decisions are its exposures in order of start date, and its reward is $R_{ij}=\mathrm{HbA1c}(t_0)-\mathrm{HbA1c}(t_1)$, the decrease in HbA1c in percentage points, so larger values are better.

\paragraph{Auxiliary reward.} For a decision starting at $s$, let $u$ be the start of the next decision in the window, or $t_1$ for the last decision. Let $h_i$ be the median of patient $i$'s daily mean heights, and $L(\cdot)$ the linear interpolation of the patient's weight between the two BMI measurements that bracket a time point, defined only when these are at most 365 days apart and the time point lies between the first and last BMI measurement. The auxiliary reward is $\{L(s)-L(u)\}/h_i^2$, the decrease in BMI at a fixed height, so that differences between recorded heights do not enter it. It is missing when $L(s)$ or $L(u)$ is undefined. Of the 228 patients, 179 have more than one distinct recorded height, and the heights nearest to the two ends of a reward interval differ for 111 of the 761 decisions with a BMI reward and an interval of positive length. A missing BMI reward is treated as a missing observation of the auxiliary reward, not as a missing decision: the decision keeps its place in its window, with its recorded state, dose and next state, and contributes nothing to the auxiliary term.

\paragraph{Analysis cohort.} A patient is retained if, in every window, the state and dose sequences have the same length, every state and dose is finite, and the window reward is finite. One patient fails this check and is excluded with all windows; no sequence is truncated or padded. Web Table~\ref{web-tab:realdata-flow} gives the counts. Of the 228 patients analyzed, 159 have one window, 56 have two, 11 have three and 2 have four. Decisions with a BMI reward are $83\%$ of all decisions; averaged over training patients, so that each patient counts equally as in the auxiliary term, their share has median $78\%$ (range $74\%$ to $82\%$) across partitions. In 16 windows, 22 pairs of consecutive decisions start on the same day, with identical recorded states and a higher dose code for the second; the recorded start times do not order them, and Web Appendix~\ref{web-app:realdata-sensitivity} collapses each pair.

\begin{table}[H]
\centering\small
\caption{Construction of the tirzepatide analysis cohort. Decisions without a BMI reward stay in their windows and have zero weight in the auxiliary term.}
\label{web-tab:realdata-flow}
\begin{tabular}{lrrr}
\toprule
Stage & Patients & Windows & Decisions\\
\midrule
Tirzepatide exposure at one of the six strengths & 745 & -- & --\\
At least one HbA1c window with a decision & 229 & 314 & 945\\
After the alignment check & 228 & 312 & 935\\
\quad decisions with a BMI reward & & & 779\\
\quad windows without any BMI reward (kept whole) & & 51 & 115\\
\quad decisions without a BMI reward in windows with one elsewhere & & 23 & 41\\
Analysis data & 228 & 312 & 935\\
\bottomrule
\end{tabular}
\end{table}

\paragraph{State.} Web Table~\ref{web-tab:realdata-state} lists the 22 state features. Every feature is computed from records dated on or before the day of the decision. For BMI, the height is the latest one recorded on or before that day; the height nearest in time to the weight would have been recorded after the decision day for 59 of the 844 decisions with a BMI value. A record dated on the decision day precedes the dose in this construction unless both carry a time of day and the record is timed after the dose: 35 of the 935 exposure starts carry a time of day, and for 3 decisions a heart-rate or blood-pressure record was timed after the dose and is replaced by the previous record. For 112 further decisions, a record dated on the decision day cannot be ordered relative to the dose, because the record or the exposure start has no time of day; it is used as dated. Every analyzed decision has an earlier heart-rate and blood-pressure record, so these vital signs are never imputed. Candidate history features were added to the seven demographic and vital-sign features when they were available for at least $95\%$ of decisions (opening HbA1c and dose history), at least $70\%$ (BMI, weight and estimated glomerular filtration rate, eGFR), or, for medication indicators, had prevalence between $5\%$ and $95\%$. A DPP-4 inhibitor indicator, with prevalence $4.2\%$, was therefore not included. Among the 945 decisions before alignment, BMI and weight were available for $89.3\%$ and eGFR for $79.4\%$. In each partition, a missing BMI, weight or eGFR value is replaced by the median among training patients and flagged by its indicator. Sex, race and ethnicity are one-hot encoded with the categories observed among training patients, and an unseen category in a validation or test patient receives an all-zero block. The 11 continuous features are standardized with training means and standard deviations. With the one-hot encoding the state has 31 columns.

\begin{table}[H]
\centering\small
\caption{State features at a decision starting at time $s$.}
\label{web-tab:realdata-state}
\begin{tabular}{p{.34\textwidth}p{.58\textwidth}}
\toprule
Feature & Definition\\
\midrule
Sex, race, ethnicity & Recorded categories, one-hot encoded\\
Insulin, metformin, sulfonylurea, SGLT2 inhibitor, other GLP-1 receptor agonist & Indicator of an exposure starting in $[s-180\,\text{d},s]$\\
Missing BMI, weight, eGFR & Indicators that the corresponding feature is missing\\
Age & Calendar year of $s$ minus year of birth\\
Heart rate, systolic and diastolic blood pressure & Last value at or before $s$\\
Opening HbA1c & HbA1c at the opening of the window\\
Previous dose & Strength in mg of the last tirzepatide exposure starting before $s$, in any window; 0 if none\\
Exposure index & Rank of the date of $s$ among the patient's distinct tirzepatide exposure dates (1 for the first)\\
Days on tirzepatide & Days from the first tirzepatide exposure to $s$\\
BMI, weight (kg) & Last value in $[s-180\,\text{d},s]$\\
eGFR & Last value in $[s-365\,\text{d},s]$\\
\bottomrule
\end{tabular}
\end{table}

\subsection{Learners, partitions and tuning}
\label{web-app:realdata-learners}

We draw 30 independent random partitions of the 228 patients into training (137 patients), validation (46) and test (45) sets, keeping all windows of a patient in one set. Within each partition, the preprocessing parameters for the fixed feature set and reward construction are estimated using the training patients and applied unchanged to the validation and test patients. These steps are the one-hot encoding of sex, race and ethnicity, the standardization of the 11 continuous features, median imputation of missing BMI, weight and eGFR, min--max scaling of the auxiliary reward, and the positive shift of window rewards used when fitting the learners. The learners are fitted to \(R^{\mathrm{fit}}_{ij}=10(R_{ij}+c)\), where \(c=\max(0,-\min R_{ij})+10^{-6}\) with the minimum over the training windows; this fitting reward enters the window term of \eqref{web-eq:std_shape_loss} and the reward model and critic fitted to HbA1c. Evaluation uses the raw HbA1c reward \(R_{ij}\) (Web Appendix~\ref{web-app:realdata-fqe}). Because the auxiliary and critic signals of \eqref{web-eq:std_shape_weight} are standardized and the window term is not, the shift and the factor 10 change the weight of the window term relative to the auxiliary term.

DWL-IDR and AUX-IDR are the primary-only and auxiliary-only counterparts of DASH-IDR. The standardized DASH-IDR loss \eqref{web-eq:std_shape_loss} contains a primary-window term with propensity factors, so DWL-IDR is here that term alone, \eqref{web-eq:std_shape_loss} with \(\lambda_{\mathrm{aux}}=0\). It uses the network, warm start, propensity factors and preprocessing of DASH-IDR and omits the BMI-based term. Both search 224 candidates, DWL-IDR tuning the window coefficient \(\lambda_{\mathrm{win}}\) and DASH-IDR the auxiliary coefficient \(\lambda_{\mathrm{aux}}\) with \(\lambda_{\mathrm{win}}\) fixed (Web Table~\ref{web-tab:realdata-tuning}), so they are separately tuned variants under a common fitting protocol. Two further variants add the components one at a time; each is fitted like DASH-IDR and tuned separately over the same 224 candidates: the window term plus the primary-oriented, standardized BMI term with \(\alpha_{\mathrm{sh}}=0\), so that the critic does not enter the weights, and a BMI-trained version, whose reward model is fitted to the window sums of the oriented BMI reward instead of the HbA1c reward and whose critic is trained on the step rewards that this reward model predicts. The earlier implementation of DWL-IDR, the unweighted loss \eqref{web-eq:code_window_loss} with its own network and a smaller grid, is reported as a reference. AUX-IDR uses \eqref{web-eq:code_aux_loss} with the scaled auxiliary reward, without the orientation or the propensity factors, and gives zero weight to decisions without a BMI reward. Grid-SOWL and Grid-SAL are discretized-dose adaptations of simultaneous outcome weighted learning \citep{zhao2015new} and stage-aware learning \citep{ye2024stage}, which classify the six dose levels with reward-dependent row weights; Grid-SAL adds stage weights that vary with the position of a decision in its window. Broadcast-Q regresses the per-decision reward $R_{ij}/T_{ij}$ on state and dose and recommends the dose that maximizes the fitted value minus a penalty for distance from typical doses. L-O and K-O are the linear and Gaussian-kernel O-learning rules of \citet{chen2016personalized}, fitted to all decisions with the window reward divided equally among the decisions of the window.

As a reference, behavior cloning (BC) predicts the recorded dose from the state without using any outcome and recommends the most probable dose. It shows how a rule that imitates the recorded doses scores under the same evaluation. BC is reported beside the learners but is not ranked with them.

Web Table~\ref{web-tab:realdata-tuning} lists the fixed settings and tuning parameters. The localization parameter $\phi$ of the IDR learners is in units of the coded dose, where one unit is $2.5$ mg; that of L-O and K-O is on their rescaled dose, described below. The bootstrap setting $b$ appends $b$ bootstrap resamples of the training patients' trajectories to the data used to fit a learner, so that $b=2$ roughly triples the number of trajectories; it does not change the validation or test patients. For DASH-IDR, the orientation of the auxiliary reward and the propensity model are fitted on the original training patients, while the subsequent standardization constants of \(z^{\mathrm{aux}}\) and \(z^{g}\) and the cap \(q_{.99}\) of \eqref{web-eq:std_shape_weight} are computed from all fitting trajectories, including the bootstrap resamples.

Decisions without a BMI reward are excluded from every quantity fitted to the auxiliary reward: the min--max scaling, the orientation, and the standardization constants and cap of \eqref{web-eq:std_shape_weight}. Their auxiliary weight is zero in DASH-IDR, its variants and AUX-IDR, while their states, doses and next states remain in the primary-window term, the reward model and critic fitted to HbA1c, the propensity model and the evaluation. The BMI reward model was fitted on training windows with complete BMI rewards, 238 of the 312 windows and a median of 145 of the 188 training windows per partition. Its predicted step rewards were then used to train the critic on all fitting windows. Because the two reward models are fitted on different windows, the contrast between the two critics compares two implementations rather than two critic targets on common data.

Tuning parameters are chosen on the validation patients, with additional cross-validation on the training patients for L-O and K-O. For DASH-IDR, its variants, DWL-IDR, AUX-IDR, Grid-SOWL, Grid-SAL, Broadcast-Q and the original DWL-IDR, the criterion is the FQE-gbm value of Web Appendix~\ref{web-app:realdata-fqe}, fitted on the training patients and averaged over the validation windows. L-O and K-O choose $C$ and the kernel bandwidth by fivefold cross-validation of the criterion $V_\varepsilon$ below on the training patients and $\phi$ by $V_\varepsilon$ on the validation patients. BC chooses among its classifiers by the validation log-loss. DASH-IDR and DWL-IDR each search 224 candidates and the other learners much smaller grids (Web Table~\ref{web-tab:realdata-tuning}), so the comparison is not an equal-tuning comparison.

L-O and K-O follow Sections 3.1--3.3 of \citet{chen2016personalized}. The dose is rescaled to $[0,1]$. Each decision receives the reward $R_{ij}/T_{ij}$, with the training-fitted positive shift, and the propensity is a log-normal density for the dose in mg whose log-mean is a support vector regression on the state. The rule is fitted by the difference-of-convex algorithm with weighted support vector regression subproblems. The value criterion is
\[
 V_\varepsilon(f)=\frac1n\sum_{\text{decisions}}\frac{R_{ij}}{T_{ij}}\,\frac{\one\{|A-f(X)|<\varepsilon\}}{2\varepsilon\,\widehat p(A\mid X)},\qquad \varepsilon=0.1,
\]
where $A$ is the rescaled dose and $\widehat p(A\mid X)$ is the fitted density at the corresponding dose in mg. The original value $\varepsilon=0.01$ is smaller than half the spacing, $0.2$, between rescaled dose levels and would almost never count a held-out match. A recommendation is $5\times\min\{\max(f(X),0),1\}$ on the coded scale.

\begin{table}[H]
\centering\small
\caption{Fixed settings and tuning parameters of the eight learners and the two references, the original implementation of DWL-IDR and behavior cloning (BC). The two further variants of Table~\ref{tab:realdata-ablation} use the settings and grid of DASH-IDR and are tuned separately; in the variant with $\alpha_{\mathrm{sh}}=0$ the critic does not enter the weights, and in the BMI-trained variant the reward model is fitted to window sums of the oriented BMI reward on the training windows with complete BMI rewards, and its predicted step rewards are used to train the critic on all fitting windows. Neural learners use two hidden layers of 16 units and weight decay $10^{-4}$. $\eta$ and $\rho_{\mathrm{tail}}$ are the smoothing and tail parameters of the localized loss.}
\label{web-tab:realdata-tuning}
{\footnotesize\linespread{1}\selectfont\setlength{\tabcolsep}{4pt}
\begin{tabular}{>{\raggedright\arraybackslash}p{.12\textwidth}p{.56\textwidth}>{\raggedright\arraybackslash}p{.27\textwidth}}
\toprule
Learner & Fixed settings & Tuning parameters\\
\midrule
DASH-IDR & Standardized variant \eqref{web-eq:std_shape_weight}--\eqref{web-eq:std_shape_loss}; $\alpha_{\mathrm{sh}}=0.6$, $\tau=0.75$, $\gamma_{\mathrm{main}}=0.9$, $\lambda_{\mathrm{win}}=0.2$; stabilized single-step propensity factors \eqref{web-eq:std_prop_weight}, with the conditional-probability denominator floored at $0.001$ and the ratio capped at 10; $\eta=5$, $\rho_{\mathrm{tail}}=0.05$; auxiliary reward oriented by the primary outcome (Web Appendix~\ref{web-sec:method_shaping}); reward model and critic 140 epochs each, shared across window positions; critic grid of 41 equally spaced doses on $[0,5]$; policy 100 epochs after a 20-epoch $L_1$ warm start; learning rate $10^{-3}$ & $\phi\in\{$0.05, 0.1, 0.15, 0.2, 0.3, 0.45, 0.6, 0.9, 1.2, 1.8, 2.4, 3.0, 3.6, 4.8$\}$; $\lambda_{\mathrm{aux}}\in\{$1, 2, 4, 8, 16, 32, 64, 128$\}$; $b\in\{0,2\}$\\
DWL-IDR & Window term of \eqref{web-eq:std_shape_loss} alone ($\lambda_{\mathrm{aux}}=0$); propensity factors, $\eta$, $\rho_{\mathrm{tail}}$, policy epochs, warm start and learning rate as for DASH-IDR; the reward model and critic are fitted but have coefficient zero in the loss & $\phi$ and $b$ as for DASH-IDR; $\lambda_{\mathrm{win}}\in 0.2\times\{$1, 2, 4, 8, 16, 32, 64, 128$\}$\\
AUX-IDR & $\eta=5$, $\rho_{\mathrm{tail}}=0.05$; 200 epochs; learning rate $10^{-3}$; 20-epoch $L_1$ warm start & $\phi$, $b$\\
Grid-SOWL & Six-class dose classifier; row weight a softplus of the window reward standardized with temperature $\tau_R$, times $1/T_{ij}$; 200 epochs & $\tau_R$, $b$\\
Grid-SAL & As Grid-SOWL with stage weight $e^{\kappa t/T_{ij}}/\sum_{s=0}^{T_{ij}-1}e^{\kappa s/T_{ij}}$ for $t=0,\dots,T_{ij}-1$; $\tau_R$ as selected for Grid-SOWL; $\kappa=0$ gives Grid-SOWL & $\kappa$, $b$\\
Broadcast-Q & Random forests (300 trees, depth 6, leaf size 20) for the reward $R_{ij}/T_{ij}$ given state, position in the window and dose, and for the dose given state and position; recommends the maximizer over $\{0,0.25,\dots,5\}$ of the fitted reward minus $\lambda_{\mathrm{supp}}$ times the squared distance from the fitted dose & $\lambda_{\mathrm{supp}}$\\
L-O & Linear rule & $C$, $\phi$\\
K-O & Gaussian kernel $\exp(-\|x-x'\|^2/\gamma^2)$ & $C$, $\gamma^2$, $\phi$\\
\midrule
DWL-IDR, original & Reference only. Unweighted loss \eqref{web-eq:code_window_loss}; $\eta=5$, $\rho_{\mathrm{tail}}=0.05$; at most 180 iterations; learning rate $0.005$; 20-epoch $L_1$ warm start & $\phi$ and $b$\\
BC & Reference only. Classifier of the recorded dose given the state; no outcome used; recommends the most probable dose. Two classifiers: multinomial logistic regression on the standardized state, and a histogram gradient-boosted classifier & Regularization (logistic); depth and learning rate (boosting)\\
\bottomrule
\end{tabular}}
\end{table}

\subsection{Fitted-Q evaluation}
\label{web-app:realdata-fqe}

A fitted rule $f$ recommends a dose $f(x)\in[0,5]$ on the coded scale. We evaluate its randomized version
\begin{equation}
 \pi_f(a\mid x)=\bigl\{1-|a-f(x)|\bigr\}_+,\qquad a=0,1,\dots,5,
 \label{web-eq:real-randomized-rule}
\end{equation}
which gives the two dose levels nearest to $f(x)$ probabilities summing to one and leaves an integer recommendation unchanged. We suppress the window or decision index in $f(x)$ when a fitted rule uses it. Each window is an episode with $T_{ij}$ decisions. Its reward is zero at every decision except the last, which receives $R_{ij}$, and $k_{ijt}=T_{ij}-t$ decisions remain after decision $t$.

Fitted-Q evaluation \citep[FQE;][]{levine2020offline} estimates $Q_f(x,a,k)$, the expected window reward when dose $a$ is given at state $x$ with $k$ decisions remaining and $\pi_f$ chooses the remaining doses. Let $K$ be the largest $k_{ijt}$ among training decisions. For $m=0,1,\dots,K$, sweep $m$ fits one regression $\widehat Q^{(m)}$ of the target
\[
 Y^{(m)}_{ijt}=
 \begin{cases}
 R_{ij}, & k_{ijt}=0,\\[2pt]
 \sum_{a=0}^{5}\pi_f(a\mid X_{ij,t+1})\,\widehat Q^{(m-1)}(X_{ij,t+1},a,k_{ijt}-1), & k_{ijt}\geq1,
 \end{cases}
\]
on $(X_{ijt},A_{ijt},k_{ijt})$, using the training decisions with $k_{ijt}\le m$; we write $\widehat Q=\widehat Q^{(K)}$. The window rewards are the raw HbA1c decreases, without the shift and scaling used for fitting (Web Appendix~\ref{web-app:realdata-learners}), and $\widehat Q$ uses training patients only. The estimated value of $f$ is the average over the test windows $\mathcal W_{\mathrm{test}}$,
\begin{equation}
 \widehat V(f)=\frac{1}{|\mathcal W_{\mathrm{test}}|}\sum_{(i,j)\in\mathcal W_{\mathrm{test}}}\;\sum_{a=0}^{5}\pi_f(a\mid X_{ij1})\,\widehat Q(X_{ij1},a,T_{ij}-1).
 \label{web-eq:real-fqe-value}
\end{equation}
Neither Q-model enters a learner's loss, and the test patients are used only for evaluation. Conditioning on the recorded number of decisions is part of the evaluation; the fitted rules do not use it.

Both Q-models take the 31-column standardized state of the partition. The primary one, FQE-gbm, fits a histogram gradient-boosted regression on the state, the coded dose $a$ and the number $k$ of remaining decisions, with maximum depth 3, learning rate $0.05$, 200 iterations, at least 20 observations per leaf, $L_2$ penalty 1 and a fixed random seed. The check, FQE-lin, fits a ridge regression on the state $z$, the six dose indicators $e_a$, the products $e_a\otimes z$, the indicators $e_k$ of $\min(k,3)$, and the products $e_a\otimes e_k$, with the penalty chosen by leave-one-out cross-validation over 11 values from $10^{-2}$ to $10^{3}$. The same Q-model settings are used for every learner, so the learners differ only in the rule $\pi_f$ entering the targets and the value.

$\widehat V(f)$ is a model-based score: the fitted-Q estimate of the mean decrease in HbA1c, in percentage points, over a window whose doses all follow $\pi_f$, starting from the recorded first-decision state and with the recorded number of decisions. That number is known only in retrospect and may depend on earlier treatment and monitoring, so \(\widehat V(f)\) conditions on information that a rule could not use at the first decision. A causal reading of the score requires further conditions. The state must contain the information on which both the dose decisions and the outcomes depend, so that there is no unmeasured confounding and the next state depends on the past only through the current state and dose. The Q-model must also extrapolate adequately to doses that were rarely given at similar states. Windows of the same patient are treated as separate episodes, so a recommendation in one window does not change the state at the opening of the next. Even under these conditions, because earlier doses and monitoring may affect the recorded number of decisions, conditioning on it can induce selection bias, as sequential exchangeability given the pre-dose history does not remove it. We therefore call $\widehat V(f)$ the conditional fitted-Q score of $f$, a model-based score conditional on the recorded window structure: it compares rules given the recorded first-decision state and the recorded number of decisions. A prospective interpretation would need a specified decision and monitoring schedule, or a model for how they evolve.

For each learner we report the mean of $\widehat V$ over the 30 partitions with its standard deviation over partitions (in Web Figure~\ref{web-fig:realdata-values}, with the conditional Monte Carlo standard error for averaging over random partitions of this cohort, the standard deviation divided by $\sqrt{30}$), and the mean rank among the eight learners, where rank 1 is the highest value in a partition. For each comparator we summarize the paired differences from DASH-IDR within partitions by their median, their interquartile range, and the number of partitions, out of 30, in which DASH-IDR is higher. The partitions are drawn independently given this cohort, but they reuse the same patients, so these summaries describe variation over random partitions of the cohort; they are not confidence statements about a new population.

\subsection{Matched component comparison}
\label{web-app:realdata-ablation}

Table~\ref{tab:realdata-ablation} and Figure~\ref{fig:realdata-contrasts} of the main paper give the values and the paired contrasts of the matched variants, and Web Table~\ref{web-tab:realdata-contrasts} adds the remaining contrasts and the threshold $c=.05$.

Adding the standardized BMI term to the window term changes the estimated value by medians of $-0.002$ under FQE-gbm and $0.002$ under FQE-lin, with the larger variant higher in 14 and 18 partitions. Adding the HbA1c-trained critic to that variant changes it by a median of $0.001$ under both Q-models, higher in 16 partitions under each, with an interquartile range of $-0.006$ to $0.005$ under FQE-gbm and $-0.023$ to $0.024$ under FQE-lin. A BMI-trained critic behaves similarly, with medians of $0.002$ and $-0.001$ and the larger variant higher in 17 and 14 partitions, and the HbA1c-trained and BMI-trained critics differ by medians of $0.000$ under both Q-models. The median changes from adding the BMI reward or either critic are therefore small under both Q-models.

The ridge-FQE contrast for adding the HbA1c-trained critic varies more across partitions than the boosted-tree one: it is below $-0.08$ in 2 partitions and within $\pm0.03$ in 17, with mean $0.001$. Across partitions it is lower where the critic adds more probability to doses with estimated behavior probability below $.05$ (Pearson correlation $-0.34$ with the difference between the two variants in that probability), consistent with some sensitivity to the extrapolation of the ridge Q-model. Under the support restriction at $c=.05$ its median is $0.003$ and its mean $0.013$, with the larger variant higher in 19 partitions.

The two signals are weakly associated. Among the training patients, the Pearson correlation between the window mean of \(r^{\mathrm{aux}}_{ijt}\) and the window reward \(R_{ij}\) ranged from $-0.08$ to $0.28$ across partitions and the Spearman correlation from $0.11$ to $0.29$; the window means use the decisions with a BMI reward, and windows without any are omitted. The fitted slope of the orientation was negative in 7 of the 30 partitions, so in these partitions the orientation reversed the auxiliary reward and gave the larger auxiliary signal to steps with smaller BMI reductions. The weak marginal association motivates caution in using the auxiliary reward, but it does not establish whether the two rewards favor the same doses.

The earlier implementation of DWL-IDR, without the propensity factors and with its own network and grid, has value $0.556$ under FQE-gbm and $0.563$ under FQE-lin. The window term alone exceeds it by medians of $0.027$ and $0.066$, in 26 and 25 partitions (Web Table~\ref{web-tab:realdata-contrasts}), and DASH-IDR by medians of $0.022$ and $0.092$, in 27 and 24. The improvement over the original implementation is thus already evident for the matched window-only learner, whereas the auxiliary components provide no consistent additional gain.

The four matched variants place more probability on rarely given doses than the original DWL-IDR (Web Appendix~\ref{web-app:realdata-support}). For the logged doses, the estimated behavior probability is below $c$ at $20\%$ and $12\%$ of test decisions for $c=.10$ and $.05$, respectively. Under the support restriction at $c=.10$ the window term still exceeds the original DWL-IDR by medians of $0.013$ and $0.076$, in 23 and 26 partitions, and at $c=.05$ by $0.011$ and $0.067$, in 26 and 27.

\begin{table}[H]
\centering\small
\caption{Matched component contrasts and selected comparisons with the original DWL-IDR, without and with the dose-support restriction: median, interquartile range and number of partitions, out of 30, in which the first variant is higher.}
\label{web-tab:realdata-contrasts}
\resizebox{\textwidth}{!}{\input{tables/realdata_contrasts.tex}}
\end{table}

\subsection{Comparison with the other learners}
\label{web-app:realdata-all}

\begin{figure}[tbp]
\centering
\includegraphics[width=\textwidth]{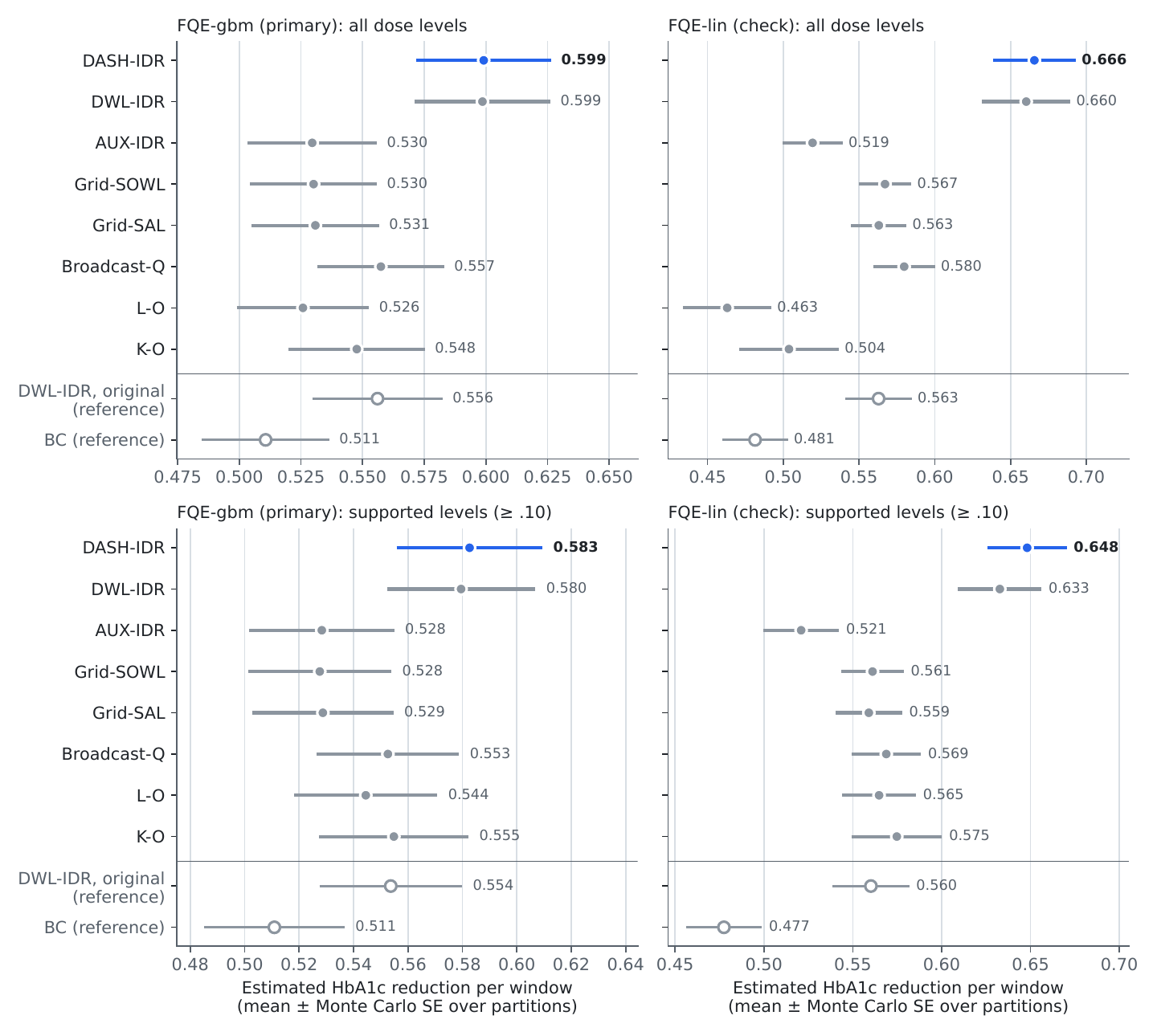}
\caption{Estimated value of each learner on the tirzepatide cohort under FQE-gbm (left) and FQE-lin (right), for the fitted policies (top) and for the policies restricted to dose levels with estimated behavior probability at least $.10$ (bottom). Points are means of $\widehat V$ over the 30 partitions, with bars of one conditional Monte Carlo standard error for averaging over random partitions of this cohort, and the number beside each point is the mean. DASH-IDR is shown in blue. The hollow markers below the line are the two reference rows of Web Table~\ref{web-tab:realdata-main}, which are not among the eight learners.}
\label{web-fig:realdata-values}
\end{figure}

\begin{figure}[tbp]
\centering
\includegraphics[width=\textwidth]{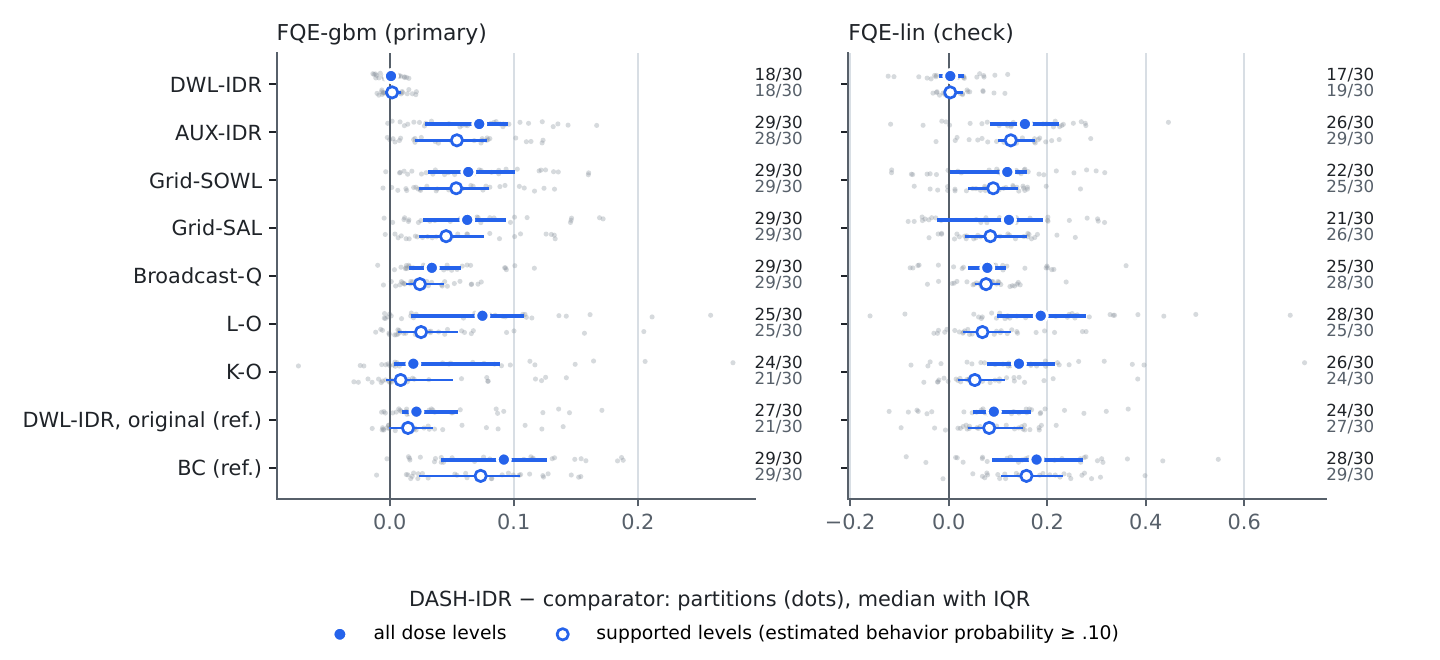}
\caption{Paired differences in estimated value, DASH-IDR minus each comparator, under FQE-gbm (left) and FQE-lin (right). Grey dots are the 30 partitions (splits). The blue point and bar are the median difference and the interquartile range over partitions, filled for the fitted policies and hollow for the policies restricted to dose levels with estimated behavior probability at least $.10$; because the partitions share patients, they describe consistency across partitions. The number at the right of each row is the number of partitions, out of 30, in which DASH-IDR has the higher value. Positive values favor DASH-IDR.}
\label{web-fig:realdata-paired}
\end{figure}

Web Table~\ref{web-tab:realdata-main} and Web Figures~\ref{web-fig:realdata-values} and~\ref{web-fig:realdata-paired} compare the eight learners. The other six have smaller tuning grids and different fitting or tuning criteria than DASH-IDR and DWL-IDR, so these comparisons do not isolate the auxiliary components. Under FQE-gbm, the mean conditional scores of DASH-IDR and DWL-IDR, $0.599109$ and $0.598605$, both round to $0.599$ (SD $0.150$ and $0.152$), with mean ranks $1.90$ and $2.10$, and both are above the other six learners. DASH-IDR exceeds AUX-IDR, Grid-SOWL, Grid-SAL and Broadcast-Q in 29 partitions each, by medians of $0.034$ to $0.072$, and L-O and K-O in 25 and 24 partitions, by medians of $0.075$ and $0.019$. The behavior-cloning reference has value $0.511$ (SD $0.142$) and is below DASH-IDR in 29 of the 30 partitions, by a median of $0.092$, so a rule that imitates the recorded doses does not reach the estimated value of the two learners.

Under FQE-lin, DASH-IDR ($0.666$, SD $0.150$) and DWL-IDR ($0.660$, $0.159$) again have the two highest values, both with mean rank $2.50$. Against the other six learners the medians of DASH-IDR minus the learner range from $0.078$ (Broadcast-Q) to $0.187$ (L-O) and are positive in 21 to 28 partitions. The two Q-models give different value levels and order some comparators differently: Grid-SOWL and Grid-SAL rank below L-O and K-O under FQE-gbm and above them under FQE-lin. Values should therefore be compared within a Q-model, not across them.

\begin{table}[tbp]
\centering
\small
\caption{Estimated values of the eight learners on the tirzepatide cohort, 30 patient-level partitions. $\widehat V$ is the fitted-Q estimate \eqref{web-eq:real-fqe-value} of the mean HbA1c decrease per window, in percentage points, given the recorded first-decision state and number of decisions, with its standard deviation over partitions. Rank is the mean rank among the eight learners (1 is highest). DWL-IDR is the primary-window term of DASH-IDR alone. DASH $-$ learner summarizes the paired differences within partitions by their median, interquartile range and the number of partitions, out of 30, in which DASH-IDR is higher; the partitions share patients, so these summaries are descriptive. The reference rows are not ranked: the original, unweighted implementation of DWL-IDR, and behavior cloning, which predicts the recorded dose without using outcomes.}
\label{web-tab:realdata-main}
{\setlength{\tabcolsep}{4pt}\makebox[\textwidth][c]{\resizebox{1.12\textwidth}{!}{\input{tables/realdata_main.tex}}}}
\end{table}

\subsection{Dose-support restriction}
\label{web-app:realdata-support}

Let \(\widehat p(a\mid x)\) be the multinomial logistic model of the coded dose given the state, fitted on the training patients, and \(S_c(x)=\{a:\widehat p(a\mid x)\ge c\}\). The policy restricted at threshold $c$ is
\[
 \pi_f^{c}(a\mid x)=\frac{\pi_f(a\mid x)\one\{a\in S_c(x)\}}{\sum_{a'\in S_c(x)}\pi_f(a'\mid x)}
\]
when the denominator is positive. Otherwise it puts probability one on the level of \(S_c(x)\) nearest to \(\min\{\max(f(x),0),5\}\), with ties broken toward the larger \(\widehat p(a\mid x)\). The restriction is applied at every decision, both in the FQE targets and in the value, and the tuning parameters selected without it are kept. The rules are not refitted, so the restricted policies are modified versions of them, and estimated support does not establish overlap under the true behavior distribution. The probability moved, or mass moved, is the average over test decisions of \(\sum_a\pi_f(a\mid X_{ijt})\one\{a\notin S_c(X_{ijt})\}\), and the fallback share is the fraction of test decisions at which the nearest-level rule is used. Table~\ref{tab:realdata-ablation} of the main paper gives the matched variants at $c=.10$ and Web Table~\ref{web-tab:realdata-ablation-c05} at $c=.05$; Web Table~\ref{web-tab:realdata-restricted} gives every learner at $c=.05$ and $.10$, and Web Table~\ref{web-tab:realdata-contrasts} the matched contrasts with and without the restriction.

At $c=.10$, the threshold used in the main paper, the restriction moves $39\%$ to $42\%$ of the matched variants' dose probability, against $17\%$ for the original DWL-IDR, and uses the nearest supported level at $19\%$ to $22\%$ of their test decisions. It lowers their mean values by about $0.02$ under FQE-gbm and by $0.02$ to $0.03$ under FQE-lin, and leaves all five matched contrasts with medians between $-0.001$ and $0.005$ under both Q-models (Web Table~\ref{web-tab:realdata-contrasts}). DASH-IDR has values $0.583$ and $0.648$, against $0.580$ and $0.633$ for DWL-IDR, with paired medians of $0.002$ and $0.003$ and DASH-IDR higher in 18 and 19 partitions. DASH-IDR remains above AUX-IDR, Grid-SOWL, Grid-SAL and Broadcast-Q in 28 or 29 partitions under FQE-gbm and in 25 to 29 under FQE-lin. L-O and K-O, which place $53\%$ and $54\%$ of their probability on unsupported levels, gain the most from the restriction; DASH-IDR exceeds them in 25 and 21 partitions under FQE-gbm, by medians of $0.025$ and $0.009$, and in 25 and 24 under FQE-lin.

At $c=.05$ (Web Table~\ref{web-tab:realdata-ablation-c05}), the restriction moves $23\%$ to $26\%$ of the matched variants' dose probability and uses the nearest supported level at $10\%$ to $12\%$ of their test decisions. DASH-IDR has values $0.588$ and $0.668$, against $0.587$ and $0.651$ for DWL-IDR, with paired medians of $0.001$ and $0.005$ and DASH-IDR higher in 16 and 19 partitions; the matched contrasts have medians between $-0.002$ and $0.005$. DASH-IDR exceeds AUX-IDR, Grid-SOWL, Grid-SAL and Broadcast-Q in 27 to 29 partitions under FQE-gbm and 26 to 29 under FQE-lin, and L-O and K-O, which place $41\%$ and $43\%$ of their probability on unsupported levels, in 26 and 21 under FQE-gbm and 28 and 26 under FQE-lin.

\begin{table}[H]
\centering\small
\caption{Matched component comparison as in Table~\ref{tab:realdata-ablation} of the main paper, with the restriction to dose levels with estimated behavior probability at least $c=.05$ and the probability it moves. $\widehat V$ is the fitted-Q estimate of the mean HbA1c decrease per window given the recorded first-decision state and number of decisions, with its standard deviation over partitions; contrasts are paired differences within partitions, the first variant minus the second: median, interquartile range and number of partitions, out of 30, in which the difference is positive.}
\label{web-tab:realdata-ablation-c05}
{\setlength{\tabcolsep}{4pt}\makebox[\textwidth][c]{\resizebox{1.12\textwidth}{!}{\input{tables/realdata_ablation_c05.tex}}}}
\end{table}

\begin{table}[H]
\centering\small
\caption{Every learner restricted to the dose levels with estimated behavior probability at least $c$, 30 patient-level partitions. Mass moved and fallback are averages over test decisions. $\widehat V$ is the fitted-Q estimate of the mean HbA1c decrease per window given the recorded first-decision state and number of decisions, with its standard deviation over partitions; DASH $-$ learner gives the median paired difference and the number of partitions, out of 30, in which DASH-IDR is higher. The restricted policies are modified versions of the fitted rules, which are not refitted.}
\label{web-tab:realdata-restricted}
{\setlength{\tabcolsep}{4pt}\makebox[\textwidth][c]{\resizebox{1.12\textwidth}{!}{\input{tables/realdata_restricted.tex}}}}
\end{table}

\subsection{Sensitivity analyses}
\label{web-app:realdata-sensitivity}

Three sensitivity analyses refit some of the matched variants on the same 30 partitions with their original tuning grids; all other settings are unchanged. S1 refits the window-only and window-plus-BMI variants, DASH-IDR and the original DWL-IDR; S2 refits the three variants that use the BMI reward; S3 refits the four matched variants and the original DWL-IDR.

\paragraph{Same-day decisions (S1).} In 16 windows, 22 pairs of consecutive decisions start on the same day. In every pair the two recorded states are identical and the second decision has the higher dose code; the earlier decision's BMI reward is zero, because its interval has length zero, in 18 pairs and missing in 4. Both starts are untimed in 20 pairs and one is timed in 2, so the recorded times do not order them. S1 collapses each pair into one decision, keeping the second record in stored order, which leaves 913 decisions; the window rewards are unchanged and the numbers of remaining decisions are recomputed. Per partition, the change in each refitted variant's value from the main analysis has median between $-0.003$ and $0.007$ under both Q-models, and $0.003$ under each for the original DWL-IDR. The mean values change by at most $0.006$ under FQE-gbm. Under FQE-lin they rise by $0.015$ and $0.014$ for the window-only and window-plus-BMI variants, fall by $0.007$ for DASH-IDR and rise by $0.004$ for the original DWL-IDR. DASH-IDR and DWL-IDR then have mean values of $0.605$ and $0.600$ under FQE-gbm and $0.659$ and $0.676$ under FQE-lin, and the original DWL-IDR has $0.560$ and $0.567$. Under FQE-gbm the three matched contrasts assessed in S1 have medians between $0.002$ and $0.004$: adding the HbA1c-trained critic changes the value by a median of $0.002$, higher in 19 partitions, and DASH-IDR minus DWL-IDR is $0.004$, higher in 21. Under FQE-lin the two contrasts that involve the critic are negative, with medians of $-0.011$ and $-0.008$ and means of $-0.020$ and $-0.017$, the larger variant higher in 11 and 13 partitions; adding the BMI term has a median of $0.005$, higher in 18. At $c=.10$ DASH-IDR and DWL-IDR have $0.584$ and $0.583$ under FQE-gbm and $0.639$ and $0.642$ under FQE-lin.

\paragraph{Filled auxiliary rewards (S2).} S2 replaces the masking of missing BMI rewards by the training median of the scaled auxiliary reward and keeps every decision. The BMI-trained reward model then uses all windows. Per partition, the change in each refitted variant's value from the main analysis has median between $-0.002$ and $0.001$ under both Q-models. The mean values change by at most $0.001$ under FQE-gbm and rise by $0.003$ to $0.014$ under FQE-lin, to $0.679$, $0.677$ and $0.670$ for the window-plus-BMI variant, DASH-IDR and the BMI-trained critic variant. Adding the HbA1c-trained critic changes the value by medians of $0.001$ (FQE-gbm) and $-0.004$ (FQE-lin), higher in 17 and 11 partitions, and adding a BMI-trained critic by $0.002$ and $-0.005$, higher in 19 and 11. The two critics differ by medians of $-0.001$ and $0.001$, DASH-IDR higher in 14 and 17 partitions.

\paragraph{Pre-dose timing (S3).} A state value recorded on the decision day precedes the dose when both are timed and the record is earlier; it follows the dose when the record is later, which happened for 3 decisions whose values the main analysis already replaces by earlier records; otherwise the order is unknown. The order is unknown for heart rate in 94 decisions, for blood pressure in 99, for BMI and weight in 92 and for eGFR in 16. S3 replaces values of unknown order by measurements from earlier days, with the look-back periods and the height rule of the main analysis. For each feature, decisions that start on the same day in one window are rebuilt together if any of their values has unknown order, unless a record of that feature is timed after the dose, in which case the values of the main analysis are kept. Before the exclusion below, 113 decisions are rebuilt in at least one feature and 111 change, with median absolute changes of 6 beats per minute for heart rate, 11.1 and 5.9 mmHg for systolic and diastolic pressure, 0.43 kg/m$^2$ for BMI, 1.3 kg for weight and 1.75 mL/min/1.73\,m$^2$ for eGFR. Without an earlier record a value becomes missing (eight values each of BMI and weight, and one each of eGFR and the three vital signs) and takes the training-median fill. S3 also excludes the 14 windows whose opening HbA1c is dated on the day of their first decision, because that measurement, which also defines the window reward, cannot be ordered relative to the first dose. These windows contain 52 decisions of 13 patients, 5 of whom have no other window, which leaves 223 patients, 298 windows and 883 decisions; every remaining patient keeps their part of each partition. Per partition, the change in each refitted variant's value from the main analysis has median between $-0.009$ and $0.017$ under both Q-models, and $0.009$ (FQE-gbm) and $0.004$ (FQE-lin) for the original DWL-IDR. The mean values change by at most $0.008$ under FQE-gbm and $0.005$ under FQE-lin, except that the window-only variant rises by $0.012$ under FQE-lin. DASH-IDR and DWL-IDR then have mean values of $0.605$ and $0.602$ under FQE-gbm and $0.665$ and $0.672$ under FQE-lin, and the original DWL-IDR has $0.563$ under both. The matched contrasts have medians between $-0.009$ and $0.004$. Under FQE-gbm and FQE-lin respectively, adding the BMI term changes the value by medians of $0.002$ and $-0.003$, higher in 21 and 14 partitions; adding the HbA1c-trained critic changes it by $-0.002$ and $0.002$, higher in 12 and 18; and the two critics differ by $0.000$ under both, DASH-IDR higher in 14 and 16. DASH-IDR minus DWL-IDR is $0.004$ under FQE-gbm, higher in 20 partitions, and $-0.009$ under FQE-lin, with mean $-0.007$, higher in 10. At $c=.10$ DASH-IDR and DWL-IDR have $0.587$ and $0.583$ under FQE-gbm and $0.641$ and $0.644$ under FQE-lin, and the nearest-level fallback is used at $20\%$ to $24\%$ of the matched variants' test decisions.

\subsection{Scope and data access}
\label{web-sub:realdata-scope}

The comparison is observational, and the values are model-based estimates that depend on the Q-model class and on the assumptions stated above. The window boundaries are the times of HbA1c measurements, which in electronic health records depend on patients' characteristics; such covariate-driven monitoring can distort effect estimates and estimated treatment rules unless it is modeled \citep{coulombe2021weighted,coulombe2022estimation,coulombe2023estimating,yang2022semiparametric}, and we do not model it here. With 45 test patients per partition and partitions that reuse the same 228 patients, the summaries do not provide population inference. The cohort definition, state, auxiliary reward and tuning grids were developed on this cohort and evaluated on the same 30 partitions, so the comparison is exploratory and needs confirmation in an independent cohort. The reward is the change in HbA1c alone and does not reflect gastrointestinal tolerability or other considerations that guide dose escalation in practice. Within these limits, the application shows that DASH-IDR can be fitted to sparse primary outcomes with dense auxiliary measurements. In this cohort, adding the BMI term to the matched primary-only learner and subsequently adding either critic produced small median changes in the conditional fitted-Q score under both Q-models, with and without the support restriction, while DASH-IDR had higher mean estimated values than the other six learners. The analysis does not show that deploying any of the rules would improve patient outcomes.

The tirzepatide records and the patient-level data derived from them are subject to UC Health data governance and cannot be shared. The code that builds the windows, doses and rewards, fits the learners and computes the fitted-Q evaluations is available at \url{https://github.com/YYKKCC-kevin/DASH}, as described in the Data Availability statement of the main paper. The split-level FQE values, moved probabilities and restricted values behind the tables and figures of this appendix and of Section~\ref{sec:realdata} are aggregate results that contain no patient-level information, and \texttt{paper/biometrics/scripts/build\_realdata.py} rebuilds the tables and figures from them without refitting any model.

%% file: tables/realdata_contrasts.tex
\begin{tabular}{lcc}
\toprule
Contrast & FQE-gbm: median [IQR], $n_+$ & FQE-lin: median [IQR], $n_+$\\
\midrule
\multicolumn{3}{l}{\emph{All dose levels}}\\
Adding primary-oriented, standardized BMI & $-0.002$ [$-0.006$, $+0.006$], 14 & $+0.002$ [$-0.006$, $+0.013$], 18\\
Adding the HbA1c-trained critic & $+0.001$ [$-0.006$, $+0.005$], 16 & $+0.001$ [$-0.023$, $+0.024$], 16\\
Adding a BMI-trained critic & $+0.002$ [$-0.006$, $+0.009$], 17 & $-0.001$ [$-0.018$, $+0.014$], 14\\
BMI and HbA1c-trained critic together & $+0.001$ [$-0.005$, $+0.005$], 18 & $+0.003$ [$-0.020$, $+0.031$], 17\\
HbA1c- versus BMI-trained critic implementation & $0.000$ [$-0.008$, $+0.006$], 15 & $0.000$ [$-0.009$, $+0.007$], 15\\
Window term versus original DWL-IDR & $+0.027$ [$+0.007$, $+0.049$], 26 & $+0.066$ [$+0.029$, $+0.194$], 25\\
DASH-IDR versus original DWL-IDR & $+0.022$ [$+0.010$, $+0.055$], 27 & $+0.092$ [$+0.050$, $+0.167$], 24\\
\midrule
\multicolumn{3}{l}{\emph{Supported levels, $c=.05$}}\\
Adding primary-oriented, standardized BMI & $+0.001$ [$-0.004$, $+0.007$], 16 & $+0.002$ [$-0.008$, $+0.015$], 16\\
Adding the HbA1c-trained critic & $0.000$ [$-0.008$, $+0.006$], 15 & $+0.003$ [$-0.009$, $+0.024$], 19\\
Adding a BMI-trained critic & $-0.002$ [$-0.006$, $+0.005$], 12 & $-0.001$ [$-0.011$, $+0.004$], 14\\
BMI and HbA1c-trained critic together & $+0.001$ [$-0.005$, $+0.006$], 16 & $+0.005$ [$-0.004$, $+0.033$], 19\\
HbA1c- versus BMI-trained critic implementation & $+0.001$ [$-0.002$, $+0.006$], 19 & $+0.002$ [$-0.009$, $+0.006$], 18\\
Window term versus original DWL-IDR & $+0.011$ [$+0.003$, $+0.047$], 26 & $+0.067$ [$+0.033$, $+0.154$], 27\\
DASH-IDR versus original DWL-IDR & $+0.017$ [$+0.003$, $+0.043$], 23 & $+0.097$ [$+0.042$, $+0.161$], 28\\
\midrule
\multicolumn{3}{l}{\emph{Supported levels, $c=.10$}}\\
Adding primary-oriented, standardized BMI & $0.000$ [$-0.008$, $+0.008$], 15 & $+0.002$ [$-0.011$, $+0.016$], 19\\
Adding the HbA1c-trained critic & $+0.005$ [$-0.002$, $+0.010$], 20 & $+0.004$ [$-0.005$, $+0.016$], 19\\
Adding a BMI-trained critic & $-0.001$ [$-0.004$, $+0.006$], 14 & $+0.001$ [$-0.008$, $+0.006$], 17\\
BMI and HbA1c-trained critic together & $+0.002$ [$-0.003$, $+0.009$], 18 & $+0.003$ [$-0.005$, $+0.028$], 19\\
HbA1c- versus BMI-trained critic implementation & $+0.003$ [$-0.001$, $+0.007$], 22 & $+0.001$ [$-0.003$, $+0.015$], 19\\
Window term versus original DWL-IDR & $+0.013$ [$+0.002$, $+0.034$], 23 & $+0.076$ [$+0.018$, $+0.129$], 26\\
DASH-IDR versus original DWL-IDR & $+0.015$ [$-0.001$, $+0.035$], 21 & $+0.082$ [$+0.039$, $+0.150$], 27\\
\bottomrule
\end{tabular}

%% file: tables/realdata_main.tex
\begin{tabular}{lccccccc}
\toprule
 & \multicolumn{3}{c}{FQE-gbm (primary)} & & \multicolumn{3}{c}{FQE-lin (check)}\\
\cmidrule(lr){2-4}\cmidrule(lr){6-8}
Learner & $\widehat V$ (SD) & Rank & DASH $-$ learner: median [IQR], $n_+$ & & $\widehat V$ (SD) & Rank & DASH $-$ learner: median [IQR], $n_+$\\
\midrule
DASH-IDR & 0.599 (0.150) & 1.90 & -- &  & 0.666 (0.150) & 2.50 & --\\
DWL-IDR & 0.599 (0.152) & 2.10 & $+0.001$ [$-0.005$, $+0.005$], 18 &  & 0.660 (0.159) & 2.50 & $+0.003$ [$-0.020$, $+0.031$], 17\\
AUX-IDR & 0.530 (0.144) & 6.03 & $+0.072$ [$+0.028$, $+0.095$], 29 &  & 0.519 (0.108) & 6.03 & $+0.155$ [$+0.084$, $+0.223$], 26\\
Grid-SOWL & 0.530 (0.141) & 6.20 & $+0.063$ [$+0.031$, $+0.101$], 29 &  & 0.567 (0.095) & 4.43 & $+0.119$ [$+0.004$, $+0.160$], 22\\
Grid-SAL & 0.531 (0.142) & 5.87 & $+0.062$ [$+0.027$, $+0.094$], 29 &  & 0.563 (0.100) & 4.63 & $+0.122$ [$-0.024$, $+0.192$], 21\\
Broadcast-Q & 0.557 (0.141) & 4.27 & $+0.034$ [$+0.015$, $+0.057$], 29 &  & 0.580 (0.111) & 4.00 & $+0.078$ [$+0.039$, $+0.116$], 25\\
L-O & 0.526 (0.147) & 5.50 & $+0.075$ [$+0.017$, $+0.109$], 25 &  & 0.463 (0.159) & 6.27 & $+0.187$ [$+0.098$, $+0.279$], 28\\
K-O & 0.548 (0.152) & 4.13 & $+0.019$ [$+0.003$, $+0.089$], 24 &  & 0.504 (0.180) & 5.63 & $+0.142$ [$+0.078$, $+0.215$], 26\\
\midrule
\emph{DWL-IDR, original implementation (reference)} & 0.556 (0.145) & -- & $+0.022$ [$+0.010$, $+0.055$], 27 &  & 0.563 (0.119) & -- & $+0.092$ [$+0.050$, $+0.167$], 24\\
\emph{Behavior cloning (reference)} & 0.511 (0.142) & -- & $+0.092$ [$+0.042$, $+0.127$], 29 &  & 0.481 (0.119) & -- & $+0.178$ [$+0.088$, $+0.273$], 28\\
\bottomrule
\end{tabular}

%% file: tables/realdata_ablation_c05.tex
\begin{tabular}{lccccc}
\toprule
 & \multicolumn{2}{c}{All dose levels} & \multicolumn{3}{c}{Supported levels, $c=.05$}\\
\cmidrule(lr){2-3}\cmidrule(lr){4-6}
Variant & $\widehat V$ FQE-gbm (SD) & $\widehat V$ FQE-lin (SD) & Probability moved & $\widehat V$ FQE-gbm (SD) & $\widehat V$ FQE-lin (SD)\\
\midrule
Window term alone (DWL-IDR) & 0.599 (0.152) & 0.660 (0.159) & 23\% & 0.587 (0.148) & 0.651 (0.141)\\
Window term $+$ primary-oriented, standardized BMI, $\alpha_{\mathrm{sh}}=0$ & 0.598 (0.153) & 0.665 (0.169) & 24\% & 0.588 (0.148) & 0.656 (0.142)\\
Window term $+$ BMI $+$ HbA1c-trained critic (DASH-IDR) & 0.599 (0.150) & 0.666 (0.150) & 26\% & 0.588 (0.149) & 0.668 (0.128)\\
Window term $+$ BMI $+$ BMI-trained critic & 0.600 (0.151) & 0.667 (0.145) & 25\% & 0.587 (0.149) & 0.661 (0.134)\\
\emph{DWL-IDR, original implementation} & 0.556 (0.145) & 0.563 (0.119) & 9\% & 0.555 (0.144) & 0.565 (0.118)\\
\midrule
Contrast, all dose levels & \multicolumn{2}{c}{FQE-gbm: median [IQR], $n_+$} & \multicolumn{3}{c}{FQE-lin: median [IQR], $n_+$}\\
\midrule
BMI and critic together (DASH-IDR $-$ DWL-IDR) & \multicolumn{2}{c}{$+0.001$ [$-0.005$, $+0.005$], 18} & \multicolumn{3}{c}{$+0.003$ [$-0.020$, $+0.031$], 17}\\
Adding primary-oriented, standardized BMI & \multicolumn{2}{c}{$-0.002$ [$-0.006$, $+0.006$], 14} & \multicolumn{3}{c}{$+0.002$ [$-0.006$, $+0.013$], 18}\\
Adding the HbA1c-trained critic & \multicolumn{2}{c}{$+0.001$ [$-0.006$, $+0.005$], 16} & \multicolumn{3}{c}{$+0.001$ [$-0.023$, $+0.024$], 16}\\
HbA1c- versus BMI-trained critic implementation & \multicolumn{2}{c}{$0.000$ [$-0.008$, $+0.006$], 15} & \multicolumn{3}{c}{$0.000$ [$-0.009$, $+0.007$], 15}\\
\midrule
Contrast, supported levels ($c=.05$) & \multicolumn{2}{c}{FQE-gbm: median [IQR], $n_+$} & \multicolumn{3}{c}{FQE-lin: median [IQR], $n_+$}\\
\midrule
BMI and critic together (DASH-IDR $-$ DWL-IDR) & \multicolumn{2}{c}{$+0.001$ [$-0.005$, $+0.006$], 16} & \multicolumn{3}{c}{$+0.005$ [$-0.004$, $+0.033$], 19}\\
Adding primary-oriented, standardized BMI & \multicolumn{2}{c}{$+0.001$ [$-0.004$, $+0.007$], 16} & \multicolumn{3}{c}{$+0.002$ [$-0.008$, $+0.015$], 16}\\
Adding the HbA1c-trained critic & \multicolumn{2}{c}{$0.000$ [$-0.008$, $+0.006$], 15} & \multicolumn{3}{c}{$+0.003$ [$-0.009$, $+0.024$], 19}\\
HbA1c- versus BMI-trained critic implementation & \multicolumn{2}{c}{$+0.001$ [$-0.002$, $+0.006$], 19} & \multicolumn{3}{c}{$+0.002$ [$-0.009$, $+0.006$], 18}\\
\bottomrule
\end{tabular}

%% file: tables/realdata_restricted.tex
\begin{tabular}{lcccccc}
\toprule
 & & & \multicolumn{2}{c}{FQE-gbm (primary)} & \multicolumn{2}{c}{FQE-lin (check)}\\
\cmidrule(lr){4-5}\cmidrule(lr){6-7}
Learner & Mass moved & Fallback & $\widehat V$ (SD) & DASH $-$ learner: median, $n_+$ & $\widehat V$ (SD) & DASH $-$ learner: median, $n_+$\\
\midrule
\multicolumn{7}{l}{\emph{Supported levels, $c=.05$}}\\
DASH-IDR & 0.257 & 0.122 & 0.588 (0.149) & -- & 0.668 (0.128) & --\\
DWL-IDR & 0.230 & 0.101 & 0.587 (0.148) & $+0.001$, 16 & 0.651 (0.141) & $+0.005$, 19\\
AUX-IDR & 0.082 & 0.028 & 0.530 (0.145) & $+0.067$, 28 & 0.518 (0.111) & $+0.148$, 29\\
Grid-SOWL & 0.057 & 0.057 & 0.529 (0.141) & $+0.056$, 29 & 0.567 (0.094) & $+0.110$, 27\\
Grid-SAL & 0.051 & 0.051 & 0.528 (0.143) & $+0.047$, 28 & 0.564 (0.101) & $+0.103$, 26\\
Broadcast-Q & 0.075 & 0.024 & 0.554 (0.141) & $+0.031$, 27 & 0.578 (0.110) & $+0.087$, 28\\
L-O & 0.411 & 0.283 & 0.541 (0.147) & $+0.043$, 26 & 0.549 (0.127) & $+0.110$, 28\\
K-O & 0.426 & 0.266 & 0.553 (0.152) & $+0.008$, 21 & 0.563 (0.158) & $+0.069$, 26\\
\emph{DWL-IDR, original (reference)} & 0.088 & 0.032 & 0.555 (0.144) & $+0.017$, 23 & 0.565 (0.118) & $+0.097$, 28\\
\emph{BC (reference)} & 0.045 & 0.045 & 0.510 (0.142) & $+0.078$, 29 & 0.479 (0.118) & $+0.187$, 29\\
\midrule
\multicolumn{7}{l}{\emph{Supported levels, $c=.10$}}\\
DASH-IDR & 0.417 & 0.221 & 0.583 (0.147) & -- & 0.648 (0.122) & --\\
DWL-IDR & 0.389 & 0.190 & 0.580 (0.149) & $+0.002$, 18 & 0.633 (0.129) & $+0.003$, 19\\
AUX-IDR & 0.159 & 0.056 & 0.528 (0.146) & $+0.054$, 28 & 0.521 (0.117) & $+0.126$, 29\\
Grid-SOWL & 0.103 & 0.103 & 0.528 (0.144) & $+0.054$, 29 & 0.561 (0.096) & $+0.090$, 25\\
Grid-SAL & 0.100 & 0.100 & 0.529 (0.142) & $+0.045$, 29 & 0.559 (0.102) & $+0.084$, 26\\
Broadcast-Q & 0.150 & 0.051 & 0.553 (0.143) & $+0.024$, 29 & 0.569 (0.107) & $+0.076$, 28\\
L-O & 0.526 & 0.380 & 0.544 (0.144) & $+0.025$, 25 & 0.565 (0.114) & $+0.068$, 25\\
K-O & 0.544 & 0.369 & 0.555 (0.150) & $+0.009$, 21 & 0.575 (0.139) & $+0.053$, 24\\
\emph{DWL-IDR, original (reference)} & 0.168 & 0.064 & 0.554 (0.143) & $+0.015$, 21 & 0.560 (0.118) & $+0.082$, 27\\
\emph{BC (reference)} & 0.087 & 0.087 & 0.511 (0.141) & $+0.073$, 29 & 0.477 (0.117) & $+0.158$, 29\\
\bottomrule
\end{tabular}